\documentclass[11pt,a4paper]{article}

\usepackage[T1]{fontenc}
\usepackage[english]{babel}

\usepackage[
  a4paper,
  margin=2.5cm
]{geometry}

\usepackage{newtxtext}

\usepackage{mathtools}
\usepackage[amsthm]{newtxmath}

\usepackage{bbm}
\usepackage{bm}
\usepackage{mathrsfs}

\mathtoolsset{showonlyrefs}

\usepackage{textcomp}
\usepackage{microtype}

\usepackage[nodisplayskipstretch]{setspace}
\usepackage{titlesec}

\titleformat{\section}[hang]
  {\normalfont\bfseries\fontsize{12}{14}\selectfont}
  {\thesection.}{0.6em}{}

\titleformat{\subsection}[hang]
  {\normalfont\bfseries\fontsize{11}{13}\selectfont}
  {\thesubsection}{0.6em}{}

\titleformat{\subsubsection}[hang]
  {\normalfont\itshape\fontsize{11}{13}\selectfont}
  {\thesubsubsection}{0.6em}{}

\titlespacing*{\section}
  {0pt}{11pt plus 2pt minus 2pt}{5pt}

\titlespacing*{\subsection}
  {0pt}{9pt plus 2pt minus 2pt}{4pt}

\titlespacing*{\subsubsection}
  {0pt}{7pt plus 2pt minus 2pt}{3pt}

\titlespacing*{\paragraph}
  {0pt}{6pt plus 1pt minus 1pt}{0.6em}

\AtBeginDocument{

    \setlength{\abovedisplayskip}{3pt plus 1pt minus 1pt}

    \setlength{\belowdisplayskip}{3pt plus 1pt minus 1pt}

    \setlength{\abovedisplayshortskip}{1pt plus 1pt minus 0pt}

    \setlength{\belowdisplayshortskip}{1pt plus 1pt minus 0pt}

    \setlength{\jot}{2pt}

}

\usepackage[table]{xcolor}

\definecolor{softgray}{gray}{0.95}
\definecolor{lightgray}{gray}{0.94}
\definecolor{sepgray}{gray}{0.78}

\definecolor{matrixgray}{gray}{0.965}
\definecolor{topgray}{gray}{0.86}
\definecolor{hypergray}{gray}{0.91}
\definecolor{selectionrowa}{gray}{0.985}
\definecolor{selectionrowb}{gray}{0.950}

\definecolor{grpA}{gray}{0.94}
\definecolor{grpB}{gray}{0.975}
\definecolor{grpC}{gray}{0.91}
\definecolor{grpD}{gray}{0.990}

\definecolor{TFBcol}{RGB}{230,120,105}
\definecolor{Matrixcol}{RGB}{120,160,35}
\definecolor{TPRFcol}{RGB}{95,190,205}
\definecolor{MFTPRFcol}{RGB}{175,120,255}

\usepackage{array}
\usepackage{booktabs}
\usepackage{caption}
\usepackage{dcolumn}
\usepackage{longtable}
\usepackage{multirow}
\usepackage{rotating}
\usepackage{siunitx}
\usepackage{tabularx}
\usepackage{threeparttable}
\usepackage{pdflscape}

\newcolumntype{L}[1]{%
  >{\raggedright\arraybackslash}p{#1}%
}

\usepackage{enumitem}
\usepackage{tasks}
\usepackage{etoolbox}

\usepackage{graphicx}
\usepackage{subcaption}

\usepackage{tikz}
\usetikzlibrary{patterns}

\usepackage{pgfplots}
\usepgfplotslibrary{fillbetween}

\pgfplotsset{compat=1.10}

\usepackage{float}

\usepackage{placeins}
\usepackage{needspace}
\usepackage{adjustbox}

\definecolor{paperlinkblue}{HTML}{007FAC}

\usepackage[
    backend=bibtex,
    style=authoryear,
    giveninits=true,
    dashed=false,
    maxcitenames=2,
    mincitenames=1,
    maxbibnames=999,
    minbibnames=999,
    uniquelist=false,
    uniquename=false
]{biblatex}

\AtEveryCite{\color{paperlinkblue}}

\AtEveryBibitem{%
  \clearfield{month}%
}

\renewbibmacro{in:}{}

\usepackage[toc]{appendix}

\usepackage{makeidx}
\makeindex

\usepackage{tcolorbox}
\usepackage{soul}
\sethlcolor{yellow}

\usepackage[
    colorlinks=true,
    linkcolor=paperlinkblue,       %
    citecolor=paperlinkblue,      %
    urlcolor=paperlinkblue,       %
    filecolor=paperlinkblue
]{hyperref}

\DeclareRobustCommand{\namedref}[3][]{\hyperref[#3]{#2~\ref*{#3}#1}}

\usepackage{etoc}

\newcommand{\kron}{\otimes}

\newcommand{\tprf}{\ensuremath{\mathit{TPRF}}}

\newcommand{\dgpsection}[1]{%
  \rowcolor{gray!30}%
  \multicolumn{15}{c}{%
    \rule{0pt}{2.4ex}\textit{#1}%
  }\\
}

\newcommand{\legendline}[2]{%
  \begin{tikzpicture}[baseline=-0.5ex]
    \draw[#1, thick] (0,0) -- (0.45,0);
    \fill[#1] (0.225,0) circle (1.4pt);
  \end{tikzpicture}
  \hspace{0.25em}{\footnotesize #2}%
}

\newcommand{\mclegend}{%
  \begin{tabular}{
    @{}c@{\hspace{0.9cm}}
    c@{\hspace{0.9cm}}
    c@{\hspace{0.9cm}}
    c@{}
  }
    \legendline{TFBcol}{True Factor Benchmark}
    &
    \legendline{Matrixcol}{Matrix MF--TPRF}
    &
    \legendline{MFTPRFcol}{MF--TPRF}
    &
    \legendline{TPRFcol}{TPRF}
  \end{tabular}
}

\newtheoremstyle{paperplain}
  {8pt plus 2pt minus 2pt}  %
  {8pt plus 2pt minus 2pt}  %
  {\itshape}                %
  {}                        %
  {\bfseries}               %
  {.}                       %
  {0.6em}                   %
  {}                        %

\newtheoremstyle{paperassumption}
  {8pt plus 2pt minus 2pt}
  {8pt plus 2pt minus 2pt}
  {\normalfont}
  {}
  {\bfseries}
  {.}
  {0.6em}
  {}

\newtheoremstyle{paperdefinition}
  {8pt plus 2pt minus 2pt}
  {8pt plus 2pt minus 2pt}
  {\normalfont}
  {}
  {\bfseries}
  {.}
  {0.6em}
  {}

\newtheoremstyle{paperremark}
  {6pt plus 2pt minus 2pt}
  {6pt plus 2pt minus 2pt}
  {\normalfont}
  {}
  {\itshape}
  {.}
  {0.6em}
  {}

\theoremstyle{paperplain}

\newtheorem{lemmaL}{Lemma}
\newtheorem{theorem}{Theorem}

\newtheorem{corollary}{Proposition}

\theoremstyle{paperassumption}
\theoremstyle{plain}
\newtheorem{matrixassumption}{Assumption}

\renewcommand{\theassumption}{A\arabic{assumption}}

\newcounter{matrixsubassumption}[matrixassumption]

\theoremstyle{paperdefinition}

\newlist{subassumptions}{enumerate}{1}

\setlist[subassumptions]{
  label=\normalfont\bfseries\theassumption.\arabic*.,
  ref=\theassumption.\arabic*,
  leftmargin=3.2em,
  labelsep=0.6em,
  topsep=3pt,
  partopsep=0pt,
  itemsep=4pt,
  parsep=0pt
}

\BeforeBeginEnvironment{subassumptions}{\leavevmode}

\theoremstyle{paperremark}

\begin{document}

\newcommand{\papertitletext}{%
  Matrix Mixed-Frequency Three-Pass Regression Filter:\\[0.10em]
  Estimation, Inference, and Nowcasting%
}

\newcommand{\paperauthors}{%
  \begingroup
  \setstretch{1}
  \renewcommand{\arraystretch}{0.85}
  \begin{tabular}{@{}
    >{\centering\arraybackslash}p{0.295\textwidth}
    >{\centering\arraybackslash}p{0.295\textwidth}
    >{\centering\arraybackslash}p{0.295\textwidth}
    @{}}
    {\fontsize{11.3}{14}\selectfont Matteo Barigozzi} &
    {\fontsize{11.3}{14}\selectfont Davide Delfino} &
    {\fontsize{11.3}{14}\selectfont Massimiliano Marcellino}
    \\[-0.15em]
    {\color{black!65}\fontsize{9.5}{11}\selectfont University of Bologna} &
    {\color{black!65}\fontsize{9.5}{11}\selectfont Aarhus University} &
    {\color{black!65}\fontsize{9.5}{11}\selectfont Bocconi University}
  \end{tabular}
  \endgroup
}

\title{%
  {\linespread{1}\fontsize{18}{22}\selectfont\bfseries
  \papertitletext\par}
}

\author{\paperauthors}

\date{}

\maketitle
\begin{abstract} 
\small

We develop the \emph{Matrix Mixed-Frequency Three-Pass Regression Filter}
(Matrix MF--TPRF) for nowcasting with high-dimensional and incomplete
matrix-valued predictor panels with mixed frequencies and ragged edges. The method exploits the multidimensional
structure of the data both to impute missing observations and to extract
target-relevant monthly matrix factors using quarterly proxies. The estimated targeted 
factors enter unit-specific U--MIDAS regressions, allowing nowcasts to be
updated every month as new information becomes available. We derive convergence rates
and asymptotic normality for the estimated loadings, targeted factors,
and regression coefficients, both for complete and imputed panels.
Monte Carlo simulations show gains in nowcast accuracy over factor models using vectorised data, particularly when irrelevant common factors are highly
persistent. In the euro-area GDP application, the gains are most
pronounced early in the quarter and in the post-COVID period, at both
the member-country and aggregate levels. 
 
\bigskip
\begingroup
\settowidth{\dimen0}{\textit{Keywords}:\ }
\noindent\textit{Keywords}:\ %
\parbox[t]{\dimexpr\linewidth-\dimen0\relax}{%
\setlength{\baselineskip}{11pt}%
Matrix factor models; Three-pass regression filter;
Targeted factor extraction; Mixed-frequency data; Missing-data imputation;
Euro-area GDP nowcasting.\par}\par
\endgroup
\vspace{4pt}

\end{abstract}
\vfill
\begin{quote}
  \footnotesize
  \noindent\rule{0.16\linewidth}{0.35pt}\par
  \smallskip
  \noindent\textit{Acknowledgements}\par
  \noindent We would like to thank seminar participants at Aarhus, ECB
  and UC Louvain for helpful comments on a previous version.
\end{quote}
\newpage

\section{Introduction}
\label{ch:introduction}

\begin{figure}[!b]
    \vspace*{-4pt}
    \captionsetup{skip=3pt}
    \noindent\raisebox{-4pt}[\height][\depth]{%
    \begin{minipage}{\linewidth}
\centering
\resizebox{0.95\textwidth}{!}{%
\begin{tikzpicture}[
    x=1cm,y=1cm,
    border/.style={draw=black!65,line width=.30pt},
    back/.style={draw=black!42,line width=.28pt},
    heading/.style={font=\small\bfseries},
    lab/.style={font=\scriptsize},
    varlab/.style={font=\fontsize{5}{6}\selectfont},
    val/.style={font=\tiny}
]

\node[heading] at (2.65,4.48) {(a) Matrix-valued time series};
\node[heading] at (10.90,4.48) {(b) Vectorised time series};

\fill[gray!13] (0.02,1.02) rectangle (4.83,4.19);
\draw[back] (0.02,1.02) rectangle (4.83,4.19);
\draw[back] (0.02,3.83) -- (4.83,3.83);
\foreach \xx in {1.32,2.20,3.08,3.58}
    \draw[back] (\xx,1.02) -- (\xx,3.83);
\node[anchor=west,lab] at (0.14,4.01) {$t=1$};

\fill[gray!9] (0.23,0.78) rectangle (5.04,3.95);
\draw[back] (0.23,0.78) rectangle (5.04,3.95);
\draw[back] (0.23,3.59) -- (5.04,3.59);
\foreach \xx in {1.53,2.41,3.29,3.79}
    \draw[back] (\xx,0.78) -- (\xx,3.59);
\node[anchor=west,lab] at (0.36,3.77) {$t=2$};
\node[lab] at (1.37,3.77) {$\cdots$};

\fill[white] (0.52,0.52) rectangle (5.33,3.66);
\draw[border] (0.52,0.52) rectangle (5.33,3.66);
\fill[gray!17] (0.52,3.31) rectangle (5.33,3.66);
\draw[border] (0.52,3.31) -- (5.33,3.31);
\node[anchor=west,lab] at (0.68,3.49) {$t=T$};

\fill[gray!11] (0.52,2.86) rectangle (5.33,3.31);
\draw[border] (0.52,2.86) -- (5.33,2.86);
\node[lab] at (1.17,3.085) {};
\node[lab] at (2.26,3.085) {GDP};
\node[lab] at (3.14,3.085) {UNM};
\node[lab] at (3.83,3.085) {$\cdots$};
\node[lab] at (4.705,3.085) {IP};

\foreach \yb in {2.392,1.456,0.520} {
    \fill[gray!5] (0.52,\yb) rectangle +(4.81,0.468);
}
\foreach \xx in {1.82,2.70,3.58,4.08}
    \draw[border] (\xx,0.52) -- (\xx,3.31);
\foreach \yy in {0.52,0.988,1.456,1.924,2.392,2.86}
    \draw[border] (0.52,\yy) -- (5.33,\yy);

\node[lab] at (1.17,2.626) {Germany};
\node[lab] at (1.17,2.158) {France};
\node[lab] at (1.17,1.690) {Italy};
\node[lab] at (1.17,1.222) {$\vdots$};
\node[lab] at (1.17,0.754) {Spain};

\foreach \yy/\ii in {2.626/1,2.158/2,1.690/3} {
    \node[val] at (2.26,\yy) {$X_{T,\ii 1}$};
    \node[val] at (3.14,\yy) {$X_{T,\ii 2}$};
    \node[lab] at (3.83,\yy) {$\cdots$};
    \node[val] at (4.705,\yy) {$X_{T,\ii p_2}$};
}
\node[lab] at (2.26,1.222) {$\vdots$};
\node[lab] at (3.14,1.222) {$\vdots$};
\node[lab] at (3.83,1.222) {$\ddots$};
\node[lab] at (4.705,1.222) {$\vdots$};
\node[val] at (2.26,0.754) {$X_{T,p_1 1}$};
\node[val] at (3.14,0.754) {$X_{T,p_1 2}$};
\node[lab] at (3.83,0.754) {$\cdots$};
\node[val] at (4.705,0.754) {$X_{T,p_1p_2}$};

\fill[gray!17] (5.90,3.05) rectangle (6.60,4.08);
\draw[border] (5.90,3.05) rectangle (6.60,4.08);
\node[lab] at (6.25,3.565) {};

\foreach \gx/\name/\ii in {
    6.60/Germany/1,
    8.80/France/2,
    11.00/Italy/3,
    13.70/Spain/p_1
} {
    \fill[gray!17] (\gx,3.55) rectangle +(2.20,0.53);
    \draw[border] (\gx,3.55) rectangle +(2.20,0.53);
    \node[lab] at ({\gx+1.10},3.815) {\name};

    \foreach \k/\namevar in {0/GDP,1/UNM,2/{$\cdots$},3/IP} {
        \pgfmathsetmacro{\vx}{\gx+0.55*\k}
        \fill[gray!11] (\vx,3.05) rectangle +(0.55,0.50);
        \draw[border] (\vx,3.05) rectangle +(0.55,0.50);
        \node[varlab] at ({\vx+0.275},3.30) {\namevar};

        \foreach \yb/\tt in {2.50/1,1.95/2,0.85/T} {
            \draw[border,fill=gray!3] (\vx,\yb) rectangle +(0.55,0.55);
            \ifnum\k=2
                \node[lab] at ({\vx+0.275},{\yb+0.275}) {$\cdots$};
            \else
                \ifnum\k=3
                    \node at ({\vx+0.275},{\yb+0.275})
                        {\resizebox{0.48cm}{!}{$X_{\tt,\ii p_2}$}};
                \else
                    \pgfmathtruncatemacro{\jj}{\k+1}
                    \node at ({\vx+0.275},{\yb+0.275})
                        {\resizebox{0.48cm}{!}{$X_{\tt,\ii\jj}$}};
                \fi
            \fi
        }
        \draw[border,fill=white] (\vx,1.40) rectangle +(0.55,0.55);
        \node[lab] at ({\vx+0.275},1.675) {$\vdots$};
    }
}

\fill[gray!17] (13.20,3.55) rectangle (13.70,4.08);
\draw[border] (13.20,3.55) rectangle (13.70,4.08);
\node[lab] at (13.45,3.815) {$\cdots$};
\fill[gray!11] (13.20,3.05) rectangle (13.70,3.55);
\draw[border] (13.20,3.05) rectangle (13.70,3.55);
\node[lab] at (13.45,3.30) {$\cdots$};
\foreach \yb in {0.85,1.40,1.95,2.50} {
    \draw[border,fill=gray!3] (13.20,\yb) rectangle (13.70,{\yb+0.55});
    \node[lab] at (13.45,{\yb+0.275}) {$\cdots$};
}

\foreach \yb/\tt in {2.50/{$1$},1.95/{$2$},1.40/{$\vdots$},0.85/{$T$}} {
    \draw[border,fill=gray!7] (5.90,\yb) rectangle +(0.70,0.55);
    \node[lab] at (6.25,{\yb+0.275}) {\tt};
}

\end{tikzpicture}%
}
\caption{A matrix-variate panel, $\mathbf X_t\in\mathbb R^{p_1\times p_2}$
for $t=1,\ldots,T$, compared with its vectorised (multivariate) time-series $\mathbf x_t=\operatorname{vec}(\mathbf X_t')\in\mathbb R^{p_1p_2}$ representation of macroeconomic indicators across countries.}
\label{fig:matrix_vs_vector_panel}
\refstepcounter{subfigure}\label{fig:matrix_panel_a}
\refstepcounter{subfigure}\label{fig:vector_panel_b}
    \end{minipage}}
\end{figure}

Timely estimates of current economic activity are central to policy-making,
yet they must often be formed before the relevant aggregate is observed.
In practice, central banks and policy institutions rely on large panels
of macroeconomic indicators, including high- and low-frequency series
released with heterogeneous publication delays, to produce real-time
estimates (nowcasts) of key aggregates such as quarterly GDP. This setting
raises two well-known challenges:
\emph{(i) parsimoniously filtering high-dimensional information to
extract the forecast-relevant signal} and \emph{(ii) handling
mixed-frequency and ragged-edge data}. Moreover, large economic shocks,
such as those induced by the COVID-19 pandemic and the recent surge in inflation, can sharply reduce the accuracy of
standard forecasting toolkits, thus motivating a reassessment of existing
nowcasting strategies, see, e.g., \textcite{eraslan2026short}
for the European Central Bank (ECB).

These challenges have been extensively addressed in the literature
on forecasting with vector-valued predictors. Diffusion-index models
provide dimensionality reduction \parencite{stock2002pcr,bai2006confidence},
while mixed-data sampling (MIDAS) regressions and state-space models
accommodate mixed-frequency and ragged-edge data
\parencite{ghysels2027econometric,giannone2008nowcasting,banbura2014maximum}.
The Three-Pass Regression Filter (TPRF) of
\textcite{kelly2015three} uses proxies, i.e., variables driven
by the same relevant factors as the forecasting target, to
filter out irrelevant common components rather than retaining
common variation regardless of its predictive relevance.
\textcite{hepenstrick2016forecasting} extend this principle to
mixed-frequency nowcasting in the Mixed-Frequency Three-Pass Regression
Filter (MF--TPRF).

A further challenge arises when predictors are organised along
economically meaningful dimensions. Collecting the same indicators
across countries gives rise to a matrix-valued time series
$\mathbf X_t\in\mathbb R^{p_1\times p_2}$, $t=1,\ldots,T$, where
$p_1$, $p_2$ and $T$ denote the numbers of countries, indicators and
months, respectively (\namedref{Figure}{fig:matrix_panel_a}). Rather
than estimating unrestricted loadings after vectorisation of $\mathbf X_t$
(\namedref{Figure}{fig:vector_panel_b}), matrix factor models exploit
dependence along both dimensions, offering gains in parsimony,
computational efficiency, and interpretability. These advantages have
motivated a growing literature on matrix and tensor factor models
\parencite{wang2019factor,yu2022projected,barigozzi2026statistical,babii2022tensor},
including applications to forecasting
\parencite{chen2026factor,cai2025matrix}. These methods, however,
primarily recover common variation rather than isolate the forecast-relevant
signal in a mixed-frequency setting. Unlike in the vector case, targeted
factor extraction requires identifying two interdependent loading spaces
through the proxies, substantially reshaping the estimation strategy
and requiring a new asymptotic theory.

To address these challenges, we develop the \emph{Matrix Mixed-Frequency Three-Pass
Regression Filter} (Matrix MF--TPRF) for nowcasting low-frequency outcomes
from high-dimensional, possibly incomplete matrix-valued predictor panels. The aim of the model is to nowcast country-specific quarterly targets, such as GDP growth, which, hereafter, we denote as $y_{i,\tau}$, $i=1,\ldots, p_1$, $\tau=1,\ldots, \mathcal T$. 

The model is characterised by three equations. First, we consider a large matrix of monthly predictors $\mathbf X_t\in\mathbb R^{p_1\times p_2}$, $t=1,\ldots, T$, with $T=3\mathcal T$, such that:
\begin{equation}\label{eq:XRFCRGC}
\mathbf X_t=\mathbf R_0\mathbf F_{0,t}\mathbf C_0'
+\mathbf R_0^{(g)}\mathbf G_{0,t}\mathbf C_0^{(g)\prime}
+\boldsymbol\Xi_{0,t},
\end{equation}
where $\mathbf F_{0,t}\in\mathbb R^{r_1\times r_2}$ and
$\mathbf G_{0,t}\in\mathbb R^{v_1\times v_2}$ contain the population
factors that are relevant and irrelevant, respectively, for
nowcasting the set of targets $y_{i,\tau}$. The two groups of factors are assumed to be uncorrelated. The population row and
column loadings are $\mathbf R_0\in\mathbb R^{p_1\times r_1}$,
$\mathbf C_0\in\mathbb R^{p_2\times r_2}$,
$\mathbf R_0^{(g)}\in\mathbb R^{p_1\times v_1}$ and
$\mathbf C_0^{(g)}\in\mathbb R^{p_2\times v_2}$, and
$\boldsymbol\Xi_{0,t}\in\mathbb R^{p_1\times p_2}$ is the idiosyncratic
component. Second, we postulate the existence of quarterly proxies $\mathbf z_\tau$ of $y_{i,\tau}$, driven by the relevant factors $\mathbf F_{0,t}$, where $t$ indicates any of the three months within quarter $\tau$. Third, the target $y_{i,\tau}$ is assumed to be driven by those same factors. 

Given this three-equation structure, we nowcast $y_{i,\tau}$ via a three-step procedure that recasts the three-pass regression filter of \textcite{kelly2015three} and \textcite{hepenstrick2016forecasting} for high-dimensional matrix-valued panels (rather than merely vectorising them), and remains operational for incomplete predictor panels with pervasive missing values (e.g., ragged-edge and asynchronous releases). First, we build proxy-predictor moments from which we identify and recover the relevant row and column loading
spaces via a principal component analysis (PCA)-based iterative projection approach. Proxies, which may also be selected on the basis of economic theory
for their close relationship with the target variable, are constructed
here sequentially, starting with an aggregate target as the initial
proxy and recursively adding its forecast residuals to generate
additional proxies if needed.
Second, via bilinear projections of $\mathbf X_t$ onto the estimated loadings we recover the targeted monthly factors $\mathbf F_{0,t}$. Third, we use these factors in unit-specific unrestricted
MIDAS (U--MIDAS) regressions to update
quarterly nowcasts, thus allowing for heterogeneous responses to shared
forecast-relevant information. 
Furthermore, to accommodate general missingness, including that arising from mixed-frequency sampling and asynchronous releases, we adopt the factor-based imputation method of \textcite{cen2025tensor}, exploiting both relevant and irrelevant common variation. The matrix structure is thus exploited sequentially both for imputation and for targeted factor extraction.

The bilinear representation in \eqref{eq:XRFCRGC} is a crucial feature of our approach, as it provides a more parsimonious and
interpretable alternative to the vector approach. In particular, while vectorising $\mathbf X_t$ ignoring its matrix structure implies a loading matrix of the relevant factors with $p_1p_2r_1r_2$ elements, \eqref{eq:XRFCRGC} implies that the loadings are in fact given by $\mathbf C_0\otimes\mathbf R_0$, so the number of elements is reduced to 
$p_1r_1+p_2r_2$. 
Moreover, the exposure of each
country--indicator pair to a relevant factor is the product of the
corresponding row and column loadings, allowing country-specific
and indicator-specific exposures to be interpreted separately.
\namedref{Figure}{fig:mc_loading_structure} illustrates this latter
advantage by comparing the loadings estimated by the Matrix and
vector MF--TPRF in a balanced version of the data-generating
process in \namedref{Section}{subsec:simulation}, with a $2\times2$
matrix of relevant factors and a $4\times1$ vector counterpart.
The estimated Kronecker-structured loadings preserve distinct
row and column patterns, whereas their unrestricted counterparts
exhibit local sign reversals.

\begin{figure}[!t]
    \vspace*{-4pt}
    \captionsetup{skip=3pt}
    \noindent\raisebox{-4pt}[\height][\depth]{%
    \begin{minipage}{\linewidth}
    \centering
    \includegraphics[
        width=0.89\textwidth,
        trim={0cm 1.25cm 0cm 1.60cm},
        clip
    ]{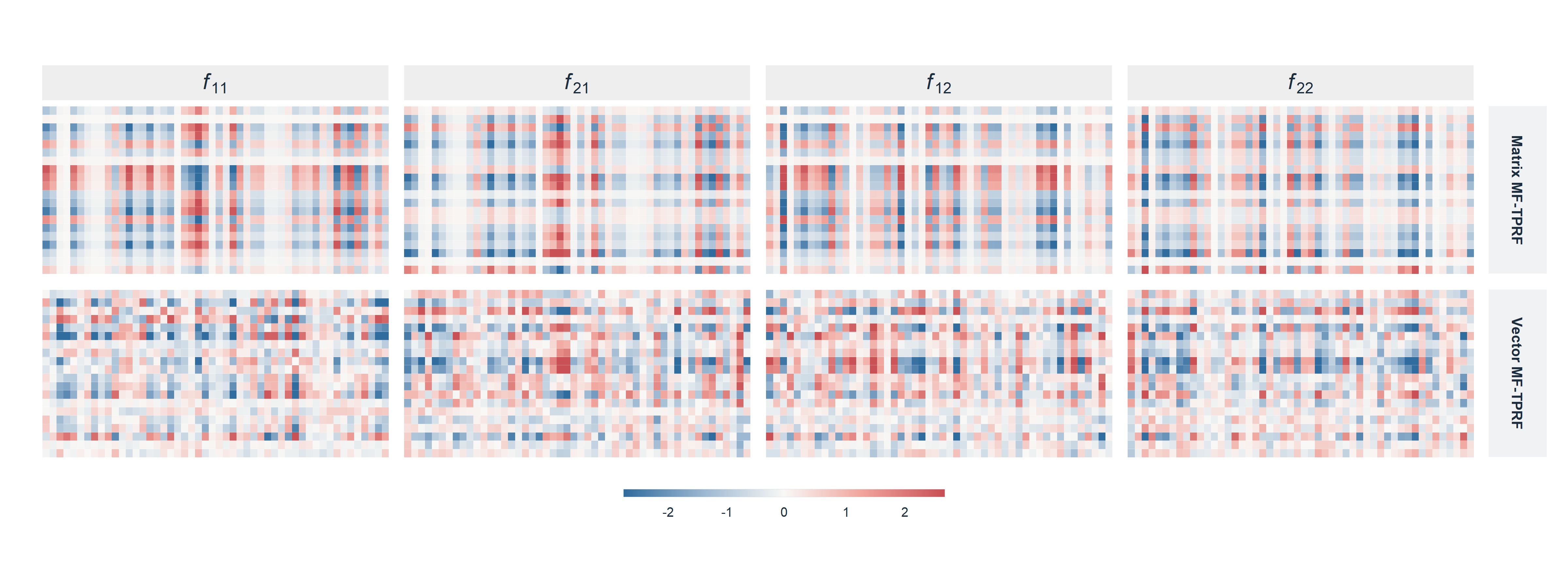}
    \caption{Kronecker-structured (Matrix MF--TPRF) and unrestricted
    (vector MF--TPRF) loadings. The four columns correspond to the loadings associated with the
    targeted factors $f_{11}$, $f_{21}$, $f_{12}$, and $f_{22}$,
    respectively.}
    \label{fig:mc_loading_structure}
    \end{minipage}}
\end{figure}

The paper makes two additional contributions. 
First, for complete panels, we derive convergence rates and asymptotic
normality for the estimated loadings, targeted factors and U--MIDAS
coefficients under suitable relative growth conditions on the time, row
and column dimensions. For imputed panels, we quantify the effects of
missingness on the estimators in all three passes. Under the stated
conditions, consistency is maintained with a non-vanishing fraction of
missing entries, while stronger conditions recover the complete-panel rates and in some cases allow us to establish asymptotic normality.
Although influential, the procedures of \textcite{kelly2015three}
and \textcite{hepenstrick2016forecasting} lack a complete asymptotic
theory for the estimated parameters. Besides extending the TPRF to
matrix-valued data, our theoretical results fill this gap, accounting
for imputed panels as well.

Second, Monte Carlo simulations assess the finite-sample accuracy
of the normal approximation for the estimated loadings, targeted
factors and U--MIDAS coefficients, and show that nowcasting gains over
vector MF--TPRF are largest when irrelevant common factors are
highly persistent. Moreover, in a pseudo-real-time
application using monthly and quarterly indicators from the EA--MD--QD
dataset of \textcite{barigozzi2024largedata}, we nowcast GDP growth for
eight euro-area countries and the euro area as a whole. Gains over vector MF--TPRF and the dynamic factor model (DFM)
are most pronounced early in the quarter, when most domestic releases are still unavailable,
and in the post-COVID period, possibly reflecting closer business-cycle
synchronisation \parencite{beck2023synchronization,de2024coherence,rodriguez2024euro}.
These results also hold when all vector benchmarks use the same matrix-imputed predictors, suggesting that the benefits extend beyond missing-data imputation.

\paragraph{Literature review.} This paper contributes to the literature on high-dimensional and
multidimensional factor models. Matrix
factor models, introduced by 
\textcite{wang2019factor}, exploit the bilinear structure of matrix-valued time series and, building on this idea, \textcite{yu2022projected} and
\textcite{chen2023statistical} develop PCA-based estimation and inference
for matrix factor models, while  \textcite{barigozzi2026statistical} and \textcite{babii2022tensor}
extend this approach to tensor factor models. These methods adapt the
multilinear algebra tools of \textcite{de2000multilinear} and \textcite{de2000best}
to high-dimensional factor models. Related work introduces dynamics
and forecasting equations in matrix and tensor settings
\parencite{chen2021autoregressive,kapetanios2021estimation,cai2025matrix,chen2026diffusion}.
\textcite{cen2025tensor} develop a Tucker factor imputation procedure
for tensor time series under general missingness patterns. More recently, \textcite{chan2024bayesian} and
\textcite{barigozzi2025estimation} have proposed a state-space approach
to handling missing observations in matrix-valued time series
(see also \cite{creal2026conditionally}).
Nevertheless, this literature remains largely non-targeted,
leaving scope for methods that use the matrix structure to isolate
variation relevant to a forecasting target, possibly
in real time and with mixed-frequency and unbalanced data.

On the other hand, the vector forecasting literature offers several approaches to targeted factor extraction. The TPRF of \textcite{kelly2015three} targets factor
extraction, and \textcite{hepenstrick2016forecasting} extend it to
mixed-frequency nowcasting using U--MIDAS regressions, drawing on
the MIDAS literature
\parencite{ghysels2004midas,ghysels2007midas,foroni2015unrestricted}. 
To address missing observations and ragged edges
in high-dimensional predictor panels, the literature has developed
several approaches.
Beyond factor-based interpolation and backdating
\parencite{angelini2002interpolation}, temporal disaggregation \parencite{chow1971best},
and balanced-panel restrictions \parencite{ludvigson2007empirical},
these include EM--PCA imputation
\parencite{stock2002macroeconomic,schumacher2008real,jin2021factor}, state-space EM and Kalman
smoothing \parencite{banbura2014maximum}, and
pure PCA methods for data completion \parencite{bai2021matrix, zhu2022high, xiong2023large}. Our Matrix MF--TPRF addresses these challenges jointly for
matrix-valued panels, preserving the bilinear structure while targeting the variation most relevant for real-time forecasting with ragged-edge data.
While the analysis focuses on matrix-valued data, the framework
naturally extends to higher-order tensor structures, accommodating
additional dimensions such as sectors or regions.

\paragraph{Structure of the paper.} \namedref{Section}{ch:methodology} introduces the Matrix MF--TPRF, including estimation, nowcasting, and missing-data treatment. \namedref{Section}{subsec:Tuning_params_TPRF} discusses proxy
and tuning-parameter selection. \namedref{Section}{ch:Theoretical_results} presents the theoretical results. \namedref{Section}{subsec:simulation} reports the Monte Carlo evidence, and \namedref{Section}{subsec:real_data} evaluates euro-area GDP growth nowcasts. \namedref{Section}{ch:conclusion} concludes. Proofs and additional theoretical, simulation, and empirical
materials are collected in \namedref{Appendices}{sec:app_asymptotic_theory}, \ref{sec:app_B}, and~\ref{sec:app_C}, respectively.
\paragraph{Notation.}
\label{par:notation}

Throughout the paper, scalars are in plain type, vectors in bold lowercase, and matrices
in bold uppercase. A subscript $0$ marks population quantities.
The indices $t$ and $\tau$ denote months and quarters, respectively.
The operator \emph{vec} stacks columns, and $\otimes$ and $\circ$
denote Kronecker and Hadamard products. We use $\|\cdot\|_2$ for the
Euclidean norm and $\|\cdot\|_F$, $\|\cdot\|$, and $\|\cdot\|_{\max}$
for the Frobenius, spectral, and entrywise maximum norms, respectively.
$\mathbf I_n$ is the identity matrix of order $n$. For symmetric
$\mathbf A$, $\mu_r(\mathbf A)$ is its $r$-th largest eigenvalue and
$\mathcal U_r(\mathbf A)$ collects its leading $r$ orthonormal
eigenvectors. We use standard notation for stochastic orders and
convergence.

\section{Methodology}
\label{ch:methodology}

\subsection{The Matrix Mixed-Frequency Three-Pass Regression Filter}
\label{sec:mf_tprf}

Macroeconomic predictor panels are often naturally organised along
two economically meaningful dimensions, such as countries and
indicators. Preserving this matrix structure allows us to exploit
common variation along both dimensions, providing a parsimonious
representation of the data and a direct economic interpretation of
row and column loadings. The TPRF of \textcite{kelly2015three} and its
mixed-frequency version (MF--TPRF) by \textcite{hepenstrick2016forecasting}
use proxies to identify a single loading space for vector-valued
predictors. Extending these methods to matrix-valued predictors is not straightforward as the proxy--predictor moments depend on
two interdependent loading spaces and projection along one
dimension helps estimate the space along the other. This leads to substantial changes in the estimation procedure and asymptotic analysis.

To address this challenge, we introduce the 
\emph{Matrix Mixed-Frequency Three-Pass Regression Filter}
(Matrix MF--TPRF), which combines proxy-based targeting with 
bilinear factor estimation. As in the MF--TPRF, quarterly 
proxies drive the extraction of target-relevant monthly 
factors, while temporal aggregation and U--MIDAS regressions 
accommodate the frequency mismatch between predictors and 
quarterly targets. The proposed framework exploits shared 
forecast-relevant information across units while allowing for 
heterogeneous unit-specific responses in real-time forecasting.

\subsubsection{The model}
\label{subsub:Model-Matrix-MF-TPRF}

At the monthly frequency, let
$\mathbf X_t\in\mathbb R^{p_1\times p_2}$,
for $t=1,\dots,T$, denote the complete predictor matrix,
where rows index units and columns index variables.
For each quarter $\tau=1,\dots,\mathcal T$, with
$\mathcal T=\lfloor T/3\rfloor$, let $y_{i,\tau}\in\mathbb R$ denote
the quarterly target for unit $i=1,\dots,p_1$, and let
$\mathbf z_\tau\in\mathbb R^L$ denote a low-dimensional vector
of quarterly proxies selected for their relation to the target,
as discussed in detail in \namedref{Section}{subsec:Tuning_params_TPRF}.
Predictors and proxies are centred and standardised prior
to estimation.

We assume that the monthly predictor panel is driven by
a relevant factor matrix
$\mathbf F_{0,t}\in\mathbb R^{r_1\times r_2}$,
with row and column loadings
$\mathbf R_0\in\mathbb R^{p_1\times r_1}$
and
$\mathbf C_0\in\mathbb R^{p_2\times r_2}$,
and an irrelevant factor matrix
$\mathbf G_{0,t}\in\mathbb R^{v_1\times v_2}$,
with corresponding loadings
$\mathbf R_0^{(g)}\in\mathbb R^{p_1\times v_1}$
and
$\mathbf C_0^{(g)}\in\mathbb R^{p_2\times v_2}$.
Let
$\boldsymbol\Xi_{0,t}\in\mathbb R^{p_1\times p_2}$
denote the idiosyncratic component.
The resulting bilinear factor representation is
\begin{equation}
\mathbf X_t
=
\mathbf R_0\mathbf F_{0,t}\mathbf C_0'
+
\mathbf R_0^{(g)}\mathbf G_{0,t}
\mathbf C_0^{(g)\prime}
+
\boldsymbol\Xi_{0,t}.
\label{eq:mmftprf_X_decomp}
\end{equation}
To relate the monthly relevant factors to quarterly targets
and proxies, define
$\mathbf f_{0,t}:=\operatorname{vec}(\mathbf F_{0,t})
\in\mathbb R^{r_f}$,
where $r_f=r_1r_2$.
The three within-quarter factor blocks, for
$m=1,2,3$, are defined as
\begin{equation}
\mathbf f_{0,\tau}^{(1)}
:=
\mathbf f_{0,3\tau-2},
\qquad
\mathbf f_{0,\tau}^{(2)}
:=
\mathbf f_{0,3\tau-1},
\qquad
\mathbf f_{0,\tau}^{(3)}
:=
\mathbf f_{0,3\tau}.
\label{eq:Factors_within_quarter_blocks}
\end{equation}
The quarterly target and proxy equations are then specified as
\begin{align}
y_{i,\tau}
&=
\alpha_{\mathrm{int},i,0}
+
\boldsymbol\alpha_{i,1,0}'
\mathbf f_{0,\tau}^{(1)}
+
\boldsymbol\alpha_{i,2,0}'
\mathbf f_{0,\tau}^{(2)}
+
\boldsymbol\alpha_{i,3,0}'
\mathbf f_{0,\tau}^{(3)}
+
\nu_{0,i,\tau},
\qquad i=1,\dots,p_1,
\label{eq:mmftprf_y}
\\
\mathbf z_\tau
&=
\boldsymbol\Lambda_{1,0}\mathbf f_{0,\tau}^{(1)}
+
\boldsymbol\Lambda_{2,0}\mathbf f_{0,\tau}^{(2)}
+
\boldsymbol\Lambda_{3,0}\mathbf f_{0,\tau}^{(3)}
+
\boldsymbol\upsilon_{0,\tau},
\label{eq:mmftprf_z}
\end{align}
where
$\boldsymbol\alpha_{i,m,0}\in\mathbb R^{r_f}$
and
$\boldsymbol\Lambda_{m,0}\in\mathbb R^{L\times r_f}$,
for $m=1,2,3$.
Proxies in \eqref{eq:mmftprf_z} are central in the model as they share the same relevant factors as the targets in \eqref{eq:mmftprf_y} and allow irrelevant variation in
\eqref{eq:mmftprf_X_decomp} to be filtered out,
while retaining the relevant signal under
the identification conditions formalised in
\namedref{Section}{ch:Theoretical_results}.

Quarterly proxies need to capture the signal in a monthly predictor panel and this requires aligning the predictor panel at a lower frequency. Thus, let $\mathcal L$ denote the monthly lag operator and $\omega_j(\mathcal L)$ the temporal aggregation operator
for indicator $j$.
In particular, flows are typically aggregated using
$\omega_j(\mathcal L)=1+\mathcal L+\mathcal L^2$,
while stocks use
$\omega_j(\mathcal L)=\frac13(1+\mathcal L+\mathcal L^2)$.
We assume that the resulting quarterly predictor matrix
admits a factor representation with the same time-invariant
row and column loadings as the monthly panel, as specified
in \namedref{Assumption}{ass:matrix_B} in \namedref{Section}{ch:Theoretical_results}.
Denoting the quarterly relevant and irrelevant matrix factors by
$\mathbf F_{0,\tau}$ and $\mathbf G_{0,\tau}$,
and the idiosyncratic component by
$\boldsymbol\Xi_{0,\tau}$, we obtain
\begin{equation}
\mathbf X_\tau
=
\mathbf R_0\mathbf F_{0,\tau}\mathbf C_0'
+
\mathbf R_0^{(g)}\mathbf G_{0,\tau}
\mathbf C_0^{(g)\prime}
+
\boldsymbol\Xi_{0,\tau}.
\label{eq:matrix_C_factor_representation}
\end{equation}

To isolate the relevant component, we impose
proxy orthogonality with respect to the irrelevant
factors and idiosyncratic disturbances,
$\mathbb E[z_\tau^{(\ell)}\mathbf G_{0,\tau}]=\mathbf 0$
and
$\mathbb E[z_\tau^{(\ell)}\boldsymbol\Xi_{0,\tau}]=\mathbf 0$,
for $\ell=1,\dots,L$, as stated more formally later in
\namedref{Assumptions}{ass:matrix_A} and~\ref{ass:matrix_C} in
\namedref{Section}{ch:Theoretical_results}.
Consequently, the population proxy--predictor moments retain only the
relevant component of the quarterly panel and satisfy
\begin{equation}
\mathbf M_{\ell,0}
:=
\mathbb E[z_\tau^{(\ell)}\mathbf X_\tau]
=
\mathbf R_0
\mathbb E[z_\tau^{(\ell)}\mathbf F_{0,\tau}]
\mathbf C_0',
\qquad
\ell=1,\dots,L.
\label{eq:matrix_proxy_predictor_moments}
\end{equation}

Finally, the proxy relevance condition in
\namedref{Assumption}{ass:matrix_A} ensures that the
population proxy--predictor moments jointly
identify both loading spaces. In particular,
\begin{equation}
\operatorname{rank}\left(
\sum_{\ell=1}^{L}
\mathbf M_{\ell,0}\mathbf M_{\ell,0}'
\right)=r_1,
\qquad
\operatorname{rank}\left(
\sum_{\ell=1}^{L}
\mathbf M_{\ell,0}'\mathbf M_{\ell,0}
\right)=r_2.
\label{eq:matrix_proxy_relevance_rank}
\end{equation}

To distinguish relevant and irrelevant sources
of common variation, their loading spaces are also
assumed orthogonal in both dimensions:
$\mathbf R_0'\mathbf R_0^{(g)}=\mathbf 0$
and
$\mathbf C_0'\mathbf C_0^{(g)}=\mathbf 0$.
Furthermore, the loading matrices satisfy the
asymptotic normalisations
$p_1^{-1}\mathbf R_0'\mathbf R_0\to\mathbf I_{r_1}$
and
$p_2^{-1}\mathbf C_0'\mathbf C_0\to\mathbf I_{r_2}$,
with analogous conditions for the irrelevant
loadings.
Together with uniformly bounded loading entries,
these restrictions ensure pervasive common factors, as detailed in
\namedref{Assumption}{ass:matrix_B}.

Finally, we allow for general patterns of missing observations
in the predictor panel arising from mixed-frequency sampling
or asynchronous data releases by applying the factor-based
tensor imputation approach of \textcite{cen2025tensor}
before estimating Matrix MF--TPRF
(see \namedref{Section}{subsubsec:EM_tensor}).

\subsubsection{Estimation}
\label{subsub:Estimation-Matrix-MF-TPRF}

The estimation proceeds in three steps. Pass~1 estimates row and
column loading spaces from quarterly targeted moments via a bilinear
reduced-rank approximation. Pass~2 recovers monthly targeted factors. Finally,
Pass~3 links their within-quarter blocks to quarterly targets through
U--MIDAS regressions.

\paragraph{Pass 1}

The first pass identifies the row and column
loading spaces by exploiting the relationship between quarterly
proxies and the quarterly-aligned predictor panel in
\eqref{eq:matrix_C_factor_representation}.
For each proxy component $z_\tau^{(\ell)}$, for $\ell=1,\dots,L$,
we construct the sample proxy--predictor moment matrix
\begin{equation}
\widehat{\mathbf M}_\ell
:=
\frac{1}{\mathcal T}
\sum_{\tau=1}^{\mathcal T}
z_\tau^{(\ell)}\mathbf X_\tau
\in\mathbb R^{p_1\times p_2}.
\label{eq:matrix_pass1_sample_moments}
\end{equation}
Under proxy orthogonality, the corresponding population
moments $\mathbf M_{\ell,0}$ in \eqref{eq:matrix_proxy_predictor_moments}
retain only the relevant component, while proxy
relevance ensures identification of the row and column
loading spaces.
When relevant factors dominate common variation,
these spaces may coincide with the leading directions
recovered by non-targeted tensor PCA
\parencite{babii2022tensor}.

We first obtain initial loading-space estimates through
the spectral decomposition of the proxy-weighted
moment matrices. Specifically, define
\begin{equation}
\widehat{\mathbf S}_R^{(0)}
:=
\sum_{\ell=1}^{L}
\widehat{\mathbf M}_\ell
\widehat{\mathbf M}_\ell',
\qquad
\widehat{\mathbf S}_C^{(0)}
:=
\sum_{\ell=1}^{L}
\widehat{\mathbf M}_\ell'
\widehat{\mathbf M}_\ell.
\label{eq:matrix_pass1_initial_gram}
\end{equation}
The initial row and column loading estimators are
\begin{equation}
\widehat{\mathbf R}^{(0)}
=
\sqrt{p_1}\,
\mathcal U_{r_1}
\left(\widehat{\mathbf S}_R^{(0)}\right),
\qquad
\widehat{\mathbf C}^{(0)}
=
\sqrt{p_2}\,
\mathcal U_{r_2}
\left(\widehat{\mathbf S}_C^{(0)}\right),
\label{eq:matrix_pass1_initial_loadings}
\end{equation}
where $\mathcal U_r(\mathbf A)$ collects the orthonormal eigenvectors
associated with the $r$ largest eigenvalues of $\mathbf A$.

To improve these initial estimates, we exploit the
bilinear structure by projecting the proxy-weighted
moments onto the estimated loading space along the
complementary dimension, following the projected
estimation approach of \textcite{yu2022projected}.
Starting from the estimated column loading space,
the projected row covariance matrix and the refined
row loadings are
\begin{equation}
\widehat{\mathbf S}_R^{(1)}
:=
\sum_{\ell=1}^{L}
\widehat{\mathbf M}_\ell
\frac{
\widehat{\mathbf C}^{(0)}
\widehat{\mathbf C}^{(0)\prime}
}{p_2}
\widehat{\mathbf M}_\ell',
\qquad
\widehat{\mathbf R}^{(1)}
=
\sqrt{p_1}\,
\mathcal U_{r_1}
\left(\widehat{\mathbf S}_R^{(1)}\right).
\label{eq:matrix_pass1_projected_row}
\end{equation}
The updated row loading space is then used to refine
the column loadings:
\begin{equation}
\widehat{\mathbf S}_C^{(1)}
:=
\sum_{\ell=1}^{L}
\widehat{\mathbf M}_\ell'
\frac{
\widehat{\mathbf R}^{(1)}
\widehat{\mathbf R}^{(1)\prime}
}{p_1}
\widehat{\mathbf M}_\ell,
\qquad
\widehat{\mathbf C}^{(1)}
=
\sqrt{p_2}\,
\mathcal U_{r_2}
\left(\widehat{\mathbf S}_C^{(1)}\right).
\label{eq:matrix_pass1_projected_column}
\end{equation}
Throughout, the column signs of $\widehat{\mathbf R}^{(1)}$ and
$\widehat{\mathbf C}^{(1)}$ are fixed using the same sign
convention as in \namedref[(ii)]{Assumption}{ass:matrix_B}.
Each projection filters out residual variation outside the estimated
loading space in one dimension, improving the signal-to-noise ratio
for spectral estimation of the loadings in the other. We retain a single row--column projection, although
further iterations are possible.
Indeed, in related tensor factor models,
\textcite{barigozzi2026statistical} show that
one-step projection can already attain the oracle
convergence rate under suitable conditions.
We further notice that the projected updates are the conditional maximisers
of a concentrated least-squares criterion, as derived
in \namedref{Appendix}{subsec:step1-derivations}.

Finally, the relevant factor dimensions $r_1$ and $r_2$
are selected by adapting the iterative eigenvalue-ratio
(ER) procedure of \textcite{yu2022projected} to the
proxy-weighted moments (see
\namedref{Section}{subsec:Tuning_params_TPRF}).

\paragraph{Pass 2}

In the second pass, we recover the monthly targeted factor matrices
by linear projection of $\mathbf X_t$ onto the row and
column loading spaces estimated in Pass~1. Since the estimated loadings satisfy
$\widehat{\mathbf R}^{(1)\prime}\widehat{\mathbf R}^{(1)}
= p_1\mathbf I_{r_1}$ and
$\widehat{\mathbf C}^{(1)\prime}\widehat{\mathbf C}^{(1)}
= p_2\mathbf I_{r_2}$, the resulting normalised factor estimator is
\begin{equation}
\widehat{\mathbf F}^{\tprf}_t
=
\frac{1}{p_1p_2}
\widehat{\mathbf R}^{(1)\prime}
\mathbf X_t
\widehat{\mathbf C}^{(1)},
\qquad
t=1,\dots,T.
\label{eq:matrix_pass2_factor_estimator}
\end{equation}

\paragraph{Pass 3}

Finally, Pass~3 estimates a unit-specific quarterly
U--MIDAS regression of the target on the monthly
targeted factors recovered in Pass~2.
To construct the regressors, we vectorise the estimated
monthly factor matrices as
$\widehat{\mathbf f}_t^{\tprf}
:=\operatorname{vec}(\widehat{\mathbf F}_t^{\tprf})
\in\mathbb R^{\widehat r_f}$,
where $\widehat r_f=\widehat r_1\widehat r_2$.
Following \eqref{eq:Factors_within_quarter_blocks},
the estimated within-quarter factor blocks are
$\widehat{\mathbf f}_\tau^{\tprf,(m)}
:=\widehat{\mathbf f}_{3\tau-3+m}^{\tprf}$,
for $m=1,2,3$.

For each unit $i=1,\dots,p_1$, the static
U--MIDAS regression is specified as
\begin{equation}
y_{i,\tau}
=
\beta_{\mathrm{int},i}
+
\boldsymbol{\beta}_{i}^{(1)\prime}
\widehat{\mathbf f}_{\tau}^{\tprf,(1)}
+
\boldsymbol{\beta}_{i}^{(2)\prime}
\widehat{\mathbf f}_{\tau}^{\tprf,(2)}
+
\boldsymbol{\beta}_{i}^{(3)\prime}
\widehat{\mathbf f}_{\tau}^{\tprf,(3)}
+
\eta_{i,\tau},
\qquad
\tau=1,\dots,\mathcal T.
\label{eq:matrix_mf_tprf_step3}
\end{equation}

The monthly targeted factors enter the quarterly
regression through separate within-quarter blocks,
preserving the U--MIDAS structure.
When nowcasting an aggregate rather than a unit-specific
target, $y_{i,\tau}$ in
\eqref{eq:matrix_mf_tprf_step3} is replaced by the
aggregate target $y_\tau$, which also serves as the
scalar proxy under the aggregate-target design described
in \namedref{Section}{subsec:Tuning_params_TPRF}.
The estimation procedure in Passes~1--2 remains unchanged.

\subsubsection{Nowcasting}
\label{subsubsec:nowcast_matrix_mftprf}

Using the U--MIDAS coefficients estimated in Pass~3,
we can now construct unit-specific real-time nowcasts for
$i=1,\dots,p_1$ by combining them with the targeted
monthly factors recovered in Pass~2 as new information
becomes available throughout the quarter.
Since the bilinear structure has already been exploited
during factor extraction, the estimated matrix factors
are vectorised for the forecasting regression.
Thus, as monthly releases arrive, the nowcast for month
$m=1,2,3$ incorporates an additional block of
contemporaneous targeted factors:
\begin{equation}
\begin{aligned}
\widehat y_{i,\tau}^{(1)}
&=
\widehat{\beta}_{\mathrm{int},i}
+
\widehat{\boldsymbol{\beta}}_{i}^{(1)\prime}
\widehat{\mathbf f}_{\tau}^{TPRF,(1)},
\\[6pt]
\widehat y_{i,\tau}^{(2)}
&=
\widehat{\beta}_{\mathrm{int},i}
+
\widehat{\boldsymbol{\beta}}_{i}^{(1)\prime}
\widehat{\mathbf f}_{\tau}^{TPRF,(1)}
+
\widehat{\boldsymbol{\beta}}_{i}^{(2)\prime}
\widehat{\mathbf f}_{\tau}^{TPRF,(2)},
\\[6pt]
\widehat y_{i,\tau}^{(3)}
&=
\widehat{\beta}_{\mathrm{int},i}
+
\widehat{\boldsymbol{\beta}}_{i}^{(1)\prime}
\widehat{\mathbf f}_{\tau}^{TPRF,(1)}
+
\widehat{\boldsymbol{\beta}}_{i}^{(2)\prime}
\widehat{\mathbf f}_{\tau}^{TPRF,(2)} +
\widehat{\boldsymbol{\beta}}_{i}^{(3)\prime}
\widehat{\mathbf f}_{\tau}^{TPRF,(3)}.
\end{aligned}
\label{eq:matrix_mftprf_nowcast_vintages}
\end{equation}

Direct aggregate nowcasts can be obtained analogously
by replacing $y_{i,\tau}$ with the aggregate quarterly
target $y_\tau$, understood as the weighted aggregate counterpart of the unit-specific outcomes.

Finally, as diffusion-index forecasting regressions
often incorporate dynamic terms that may improve
forecast performance \parencite[see, e.g.][]{stock2002macroeconomic},
we also allow for $P_\rho$ autoregressive lags of the target
and $P_f$ quarterly lags of the within-quarter factor
blocks in the empirical analysis.\footnote{In this case, lag orders are
selected as described in
\namedref{Section}{subsec:Tuning_params_TPRF} and the nowcast specification for month $m=1,2,3$ is
{\normalsize
\setlength{\abovedisplayskip}{1pt}
\setlength{\belowdisplayskip}{1pt}
\setlength{\abovedisplayshortskip}{1pt}
\setlength{\belowdisplayshortskip}{1pt}
\[
\widehat y_{i,\tau}^{(m)}=\widehat{\beta}_{\mathrm{int},i}+\sum_{p_\rho=1}^{P_\rho}\widehat{\rho}_{i,p_\rho}\,y_{i,\tau-p_\rho}+\sum_{p_f=1}^{P_f}\sum_{j=1}^{3}\widehat{\boldsymbol{\beta}}_{i,p_f}^{(j)\prime}\widehat{\mathbf f}_{\tau-p_f}^{TPRF,(j)}+\sum_{j=1}^{m}\widehat{\boldsymbol{\beta}}_{i}^{(j)\prime}\widehat{\mathbf f}_{\tau}^{TPRF,(j)}.
\]
}}

\subsubsection{Handling missing values}
\label{subsubsec:EM_tensor}

To accommodate general patterns of missing observations,
including structural missingness arising from mixed-frequency
sampling and ragged-edge releases, we complete the predictor
panel using the matrix (order-two tensor) version of the
"all-purpose" imputation method by \textcite{cen2025tensor},
which extends the re-weighted covariance approach of
\textcite{xiong2023large}.
Since \eqref{eq:mmftprf_X_decomp} contains both relevant
and irrelevant common components, imputation is
non-targeted. Thus, we recover the joint low-rank structure
before the irrelevant component is filtered out through
the procedure in \namedref{Section}{subsub:Estimation-Matrix-MF-TPRF}.

Let $\mathbf X_t\in\mathbb R^{p_1\times p_2}$ denote
the latent monthly predictor matrix, considered after
centring and standardisation, and let
$\mathbf O_t\in\{0,1\}^{p_1\times p_2}$ denote its
observation indicator, with $O_{i,j,t}=1$ if
$X_{i,j,t}$ is observed and zero otherwise.
Let $\mathbf A_0\in\mathbb R^{p_1\times\widetilde r_1}$ and
$\mathbf B_0\in\mathbb R^{p_2\times\widetilde r_2}$ be orthonormal
bases for the column spaces of $[\mathbf R_0,\mathbf R_0^{(g)}]$
and $[\mathbf C_0,\mathbf C_0^{(g)}]$, respectively. Let
$\mathbf K_{0,t}\in\mathbb R^{\widetilde r_1\times\widetilde r_2}$
denote the joint factor matrix in these bases. Additionally, define $\widetilde{\mathcal X}_t$ as the joint common component, so
\begin{equation}
\mathbf X_t=\widetilde{\mathcal X}_t+\boldsymbol\Xi_{0,t}=\mathbf A_0\mathbf K_{0,t}\mathbf B_0'+\boldsymbol\Xi_{0,t}.
\label{eq:tensor_factor_model}
\end{equation}
To estimate the row and column loading spaces,
we reconstruct their sample covariance matrices using
only jointly observed entries.
For each pair of rows $i,i'$ at column $j$, define
$\psi^{(1)}_{ii',j}
:=\{t\leq T:O_{i,j,t}=O_{i',j,t}=1\}$.
Similarly, for each pair of columns $j,j'$ at row $i$,
define
$\psi^{(2)}_{jj',i}
:=\{t\leq T:O_{i,j,t}=O_{i,j',t}=1\}$.
Using pairwise-overlapping observations, the re-weighted
row and column covariance estimators are
\begin{equation}
(\widehat{\boldsymbol{\Sigma}}^{imp}_{\mathrm{R}})_{ii'}
=
\sum_{j=1}^{p_2}
\frac{
\sum_{t\in\psi^{(1)}_{ii',j}}
X_{i,j,t}X_{i',j,t}
}{
|\psi^{(1)}_{ii',j}|
},
\qquad
(\widehat{\boldsymbol{\Sigma}}^{imp}_{\mathrm{C}})_{jj'}
=
\sum_{i=1}^{p_1}
\frac{
\sum_{t\in\psi^{(2)}_{jj',i}}
X_{i,j,t}X_{i,j',t}
}{
|\psi^{(2)}_{jj',i}|
}.
\label{eq:Sigma_col_rew}
\end{equation}

The observation-pattern condition (O1) of
\textcite{cen2025tensor} assumes that missingness is
independent of the factor and error processes and that
the proportions of joint observations in both modes
are uniformly bounded below by some $\psi_0>0$,
with probability approaching one.
This allows general missingness patterns while ensuring
sufficient overlap for covariance estimation.

The imputation ranks $\widetilde r_1$ and
$\widetilde r_2$ are selected using the iterative
eigenvalue-ratio (ER) procedure of
\textcite{yu2022projected}, applied to the
non-targeted predictor panel
(see \namedref{Section}{subsec:Tuning_params_TPRF}).
Since imputation recovers the joint common structure,
its selected ranks may exceed the estimated relevant
dimensions $r_1$ and $r_2$ of Matrix MF--TPRF.
The estimated loading spaces are obtained by PCA as
$\widehat{\mathbf A}
=
\mathcal U_{\widetilde r_1}
\!\left(\widehat{\boldsymbol{\Sigma}}^{imp}_{\mathrm{R}}\right)$,
and $\widehat{\mathbf B}
=
\mathcal U_{\widetilde r_2}
\!\left(\widehat{\boldsymbol{\Sigma}}^{imp}_{\mathrm{C}}\right)$,
where $\mathcal U_r(\cdot)$ collects the eigenvectors
associated with the $r$ largest eigenvalues.

Let $\mathbf x_t=\operatorname{vec}(\mathbf X_t)\in\mathbb R^{p_1p_2}$
and $\mathbf o_t=\operatorname{vec}(\mathbf O_t)\in\{0,1\}^{p_1p_2}$,
with $\operatorname{diag}(\mathbf o_t)$ the $(p_1p_2)\times(p_1p_2)$
matrix with diagonal $\mathbf o_t$. Least squares on the observed entries gives
\begin{equation}
\operatorname{vec}(\widehat{\mathbf K}_t)=\left[(\widehat{\mathbf B}\otimes\widehat{\mathbf A})'\operatorname{diag}(\mathbf o_t)(\widehat{\mathbf B}\otimes\widehat{\mathbf A})\right]^{-1}(\widehat{\mathbf B}\otimes\widehat{\mathbf A})'\operatorname{diag}(\mathbf o_t)\mathbf x_t.
\label{eq:tensor_core_ls}
\end{equation}
The fitted common component is
$\widehat{\widetilde{\mathcal X}}_t
=\widehat{\mathbf A}\widehat{\mathbf K}_t\widehat{\mathbf B}'$,
and the completed predictor matrix is
\begin{equation}
\widetilde{\mathbf X}_t
=
\mathbf O_t\circ\mathbf X_t
+
(\mathbf 1-\mathbf O_t)
\circ\widehat{\widetilde{\mathcal X}}_t,
\qquad t=1,\dots,T.
\end{equation}

We apply the same three-pass procedure to the completed panel, using
the same quarterly aggregation and no further standardisation.
Pass~1 yields the row and column loading estimates
$\widehat{\mathbf R}^{(1),\mathrm{imp}}$ and
$\widehat{\mathbf C}^{(1),\mathrm{imp}}$, which Pass~2 uses to project
the completed monthly predictors and recover the targeted factors
$\widehat{\mathbf F}^{\tprf,\mathrm{imp}}_t$.
\space

\section{Proxy selection and tuning parameters}
\label{subsec:Tuning_params_TPRF}

The Matrix MF--TPRF requires selecting the imputation
ranks $(\widetilde r_1,\widetilde r_2)$, the number of
quarterly proxies $L$, and the relevant factor dimensions
$(r_1,r_2)$. Additionally, for the empirical analysis we also allow for the selection of U--MIDAS lag orders
$(P_\rho,P_f)$. In this section we discuss the tuning choices used in the Matrix MF--TPRF implementations and provide some discussion on the proxy selection.

\paragraph{Number of factors for imputation.}

The number of pervasive factors used in the imputation
step is selected using an eigenvalue-ratio (ER) criterion
in both implementations. The vector procedure selects
a single imputation rank, while the matrix procedure
selects separate row and column ranks.

In the vector MF--TPRF, the imputation rank
$\widetilde r$ is selected following
\textcite{ahn2013eigenvalue}, as
$\widetilde r
=\arg\max_{1\leq k\leq k_{\max}}
\widehat\mu_k/\widehat\mu_{k+1}$,
where $\widehat\mu_k$ denotes the $k$-th largest
eigenvalue of the re-weighted covariance matrix
$\widehat{\boldsymbol{\Sigma}}$. On the other hand, for the
Matrix MF--TPRF, the imputation ranks
$\widetilde r_1$ and $\widetilde r_2$ are selected
using the iterative ER procedure of
\textcite{yu2022projected}, applied to the
re-weighted covariance matrices
$\widehat{\boldsymbol{\Sigma}}^{imp}_{\mathrm{R}}$ and
$\widehat{\boldsymbol{\Sigma}}^{imp}_{\mathrm{C}}$, thus capturing both relevant and irrelevant
common variation, as discussed in
\namedref{Section}{subsubsec:EM_tensor}.

\paragraph{Proxy selection and number of proxies.}

Following \textcite{kelly2015three}, proxies
are variables whose common components span the
target-relevant factor space while excluding
target-irrelevant variation.
In the TPRF, and hence in the vector MF--TPRF,
proxies may be theory-based or automatically
constructed.

Automatic construction starts from the quarterly
target, yielding the so-called \emph{target--proxy TPRF},
which is sufficient when a single relevant factor
drives the target. With multiple relevant factors,
additional proxies are constructed recursively
from the residuals of the preceding TPRF forecast.
With centred and standardised predictors, no
intercepts in the first two passes, and automatically
constructed proxies, the procedure is equivalent
to partial least squares.

In Matrix MF--TPRF, we extend this approach through
the \emph{aggregate-target design}, using a
cross-unit aggregate target as the initial proxy
and recursively constructing additional proxies
from its forecast residuals.
Pass~1 identifies loading spaces relevant to
the aggregate target, while Pass~3 uses the
monthly factors in unit-specific U--MIDAS
regressions to capture heterogeneous dynamics across countries.

For automatically constructed proxies, the number
$L$ is selected using a BIC criterion adjusted for
the effective degrees of freedom, following
\textcite{kelly2015three} and
\textcite{kramer2011degrees}.
For each candidate $L$, let
$\widehat y_{\tau\mid\tau-1}^{(L)}$ denote the
in-sample one-step-ahead fitted value from the
auxiliary three-pass regression.
After centring and standardisation, define
$\mathrm{RSS}(L)
=\sum_{\tau=2}^{\mathcal T}
(y_\tau-\widehat y_{\tau\mid\tau-1}^{(L)})^2$
and $n=\mathcal T-1$.

The selection criterion is
\begin{equation}
\mathrm{BIC}(L)
=
\frac{\mathrm{RSS}(L)}{n}
+
\frac{\log(n)}{n}
\widehat{\sigma}_L^2
\widehat{\mathrm{DoF}}(L),
\qquad
\widehat{\sigma}_L^2
=
\frac{\mathrm{RSS}(L)}
{n-\widehat{\mathrm{DoF}}(L)}.
\label{eq:matrix_proxy_BIC}
\end{equation}
Here, $\widehat{\mathrm{DoF}}(L)$ is computed
using the Krylov-based PLS procedure of
\textcite{kramer2011degrees}, accounting for
the additional complexity induced by the
target-dependent construction of the factors.
The selected number of proxies is
$\widehat L
=\arg\min_{1\leq L\leq L_{\max}}\mathrm{BIC}(L)$.

The criterion is applied separately to each
target in vector MF--TPRF and to the aggregate
target in the aggregate-target matrix design.
In the latter case, proxy selection is performed
using an auxiliary regression based on the
vectorised quarterly predictor panel, before
targeted matrix estimation.

As an empirical alternative, Matrix MF--TPRF
also considers a \emph{unit-target design},
where the standardised unit-specific quarterly
targets are used directly as proxies:
$\mathbf z_\tau
=(y_{1,\tau}^{\mathrm{std}},\dots,
y_{p_1,\tau}^{\mathrm{std}})'$.
In this case, $L=p_1$ by construction,
and no residual proxies are appended.
Each unit contributes a separate proxy-weighted
moment matrix in Pass~1, allowing the
loading spaces to be identified using the joint
information from the system of targets.
The remaining estimation steps are unchanged.
We provide the asymptotic analysis for the
aggregate-target design, as under the unit-target design $L$ would increase with $p_1$.

\paragraph{Number of relevant factors.}

Unlike imputation, targeted factor extraction retains only the common
variation identified by the quarterly proxies. The relevant dimensions
$r_1$ and $r_2$ are selected separately by adapting the iterative ER
procedure of \textcite{yu2022projected} to the proxy-weighted moments
of Pass~1. The estimated factor dimension is
$\widehat r_f=\widehat r_1\widehat r_2$, which may be smaller than
$\widetilde r_1\widetilde r_2$ used for imputation.

\paragraph{Lag-order selection in the empirical U--MIDAS regression.}

As introduced in
\namedref{Section}{subsubsec:nowcast_matrix_mftprf},
the empirical U--MIDAS specification may also include
$P_\rho$ autoregressive lags of the target
and $P_f$ quarterly lags of the three
within-quarter factor blocks.
These orders are selected over the grids
$P_\rho\in\{0,\dots,P_{\rho,\max}\}$ and
$P_f\in\{0,\dots,P_{f,\max}\}$.

To ensure comparability across candidate
specifications, all regressions are estimated
over the common sample
$\tau=1+\max\{P_{\rho,\max},P_{f,\max}\},
\dots,\mathcal T$, with
$n_{\mathrm{eff}}
=\mathcal T-\max\{P_{\rho,\max},P_{f,\max}\}$.

In vector MF--TPRF, the lag orders are selected
separately for each target $i$, with
$k_{\mathrm{vec},i}
=1+P_\rho+3\widehat L_i(P_f+1)$
estimated coefficients, where $\widehat L_i$
is the selected number of targeted factors
for that target.

In Matrix MF--TPRF, a common pair of lag orders
is selected from the aggregate-target U--MIDAS
regression and subsequently used for all
unit-specific targets.
Since Pass~3 uses vectorised targeted matrix
factors of dimension $\widehat r_f$, the
coefficient count is
$k_{\mathrm{mat}}
=1+P_\rho+3\widehat r_f(P_f+1)$.

For either implementation, we retain the lag order that minimises the
$\mathrm{BIC}
=\log(\widehat{\sigma}^2)
+k\log(n_{\mathrm{eff}})/n_{\mathrm{eff}}$,
where $k$ and $\widehat{\sigma}^2$ denote
the coefficient count and residual variance
of the corresponding regression.

\section{Theoretical results}
\label{ch:Theoretical_results}

In this section, we establish convergence rates and asymptotic
normality for the estimated loadings
(\namedref{Theorem}{thm:matrix_pass1}), targeted matrix factors
(\namedref{Theorem}{thm:matrix_pass2}), and U--MIDAS coefficients
(\namedref{Theorem}{thm:matrix_pass3}) under a fully observed predictor
panel. For imputed panels, we also establish consistency and convergence
rates for the three passes and provide conditions for asymptotic normality (\namedref{Propositions}{cor:matrix_pass1_imputed}, \ref{cor:matrix_pass2_imputed}
and~\ref{cor:matrix_pass3_imputed}).

\begingroup
\subsection{Assumptions}
\label{subsec:ass}

To derive our theoretical results, we require the following assumptions,
which extend those of \textcite{yu2022projected} and
\textcite{barigozzi2026statistical} to targeted matrix factor designs
and draw on \textcite{cen2025tensor} for the treatment of missing observations.

\begin{matrixassumption}[]\label{ass:matrix_A}
\leavevmode\par
\begin{enumerate}[label=(\roman*),leftmargin=1.75em,labelsep=0.4em,topsep=0pt,itemsep=3pt,parsep=0pt,partopsep=0pt]
\item The quarterly process
$\{(z_\tau^{(1)},\ldots,z_\tau^{(L)},\operatorname{vec}(\mathbf F_{0,\tau}),
\operatorname{vec}(\mathbf G_{0,\tau}))\}_{\tau\in\mathbb Z}$ is jointly
strictly stationary and $\alpha$-mixing, with
$\sum_{h=1}^{\infty}\alpha(h)^{1-2/\gamma}\le c$ for some
$\gamma\in(2,4]$ and $0<c<\infty$.
\item For all $\ell=1,\ldots, L$,
$\mathbb E[z_\tau^{(\ell)}\mathbf G_{0,\tau}]=\mathbf0$.
\item For all $\tau\in\mathbb Z$ and all $\ell=1,\ldots, L$,
$
\mathbb E[\|z_\tau^{(\ell)}\mathbf F_{0,\tau}\|_F^4]
+\mathbb E[\|z_\tau^{(\ell)}\mathbf G_{0,\tau}\|_F^4]\le c$, and $\mathbb E[\|\mathbf F_{0,t}\|_F^2]
+\mathbb E[\|\mathbf G_{0,t}\|_F^2]\le c$, for some $0<c<\infty$. 
\item For all $\tau\in\mathbb Z$, $\sum_{\ell=1}^L\mathbb E[z_\tau^{(\ell)}\mathbf F_{0,\tau}]
\mathbb E[z_\tau^{(\ell)}\mathbf F_{0,\tau}]'
=\boldsymbol\Gamma_R\boldsymbol\Lambda_R\boldsymbol\Gamma_R'$ and
$\sum_{\ell=1}^L\mathbb E[z_\tau^{(\ell)}\mathbf F_{0,\tau}]'
\mathbb E[z_\tau^{(\ell)}\mathbf F_{0,\tau}]
=\boldsymbol\Gamma_C\boldsymbol\Lambda_C\boldsymbol\Gamma_C'$, where
$\boldsymbol\Gamma_R\in\mathbb R^{r_1\times r_1}$ and
$\boldsymbol\Gamma_C\in\mathbb R^{r_2\times r_2}$ are orthogonal, and
$\boldsymbol\Lambda_R\in\mathbb R^{r_1\times r_1}$ and
$\boldsymbol\Lambda_C\in\mathbb R^{r_2\times r_2}$ are diagonal with distinct, strictly positive and finite entries, ordered decreasingly. 
\item The dimensions $r_1,r_2,v_1,v_2$ and $L$ are fixed and independent of $T$, $p_1$, and $p_2$.
\end{enumerate}
\end{matrixassumption}

\namedref{Assumption}{ass:matrix_A} imposes weak temporal
dependence on the joint quarterly proxy and factor
process. Orthogonality to the proxies excludes the
irrelevant factors from the population
proxy--predictor moments. Proxy relevance ensures
that these moments jointly span both relevant
loading spaces. This requires $r_1\leq Lr_2$ and
$r_2\leq Lr_1$. In particular, when $L=1$,
both spaces can be identified only if $r_1=r_2$
and $\mathbb E[z_\tau^{(1)}\mathbf F_{0,\tau}]$
has full rank. Distinct eigenvalues identify the
corresponding eigenvectors up to sign.

\begin{matrixassumption}[]\label{ass:matrix_B}
\leavevmode\par
\begin{enumerate}[label=(\roman*),leftmargin=1.75em,labelsep=0.4em,topsep=0pt,itemsep=3pt,parsep=0pt,partopsep=0pt]
\item The monthly and quarterly predictor matrix representations
\eqref{eq:mmftprf_X_decomp} and \eqref{eq:matrix_C_factor_representation} hold with the same time-invariant
loading matrices $\mathbf R_0,\mathbf C_0,\mathbf R_0^{(g)},\mathbf C_0^{(g)}$.
\item 
$\max\{\|\mathbf R_0\|_{\max},\|\mathbf C_0\|_{\max},
\|\mathbf R_0^{(g)}\|_{\max},\|\mathbf C_0^{(g)}\|_{\max}\}\le c$, for some $0<c<\infty$ independent of $(p_1,p_2)$.
As $\min\{p_1,p_2\}\to\infty$,
$\|\mathbf R_0'\mathbf R_0/p_1-\mathbf I_{r_1}\|_F\to0$,
$\|\mathbf C_0'\mathbf C_0/p_2-\mathbf I_{r_2}\|_F\to0$,
$\|\mathbf R_0^{(g)\prime}\mathbf R_0^{(g)}/p_1-\mathbf I_{v_1}\|_F\to0$, and
$\|\mathbf C_0^{(g)\prime}\mathbf C_0^{(g)}/p_2-\mathbf I_{v_2}\|_F\to0$.
For all $p_1,p_2\in\mathbb N$, the column signs of $\mathbf R_0$ and $\mathbf C_0$
are chosen so that the nonzero entries of
$\operatorname{diag}((\mathbf R_0)_{1:r_1,\,:})$ and
$\operatorname{diag}((\mathbf C_0)_{1:r_2,\,:})$ are strictly positive and bounded away from zero.%
\footnote{If a diagonal entry is zero, use a fixed entry below it
satisfying the same condition and orient the column so
that this entry is positive.} 
\item $\mathbf R_0'\mathbf R_0^{(g)}=\mathbf0$ and
$\mathbf C_0'\mathbf C_0^{(g)}=\mathbf0$. 
\end{enumerate}
\end{matrixassumption}

\namedref{Assumption}{ass:matrix_B} normalises the loadings and requires
them to be common to the monthly and quarterly panels. This allows
the loading spaces identified from quarterly moments to be used for
monthly factor extraction. Orthogonality between the relevant and
irrelevant loading spaces removes the irrelevant component
when projecting onto the true relevant spaces.

\begin{matrixassumption}[]\label{ass:matrix_C}
\leavevmode\par
\begin{enumerate}[label=(\roman*),leftmargin=1.75em,labelsep=0.4em,topsep=0pt,itemsep=3pt,parsep=0pt,partopsep=0pt]
\item For all $\ell=1,\ldots, L$, $\tau\in\mathbb Z$, and
$i,j\in\mathbb N$,
$\mathbb E[\xi_{0,\tau,ij}]
=\mathbb E[z_\tau^{(\ell)}\xi_{0,\tau,ij}]=0$, and 
$\mathbb E[|\xi_{0,\tau,ij}|^4]+\mathbb E[|z_\tau^{(\ell)}\xi_{0,\tau,ij}|^4]\le c$, for some $0<c<\infty$. 
\item For all $\ell=1,\ldots, L$,
\begin{equation}
\frac{1}{\mathcal Tp_1p_2}
\sum_{\tau,\sigma=1}^{\mathcal T}\sum_{i,a=1}^{p_1}\sum_{j,b=1}^{p_2}
\big|\mathbb E[z_\tau^{(\ell)}\xi_{0,\tau,ij}
z_\sigma^{(\ell)}\xi_{0,\sigma,ab}]\big|\le c,
\label{eq:matrix_D_weighted_second_order}
\end{equation}
for some $0<c<\infty$ independent of $\mathcal T$, $p_1$, and $p_2$.
For all $t\in\mathbb Z$,
\begin{equation}
\frac{1}{p_1p_2}\sum_{i,a=1}^{p_1}\sum_{j,b=1}^{p_2}
\big|\mathbb E[\xi_{0,t,ij}\xi_{0,t,ab}]\big|\le c,
\label{eq:matrix_G_monthly_idio_second_order}
\end{equation}
for some $0<c<\infty$ independent of $p_1$ and $p_2$.
\item For all $\ell,k=1,\ldots, L$,
\begin{equation}
\frac{1}{\mathcal T^2p_1^2p_2}
\sum_{\tau,\sigma,u,v=1}^{\mathcal T}\sum_{i,a,b=1}^{p_1}\sum_{j,h=1}^{p_2}
\big|\operatorname{Cov}(z_\tau^{(\ell)}\xi_{0,\tau,ij}
 z_\sigma^{(k)}\xi_{0,\sigma,aj},
z_u^{(\ell)}\xi_{0,u,ih}z_v^{(k)}\xi_{0,v,bh})\big|\le c,
\label{eq:matrix_D_fourth_row}
\end{equation}
for some $0<c<\infty$ independent of $\mathcal T$, $p_1$, and $p_2$.
\item For all $\ell,k=1,\ldots, L$,
\begin{equation}
\frac{1}{\mathcal T^2p_1p_2^2}
\sum_{\tau,\sigma,u,v=1}^{\mathcal T}\sum_{j,b,h=1}^{p_2}\sum_{i,a=1}^{p_1}
\big|\operatorname{Cov}(z_\tau^{(\ell)}\xi_{0,\tau,ij}
 z_\sigma^{(k)}\xi_{0,\sigma,ib},
z_u^{(\ell)}\xi_{0,u,aj}z_v^{(k)}\xi_{0,v,ah})\big|\le c,
\label{eq:matrix_D_fourth_column}
\end{equation}
for some $0<c<\infty$ independent of $\mathcal T$, $p_1$, and $p_2$.
\end{enumerate}
\end{matrixassumption}

\namedref{Assumption}{ass:matrix_C} requires the idiosyncratic errors to be
orthogonal to the proxies, so that they do not enter the population
proxy--predictor moments. Its moment and summability conditions control
the idiosyncratic contribution to the sample quarterly moments and to
the monthly factor estimates. In particular, the summability conditions allow for temporal
heteroskedasticity in the idiosyncratic errors in Pass~1.

\begin{matrixassumption}[]\label{ass:matrix_D}
\leavevmode\par
Let $\mathbf z_\tau=(z_\tau^{(1)},\ldots,z_\tau^{(L)})'$.
For every fixed $i=1,\ldots, p_1$ and $j=1,\ldots, p_2$, as
$\min\{\mathcal T,p_1,p_2\}\to\infty$,
\begin{equation}
\frac{1}{\sqrt{\mathcal Tp_2}}\sum_{\tau=1}^{\mathcal T}
\mathbf z_\tau\otimes[\mathbf C_0'(\boldsymbol\Xi_{0,\tau})_{i\cdot}']
\xrightarrow{d}N(\mathbf0,\mathbf V_{R,i}), \quad
\frac{1}{\sqrt{\mathcal Tp_1}}\sum_{\tau=1}^{\mathcal T}
\mathbf z_\tau\otimes[\mathbf R_0'(\boldsymbol\Xi_{0,\tau})_{\cdot j}]
\xrightarrow{d}N(\mathbf0,\mathbf V_{C,j}).
\label{eq:matrix_D_loading_score_clts}
\end{equation}
The matrices $\mathbf V_{R,i}\in\mathbb R^{Lr_2\times Lr_2}$ and
$\mathbf V_{C,j}\in\mathbb R^{Lr_1\times Lr_1}$ are positive definite,
with eigenvalues bounded away from zero and infinity.
\end{matrixassumption}

\begin{matrixassumption}[]\label{ass:matrix_E}
\leavevmode\par
For any fixed monthly date $t=1,\ldots,T$, as $\min\{p_1,p_2\}\to\infty$,
\begin{equation}
\frac{1}{\sqrt{p_1p_2}}\operatorname{vec}(\mathbf R_0'\boldsymbol\Xi_{0,t}\mathbf C_0)
\xrightarrow{d}N(\mathbf0,\boldsymbol\Omega_t).
\label{eq:matrix_H_factor_score_clt}
\end{equation}
The matrix $\boldsymbol\Omega_t\in\mathbb R^{r_1r_2\times r_1r_2}$
is positive definite, with eigenvalues bounded away from zero and infinity.
\end{matrixassumption}

\namedref{Assumptions}{ass:matrix_D} and~\ref{ass:matrix_E} impose central
limit conditions on different projections of the idiosyncratic
component. The former is related to the quarterly proxy-weighted scores
that determine the limiting distributions of the estimated loadings.
The latter concerns the monthly idiosyncratic component projected onto
both relevant loading spaces, which determines the limiting
distribution of the estimated factors.

\begin{matrixassumption}[]
\label{ass:matrix_F}
\leavevmode\par

For each fixed unit $i=1,\ldots, p_1$, let $w_{0,\tau,a}$ denote the $a$-th entry of
$\mathbf w_{0,\tau}$, for $a=1,\ldots,1+3r_1r_2$ where
\begin{equation}
\begin{gathered}
\mathbf w_{0,\tau}
=(1,\operatorname{vec}(\mathbf F_{0,3\tau-2})',
\operatorname{vec}(\mathbf F_{0,3\tau-1})',
\operatorname{vec}(\mathbf F_{0,3\tau})')',\\
\boldsymbol\theta_{i,0}
=\arg\min_{\boldsymbol\theta}
\mathbb E[(y_{i,\tau}-\mathbf w_{0,\tau}'\boldsymbol\theta)^2],
\qquad
u_{0,i,\tau}
=y_{i,\tau}-\mathbf w_{0,\tau}'\boldsymbol\theta_{i,0}.
\end{gathered}
\label{eq:matrix_pass3_population_regression}
\end{equation}

\begin{enumerate}[
label=(\roman*),
leftmargin=1.75em,
labelsep=0.4em,
topsep=0pt,
itemsep=3pt,
parsep=0pt,
partopsep=0pt
]

\item
There exists a deterministic positive definite matrix
$\mathbf Q_0\in
\mathbb R^{(1+3r_1r_2)\times(1+3r_1r_2)}$
such that
$\mathbb E[\mathbf w_{0,\tau}\mathbf w_{0,\tau}']
\to\mathbf Q_0$
as $\mathcal T\to\infty$.

\item
The processes
$\{(\mathbf w_{0,\tau},u_{0,i,\tau})\}_{\tau\in\mathbb Z}$,
$\{w_{0,\tau,a}w_{0,\tau,b}\}_{\tau\in\mathbb Z}$
for any fixed $a,b=1,\ldots,1+3r_1r_2$, and
$\{\mathbf w_{0,\tau}u_{0,i,\tau}\}_{\tau\in\mathbb Z}$
are second-order stationary, and for all $\tau\in\mathbb Z$,
$\mathbb E[
\|\mathbf w_{0,\tau}\|_2^4]+\mathbb E[
|y_{i,\tau}|^4]+\mathbb E[
|u_{0,i,\tau}|^4]\le c$, for some $0<c<\infty$.

\item
For each fixed unit $i=1,\ldots,p_1$,
$a,b=1,\ldots,1+3r_1r_2$, and for all $\tau\in\mathbb Z$,
\begin{equation*}
\sum_{h=-\infty}^{\infty}
\left|
\operatorname{Cov}\left(
w_{0,\tau,a}w_{0,\tau,b},
w_{0,\tau-h,a}w_{0,\tau-h,b}
\right)
\right|\le c,
\quad
\sum_{h=-\infty}^{\infty}
\left\|
\operatorname{Cov}\left(
\mathbf w_{0,\tau}u_{0,i,\tau},
\mathbf w_{0,\tau-h}u_{0,i,\tau-h}
\right)
\right\|_F\le c,
\end{equation*}
for some $0<c<\infty$.

\item
For all $m=1,2,3$ and $q=1,\ldots,1+3r_1r_2$,
the following bounds hold uniformly over deterministic
unit vectors $\mathbf a\in\mathbb R^{p_1}$ and
$\mathbf b\in\mathbb R^{p_2}$:
\begin{equation*}
\mathbb E\left|
\frac{1}{\sqrt{\mathcal T}}
\sum_{\tau=1}^{\mathcal T}
u_{0,i,\tau}
\mathbf a'\boldsymbol\Xi_{0,3\tau-3+m}\mathbf b
\right|^2\le c,
\quad
\mathbb E\left|
\frac{1}{\sqrt{\mathcal T}}
\sum_{\tau=1}^{\mathcal T}
[\mathbf w_{0,\tau}]_q
\mathbf a'\boldsymbol\Xi_{0,3\tau-3+m}\mathbf b
\right|^2\le c,
\end{equation*}
for some $0<c<\infty$ independent of $\mathcal T$.

\end{enumerate}
\end{matrixassumption}

\namedref{Assumption}{ass:matrix_F} defines the population U--MIDAS
coefficients through a linear projection of the quarterly target
on the true monthly factors. Positive definiteness of the limiting
regressor second-moment matrix ensures identification. The moment
and dependence conditions control the variation in sample
second moments and regression scores, while the weighted moment
bounds control the factor-estimation terms.

\begin{matrixassumption}[]\label{ass:matrix_G}
\leavevmode\par
For each fixed unit $i=1,\ldots, p_1$, as $\mathcal T\to\infty$,
\begin{equation}
\frac{1}{\sqrt{\mathcal T}}\sum_{\tau=1}^{\mathcal T}\mathbf w_{0,\tau}u_{0,i,\tau}
\xrightarrow{d}N(\mathbf0,\boldsymbol\Omega_i),\qquad
\boldsymbol\Omega_i=\lim_{\mathcal T\to\infty}
\operatorname{Var}\left(\frac{1}{\sqrt{\mathcal T}}
\sum_{\tau=1}^{\mathcal T}\mathbf w_{0,\tau}u_{0,i,\tau}\right).
\label{eq:matrix_J_primitive_score_clt}
\end{equation}
The matrix $\boldsymbol\Omega_i\in\mathbb R^{(1+3r_1r_2)\times(1+3r_1r_2)}$
is finite, deterministic, and positive semidefinite.
\end{matrixassumption}

\namedref{Assumption}{ass:matrix_G} states a central limit theorem for the
U--MIDAS score constructed from the true monthly factors and the
population regression residual.

\begin{matrixassumption}[]\label{ass:matrix_H}
\leavevmode\par
Let $\widetilde r_1=r_1+v_1$ and $\widetilde r_2=r_2+v_2$ be fixed
and independent of $T$, $p_1$, and $p_2$.

\begin{enumerate}[label=(\roman*),leftmargin=1.75em,labelsep=0.4em,
                  topsep=0pt,itemsep=3pt,parsep=0pt,partopsep=0pt]

\item The observation pattern $\{\mathbf O_t\}_{t=1}^T$ is
deterministic or independent of the joint proxy, factor, and error
process. For some $\psi_0\in(0,1]$ with $\inf_{T,p_1,p_2}\psi_0>0$,
as $\min\{T,p_1,p_2\}\to\infty$,
\[\mathbb P\left(
\min_{1\leq i,i'\leq p_1,\;1\leq j\leq p_2}
|\psi^{(1)}_{ii',j}|\geq\psi_0T,\allowbreak
\min_{1\leq i\leq p_1,\;1\leq j,j'\leq p_2}
|\psi^{(2)}_{jj',i}|\geq\psi_0T\right)\to1.\]

\item For all $s,t\in\mathbb Z$ and $i,i',j,j'\in\mathbb N$,
$\mathbb E[X_{i,j,t}X_{i',j',t}]
=\mathbb E[X_{i,j,s}X_{i',j',s}]$
whenever $i=i'$ or $j=j'$. Moreover,
\begin{equation*}
\sum_{s=1}^T
\left|\operatorname{Cov}
(X_{i,j,t}X_{i',j,t},X_{i,j,s}X_{i',j,s})\right|\leq c,
\quad
\sum_{s=1}^T
\left|\operatorname{Cov}
(X_{i,j,t}X_{i,j',t},X_{i,j,s}X_{i,j',s})\right|\leq c,
\end{equation*}
for some $0<c<\infty$ independent of $T$.

\item For all $t\in\mathbb T$ and $p_1,p_2\in\mathbb N$, 
$
\mu_{\widetilde r_1}(\mathbb E[\widetilde{\mathcal X}_t
\widetilde{\mathcal X}_t']/(p_1p_2))\geq c^{-1}$ and
$
\mu_{\widetilde r_2}(\mathbb E[\widetilde{\mathcal X}_t'
\widetilde{\mathcal X}_t]/(p_1p_2))\geq c^{-1}$, for some $0<c<\infty$ independent of $T$, $p_1$, and $p_2$.
Moreover, for all $t\in\mathbb Z$, almost surely,
$\mathbb E[\operatorname{vec}(\boldsymbol\Xi_{0,t})
\mid\mathbf K_{0,t}]=\mathbf 0$ 
and
$
\|\operatorname{Cov}(\operatorname{vec}(\boldsymbol\Xi_{0,t})
\mid\mathbf K_{0,t})\|\leq c$, for some $0<c<\infty$.

\item For all $t\in\mathbb T$ and $p_1,p_2\in\mathbb N$,  with probability tending to one as $\min\{T,p_1,p_2\}\to\infty$,
$
\lambda_{\min}(
(\mathbf B_0\otimes\mathbf A_0)'\operatorname{diag}(\mathbf o_t)
(\mathbf B_0\otimes\mathbf A_0))\geq c^{-1}$,  for some $0<c<\infty$ independent of $T$, $p_1$, and $p_2$.

\item For all $\ell=1,\ldots, L$, $t\in\mathbb Z$, $i,j\in\mathbb N$,
$\mathbb E[z_{\lceil t/3\rceil}^{(\ell)}\xi_{0,t,ij}]=0$,
and
$
\mathbb E[|z_\tau^{(\ell)}|^4]\leq c$,
\begin{equation*}
\sum_{s=1}^T
\left|\operatorname{Cov}\!\left(
z_{\lceil t/3\rceil}^{(\ell)}\xi_{0,t,ij},
z_{\lceil s/3\rceil}^{(\ell)}\xi_{0,s,ij}
\right)\right|\leq c,
\end{equation*}
for some $0<c<\infty$ independent of $T$.

\end{enumerate}
\end{matrixassumption}
\namedref{Assumption}{ass:matrix_H} controls reweighted covariance estimation in (i)--(ii), common-factor identification and stable reconstruction in (iii)--(iv), and proxy-weighted completion errors in (v).

\par

\titleformat{\paragraph}[block]
  {\normalfont\normalsize\bfseries}{}{0pt}{}
\titlespacing*{\paragraph}{0pt}{6pt plus 1pt minus 1pt}{0pt}
\subsection{Asymptotic properties of the loadings}
\begin{theorem}
\label{thm:matrix_pass1}
\leavevmode
\begin{enumerate}[label=(\roman*),ref=\thetheorem(\roman*)]
\item\label{thm:matrix_pass1_projected_rates}
Suppose \namedref{Assumptions}{ass:matrix_A}--\ref{ass:matrix_C} hold.
As $\min\{\mathcal T,p_1,p_2\}\to\infty$, there exist
$\widehat{\mathbf H}_R^{(1)}\in\mathbb R^{r_1\times r_1}$ and
$\widehat{\mathbf H}_C^{(1)}\in\mathbb R^{r_2\times r_2}$ satisfying $\widehat{\mathbf H}_R^{(1)\prime}\widehat{\mathbf H}_R^{(1)}\xrightarrow{p}\mathbf I_{r_1}$ and $\widehat{\mathbf H}_C^{(1)\prime}\widehat{\mathbf H}_C^{(1)}\xrightarrow{p}\mathbf I_{r_2}$ such that
\begin{equation}
\frac{1}{\sqrt{p_1}}\|\widehat{\mathbf R}^{(1)}-\mathbf R_0\widehat{\mathbf H}_R^{(1)}\|_F
=O_p\left(\frac{1}{\sqrt{\mathcal Tp_2}}+\frac{1}{\mathcal Tp_1}\right),
\frac{1}{\sqrt{p_2}}\|\widehat{\mathbf C}^{(1)}-\mathbf C_0\widehat{\mathbf H}_C^{(1)}\|_F
=O_p\left(\frac{1}{\sqrt{\mathcal Tp_1}}+\frac{1}{\mathcal Tp_2}\right).
\nonumber
\end{equation}

\item\label{thm:matrix_pass1_projected_an}
Suppose further that \namedref{Assumption}{ass:matrix_D} holds. For each fixed $i=1,\ldots, p_1$, if
$p_2/(\mathcal Tp_1)\to0$, then
\begin{equation}
\begin{aligned}
&\sqrt{\mathcal Tp_2}
(\widehat{\mathbf R}_{i\cdot}^{(1)}-\mathbf R_{0,i\cdot}\widehat{\mathbf H}_R^{(1)})'
\xrightarrow{d}N(\mathbf0,\boldsymbol\Sigma_{R,i}),\\
&\boldsymbol\Sigma_{R,i}
:=\boldsymbol\Lambda_R^{-1}\boldsymbol\Gamma_R'
\left(\mathbb E[z_\tau^{(1)}\mathbf F_{0,\tau}],\ldots,\mathbb E[z_\tau^{(L)}\mathbf F_{0,\tau}]\right)\mathbf V_{R,i}\left(\mathbb E[z_\tau^{(1)}\mathbf F_{0,\tau}],\ldots,\mathbb E[z_\tau^{(L)}\mathbf F_{0,\tau}]\right)'
\boldsymbol\Gamma_R\boldsymbol\Lambda_R^{-1}.
\end{aligned}
\label{eq:matrix_projected_main_row_an}
\end{equation}
For each fixed $j=1,\ldots,p_2$, if $p_1/(\mathcal Tp_2)\to0$, then
\begin{equation}
\begin{aligned}
&\sqrt{\mathcal Tp_1}
(\widehat{\mathbf C}_{j\cdot}^{(1)}-\mathbf C_{0,j\cdot}\widehat{\mathbf H}_C^{(1)})'
\xrightarrow{d}N(\mathbf0,\boldsymbol\Sigma_{C,j}),\\
&\boldsymbol\Sigma_{C,j}
:=\boldsymbol\Lambda_C^{-1}\boldsymbol\Gamma_C'
\left(\mathbb E[z_\tau^{(1)}\mathbf F_{0,\tau}]',\ldots,\mathbb E[z_\tau^{(L)}\mathbf F_{0,\tau}]'\right)\mathbf V_{C,j}\left(\mathbb E[z_\tau^{(1)}\mathbf F_{0,\tau}]',\ldots,\mathbb E[z_\tau^{(L)}\mathbf F_{0,\tau}]'\right)'
\boldsymbol\Gamma_C\boldsymbol\Lambda_C^{-1}.
\end{aligned}
\label{eq:matrix_projected_main_col_an}
\end{equation}
\end{enumerate}
\end{theorem}

\namedref{Theorem}{thm:matrix_pass1_projected_rates} establishes consistency
of the loading spaces. Whereas \textcite{yu2022projected}
form a sample covariance from the projected observations, we form
products of quarterly proxy--predictor moments after averaging over
time. Proxy orthogonality centres the idiosyncratic contribution to
each moment, so the quadratic noise terms are products of centred
sample averages. This accounts for the different remainder terms in
the convergence bounds. The constraints in \namedref{Theorem}{thm:matrix_pass1_projected_an}
have the same form as in \textcite{yu2022projected}, with $\mathcal T$ replacing $T$
because the moments are computed at the quarterly frequency. When
$p_1=p_2$, both constraints reduce to $1/\mathcal T\to 0$ which is trivially satisfied as $\mathcal T\to\infty$.
\begin{corollary}
\label{cor:matrix_pass1_imputed}
\label{cor:matrix_pass1_imputed_rates}
Under \namedref{Assumptions}{ass:matrix_A}--\ref{ass:matrix_C} and
\ref{ass:matrix_H}, as $\min\{\mathcal T,p_1,p_2\}\to\infty$,
there exist matrices
$\widehat{\mathbf H}_R^{(1),\mathrm{imp}}\in\mathbb R^{r_1\times r_1}$
and $\widehat{\mathbf H}_C^{(1),\mathrm{imp}}\in\mathbb R^{r_2\times r_2}$,
satisfying $\widehat{\mathbf H}_R^{(1),\mathrm{imp}\prime}
\widehat{\mathbf H}_R^{(1),\mathrm{imp}}\xrightarrow{p}\mathbf I_{r_1}$
and $\widehat{\mathbf H}_C^{(1),\mathrm{imp}\prime}
\widehat{\mathbf H}_C^{(1),\mathrm{imp}}\xrightarrow{p}\mathbf I_{r_2}$,
such that
\begin{equation*}
\frac{\|\widehat{\mathbf R}^{(1),\mathrm{imp}}-\mathbf R_0\widehat{\mathbf H}_R^{(1),\mathrm{imp}}\|_F}{\sqrt{p_1}}
=O_p\!\left(
\frac{1}{\sqrt{\mathcal T p_2}}
+\frac{1}{\mathcal T p_1}
+(1-\psi_0)^{1/4}
\left(\frac{1}{\sqrt{\mathcal T}}+\frac{1}{p_1}+\frac{1}{p_2}\right)
\right),
\end{equation*}
\begin{equation*}
\frac{\|\widehat{\mathbf C}^{(1),\mathrm{imp}}-\mathbf C_0\widehat{\mathbf H}_C^{(1),\mathrm{imp}}\|_F}{\sqrt{p_2}}
=O_p\!\left(
\frac{1}{\sqrt{\mathcal T p_1}}
+\frac{1}{\mathcal T p_2}
+(1-\psi_0)^{1/4}
\left(\frac{1}{\sqrt{\mathcal T}}+\frac{1}{p_1}+\frac{1}{p_2}\right)
\right).
\end{equation*}
Furthermore, if, as $\min(\mathcal T,p_1,p_2)\to\infty$, there are with probability tending to one at most
$K<\infty$ distinct missing-month sets
$\mathcal S_{ij}=\{t\leq T:O_{i,j,t}=0\}$, where $K$ is independent
of $(T,p_1,p_2)$, then $1-\psi_0$ can be replaced by
a constant. 

For $p_1\leq p_2$, a sufficient condition for retaining the same rate as in \namedref[(i)]{Theorem}{thm:matrix_pass1} is:
\begin{equation}
1-\psi_0
=O\!\left(
\left[\frac{1/\sqrt{\mathcal T p_2}+1/(\mathcal T p_1)}
{1/\sqrt{\mathcal T}+1/p_1}\right]^4
\right).
\label{eq:matrix_pass1_rate_preservation_A}
\end{equation}
The case $p_2<p_1$ follows
by interchanging the indices.
\end{corollary}

This result shows that consistency of the first step still holds in the case of non-vanishing missingness. However, condition \eqref{eq:matrix_pass1_rate_preservation_A} is too strong as it implies that we retain the leading rates of \namedref[(i)]{Theorem}{thm:matrix_pass1} for $1-\psi_0\to 0$, i.e., when the proportion of missing entries vanishes. It follows that we cannot derive asymptotic normality of the estimated loadings in the presence of non-vanishing missingness. The same result is found in \textcite{cen2025tensor}, where asymptotic normality of the loadings is proved only for the rows with no missing values. 

\Needspace{6\baselineskip}
\subsection{Asymptotic properties of the targeted factors}
\begin{theorem}
\label{thm:matrix_pass2}
\leavevmode
\begin{enumerate}[label=(\roman*),ref=\thetheorem(\roman*)]
\item\label{thm:matrix_pass2_rates}
Suppose \namedref{Assumptions}{ass:matrix_A}--\ref{ass:matrix_C} hold, and let
$\widehat{\mathbf F}_t^{\tprf}=(p_1p_2)^{-1}
\widehat{\mathbf R}^{(1)\prime}\mathbf X_t\widehat{\mathbf C}^{(1)}$.
For any fixed monthly date $t=1,\ldots,T$, as $\min\{\mathcal T,p_1,p_2\}\to\infty$,
\begin{equation}
\left\|\widehat{\mathbf F}_t^{\tprf}
-(\widehat{\mathbf H}_R^{(1)})^{-1}\mathbf F_{0,t}
[(\widehat{\mathbf H}_C^{(1)})^{-1}]'\right\|_F
=O_p\left(
\frac{1}{\sqrt{\mathcal T}\min\{p_1,p_2\}}
+\frac{1}{\sqrt{p_1p_2}}
\right).
\nonumber
\end{equation}

\item\label{thm:matrix_pass2_an}
Suppose further that \namedref{Assumption}{ass:matrix_E} holds. For any fixed monthly date $t=1,\ldots,T$, if
$p_1/(\mathcal Tp_2)\to0$ and $p_2/(\mathcal Tp_1)\to0$, then
\begin{equation}
\sqrt{p_1p_2}\operatorname{vec}\left(\widehat{\mathbf F}_t^{\tprf}
-(\widehat{\mathbf H}_R^{(1)})^{-1}\mathbf F_{0,t}
[(\widehat{\mathbf H}_C^{(1)})^{-1}]'\right)
\xrightarrow{d}N\left(\mathbf0,(\boldsymbol\Gamma_C\otimes\boldsymbol\Gamma_R)'
\boldsymbol\Omega_t(\boldsymbol\Gamma_C\otimes\boldsymbol\Gamma_R)\right).
\nonumber
\end{equation}
\end{enumerate}
\end{theorem}

\namedref{Theorem}{thm:matrix_pass2_rates} establishes consistency of the
estimated monthly targeted factors up to row and column rotations.
To see how the projection isolates the relevant component, substitute
the factor decomposition in \eqref{eq:mmftprf_X_decomp} into
\eqref{eq:matrix_pass2_factor_estimator} to obtain
\begin{equation}
\widehat{\mathbf F}^{\tprf}_t
=
\left(
\frac{\widehat{\mathbf R}^{(1)\prime}\mathbf R_0}{p_1}
\right)
\mathbf F_{0,t}
\left(
\frac{\mathbf C_0'\widehat{\mathbf C}^{(1)}}{p_2}
\right)
+
\frac{1}{p_1p_2}
\widehat{\mathbf R}^{(1)\prime}
\mathbf R_0^{(g)}
\mathbf G_{0,t}
\mathbf C_0^{(g)\prime}
\widehat{\mathbf C}^{(1)}
+
\frac{1}{p_1p_2}
\widehat{\mathbf R}^{(1)\prime}
\boldsymbol\Xi_{0,t}
\widehat{\mathbf C}^{(1)}.
\label{eq:matrix_pass2_decomposition}
\end{equation}
The first term represents the relevant factor matrix up to row
and column rotations. The second term vanishes asymptotically by
loading-space consistency and the orthogonality conditions in
\namedref{Assumption}{ass:matrix_B}. As in \textcite[Theorem~3.5(i)]{yu2022projected},
the convergence bound combines terms due to loading estimation and
the projected idiosyncratic component. Under the conditions in
\namedref{Theorem}{thm:matrix_pass2_an}, the latter, projected onto the true
relevant loading spaces, determines the limiting distribution
at the $\sqrt{p_1p_2}$ scale after accounting for the row and column
rotations.
\begingroup

\begin{corollary}
\label{cor:matrix_pass2_imputed}
\label{cor:matrix_pass2_imputed_rates}
Under \namedref{Assumptions}{ass:matrix_A}--\ref{ass:matrix_C}
and \ref{ass:matrix_H}, let $
\widehat{\mathbf F}^{\tprf,\mathrm{imp}}_t
=\frac{1}{p_1p_2}
(\widehat{\mathbf R}^{(1),\mathrm{imp}})'\widetilde{\mathbf X}_t
\widehat{\mathbf C}^{(1),\mathrm{imp}}$, and $
\rho_t=\frac{1}{p_1p_2}\sum_{i=1}^{p_1}\sum_{j=1}^{p_2}(1-O_{i,j,t})$.
For any fixed monthly date $t=1,\ldots,T$, as
$\min\{\mathcal T,p_1,p_2\}\to\infty$,
given
$\widehat{\mathbf H}_R^{(1),\mathrm{imp}}$
and $\widehat{\mathbf H}_C^{(1),\mathrm{imp}}$,
\begin{equation}
\begin{multlined}
\left\|
\widehat{\mathbf F}^{\tprf,\mathrm{imp}}_t
-(\widehat{\mathbf H}_R^{(1),\mathrm{imp}})^{-1}
\mathbf F_{0,t}
[(\widehat{\mathbf H}_C^{(1),\mathrm{imp}})^{-1}]'
\right\|_F\\
=O_p\!\left(
\frac{1}{\sqrt{\mathcal T}\min\{p_1,p_2\}}
+\frac{1}{\sqrt{p_1p_2}}
+(1-\psi_0)^{1/4}
\left(
\frac{1}{\sqrt{\mathcal T}}
+\frac{1}{\min\{p_1,p_2\}}
\right)
+\frac{\sqrt{\rho_t}}{\min\{p_1,p_2\}}
\right).
\end{multlined}
\nonumber
\end{equation}
Furthermore, if, as $\min(\mathcal T,p_1,p_2)\to\infty$, there are with probability tending to one at most
$K<\infty$ distinct missing-month sets
$\mathcal S_{ij}=\{t\leq T:O_{i,j,t}=0\}$, where $K$ is independent
of $(T,p_1,p_2)$, then $1-\psi_0$ can be replaced by
a constant. 

For $p_1\leq p_2$, sufficient conditions for retaining the same rates as in \namedref[(i)]{Theorem}{thm:matrix_pass2} are:
\begin{equation}
1-\psi_0
=O\!\left(
\left[\frac{1/\mathcal T+p_1/p_2}
{1+p_1^2/\mathcal T}\right]^2\right),\qquad
\rho_t=O_p\!\left(\frac{1}{\mathcal T}+\frac{p_1}{p_2}\right).
\label{eq:matrix_pass2_rate_preservation}
\end{equation}
The case $p_2<p_1$ follows by
interchanging the indices.
\end{corollary}

As for the first step, this result shows that consistency of the second step still holds in the case of non-vanishing missingness. The sufficient conditions in \eqref{eq:matrix_pass2_rate_preservation} allow for non-vanishing missingness only if $p_1=p_2$, when they simplify to the milder conditions $1-\psi_0=O(1)$ and $\rho_t=O_p(1)$. In this last case, since $p_1/(\mathcal Tp_2)=p_2/(\mathcal Tp_1)=1/\mathcal T\to 0$ are trivially satisfied, we can still establish asymptotic normality as in \namedref[(ii)]{Theorem}{thm:matrix_pass2}.
\par
\endgroup

\subsection{Asymptotic properties of the U--MIDAS coefficients}
Let $\widehat{\mathbf w}_\tau$ be obtained from
$\mathbf w_{0,\tau}$ in \namedref{Assumption}{ass:matrix_F}
by replacing $\mathbf F_{0,t}$ with
$\widehat{\mathbf F}_t^{\tprf}$.
For each fixed unit $i$, define
$\widehat{\boldsymbol\theta}_i
=\arg\min_{\boldsymbol\theta}
\sum_{\tau=1}^{\mathcal T}
(y_{i,\tau}-\widehat{\mathbf w}_\tau'
\boldsymbol\theta)^2$.
The corresponding coefficient in the estimated
factor coordinates is
\begin{equation}
\boldsymbol\theta_{i,0}^{\dagger}
=
\operatorname{diag}\left(
1,\mathbf I_3\otimes
(\widehat{\mathbf H}_C^{(1)\prime}
\otimes\widehat{\mathbf H}_R^{(1)\prime})
\right)\boldsymbol\theta_{i,0}.
\label{eq:matrix_pass3_rotated_coefficient}
\end{equation}

\begin{theorem}
\label{thm:matrix_pass3}
\leavevmode
\begin{enumerate}[label=(\roman*),ref=\thetheorem(\roman*)]
\item\label{thm:matrix_pass3_rates}

Suppose \namedref{Assumptions}{ass:matrix_A}--\ref{ass:matrix_C}
and~\ref{ass:matrix_F} hold. For each fixed unit $i=1,\ldots, p_1$, as
$\min\{\mathcal T,p_1,p_2\}\to\infty$,
\begin{equation}
\|\widehat{\boldsymbol\theta}_i
-\boldsymbol\theta_{i,0}^{\dagger}\|_2
=
O_p\left(
\frac{1}{\sqrt{\mathcal T}}
+\frac{1}{p_1p_2}
\right).
\label{eq:matrix_pass3_convergence_rate}
\end{equation}

\item\label{thm:matrix_pass3_an}

Suppose further that \namedref{Assumption}{ass:matrix_G} holds,
and let $\sqrt{\mathcal T}/(p_1p_2)\to0$. Define $\mathbf H_0=\operatorname{diag}(1,
\boldsymbol\Gamma_C'\otimes\boldsymbol\Gamma_R',
\boldsymbol\Gamma_C'\otimes\boldsymbol\Gamma_R',
\boldsymbol\Gamma_C'\otimes\boldsymbol\Gamma_R')$. For each fixed unit $i=1,\ldots, p_1$,
\begin{equation}
\sqrt{\mathcal T}
(\widehat{\boldsymbol\theta}_i
-\boldsymbol\theta_{i,0}^{\dagger})
\xrightarrow{d}
N\left(
\mathbf0,
\mathbf H_0\mathbf Q_0^{-1}
\boldsymbol\Omega_i
\mathbf Q_0^{-1}\mathbf H_0'
\right).
\nonumber
\end{equation}

\end{enumerate}
\end{theorem}

Under $\sqrt{\mathcal T}/(p_1p_2)\to0$, estimating the targeted
factors has no first-order effect on the U--MIDAS coefficient
estimator. After aligning the factor coordinates, the feasible
estimator is asymptotically equivalent to the infeasible estimator
based on the true factors. An analogous growth condition makes
the factor-estimation term negligible in the matrix-factor-augmented
regression of \textcite[Theorem~3.1]{cai2025matrix}.
When factor-estimation errors are not negligible,
they may affect the limiting distribution and
introduce asymptotic bias, as shown by
\textcite{gonccalves2014bootstrapping} for factor-augmented regressions and
\textcite{koh2023inference} for Factor--MIDAS models. In a related setting, \textcite{gonccalves2025bootstrap} develop a
bootstrap test for common factors across groups that accounts for factor estimation error.

\begin{corollary}
\label{cor:matrix_pass3_imputed}
\label{cor:matrix_pass3_imputed_rates}
Suppose \namedref{Assumptions}{ass:matrix_A}--\ref{ass:matrix_C},
\ref{ass:matrix_F} and~\ref{ass:matrix_H} hold.
Let $\widehat{\mathbf w}_\tau^{\mathrm{imp}}$ and
$\widehat{\boldsymbol\theta}_i^{\mathrm{imp}}$ be obtained by replacing
$\widehat{\mathbf F}^{\tprf}_t$ with $\widehat{\mathbf F}^{\tprf,\mathrm{imp}}_t$
in the regressors and least-squares estimator, respectively.
Let $\boldsymbol\theta_{i,0}^{\dagger,\mathrm{imp}}$ be defined by
\eqref{eq:matrix_pass3_rotated_coefficient} with the linear transformations defined in
\namedref{Proposition}{cor:matrix_pass1_imputed}. For each fixed unit $i=1,\ldots, p_1$,
as $\min\{\mathcal T,p_1,p_2\}\to\infty$,
\begin{equation}
\|\widehat{\boldsymbol\theta}_i^{\mathrm{imp}}
-\boldsymbol\theta_{i,0}^{\dagger,\mathrm{imp}}\|_2
=O_p\!\left(\frac{1}{\sqrt{\mathcal T}}+\frac{1}{p_1p_2}
+(1-\psi_0)^{1/4}\left(\frac{1}{p_1}+\frac{1}{p_2}\right)\right).
\label{eq:matrix_pass3_imputed_coarse_rate}
\end{equation}
Furthermore, if, as $\min(\mathcal T,p_1,p_2)\to\infty$, there are with probability tending to one at most
$K<\infty$ distinct missing-month sets
$\mathcal S_{ij}=\{t\leq T:O_{i,j,t}=0\}$, where $K$ is independent
of $(T,p_1,p_2)$, then $1-\psi_0$ can be replaced by
a constant. 

For $p_1\leq p_2$, a sufficient condition for retaining the same rates as in \namedref[(i)]{Theorem}{thm:matrix_pass3} is:
\begin{equation}
1-\psi_0=O\!\left(
\left(\frac{p_1}{\sqrt{\mathcal T}}+\frac{1}{p_2}\right)^4
\right).
\label{eq:matrix_pass3_imputed_rate_growth}
\end{equation}
Under this condition, if we also assume
$\sqrt{\mathcal T}/(p_1p_2)\to0$, then the result of \namedref[(ii)]{Theorem}{thm:matrix_pass3} still applies.
The case $p_2<p_1$ follows by
interchanging the indices.
\end{corollary}

As for the first two steps, this result shows that consistency of the third step still holds in the case of non-vanishing missingness. The sufficient condition \eqref{eq:matrix_pass3_imputed_rate_growth} for retaining the rates of \namedref[(i)]{Theorem}{thm:matrix_pass3} is not too binding.  For example, if $p_1\le p_2$ it is enough to assume $\sqrt{\mathcal T}/p_1\to0$ and we can still establish asymptotic normality as in \namedref[(ii)]{Theorem}{thm:matrix_pass3}  even under non-vanishing missingness.
\endgroup

\section{Monte Carlo evaluation}
\label{subsec:simulation}

To assess the finite-sample performance of Matrix MF--TPRF, we consider a matrix-valued data-generating process inspired by the vector counterpart in \textcite{hepenstrick2016forecasting}. The experiment compares current-quarter nowcasts from the proposed matrix procedure with vector MF--TPRF, the standard quarterly TPRF by \textcite{kelly2015three}, and an infeasible benchmark based on the true relevant factor matrix.

\paragraph{Data-generating process and simulation design.}

For \(t=1,\dots,T\), with \(T\in\{102,201,402\}\), the high-frequency predictor panel is generated as \(\mathbf{X}_t\in\mathbb{R}^{p_1\times p_2}\), where \(p_1\in\{10,20\}\) and \(p_2\in\{25,50,100\}\). We set \((r_1,r_2)=(1,1)\) for the relevant factor block and \((v_1,v_2)=(1,4)\) for the irrelevant factor block.

The predictor matrix is generated as in \eqref{eq:mmftprf_X_decomp}. The row and column loading matrices are drawn from Gaussian distributions, then orthonormalised and rescaled. The loading spaces associated with the irrelevant factors are constructed to be orthogonal to those associated with the relevant factors, so that signal and noise remain separated. The latent blocks follow matrix autoregressive dynamics
\[
\mathbf{F}_{0,t}=\mathbf{A}_f\mathbf{F}_{0,t-1}\mathbf{B}_f'+\mathbf{U}_{f,t},
\qquad
\mathbf{G}_{0,t}=\mathbf{A}_g\mathbf{G}_{0,t-1}\mathbf{B}_g'+\mathbf{U}_{g,t},
\]
with \(\mathbf{B}_f\otimes\mathbf{A}_f=\rho_f\,\mathbf{I}_{r_1r_2}\) where \(\rho_f=0.9\) and \(\mathbf{B}_g\otimes\mathbf{A}_g=\rho_g\,\mathbf{I}_{v_1v_2}\), where \(\rho_g\in\{0.3,0.95\}\). The innovation to the relevant factors satisfies \(\operatorname{vec}(\mathbf{U}_{f,t})\sim N(\mathbf{0},\mathbf{I}_{r_1r_2})\), while the innovation to the irrelevant factors satisfies \(\operatorname{vec}(\mathbf{U}_{g,t})\sim N(\mathbf{0},\boldsymbol{\Sigma}_g)\), with \(\boldsymbol{\Sigma}_g=\operatorname{diag}(1.25,1.75,2.25,2.75)\), so that the irrelevant factors are dominant, which makes the exercise more challenging for the TPRF procedures.

The idiosyncratic component is also allowed to be persistent and cross-sectionally correlated:
\[
\boldsymbol{\Xi}_{0,t}
=
\mathbf{A}_e\boldsymbol{\Xi}_{0,t-1}\mathbf{B}_e'
+
\widetilde{\boldsymbol{\Xi}}_t,
\qquad
\mathbf{B}_e\otimes\mathbf{A}_e
=
\rho_e\mathbf{I}_{p_1p_2},
\]
where \(\rho_e\in\{0,0.9\}\). The innovation term satisfies $
\operatorname{vec}(\widetilde{\boldsymbol{\Xi}}_t)
\sim
N\!\left(\mathbf{0},
\boldsymbol{\Sigma}_{e_c}\otimes\boldsymbol{\Sigma}_{e_r}
\right)$,
where both \(\boldsymbol{\Sigma}_{e_r}\) and \(\boldsymbol{\Sigma}_{e_c}\) are symmetric tridiagonal matrices with unit diagonal and first off-diagonal equal to \(0.3\), so that dependence is local in both dimensions.

Since \(r_1=r_2=1\), the relevant matrix factor reduces to a scalar, denoted by \(f_{0,t}\). For each unit \(i=1,\dots,p_1\), the latent monthly target is generated as
\[
\tilde y_{i,t}=f_{0,t}+\sigma_y\eta_{i,t},
\qquad
\eta_{i,t}\stackrel{iid}{\sim}N(0,1).
\]
The parameter \(\sigma_y\) is calibrated so that the forecast based on the true relevant factor \(f_{0,t}\) attains \(R^2=0.50\) at the monthly latent level. The observed quarterly target is then obtained through the \textcite{mariano2003new} aggregation scheme
\[
y_{i,\tau}\approx \frac{1}{3}\Bigl(\tilde y_{i,3\tau}+2\tilde y_{i,3\tau-1}+3\tilde y_{i,3\tau-2}+2\tilde y_{i,3\tau-3}+\tilde y_{i,3\tau-4}\Bigr).
\]

The quarterly proxy in Matrix MF--TPRF is the equally weighted aggregate of
the unit-specific targets:
\[
z_\tau
=
\frac{1}{p_1}\sum_{i=1}^{p_1}y_{i,\tau}
+
\varepsilon_\tau,
\qquad
\varepsilon_\tau\sim N(0,\sigma_z^2),
\]
with \(\sigma_z=0.25\). Thus, \(z_\tau\) provides a noisy aggregate measure of
the common relevant signal.

To mimic a realistic mixed-frequency environment, monthly predictors account for \(80\%\) of the panel and are released with delays of \(0\), \(1\), or \(2\) months. Quarterly predictors are
observed only in the third month, using three-month sums for flows
and averages for stocks. Flows and stocks are equally represented.

For each parameter configuration, we use \(\mathcal B=500\) replications to
nowcast current-quarter \(y_{i,\tau}\) in the three months of
quarter \(\tau\), denoted by \(M1\), \(M2\), and \(M3\). In each replication, for $b = 1 \ldots \mathcal{B}$, we evaluate nowcasts for the final quarter at \(M1\), \(M2\), and \(M3\), using earlier quarters for estimation. The tuning parameters, including the factor dimensions, the number of proxies, and the lag orders, are fixed. Both matrix and vector MF--TPRF procedures use the same predictor panel, truncated at each
nowcast month, with entries masked by the release calendar filled in with
their true simulated values.

In each month of the quarter, we compare Matrix MF--TPRF with vector MF--TPRF, the standard quarterly TPRF, and the True Factor benchmark.
For each unit, the True Factor benchmark fits a
quarterly OLS regression with an intercept on five consecutive values
of the true monthly factor, ending at quarter-end in estimation and
at the nowcast month in prediction.
Because of the ragged edge, the quarterly TPRF effectively behaves as a two-step-ahead forecast at \(M1\) and as a one-step-ahead forecast from \(M2\) onward, once the previous quarter is fully observed. This explains the step at \(M2\) in the quarterly benchmark. By contrast, the mixed-frequency procedures deliver more timely predictions exploiting partial within-quarter information.
\space

\paragraph{Simulation results.}

\namedref{Table}{tab:mc_all} reports Monte Carlo RMSFEs
(\(\sqrt{\frac{1}{\mathcal B p_1}
\sum_{b=1}^{\mathcal B}\sum_{i=1}^{p_1}
(\widehat y_{i,b}-y_{i,b})^2}\)) of Matrix MF--TPRF together with its relative performance against vector MF--TPRF, the standard quarterly TPRF, and the infeasible benchmark based on the true relevant factor matrix.\footnote{\namedref{Figure}{fig:mc_vintage_2x2} in \namedref{Appendix}{subsec:mc_vintage} complements \namedref{Table}{tab:mc_all} by displaying month-specific RMSFEs for the representative specification \(T=201\), \(p_1=20\), and \(p_2=50\), across the four persistence configurations.} Several systematic patterns emerge.

\begin{table}[!htbp]
\centering
\scriptsize
\renewcommand{\arraystretch}{1.04}
\setlength{\tabcolsep}{3.2pt}
\setlength{\arrayrulewidth}{0.5pt}
\caption{The Monte Carlo simulation results}
\resizebox{\textwidth}{!}{%
\begin{tabular}{
>{\columncolor{grpC}\centering\arraybackslash}p{0.35cm}
>{\columncolor{grpC}\centering\arraybackslash}p{0.35cm}
>{\columncolor{grpC}\centering\arraybackslash}p{0.7cm}
*{3}{>{\columncolor{grpB}\centering\arraybackslash}p{1.3cm}}
*{3}{>{\columncolor{grpA}\centering\arraybackslash}p{1.3cm}}
*{3}{>{\columncolor{grpB}\centering\arraybackslash}p{1.3cm}}
*{3}{>{\columncolor{grpA}\centering\arraybackslash}p{1.3cm}}
}
\toprule
\multicolumn{3}{c}{}
& \multicolumn{3}{>{\columncolor{grpB}}c}{\textbf{Matrix MF--TPRF}}
& \multicolumn{3}{>{\columncolor{grpA}}c}{\textbf{$\dfrac{\text{Matrix MF--TPRF}}{\text{MF--TPRF}}$}}
& \multicolumn{3}{>{\columncolor{grpB}}c}{\textbf{$\dfrac{\text{Matrix MF--TPRF}}{\text{True Factor}}$}}
& \multicolumn{3}{>{\columncolor{grpA}}c}{\textbf{$\dfrac{\text{Matrix MF--TPRF}}{\text{TPRF}}$}}
\\
\cmidrule(lr){4-6}\cmidrule(lr){7-9}\cmidrule(lr){10-12}\cmidrule(lr){13-15}
\cellcolor{grpC}$p_1$ & \cellcolor{grpC}$p_2$ & \cellcolor{grpC}$T$
& \cellcolor{grpB}M1 & \cellcolor{grpB}M2 & \cellcolor{grpB}M3
& \cellcolor{grpA}M1 & \cellcolor{grpA}M2 & \cellcolor{grpA}M3
& \cellcolor{grpB}M1 & \cellcolor{grpB}M2 & \cellcolor{grpB}M3
& \cellcolor{grpA}M1 & \cellcolor{grpA}M2 & \cellcolor{grpA}M3
\\
\midrule

\dgpsection{$B_f \otimes A_f = 0.9 I_{r_1r_2}$; $B_g \otimes A_g = 0.3 I_{v_1v_2}$; $B_e \otimes A_e = 0 I_{p_1p_2}$}
\midrule

10  & 25  & 102  & 4.053 & 4.070 & 3.870 & 0.972 & 0.984 & 0.978 & 0.932 & 1.055 & 1.074 & 0.700 & 1.064 & 1.012 \\
10  & 50  & 102  & 3.981 & 3.964 & 3.806 & 0.961 & 0.984 & 0.981 & 0.897 & 1.030 & 1.046 & 0.691 & 1.027 & 0.986 \\
10  & 100 & 102  & 3.995 & 4.010 & 3.861 & 0.969 & 0.992 & 0.981 & 0.886 & 1.023 & 1.048 & 0.691 & 1.028 & 0.990 \\
20  & 25  & 102  & 4.102 & 4.062 & 3.838 & 0.979 & 0.993 & 0.987 & 0.914 & 1.050 & 1.052 & 0.690 & 1.046 & 0.988 \\
20  & 50  & 102  & 4.043 & 4.085 & 3.883 & 0.969 & 0.991 & 0.987 & 0.913 & 1.056 & 1.059 & 0.696 & 1.065 & 1.013 \\
20  & 100 & 102  & 3.981 & 4.022 & 3.863 & 0.973 & 0.992 & 0.982 & 0.887 & 1.035 & 1.050 & 0.671 & 1.052 & 1.010 \\
10  & 25  & 201  & 3.850 & 3.731 & 3.653 & 0.979 & 0.987 & 0.989  & 0.861 & 0.995 & 1.059 & 0.661 & 0.981 & 0.960 \\
10  & 50  & 201   & 3.851 & 3.781 & 3.695 & 0.983 & 0.995 & 0.993 & 0.886 & 1.015 & 1.063 & 0.671 & 0.998 & 0.975 \\
10  & 100 & 201  & 3.908 & 3.829 & 3.754 & 0.980 & 0.989 & 0.990 & 0.881 & 1.023 & 1.081 & 0.644 & 1.014 & 0.995 \\
20  & 25  & 201  & 3.816 & 3.754 & 3.638 & 0.977 & 0.989 & 0.984 & 0.882 & 1.023 & 1.065 & 0.671 & 1.012 & 0.981 \\
20  & 50  & 201  & 3.818 & 3.756 & 3.638 & 0.980 & 0.995 & 0.994 & 0.896 & 1.017 & 1.054 & 0.663 & 1.010 & 0.979 \\
20  & 100 & 201  & 3.818 & 3.771 & 3.689 & 0.984 & 0.996 & 0.992 & 0.892 & 1.029 & 1.070 & 0.673 & 1.024 & 1.001 \\
10  & 25  & 402  & 3.722 & 3.640 & 3.600 & 0.990 & 0.995 & 0.996 & 0.868 & 1.006 & 1.060 & 0.659 & 0.984 & 0.974 \\
10  & 50  & 402  & 3.720 & 3.634 & 3.586 & 0.990 & 0.996 & 0.995 & 0.874 & 0.997 & 1.065 & 0.684 & 0.977 & 0.964 \\
10  & 100 & 402  & 3.695 & 3.677 & 3.605 & 0.998 & 1.000 & 0.999 & 0.893 & 1.030 & 1.075 & 0.692 & 1.016 & 0.996 \\
20  & 25  & 402  & 3.721 & 3.634 & 3.596 & 0.993 & 0.998 & 0.997 & 0.872 & 1.003 & 1.054 & 0.666 & 0.984 & 0.974 \\
20  & 50  & 402  & 3.753 & 3.691 & 3.644 & 0.990 & 0.995 & 0.995 & 0.879 & 1.017 & 1.071 & 0.671 & 1.004 & 0.991 \\
20  & 100 & 402  & 3.806 & 3.762 & 3.695 & 0.992 & 1.000 & 0.998 & 0.880 & 1.024 & 1.077 & 0.656 & 1.007 & 0.990 \\

\midrule

\dgpsection{$B_f \otimes A_f = 0.9 I_{r_1r_2}$; $B_g \otimes A_g = 0.95 I_{v_1v_2}$; $B_e \otimes A_e = 0 I_{p_1p_2}$}
\midrule

10  & 25  & 102  & 4.890 & 4.829 & 4.490 & 0.924 & 0.885 & 0.919 & 1.125 & 1.251 & 1.246 & 0.768 & 0.962 & 0.894 \\
10  & 50  & 102  & 4.901 & 4.847 & 4.558 & 0.946 & 0.917 & 0.944 & 1.105 & 1.259 & 1.253 & 0.781 & 0.977 & 0.919 \\
10  & 100 & 102  & 4.672 & 4.765 & 4.428 & 0.916 & 0.918 & 0.928 & 1.036 & 1.216 & 1.202 & 0.751 & 0.972 & 0.903 \\
20  & 25  & 102  & 5.012 & 5.043 & 4.646 & 0.934 & 0.929 & 0.935 & 1.117 & 1.304 & 1.273 & 0.778 & 0.980 & 0.903 \\
20  & 50  & 102  & 5.118 & 5.169 & 4.617 & 0.948 & 0.941 & 0.932 & 1.156 & 1.336 & 1.259 & 0.809 & 1.020 & 0.911 \\
20  & 100 & 102  & 4.890 & 4.846 & 4.623 & 0.915 & 0.910 & 0.927 & 1.090 & 1.247 & 1.257 & 0.768 & 0.957 & 0.913 \\
10  & 25  & 201  & 4.209 & 4.110 & 4.009 & 0.889 & 0.881 & 0.885 & 0.941 & 1.096 & 1.162 & 0.677 & 0.841 & 0.820 \\
10  & 50  & 201  & 4.275 & 4.182 & 4.010 & 0.910 & 0.891 & 0.885 & 0.984 & 1.122 & 1.154 & 0.682 & 0.858 & 0.823 \\
10  & 100 & 201  & 4.193 & 4.139 & 4.028 & 0.887 & 0.877 & 0.884 & 0.946 & 1.106 & 1.159 & 0.643 & 0.839 & 0.816 \\
20  & 25  & 201  & 4.085 & 4.012 & 3.901 & 0.865 & 0.843 & 0.854 & 0.944 & 1.094 & 1.143 & 0.652 & 0.819 & 0.796 \\
20  & 50  & 201  & 4.045 & 3.953 & 3.839 & 0.864 & 0.842 & 0.851 & 0.949 & 1.071 & 1.113 & 0.639 & 0.809 & 0.786 \\
20  & 100 & 201  & 3.999 & 3.974 & 3.836  & 0.860 & 0.856 & 0.861 & 0.935 & 1.085 & 1.112 & 0.643 & 0.837 & 0.808 \\
10  & 25  & 402  & 3.808 & 3.721 & 3.674 & 0.891 & 0.868 & 0.875 & 0.888 & 1.028 & 1.082 & 0.638 & 0.828 & 0.818 \\
10  & 50  & 402  & 3.765 & 3.672 & 3.633 & 0.895 & 0.883 & 0.887 & 0.884 & 1.008 & 1.079 & 0.655 & 0.829 & 0.820 \\
10  & 100 & 402  & 3.724 & 3.710 & 3.630 & 0.893 & 0.888 & 0.890 & 0.900 & 1.039 & 1.083 & 0.657 & 0.847 & 0.829 \\
20  & 25  & 402  & 3.781 & 3.709 & 3.667 & 0.872 & 0.859 & 0.868  & 0.886 & 1.024 & 1.075 & 0.633 & 0.828 & 0.819 \\
20  & 50  & 402  & 3.801 & 3.731 & 3.684 & 0.891 & 0.881 & 0.884 & 0.890 & 1.029 & 1.082 & 0.641 & 0.826 & 0.815 \\
20  & 100 & 402  & 3.836 & 3.794 & 3.740 & 0.877 & 0.874 & 0.876 & 0.887 & 1.033 & 1.090 & 0.627 & 0.833 & 0.822 \\

\midrule

\dgpsection{$B_f \otimes A_f = 0.9 I_{r_1r_2}$; $B_g \otimes A_g = 0.3 I_{v_1v_2}$; $B_e \otimes A_e = 0.9 I_{p_1p_2}$}
\midrule

10  & 25  & 102  & 4.079 & 4.106 & 3.898  & 0.949 & 0.966 & 0.964 & 0.939 & 1.064 & 1.082 & 0.692 & 1.028 & 0.976 \\
10  & 50  & 102  & 4.006 & 3.963 & 3.823 & 0.929 & 0.962 & 0.957 & 0.903 & 1.029 & 1.051 & 0.684 & 0.982 & 0.947 \\
10  & 100 & 102  & 4.002 & 4.021 & 3.871 & 0.942 & 0.975 & 0.968 & 0.888 & 1.026 & 1.051 & 0.686 & 0.994 & 0.957 \\
20  & 25  & 102  & 4.121 & 4.079 & 3.862 & 0.948 & 0.971 & 0.966 & 0.918 & 1.054 & 1.059 & 0.686 & 1.006 & 0.953 \\
20  & 50  & 102  & 4.049 & 4.091 & 3.898 & 0.939 & 0.970 & 0.968 & 0.914 & 1.057 & 1.063 & 0.691 & 1.033 & 0.985 \\
20  & 100 & 102  & 3.987 & 4.016 & 3.864 & 0.943 & 0.971 & 0.963 & 0.888 & 1.034 & 1.051 & 0.662 & 0.999 & 0.961 \\
10  & 25  & 201  & 3.843 & 3.748 & 3.667 & 0.960 & 0.973 & 0.973 & 0.860 & 1.000 & 1.063 & 0.657 & 0.965 & 0.945 \\
10  & 50  & 201  & 3.863 & 3.798 & 3.711 & 0.966 & 0.983 & 0.982 & 0.889 & 1.019 & 1.068 & 0.667 & 0.980 & 0.958 \\
10  & 100 & 201  & 3.925 & 3.846 & 3.770 & 0.963 & 0.979 & 0.978 & 0.885 & 1.027 & 1.085 & 0.642 & 0.995 & 0.975 \\
20  & 25  & 201  & 3.829 & 3.772 & 3.656 & 0.960 & 0.979 & 0.973 & 0.885 & 1.028 & 1.071 & 0.667 & 0.992 & 0.962 \\
20  & 50  & 201  & 3.830 & 3.768 & 3.647 & 0.962 & 0.984 & 0.978 & 0.898 & 1.021 & 1.057 & 0.661 & 0.997 & 0.966 \\
20  & 100 & 201  & 3.824 & 3.778 & 3.699 & 0.966 & 0.987 & 0.982 & 0.894 & 1.031 & 1.072 & 0.666 & 1.002 & 0.981 \\
10  & 25  & 402  & 3.727 & 3.662 & 3.622 & 0.982 & 0.990 & 0.989 & 0.869 & 1.012 & 1.067 & 0.656 & 0.974 & 0.963 \\
10  & 50  & 402  & 3.730 & 3.646 & 3.600 & 0.984 & 0.993 & 0.991 & 0.876 & 1.001 & 1.069& 0.683 & 0.970 & 0.958 \\
10  & 100 & 402   & 3.701 & 3.682 & 3.610 & 0.990 & 0.997 & 0.997 & 0.894 & 1.032 & 1.077 & 0.693 & 1.016 & 0.996 \\
20  & 25  & 402  & 3.726 & 3.646 & 3.607 & 0.984 & 0.993 & 0.991 & 0.873 & 1.006 & 1.057 & 0.665 & 0.978 & 0.968 \\
20  & 50  & 402  & 3.756 & 3.696 & 3.652 & 0.983 & 0.992 & 0.991 & 0.880 & 1.019 & 1.073 & 0.671 & 0.999 & 0.987 \\
20  & 100 & 402  & 3.814 & 3.768 & 3.703 & 0.985 & 0.995 & 0.993 & 0.882 & 1.026 & 1.080 & 0.657 & 1.005 & 0.988 \\

\midrule

\dgpsection{$B_f \otimes A_f = 0.9 I_{r_1r_2}$; $B_g \otimes A_g = 0.95 I_{v_1v_2}$; $B_e \otimes A_e = 0.9 I_{p_1p_2}$}
\midrule

10  & 25  & 102   & 5.034 & 4.967 & 4.606 & 0.924 & 0.884 & 0.925 & 1.158 & 1.287 & 1.278 & 0.776 & 0.956 & 0.887 \\
10  & 50  & 102  & 5.048 & 5.003 & 4.668 & 0.935 & 0.916 & 0.944 & 1.138 & 1.300 & 1.283 & 0.790 & 0.975 & 0.910 \\
10  & 100 & 102  & 4.763 & 4.853 & 4.465 & 0.905 & 0.905 & 0.917 & 1.057 & 1.238 & 1.212 & 0.757 & 0.960 & 0.883 \\
20  & 25  & 102  & 5.154 & 5.192 & 4.760 & 0.926 & 0.924 & 0.932 & 1.148 & 1.342 & 1.305 & 0.789 & 0.975 & 0.894 \\
20  & 50  & 102  & 5.232 & 5.308 & 4.704 & 0.937 & 0.937 & 0.927 & 1.181 & 1.372 & 1.282 & 0.814 & 1.014 & 0.898 \\
20  & 100 & 102  & 5.024 & 4.996 & 4.751 & 0.906 & 0.906 & 0.927 & 1.119 & 1.286 & 1.292 & 0.777 & 0.950 & 0.904 \\
10  & 25  & 201  & 4.295 & 4.221 & 4.106 & 0.881 & 0.879 & 0.884 & 0.961 & 1.126 & 1.190 & 0.682 & 0.827 & 0.805 \\
10  & 50  & 201  & 4.338 & 4.276 & 4.098 & 0.897 & 0.884 & 0.881 & 0.998 & 1.147 & 1.179 & 0.682 & 0.846 & 0.810 \\
10  & 100 & 201  & 4.282 & 4.194 & 4.092 & 0.874 & 0.860 & 0.871 & 0.966 & 1.120 & 1.178 & 0.644 & 0.814 & 0.794 \\
20  & 25  & 201  & 4.231 & 4.166 & 4.050 & 0.866 & 0.847 & 0.859 & 0.978 & 1.136 & 1.186 & 0.660 & 0.807 & 0.785 \\
20  & 50  & 201  & 4.136 & 4.061 & 3.920  & 0.857 & 0.837 & 0.843 & 0.970 & 1.100 & 1.136 & 0.642 & 0.797 & 0.769 \\
20  & 100 & 201  & 4.096 & 4.065 & 3.912 & 0.852 & 0.849 & 0.853 & 0.957 & 1.109 & 1.134 & 0.646 & 0.818 & 0.787 \\
10  & 25  & 402  & 3.834 & 3.766 & 3.718 & 0.875 & 0.853 & 0.861 & 0.894 & 1.040 & 1.095 & 0.632 & 0.803 & 0.793 \\
10  & 50  & 402  & 3.782 & 3.692 & 3.654 & 0.882 & 0.870 & 0.876 & 0.888 & 1.013 & 1.085 & 0.648 & 0.804 & 0.796 \\
10  & 100 & 402  & 3.739 & 3.725 & 3.644 & 0.876 & 0.873 & 0.876 & 0.903 & 1.044 & 1.087 & 0.651 & 0.820 & 0.802 \\
20  & 25  & 402  & 3.814 & 3.751 & 3.702 & 0.865 & 0.843 & 0.853 & 0.893 & 1.035 & 1.085 & 0.627 & 0.796 & 0.785 \\
20  & 50  & 402  & 3.822 & 3.753 & 3.709 & 0.876 & 0.866 & 0.870 & 0.895 & 1.035 & 1.090 & 0.637 & 0.799 & 0.789 \\
20  & 100 & 402  & 3.860 & 3.817 & 3.761 & 0.859 & 0.856 & 0.858 & 0.893 & 1.039 & 1.096 & 0.622 & 0.802 & 0.790 \\

\bottomrule
\end{tabular}%
}
\vspace{0.03cm}

\parbox{0.96\textwidth}{\footnotesize
\textit{Notes:} Matrix MF--TPRF vs MF--TPRF, True Factor, and TPRF, across alternative values of $B_g \otimes A_g$ and $B_e \otimes A_e$.
}
\label{tab:mc_all}
\end{table}

First, forecast accuracy improves as the information set expands
within the quarter, with RMSFE declining from \(M1\) to \(M3\) across all
configurations as additional months enter the oracle-completed panel.

Second, Matrix MF--TPRF systematically outperforms its vector
counterpart across all parameter configurations, sample sizes, and
panel dimensions. The gains are largest when the irrelevant
factor component is highly persistent. In such settings, the
bilinear structure helps isolate the relevant signal by
exploiting variation across units and indicators separately.

Third, Matrix MF--TPRF generally performs best among feasible methods
over the quarter, with the largest improvements at \(M1\). As additional information becomes available at \(M2\) and
\(M3\), the relative advantage of the matrix specification narrows,
although it typically remains favourable.
Matrix MF--TPRF sometimes yields a lower RMSFE at \(M1\) than the
True Factor benchmark, whose RMSFE need not be a lower bound in finite
samples because its regression coefficients are estimated. At \(M2\) and \(M3\), the True Factor benchmark typically
performs best, with Matrix MF--TPRF often the closest feasible
alternative, particularly when both the
irrelevant and idiosyncratic components are weakly persistent.

Fourth, Matrix MF--TPRF outperforms quarterly TPRF at \(M1\) in every
configuration, when publication delays make partial current-quarter
information especially valuable. The gap narrows from \(M2\), once
the previous quarter is fully observed, and quarterly TPRF regains
competitiveness in some designs.

Finally, panel dimensions affect nowcast accuracy less systematically
than sample length or persistence, possibly because additional predictors
provide little additional information or are redundant and the TPRF already filters out much of
the irrelevant variation. The results suggest that preserving the matrix
structure matters more than increasing panel dimensions.

\paragraph{Verifying the asymptotic normality.}

As a final exercise, we
assess the finite-sample accuracy of the normal approximations
derived in \namedref{Section}{ch:Theoretical_results} for the
estimated loadings, targeted factors and U--MIDAS coefficients.
We retain the factor structure described above and consider
completely observed panels with $p_1=p_2=100$. The relevant
and irrelevant factors and the idiosyncratic errors are
simulated as serially independent ($\rho_f=\rho_g=\rho_e=0$).
For the loading estimators, we simulate the panel directly
at quarterly frequency with $\mathcal T=200$, while for the
targeted factors and U--MIDAS coefficients we generate
$T=3\mathcal T=600$ monthly observations.

Across 2,000 replications for each exercise, we centre the
estimators at their rotated population counterparts, scale
the estimation errors by $\sqrt{\mathcal T p_2}$ and
$\sqrt{\mathcal T p_1}$ for the row and column loadings,
$\sqrt{p_1p_2}$ for the targeted factors, and
$\sqrt{\mathcal T}$ for the U--MIDAS coefficients, and divide
by their theoretical asymptotic standard deviations as in  \textcite{yu2022projected} and \textcite{barigozzi2026statistical}.
The Q--Q plots in \namedref{Figure}{fig:an_qq_all_passes}
and the histograms in
\namedref{Appendix}{subsubsec:mc_loading_an_diagnostics}
show that the distributions are close to standard normal
in all three passes.

\begin{figure}[!t]
    \centering
    \includegraphics[width=\textwidth]{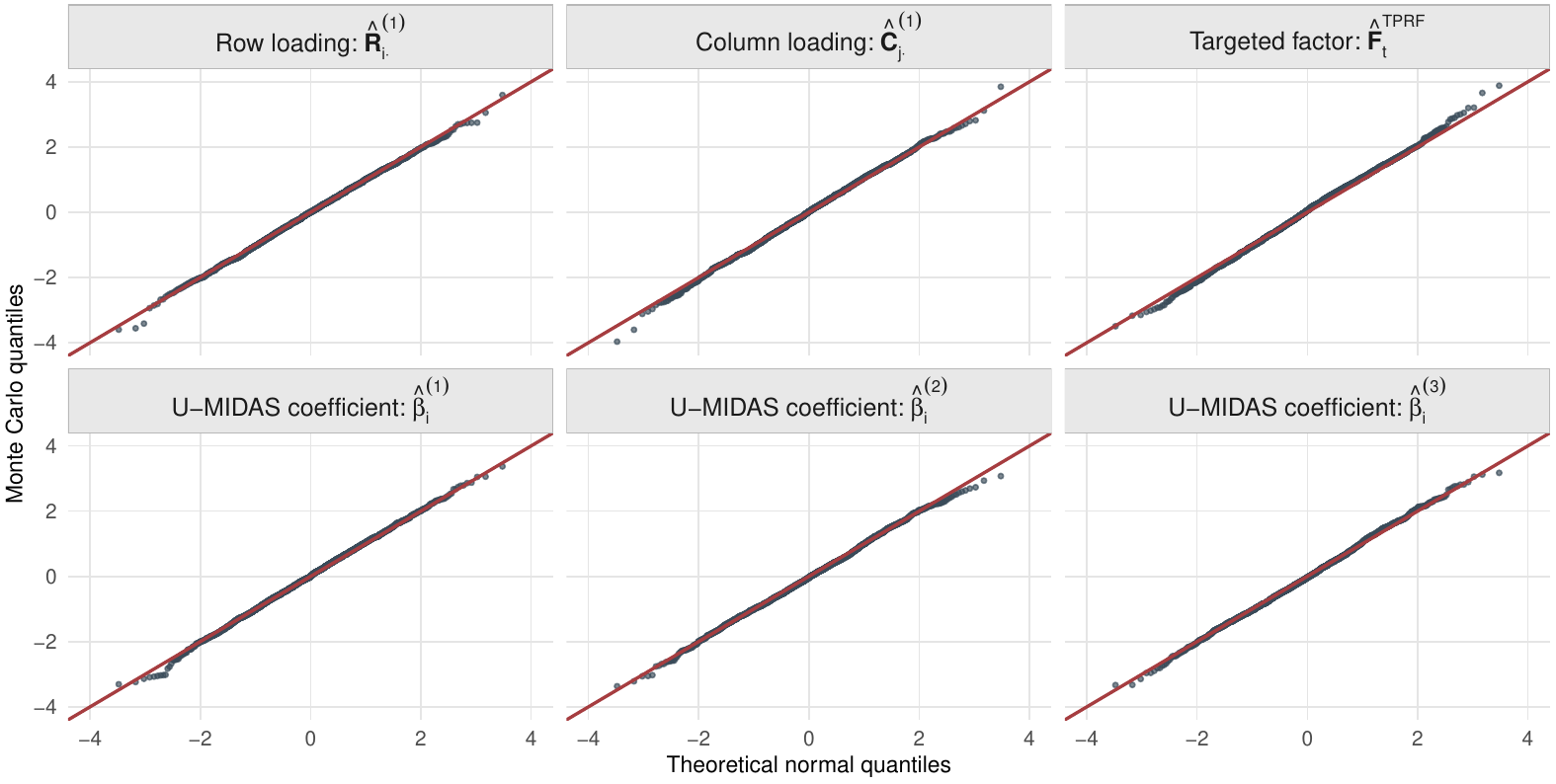}
    \caption{Normal Q--Q plots of the standardised estimation errors of the projected loadings, targeted factor and U--MIDAS coefficients over 2,000 replications, with $i=j=t=1$.}
    \label{fig:an_qq_all_passes}
\end{figure}

Taken together, the simulation results suggest that preserving the
matrix structure improves factor recovery and nowcast accuracy.
These gains are largest when signal extraction is most challenging,
namely early in the quarter and in the presence of persistent
irrelevant components, highlighting the value of matrix-based
methods for real-time macroeconomic forecasting.

\section{Nowcasting GDP growth}
\label{subsec:real_data}

We now turn to the empirical analysis, which studies pseudo-real-time nowcasts of GDP growth for eight euro-area (EA) member countries and for the area as a whole.
The full replication package is available on GitHub ({\def\UrlBreaks{\do\/\do\-\do\.\do\_}\url{https://github.com/dolpolo/Matrix-Mixed-Frequency-Three-Pass-Regression-Filter}}), 
and the data are available on Zenodo
(\url{https://zenodo.org/records/23734030}).

\subsection{Dataset}

The empirical analysis is based on the EA--MD--QD dataset introduced by
\textcite{barigozzi2024largedata}, which collects monthly and quarterly
macroeconomic and financial series for the euro area and its main member countries from institutional sources such as Eurostat, the ECB, the OECD, and national statistical institutes. The dataset can be viewed as the European counterpart of the FRED-MD/QD family.

The data are organised as a three-dimensional tensor, with countries
as rows, predictors as columns, and monthly time periods in the third
dimension. We denote its dimensions by $p_1$, $p_2$, and $T$,
respectively. We focus on Germany (DE), France (FR), Italy (IT),
Spain (ES), the Netherlands (NL), Belgium (BE), Austria (AT), and
Portugal (PT), so that $p_1=8$. The sample spans April 2000 to
February 2026, for a total of $T=311$ monthly observations. The country-level exercise targets each country's quarterly GDP growth,
and the EA exercise targets aggregate EA quarterly GDP growth. The information set consists of 35 monthly and 15 quarterly indicators
drawn from EA--MD--QD, yielding $p_2=50$. For each country, the
corresponding GDP series is excluded from the predictor set, and the
remaining variables are transformed as in \textcite{barigozzi2024largedata} to induce stationarity.
\namedref{Table}{tab:fixed_information_set} in
\namedref{Appendix}{subsec:PredictorSelected} reports the indicators
included in the information set and summarises their main
characteristics, including approximate publication delays and
availability across countries.
The latter is particularly relevant when constructing the matrix
representation, which requires a common set of indicators across
countries. In our application, 11 country--indicator series are
entirely unavailable, including several producer price indices
for Portugal and investment indicators for Belgium.
We retain these series as missing in the $8\times50$ predictor
panel and recover their common components through matrix imputation following \textcite{cen2025tensor}.
This avoids discarding indicators that are available and potentially
informative for other countries. By contrast, the vector
representation allows unavailable series to be excluded without
restricting the information set of other countries.

Following the COVID-treatment strategy of \textcite{barigozzi2024largedata}, we first mask real variables, notably those most severely affected by the pandemic, from March 2020 to July 2021. Recent alternatives based on outlier-correction methods have also been proposed to address such disruptions \parencite{boug2025getting}. Missing observations, accommodated through the preliminary imputation procedure described in \namedref{Section}{subsubsec:EM_tensor}, therefore arise from the mixed-frequency structure, heterogeneous publication delays, unavailable country-specific series, and COVID masking. \namedref{Table}{tab:realtime_missingness} in the \namedref{Appendix}{subsec:PredictorSelected} reports predictor
unavailability by subperiod and frequency.

\subsection{In-sample results}
\label{subsec:in_sample}

We estimate a static matrix factor with rank $(r_1,r_2)=(1,1)$ on the full sample
and examine whether it captures a common component of euro-area economic activity by interpreting the estimated row and column loadings (see \namedref{Appendix}{subsec:factor_interpretation}). \namedref{Figure}{fig:factor_estimated} shows that the estimated factor
tracks the main phases of euro-area activity, contracting during
the Great Recession, declining more mildly around the sovereign-debt
crisis, and falling sharply during the COVID period before a rapid
rebound. These dynamics are consistent with a common euro-area
business-cycle component. The estimated column and row loadings
support this interpretation. The largest column loadings in
\namedref{Figure}{fig:col_int} are on employment, trade, and expenditure
indicators. Several confidence indicators also have sizeable exposures to the matrix factor.
The row loadings share the same sign and are close to one across
countries (\namedref{Table}{tab:rowloadings_factor1}), suggesting that
countries tend to move together in response to the common factor.

To assess the relevance of the targeted matrix factor for
national GDP growth, \namedref{Table}{tab:midas_coefficients}
reports the full-sample country-specific U--MIDAS coefficient
estimates and their standard errors based on
\namedref{Theorem}{thm:matrix_pass3}. At the 5\% level, the
individual monthly coefficients are insignificant except for
the third-month coefficient for Italy. Nevertheless, we reject
the null hypothesis $H_0:\beta_i^{(1)}=\beta_i^{(2)}
=\beta_i^{(3)}=0$ for all countries, and the sum of the three
coefficients is significantly positive. Negative covariances
between the coefficient estimates contribute to the greater
precision of their sum. To assess the incremental contribution
of each month, we re-estimate the regressions by sequentially
including the monthly factor values and test whether the
coefficient associated with the last included month is zero
($H_0:\beta_i^{(m)}=0$). The first monthly factor is significant
for all countries when included alone, while the second month
does not provide significant additional information in any
country and the third does so only for Italy.

\begin{table}[!t]
\centering
\caption{Country-specific U--MIDAS coefficient estimates and tests: Full sample (2000Q2--2025Q4)}
\label{tab:midas_coefficients}
\scriptsize
\setlength{\tabcolsep}{3pt}
\renewcommand{\arraystretch}{0.96}
\resizebox{\textwidth}{!}{%
\begin{tabular}{lcccccccc}
\toprule
 & DE & FR & IT & ES & NL & BE & AT & PT \\
\midrule
$\widehat{\beta}_i^{(1)}$ & \makebox[1.35em]{}0.0083\makebox[1.35em][l]{\textsuperscript{}} & \makebox[1.35em]{}0.0133\makebox[1.35em][l]{\textsuperscript{}} & \makebox[1.35em]{}0.0120\makebox[1.35em][l]{\textsuperscript{}} & \makebox[1.35em]{}0.0251\makebox[1.35em][l]{\textsuperscript{}} & \makebox[1.35em]{}0.0119\makebox[1.35em][l]{\textsuperscript{}} & \makebox[1.35em]{}0.0102\makebox[1.35em][l]{\textsuperscript{}} & \makebox[1.35em]{}0.0190\makebox[1.35em][l]{\textsuperscript{}} & \makebox[1.35em]{}0.0155\makebox[1.35em][l]{\textsuperscript{}} \\
 & \makebox[1.35em]{}(0.0117)\makebox[1.35em]{} & \makebox[1.35em]{}(0.0152)\makebox[1.35em]{} & \makebox[1.35em]{}(0.0147)\makebox[1.35em]{} & \makebox[1.35em]{}(0.0222)\makebox[1.35em]{} & \makebox[1.35em]{}(0.0102)\makebox[1.35em]{} & \makebox[1.35em]{}(0.0146)\makebox[1.35em]{} & \makebox[1.35em]{}(0.0165)\makebox[1.35em]{} & \makebox[1.35em]{}(0.0189)\makebox[1.35em]{} \\
$\widehat{\beta}_i^{(2)}$ & \makebox[1.35em]{}-0.0028\makebox[1.35em][l]{\textsuperscript{}} & \makebox[1.35em]{}-0.0081\makebox[1.35em][l]{\textsuperscript{}} & \makebox[1.35em]{}-0.0073\makebox[1.35em][l]{\textsuperscript{}} & \makebox[1.35em]{}-0.0041\makebox[1.35em][l]{\textsuperscript{}} & \makebox[1.35em]{}-0.0014\makebox[1.35em][l]{\textsuperscript{}} & \makebox[1.35em]{}0.0002\makebox[1.35em][l]{\textsuperscript{}} & \makebox[1.35em]{}-0.0005\makebox[1.35em][l]{\textsuperscript{}} & \makebox[1.35em]{}-0.0019\makebox[1.35em][l]{\textsuperscript{}} \\
 & \makebox[1.35em]{}(0.0052)\makebox[1.35em]{} & \makebox[1.35em]{}(0.0100)\makebox[1.35em]{} & \makebox[1.35em]{}(0.0101)\makebox[1.35em]{} & \makebox[1.35em]{}(0.0104)\makebox[1.35em]{} & \makebox[1.35em]{}(0.0037)\makebox[1.35em]{} & \makebox[1.35em]{}(0.0081)\makebox[1.35em]{} & \makebox[1.35em]{}(0.0081)\makebox[1.35em]{} & \makebox[1.35em]{}(0.0082)\makebox[1.35em]{} \\
$\widehat{\beta}_i^{(3)}$ & \makebox[1.35em]{}0.0146\makebox[1.35em][l]{\textsuperscript{*}} & \makebox[1.35em]{}0.0133\makebox[1.35em][l]{\textsuperscript{}} & \makebox[1.35em]{}0.0209\makebox[1.35em][l]{\textsuperscript{**}} & \makebox[1.35em]{}0.0066\makebox[1.35em][l]{\textsuperscript{}} & \makebox[1.35em]{}0.0105\makebox[1.35em][l]{\textsuperscript{}} & \makebox[1.35em]{}0.0071\makebox[1.35em][l]{\textsuperscript{}} & \makebox[1.35em]{}0.0054\makebox[1.35em][l]{\textsuperscript{}} & \makebox[1.35em]{}0.0129\makebox[1.35em][l]{\textsuperscript{}} \\
 & \makebox[1.35em]{}(0.0075)\makebox[1.35em]{} & \makebox[1.35em]{}(0.0091)\makebox[1.35em]{} & \makebox[1.35em]{}(0.0087)\makebox[1.35em]{} & \makebox[1.35em]{}(0.0120)\makebox[1.35em]{} & \makebox[1.35em]{}(0.0068)\makebox[1.35em]{} & \makebox[1.35em]{}(0.0077)\makebox[1.35em]{} & \makebox[1.35em]{}(0.0113)\makebox[1.35em]{} & \makebox[1.35em]{}(0.0116)\makebox[1.35em]{} \\
$\widehat{\beta}_i^{(1)}+\widehat{\beta}_i^{(2)}+\widehat{\beta}_i^{(3)}$ & \makebox[1.35em]{}0.0200\makebox[1.35em][l]{\textsuperscript{***}} & \makebox[1.35em]{}0.0186\makebox[1.35em][l]{\textsuperscript{**}} & \makebox[1.35em]{}0.0255\makebox[1.35em][l]{\textsuperscript{***}} & \makebox[1.35em]{}0.0276\makebox[1.35em][l]{\textsuperscript{**}} & \makebox[1.35em]{}0.0211\makebox[1.35em][l]{\textsuperscript{***}} & \makebox[1.35em]{}0.0175\makebox[1.35em][l]{\textsuperscript{***}} & \makebox[1.35em]{}0.0239\makebox[1.35em][l]{\textsuperscript{***}} & \makebox[1.35em]{}0.0266\makebox[1.35em][l]{\textsuperscript{***}} \\
 & \makebox[1.35em]{}(0.0054)\makebox[1.35em]{} & \makebox[1.35em]{}(0.0077)\makebox[1.35em]{} & \makebox[1.35em]{}(0.0078)\makebox[1.35em]{} & \makebox[1.35em]{}(0.0112)\makebox[1.35em]{} & \makebox[1.35em]{}(0.0045)\makebox[1.35em]{} & \makebox[1.35em]{}(0.0064)\makebox[1.35em]{} & \makebox[1.35em]{}(0.0067)\makebox[1.35em]{} & \makebox[1.35em]{}(0.0094)\makebox[1.35em]{} \\
\addlinespace[2pt]
\multicolumn{9}{l}{\textit{Incremental tests ($p$-values)}} \\
M1: $H_0:\ \beta_i^{(1)}=0$ & 0.007 & 0.048 & 0.006 & 0.043 & 0.000 & 0.044 & 0.010 & 0.028 \\
M2: $H_0:\ \beta_i^{(2)}=0$ & 0.333 & 0.927 & 0.612 & 0.967 & 0.286 & 0.605 & 0.759 & 0.516 \\
M3: $H_0:\ \beta_i^{(3)}=0$ & 0.054 & 0.146 & 0.017 & 0.581 & 0.120 & 0.356 & 0.634 & 0.263 \\
\addlinespace[2pt]
\multicolumn{9}{l}{\textit{Joint tests ($p$-values)}} \\
M2: $H_0:\ \beta_i^{(1)}=\beta_i^{(2)}=0$ & 0.000 & 0.049 & 0.001 & 0.026 & 0.000 & 0.010 & 0.000 & 0.002 \\
M3: $H_0:\ \beta_i^{(1)}=\beta_i^{(2)}=\beta_i^{(3)}=0$ & 0.000 & 0.002 & 0.000 & 0.004 & 0.000 & 0.000 & 0.000 & 0.000 \\
\addlinespace[2pt]
Adjusted $R^2$ & 0.189 & 0.078 & 0.159 & 0.134 & 0.307 & 0.109 & 0.182 & 0.133 \\
Observations & 103 & 103 & 103 & 103 & 103 & 102 & 103 & 102 \\
\bottomrule
\end{tabular}%
}
\par\smallskip
\begin{minipage}{0.96\linewidth}\footnotesize
\emph{Notes:} M1--M3 denote regressions sequentially including the first one, two and three monthly factor values, respectively. Reported coefficients and adjusted $R^2$ refer to M3. HAC standard errors (Newey--West, with a bandwidth of 4 quarterly lags), based on \namedref{Theorem}{thm:matrix_pass3}, are in parentheses. $^{*}$, $^{**}$ and $^{***}$ denote significance at 10\%, 5\% and 1\%, respectively. Inference for imputed panels is approximate.
\end{minipage}
\end{table}

We further compare the matrix factor with its vector counterpart
extracted from the aggregate euro-area dataset using the MF--TPRF
procedure of \textcite{hepenstrick2016forecasting} (see
\namedref{Appendix}{subsec:factor_comparison}). As shown in
\namedref{Figure}{fig:comparizon_fit}, the matrix factor is closely aligned
with its vector counterpart but is smoother and less volatile after
the COVID shock and exhibits a stronger association with year-on-year
euro-area GDP growth. As reported in \namedref{Table}{tab:ea_factor_fit},
regressing year-on-year GDP growth on the quarterly average of the
estimated monthly factor yields an $R^2$ of 64.8\% for the matrix
specification and 54.8\% for the vector specification. Entering the
three monthly factor values $(M1,M2,M3)$ separately raises the
respective $R^2$ values to 66.3\% and 57.0\%. The adjusted $R^2$
preserves the same ranking, supporting the interpretation of the
matrix factor as a euro-area business-cycle component.

\subsection{Nowcast evaluation} 
\label{subsec:pseudo_realtime_nowcast}

\paragraph{Design of the exercise.}

We evaluate Matrix MF--TPRF in an expanding-window pseudo-real-time
exercise that nowcasts current-quarter GDP growth for euro-area
member countries and the EA aggregate from January 2017 to February 2026. We use the data downloaded in February 2026 and apply variable-specific publication delays to reconstruct the ragged-edge information set at each monthly nowcast date. Predictors are centred and standardised
within the corresponding estimation window. We denote nowcasts produced in the
first, second, and third months of the target quarter by \(M1\), \(M2\),
and \(M3\), respectively. 

We initially select hyperparameters using observations available
through December 2016, before the start of the evaluation period.
We hold them fixed from January 2017 through July 2021, then
recalibrate once using data through July 2021 and retain the updated
values for the post-COVID period. For Matrix MF--TPRF, we select the number of proxies \(L\), the factor
lag order \(P_f\), the autoregressive order \(P_\rho\), and the
targeted factor dimensions \((\hat r_1,\hat r_2)\). Under the
aggregate-target design, euro-area GDP growth serves as the initial
proxy. We construct any additional proxies recursively from the
aggregate forecasting residuals. For each country, the vector
MF--TPRF models are tuned separately and use that country's GDP
growth as their initial proxy. As reported in \namedref{Table}{tab:EA_nowcast_fixed50_fixed},
Matrix MF--TPRF selects \((\hat r_1,\hat r_2)=(1,1)\),
\(P_f=P_\rho=0\), and \(L=2\) in both regimes. The matrix model
selects a static U--MIDAS specification, while the vector benchmarks
generally select richer models with varying factor dimensions,
lag orders, and proxy counts.\footnote{We note that empirically the BIC selects the U--MIDAS specification without quarterly
lags, as in \namedref{Theorem}{thm:matrix_pass3}.}

Over the pre-COVID, COVID, and post-COVID subperiods, we compare the
out-of-sample nowcast accuracy of Matrix MF--TPRF with that of three vector benchmarks:
\textit{(i)} pooled vector MF--TPRF (VEC-P), estimated on the vectorised
predictor panel for all countries,
\textit{(ii)} country-specific vector MF--TPRF (VEC-C), estimated
separately for each country using only domestic predictors, and
\textit{(iii)} a dynamic factor model (DFM), with factor lags included
in the state vector when required. All methods use the same publication-delay and COVID-masking
conventions. The MF--TPRF methods impute missing predictors before
targeted factor extraction, following \textcite{xiong2023large} for
the vector specifications and \textcite{cen2025tensor} for the matrix
specification. The DFM handles missing observations within the EM
algorithm using Kalman filtering and smoothing, following
\textcite{banbura2014maximum}.

Our baseline therefore compares the complete nowcasting
procedures, allowing each method to handle missing observations
according to its own data representation. Since the gains from
Matrix MF--TPRF may reflect both matrix imputation and targeted
matrix factor extraction, \namedref{Appendix}{app:common_imputation} repeats the comparison
using the same matrix-completed predictors to assess whether
the gains extend beyond the preliminary imputation step.

\paragraph{Nowcast results.}
\label{subsubsec:real_data_now}

\namedref{Table}{tab:EA_nowcast_fixed50_fixed} reports GDP growth nowcast results for the considered euro area member countries. In particular, we report the RMSFE of Matrix MF--TPRF and assess its performance relative to pooled and country-specific vector MF--TPRF specifications (VEC-P and VEC-C) and a dynamic factor model (DFM).\footnote{The January and February 2026 nowcasts target 2026Q1, for which
GDP growth is unavailable. Consequently, RMSFEs are computed through 2025Q4.} Several robust patterns emerge across countries, months of the quarter, and subsamples.

\begin{table}[!bt]
\centering
\scriptsize
\renewcommand{\arraystretch}{1.06}
\setlength{\tabcolsep}{1.25pt}

\newcommand{\hpstyle}{\fontsize{4.2}{4.8}\selectfont}
\newcommand{\hphdr}{\fontsize{4.3}{5.0}\selectfont}
\newcommand{\matcell}[1]{\cellcolor{matrixgray}#1}
\newcommand{\sym}[1]{\textsuperscript{\fontsize{3.8}{3.8}\selectfont#1}}

\definecolor{topgray}{gray}{0.86}
\definecolor{hypergray}{gray}{0.91}
\definecolor{matrixgray}{gray}{0.965}

\caption{Country-level nowcast performance of Matrix MF--TPRF relative to the benchmarks}
\label{tab:EA_nowcast_fixed50_fixed}

\resizebox{\textwidth}{!}{%
\begin{tabular}{
>{\centering\arraybackslash}p{1.05cm}@{\hspace{0.16cm}}>{\columncolor{matrixgray}\centering\arraybackslash}p{0.82cm}>{\columncolor{matrixgray}\centering\arraybackslash}p{0.82cm}>{\columncolor{matrixgray}\centering\arraybackslash}p{0.82cm}@{\hspace{0.16cm}}*{3}{>{\centering\arraybackslash}p{0.72cm}}*{4}{>{\centering\arraybackslash}p{0.13cm}}@{\hspace{0.16cm}}*{3}{>{\centering\arraybackslash}p{0.72cm}}*{4}{>{\centering\arraybackslash}p{0.13cm}}@{\hspace{0.16cm}}*{3}{>{\centering\arraybackslash}p{0.72cm}}*{2}{>{\centering\arraybackslash}p{0.13cm}}
}
\toprule
\multicolumn{1}{>{\cellcolor{white}}c@{\hspace{0.16cm}}}{\textbf{}} & \multicolumn{3}{@{}>{\columncolor{matrixgray}}c@{\hspace{0.16cm}}}{\textbf{Matrix MF--TPRF}} & \multicolumn{7}{c}{\textbf{$\dfrac{\text{Matrix MF--TPRF}}{\text{VEC-P MF--TPRF}}$}} & \multicolumn{7}{c}{\textbf{$\dfrac{\text{Matrix MF--TPRF}}{\text{VEC-C MF--TPRF}}$}} & \multicolumn{5}{c}{\textbf{$\dfrac{\text{Matrix MF--TPRF}}{\text{DFM}}$}}
\\
\cmidrule(lr){2-4}\cmidrule(lr){5-11}\cmidrule(lr){12-18}\cmidrule(lr){19-23}
\textbf{Country}& \cellcolor{matrixgray}M1 & \cellcolor{matrixgray}M2 & \cellcolor{matrixgray}M3& M1 & M2 & M3 & \multicolumn{4}{c}{HP}& M1 & M2 & M3 & \multicolumn{4}{c}{HP}& M1 & M2 & M3 & \multicolumn{2}{c}{HP}
\\
\specialrule{0.08em}{0.15em}{0.08em}
\multicolumn{23}{l}{{\fontsize{5.8}{6.3}\selectfont\textbf{Pre-COVID}}}\\[-0.60em]
\multicolumn{23}{l}{{\fontsize{4.5}{4.8}\selectfont Jan 2017 -- Feb 2020}}\\[-0.32em]
\cmidrule{1-23}
\rowcolor{hypergray}
\textit{\fontsize{5.0}{5.8}\selectfont Hyper-params} & \multicolumn{3}{@{}>{\columncolor{hypergray}}c@{\hspace{0.18cm}}}{\fontsize{4.8}{5.5}\selectfont $L=2,\; P_f=0,\; P_\rho=0,\; (\hat r_1,\hat r_2)=(1,1)$} & \multicolumn{3}{c}{} & \cellcolor{hypergray}\hphdr $L$ & \cellcolor{hypergray}\hphdr $P_f$ & \cellcolor{hypergray}\hphdr $P_\rho$ & \cellcolor{hypergray}\hphdr $r$ & \multicolumn{3}{c}{} & \cellcolor{hypergray}\hphdr $L$ & \cellcolor{hypergray}\hphdr $P_f$ & \cellcolor{hypergray}\hphdr $P_\rho$ & \cellcolor{hypergray}\hphdr $r$ & \multicolumn{3}{c}{} & \cellcolor{hypergray}\hphdr $P_f$ & \cellcolor{hypergray}\hphdr $r$\\[0.25em]
DE & \matcell{0.006} & \matcell{0.007} & \matcell{0.008} & 1.008 & 1.059 & 0.971 & \hpstyle 2 & \hpstyle 0 & \hpstyle 0 & \hpstyle 1 & 0.639\sym{***} & 1.045 & 1.332 & \hpstyle 1 & \hpstyle 3 & \hpstyle 0 & \hpstyle 1 & 0.408\sym{**} & 0.383\sym{***} & 0.432\sym{***} & \hpstyle 2 & \hpstyle 1 \\
FR & \matcell{0.004} & \matcell{0.004} & \matcell{0.005} & 0.887\sym{***} & 0.888\sym{***} & 1.017 & \hpstyle 1 & \hpstyle 0 & \hpstyle 1 & \hpstyle 1 & 0.859\sym{***} & 0.893\sym{***} & 1.029 & \hpstyle 1 & \hpstyle 1 & \hpstyle 0 & \hpstyle 1 & 0.728 & 0.583\sym{*} & 0.678\sym{***} & \hpstyle 2 & \hpstyle 1 \\
IT & \matcell{0.004} & \matcell{0.004} & \matcell{0.006} & 1.230 & 1.275 & 1.117 & \hpstyle 2 & \hpstyle 0 & \hpstyle 0 & \hpstyle 1 & 1.082 & 1.114 & 1.721 & \hpstyle 1 & \hpstyle 0 & \hpstyle 1 & \hpstyle 1 & 0.615\sym{*} & 0.447\sym{**} & 0.693\sym{**} & \hpstyle 2 & \hpstyle 1 \\
ES & \matcell{0.003} & \matcell{0.003} & \matcell{0.005} & 0.690\sym{***} & 1.787 & 1.066 & \hpstyle 2 & \hpstyle 0 & \hpstyle 0 & \hpstyle 1 & 1.217 & 0.851 & 1.031 & \hpstyle 1 & \hpstyle 0 & \hpstyle 0 & \hpstyle 1 & 0.438\sym{***} & 0.385\sym{***} & 0.447\sym{***} & \hpstyle 3 & \hpstyle 1 \\
NL & \matcell{0.003} & \matcell{0.003} & \matcell{0.005} & 1.212 & 0.968 & 1.003 & \hpstyle 2 & \hpstyle 0 & \hpstyle 0 & \hpstyle 1 & 1.202 & 0.910 & 1.127 & \hpstyle 2 & \hpstyle 0 & \hpstyle 0 & \hpstyle 1 & 0.336\sym{***} & 0.280\sym{***} & 0.433\sym{***} & \hpstyle 2 & \hpstyle 1 \\
BE & \matcell{0.005} & \matcell{0.003} & \matcell{0.005} & 1.751 & 0.942 & 1.268 & \hpstyle 2 & \hpstyle 0 & \hpstyle 0 & \hpstyle 1 & 1.625 & 1.036 & 1.396 & \hpstyle 2 & \hpstyle 0 & \hpstyle 0 & \hpstyle 1 & 0.968 & 0.491\sym{***} & 0.697\sym{*} & \hpstyle 2 & \hpstyle 1 \\
AT & \matcell{0.006} & \matcell{0.006} & \matcell{0.007} & 0.844\sym{***} & 0.983 & 1.053 & \hpstyle 1 & \hpstyle 0 & \hpstyle 0 & \hpstyle 1 & 0.986 & 0.738 & 0.629 & \hpstyle 1 & \hpstyle 0 & \hpstyle 3 & \hpstyle 2 & 0.394\sym{***} & 0.395\sym{***} & 0.486\sym{**} & \hpstyle 2 & \hpstyle 2 \\
PT & \matcell{0.008} & \matcell{0.009} & \matcell{0.004} & 0.787\sym{***} & 1.316 & 0.902 & \hpstyle 1 & \hpstyle 0 & \hpstyle 0 & \hpstyle 1 & 1.206 & 0.702 & 0.230\sym{***} & \hpstyle 1 & \hpstyle 0 & \hpstyle 0 & \hpstyle 2 & 0.685\sym{***} & 0.620\sym{***} & 0.221\sym{***} & \hpstyle 3 & \hpstyle 1 \\
\specialrule{0.08em}{0.15em}{0.08em}
\multicolumn{23}{l}{{\fontsize{5.8}{6.3}\selectfont\textbf{COVID}}}\\[-0.60em]
\multicolumn{23}{l}{{\fontsize{4.5}{4.8}\selectfont Mar 2020 -- Jul 2021}}\\[-0.32em]
\cmidrule{1-23}
DE & \matcell{0.056} & \matcell{0.058} & \matcell{0.052} & 1.074 & 1.100 & 1.039 & \hpstyle 2 & \hpstyle 0 & \hpstyle 0 & \hpstyle 1 & 1.149 & 1.253 & 1.157 & \hpstyle 1 & \hpstyle 3 & \hpstyle 0 & \hpstyle 1 & 1.087 & 1.223 & 1.111 & \hpstyle 2 & \hpstyle 1 \\
FR & \matcell{0.089} & \matcell{0.091} & \matcell{0.084} & 0.543 & 0.551 & 0.520 & \hpstyle 1 & \hpstyle 0 & \hpstyle 1 & \hpstyle 1 & 1.214 & 1.276 & 1.207 & \hpstyle 1 & \hpstyle 1 & \hpstyle 0 & \hpstyle 1 & 1.044 & 1.188 & 1.086 & \hpstyle 2 & \hpstyle 1 \\
IT & \matcell{0.088} & \matcell{0.090} & \matcell{0.082} & 1.064 & 1.072 & 1.022 & \hpstyle 2 & \hpstyle 0 & \hpstyle 0 & \hpstyle 1 & 0.593 & 0.611 & 0.557 & \hpstyle 1 & \hpstyle 0 & \hpstyle 1 & \hpstyle 1 & 0.901 & 1.029 & 0.971 & \hpstyle 2 & \hpstyle 1 \\
ES & \matcell{0.111} & \matcell{0.114} & \matcell{0.105} & 1.035 & 1.031 & 0.992 & \hpstyle 2 & \hpstyle 0 & \hpstyle 0 & \hpstyle 1 & 1.054 & 1.076 & 1.016 & \hpstyle 1 & \hpstyle 0 & \hpstyle 0 & \hpstyle 1 & 1.059 & 1.149 & 1.062 & \hpstyle 3 & \hpstyle 1 \\
NL & \matcell{0.049} & \matcell{0.049} & \matcell{0.044} & 1.027 & 1.053 & 1.057 & \hpstyle 2 & \hpstyle 0 & \hpstyle 0 & \hpstyle 1 & 1.070 & 1.089 & 1.010 & \hpstyle 2 & \hpstyle 0 & \hpstyle 0 & \hpstyle 1 & 1.029 & 1.160 & 1.081 & \hpstyle 2 & \hpstyle 1 \\
BE & \matcell{0.073} & \matcell{0.073} & \matcell{0.068} & 1.059 & 1.058 & 1.040 & \hpstyle 2 & \hpstyle 0 & \hpstyle 0 & \hpstyle 1 & 1.076 & 0.993 & 1.036 & \hpstyle 2 & \hpstyle 0 & \hpstyle 0 & \hpstyle 1 & 1.058 & 1.170 & 1.032 & \hpstyle 2 & \hpstyle 1 \\
AT & \matcell{0.078} & \matcell{0.078} & \matcell{0.074} & 0.988 & 1.012 & 1.018 & \hpstyle 1 & \hpstyle 0 & \hpstyle 0 & \hpstyle 1 & 0.949 & 0.900 & 0.970 & \hpstyle 1 & \hpstyle 0 & \hpstyle 3 & \hpstyle 2 & 1.041 & 1.116 & 1.093 & \hpstyle 2 & \hpstyle 2 \\
PT & \matcell{0.099} & \matcell{0.101} & \matcell{0.093} & 1.000 & 1.058 & 1.031 & \hpstyle 1 & \hpstyle 0 & \hpstyle 0 & \hpstyle 1 & 0.973 & 0.640 & 0.854 & \hpstyle 1 & \hpstyle 0 & \hpstyle 0 & \hpstyle 2 & 1.019 & 1.131 & 1.047 & \hpstyle 3 & \hpstyle 1 \\
\specialrule{0.08em}{0.15em}{0.08em}
\multicolumn{23}{l}{{\fontsize{5.8}{6.3}\selectfont\textbf{Post-COVID}}}\\[-0.60em]
\multicolumn{23}{l}{{\fontsize{4.5}{4.8}\selectfont Aug 2021 -- Feb 2026}}\\[-0.32em]
\cmidrule{1-23}
\rowcolor{hypergray}
\textit{\fontsize{5.0}{5.8}\selectfont Hyper-params} & \multicolumn{3}{@{}>{\columncolor{hypergray}}c@{\hspace{0.18cm}}}{\fontsize{4.8}{5.5}\selectfont $L=2,\; P_f=0,\; P_\rho=0,\; (\hat r_1,\hat r_2)=(1,1)$} & \multicolumn{3}{c}{} & \cellcolor{hypergray}\hphdr $L$ & \cellcolor{hypergray}\hphdr $P_f$ & \cellcolor{hypergray}\hphdr $P_\rho$ & \cellcolor{hypergray}\hphdr $r$ & \multicolumn{3}{c}{} & \cellcolor{hypergray}\hphdr $L$ & \cellcolor{hypergray}\hphdr $P_f$ & \cellcolor{hypergray}\hphdr $P_\rho$ & \cellcolor{hypergray}\hphdr $r$ & \multicolumn{3}{c}{} & \cellcolor{hypergray}\hphdr $P_f$ & \cellcolor{hypergray}\hphdr $r$\\[0.25em]
DE & \matcell{0.005} & \matcell{0.006} & \matcell{0.008} & 0.399\sym{***} & 0.765\sym{*} & 0.888 & \hpstyle 1 & \hpstyle 1 & \hpstyle 2 & \hpstyle 1 & 0.478\sym{***} & 0.870 & 0.848 & \hpstyle 1 & \hpstyle 1 & \hpstyle 0 & \hpstyle 1 & 0.278\sym{**} & 0.277\sym{***} & 0.303\sym{**} & \hpstyle 2 & \hpstyle 1 \\
FR & \matcell{0.005} & \matcell{0.008} & \matcell{0.009} & 0.289\sym{**} & 0.513\sym{**} & 0.609\sym{***} & \hpstyle 1 & \hpstyle 2 & \hpstyle 2 & \hpstyle 1 & 0.244\sym{**} & 0.572\sym{**} & 0.652\sym{**} & \hpstyle 1 & \hpstyle 2 & \hpstyle 0 & \hpstyle 1 & 0.586\sym{**} & 0.609\sym{**} & 0.534\sym{**} & \hpstyle 2 & \hpstyle 1 \\
IT & \matcell{0.005} & \matcell{0.007} & \matcell{0.009} & 0.222\sym{**} & 0.425\sym{**} & 0.638\sym{*} & \hpstyle 1 & \hpstyle 2 & \hpstyle 0 & \hpstyle 1 & 0.221\sym{*} & 0.458\sym{***} & 0.528\sym{**} & \hpstyle 1 & \hpstyle 2 & \hpstyle 0 & \hpstyle 1 & 0.446\sym{*} & 0.344\sym{*} & 0.418\sym{*} & \hpstyle 2 & \hpstyle 1 \\
ES & \matcell{0.007} & \matcell{0.012} & \matcell{0.012} & 0.271\sym{*} & 0.651\sym{*} & 0.651\sym{**} & \hpstyle 1 & \hpstyle 2 & \hpstyle 2 & \hpstyle 1 & 0.302\sym{*} & 0.661 & 0.805 & \hpstyle 1 & \hpstyle 1 & \hpstyle 1 & \hpstyle 1 & 1.541 & 1.747 & 1.227 & \hpstyle 3 & \hpstyle 1 \\
NL & \matcell{0.007} & \matcell{0.009} & \matcell{0.008} & 0.493\sym{*} & 0.911 & 0.914 & \hpstyle 1 & \hpstyle 1 & \hpstyle 1 & \hpstyle 1 & 0.624\sym{**} & 0.907 & 0.679\sym{**} & \hpstyle 1 & \hpstyle 1 & \hpstyle 0 & \hpstyle 1 & 0.775 & 0.891 & 0.805 & \hpstyle 2 & \hpstyle 1 \\
BE & \matcell{0.003} & \matcell{0.007} & \matcell{0.008} & 0.180\sym{**} & 0.669\sym{*} & 0.816 & \hpstyle 1 & \hpstyle 1 & \hpstyle 1 & \hpstyle 1 & 0.210\sym{***} & 0.626\sym{*} & 0.648\sym{*} & \hpstyle 1 & \hpstyle 1 & \hpstyle 2 & \hpstyle 1 & 0.214\sym{***} & 0.373\sym{***} & 0.376\sym{***} & \hpstyle 2 & \hpstyle 1 \\
AT & \matcell{0.009} & \matcell{0.012} & \matcell{0.011} & 0.507\sym{**} & 0.977 & 0.901 & \hpstyle 1 & \hpstyle 2 & \hpstyle 0 & \hpstyle 1 & 0.423\sym{**} & 0.870 & 0.712 & \hpstyle 1 & \hpstyle 1 & \hpstyle 2 & \hpstyle 1 & 0.479\sym{***} & 0.542\sym{***} & 0.437\sym{***} & \hpstyle 1 & \hpstyle 1 \\
PT & \matcell{0.008} & \matcell{0.010} & \matcell{0.011} & 0.310\sym{*} & 0.531\sym{**} & 0.655\sym{*} & \hpstyle 1 & \hpstyle 1 & \hpstyle 2 & \hpstyle 1 & 0.225\sym{**} & 0.249\sym{***} & 0.251\sym{**} & \hpstyle 1 & \hpstyle 1 & \hpstyle 2 & \hpstyle 2 & 0.941 & 1.169 & 1.226 & \hpstyle 1 & \hpstyle 2 \\
\bottomrule
\end{tabular}%
}
\vspace{0.15cm}
\parbox{0.96\textwidth}{\footnotesize The first shaded column block reports the Matrix MF--TPRF RMSFE for M1, M2, and M3 nowcasts. The remaining column blocks report relative RMSFE with respect to VEC-P, VEC-C, and DFM. Values below one favour Matrix MF--TPRF. RMSFEs are computed through 2025Q4. Asterisks denote one-sided Diebold--Mariano significance in favour of Matrix MF--TPRF based on squared forecast errors and a Newey--West HAC
variance estimator with 2, 1, and 2 lags in the pre-COVID, COVID, and
post-COVID periods, respectively ($^{*}\,p\!<\!0.10$,
$^{**}\,p\!<\!0.05$, $^{***}\,p\!<\!0.01$).}
\end{table}

In the pre-COVID period, the most striking finding is that both Matrix
MF--TPRF and the vector MF--TPRF benchmarks consistently outperform
the DFM (see also \namedref{Table}{tab:dfm_relative_rmsfe} in
\namedref{Appendix}{subsec:benchmark_comparison}). In this phase, targeting factor extraction helps filter out common
variation that the DFM retains and that has limited forecasting value
for GDP growth. At the same time, vector MF--TPRF benchmarks often perform comparably to the Matrix MF--TPRF, suggesting that targeted filtering is particularly
valuable in this period and that preserving the cross-country structure may yield only modest additional gains.

During the COVID period, forecast accuracy deteriorated sharply across
all models, and no clear model ranking emerged. The pandemic shock may
have disrupted historical relationships and weakened the forecasting
content of both common and idiosyncratic dynamics. At the same time,
euro area business cycles became more closely synchronised, while the
magnitude of fluctuations continued to vary across countries
\parencite{de2024coherence,beck2023synchronization,rodriguez2024euro}.
These results echo the forecasting difficulties documented by
\textcite{eraslan2026short}, who highlight the need for policy
institutions to adapt their forecasting tools  after
such economic upheavals.

The post-COVID period provides the most informative evidence.
In this period, the Matrix MF--TPRF delivers systematic and economically meaningful gains
over both VEC-P and VEC-C in all eight countries in each month of the quarter.
It also delivers substantial gains over the DFM in most countries, with the only exceptions being Spain and Portugal.\footnote{\namedref{Appendix}{app:summary_results}
reports win shares for individual nowcasts. \namedref{Figures}{fig:EA_member_country_nowcasts}
and~\ref{fig:postcovid_country_nowcasts} show country-level nowcast paths
over the full evaluation period and the post-COVID period, respectively.} Overall, the gains are largest at \(M1\) and narrow slightly at \(M2\) and \(M3\). This early-quarter advantage is a central result and is
also consistent with the Monte Carlo findings. At the beginning of
the quarter, most domestic releases are still unavailable, making it
difficult to extract reliable country-specific information. In this environment, exploiting the cross-country
dimension becomes particularly valuable. The matrix specification
effectively pools information across countries while preserving their joint structure, allowing it to extract a stronger common signal at an early stage. As the quarter progresses and additional releases
become available, the relative importance of cross-country information declines, and the performance gap with vector methods narrows.

The post-COVID results also suggest that, after the pandemic, the euro-area GDP dynamics have become more strongly driven by a common EA component. This stronger cyclical alignment also
provides a rationale for the \emph{aggregate-target design}. Using
euro-area GDP growth as a proxy helps extract a targeted factor space that
tracks the EA aggregate activity. Simultaneously, the country-specific regressions in Pass~3 allow the relationship between that signal and national GDP
growth to vary across countries, thus introducing some heterogeneity in the responses. As a robustness analysis, \namedref{Appendix}{subsec:multivariate_proxy_robustness_corr} compares these results with those obtained under a
\emph{unit-target design} (introduced in \namedref{Section}{subsec:Tuning_params_TPRF}). Using country-specific GDP growth as a proxy vector improves nowcast
accuracy particularly before COVID, when national GDP dynamics were
more heterogeneous and the common signal was weaker. This finding
is also consistent with the decline in euro-area business-cycle
synchronisation after the global financial crisis documented by
\textcite{beck2023synchronization} and \textcite{rodriguez2024euro}. However, in the post-COVID period, the unit-target design yields no systematic
gains in nowcast accuracy over the aggregate-target procedure.

To assess whether these gains stem from targeted filtering rather
than preliminary imputation, we repeat the exercise using a common
matrix-completed predictor panel (\namedref{Appendix}{app:common_imputation}).
The main post-COVID findings are confirmed, with Matrix MF--TPRF
outperforming all three benchmarks across countries and months of the quarter.
These results suggest that the gains extend beyond missing-data
imputation and support the use of the matrix structure in targeted
factor extraction.

We also document a computational advantage for Matrix MF--TPRF,
which takes less time overall to estimate the model, select
hyperparameters, and produce nowcasts than VEC-P (which uses the same
pooled data in vectorised form) and the DFM (which uses country-specific
predictor panels). This difference is particularly noteworthy given
that both benchmarks parallelise nowcast production across the eight
countries (see \namedref{Table}{tab:computational_cost} in
\namedref{Appendix}{subsubsec:computational_cost}).

Finally, beyond country-specific results, Matrix MF--TPRF can also support direct nowcasts of aggregate
euro-area activity. Here, using EA GDP growth as a proxy follows the
procedure of \textcite{kelly2015three}, extended to the matrix setting.
The results in \namedref{Appendix}{app:nowcast_EA} are consistent with
the country-level findings, with substantial gains over the MF--TPRF
estimated on aggregate EA data.

Overall, the results show that preserving the matrix structure of
macroeconomic data can substantially improve real-time forecasting
performance. The gains are largest early in the quarter, when most domestic releases
are still unavailable, and in the post-COVID period, when cross-country
dependence is strong. These
findings highlight the importance of exploiting the multidimensional structure of macroeconomic data and
provide empirical support for targeted matrix factor models in applied forecasting.

\section{Conclusion}
\label{ch:conclusion}
This paper proposes the Matrix Mixed-Frequency Three-Pass Regression
Filter (Matrix MF--TPRF) for nowcasting with high-dimensional and multidimensional predictor
panels possibly affected by general missingness. The proposed methodology exploits the matrix structure of the data sequentially both for
imputation and for targeted factor extraction.

Theoretically, we establish convergence rates and asymptotic normality for the estimated loadings, targeted factors and regression coefficients for both complete and imputed panels.

Simulation experiments support the validity of the theoretical results
and the good finite-sample nowcasting performance of Matrix MF--TPRF. Finally, in a pseudo-real-time application
to euro-area GDP growth, country-level gains over vector methods are
most pronounced early in the quarter and in the post-COVID period,
suggesting that preserving the country--indicator structure helps exploit cross-country information when most domestic releases are still unavailable and when euro-area business cycles appear more closely synchronised.

While the analysis focuses on matrix-valued data, the framework
naturally extends to higher-order tensor structures, accommodating
additional dimensions such as sectors or regions.

{\footnotesize
\setlength{\bibitemsep}{-0.1em}
\printbibliography
}
\newpage
\clearpage
\clearpage

\appendix
\phantomsection
\addcontentsline{toc}{part}{Appendices}

\begin{center}
  {\linespread{1}\fontsize{16}{19}\selectfont\bfseries
  \papertitletext\par}
  \vspace{0.45em}
  {\large Supplementary material\par}
  \vspace{0.85em}
  \paperauthors\par
\end{center}

\section*{Contents}

\vspace{-0.3cm}

\begingroup
\hypersetup{linkcolor=black}
\etocsettocstyle{}{}
\etocsettocdepth{subsubsection}
\localtableofcontents
\endgroup
\clearpage

\section{Proofs and technical details}
\label{sec:app_asymptotic_theory}
The number of proxies $L$, the relevant factor dimensions $r_1$ and
$r_2$, and the irrelevant factor dimensions $v_1$ and $v_2$ are
fixed as $\min\{\mathcal T,p_1,p_2\}\to\infty$.
The initial and refined loading estimators are defined in Pass~1.
The row loading estimators satisfy
$\widehat{\mathbf R}^{(0)\prime}\widehat{\mathbf R}^{(0)}=p_1\mathbf I_{r_1}$
and
$\widehat{\mathbf R}^{(1)\prime}\widehat{\mathbf R}^{(1)}=p_1\mathbf I_{r_1}$.
The column loading estimators satisfy
$\widehat{\mathbf C}^{(0)\prime}\widehat{\mathbf C}^{(0)}=p_2\mathbf I_{r_2}$
and
$\widehat{\mathbf C}^{(1)\prime}\widehat{\mathbf C}^{(1)}=p_2\mathbf I_{r_2}$.

\subsection{Pass 1}
\label{subsec:app_pass1}

\subsubsection{Concentrated least-squares criterion}
\label{subsec:step1-derivations}

The projected updates in Pass~1 also admit a concentrated
least-squares interpretation. For loading matrices
$\mathbf R\in\mathbb R^{p_1\times r_1}$ and
$\mathbf C\in\mathbb R^{p_2\times r_2}$ satisfying
$\mathbf R'\mathbf R=p_1\mathbf I_{r_1}$ and
$\mathbf C'\mathbf C=p_2\mathbf I_{r_2}$,
consider, for each $\ell=1,\ldots,L$,
\begin{equation}
\min_{\mathbf F\in\mathbb R^{r_1\times r_2}}
\left\|
\widehat{\mathbf M}_\ell
-\mathbf R\mathbf F\mathbf C'
\right\|_F^2.
\label{eq:step1_joint_problem}
\end{equation}

The first-order conditions (FOC) give:
 \begin{equation}
\mathbf R'\widehat{\mathbf M}_\ell\mathbf C
=p_1p_2\mathbf F,
\qquad
\mathbf F
=\frac{1}{p_1p_2}
\mathbf R'\widehat{\mathbf M}_\ell\mathbf C.
\end{equation}

Substituting into the objective yields
\begin{equation}
\min_{\mathbf F}
\left\|
\widehat{\mathbf M}_\ell
-\mathbf R\mathbf F\mathbf C'
\right\|_F^2
=
\|\widehat{\mathbf M}_\ell\|_F^2
-\frac{1}{p_1p_2}
\|\mathbf R'\widehat{\mathbf M}_\ell\mathbf C\|_F^2.
\end{equation}

Hence, the concentrated criterion is
\begin{equation}
\max_{\mathbf R,\mathbf C}
\frac{1}{p_1p_2}
\sum_{\ell=1}^{L}
\|\mathbf R'\widehat{\mathbf M}_\ell\mathbf C\|_F^2,
\quad
\text{subject to}\quad
\mathbf R'\mathbf R=p_1\mathbf I_{r_1},
\quad
\mathbf C'\mathbf C=p_2\mathbf I_{r_2}.
\label{eq:step1_reduced_normalized}
\end{equation}

Conditional on $\mathbf C=\widehat{\mathbf C}^{(0)}$,
\begin{equation}
\frac{1}{p_1p_2}
\sum_{\ell=1}^{L}
\|\mathbf R'\widehat{\mathbf M}_\ell
\widehat{\mathbf C}^{(0)}\|_F^2
=
\frac{1}{p_1}
\operatorname{tr}
\left(
\mathbf R'\widehat{\mathbf S}_R^{(1)}\mathbf R
\right).
\end{equation}

Since $\widehat{\mathbf S}_R^{(1)}$ is symmetric
and positive semidefinite, maximising the trace
under the constraint
$\mathbf R'\mathbf R=p_1\mathbf I_{r_1}$
amounts to selecting its $r_1$ leading eigenvectors.
This yields $\widehat{\mathbf R}^{(1)}$ in
\eqref{eq:matrix_pass1_projected_row}.

Similarly, conditional on
$\mathbf R=\widehat{\mathbf R}^{(1)}$,
\begin{equation}
\frac{1}{p_1p_2}
\sum_{\ell=1}^{L}
\|\widehat{\mathbf R}^{(1)\prime}
\widehat{\mathbf M}_\ell\mathbf C\|_F^2
=
\frac{1}{p_2}
\operatorname{tr}
\left(
\mathbf C'\widehat{\mathbf S}_C^{(1)}\mathbf C
\right).
\end{equation}
Maximising this expression under
$\mathbf C'\mathbf C=p_2\mathbf I_{r_2}$
selects the $r_2$ leading eigenvectors of
$\widehat{\mathbf S}_C^{(1)}$, yielding
$\widehat{\mathbf C}^{(1)}$ in
\eqref{eq:matrix_pass1_projected_column}.

\subsubsection{Proof of \texorpdfstring{\namedref{Theorem}{thm:matrix_pass1}}{Theorem \ref{thm:matrix_pass1}}}
\label{subsubsec:app_pass1_rates}
\label{subsubsec:app_pass1_an}
\begin{proof}[Proof of \namedref{Theorem}{thm:matrix_pass1_projected_rates}]

We only prove the results for $\widehat{\mathbf R}^{(1)}$,
since $\widehat{\mathbf C}^{(1)}$ is estimated by a parallel procedure.

Using the initial column-loading estimator
$\widehat{\mathbf C}^{(0)}$ from
\namedref{Lemma}{lem:matrix_pass1_initial_rates},
the projected row-loading operator is defined as
\begin{equation}
\widehat{\mathbf S}_R^{(1)}
=
\frac1{p_2}
\sum_{\ell=1}^{L}
\widehat{\mathbf M}_\ell
\widehat{\mathbf C}^{(0)}
\widehat{\mathbf C}^{(0)\prime}
\widehat{\mathbf M}_\ell'.
\label{eq:matrix_projected_row_operator}
\end{equation}

Let $\widehat{\mathbf R}^{(1)}$ contain the leading
$r_1$ eigenvectors of $\widehat{\mathbf S}_R^{(1)}$,
normalised such that
$\widehat{\mathbf R}^{(1)\prime}\widehat{\mathbf R}^{(1)}
=p_1\mathbf I_{r_1}$.
Define $\widehat{\boldsymbol\Lambda}_R^{(1)}$
as the $r_1\times r_1$ diagonal matrix of the
corresponding leading eigenvalues. Then
\begin{equation}
\widehat{\mathbf R}^{(1)}
\left(\frac{\widehat{\boldsymbol\Lambda}_R^{(1)}}{p_1p_2}\right)
=
\frac{\widehat{\mathbf S}_R^{(1)}}{p_1p_2}
\widehat{\mathbf R}^{(1)}.
\label{eq:matrix_projected_normalized_eigenequation}
\end{equation}

Substituting the proxy-weighted sample moments
from \eqref{eq:matrix_pass1_initial_moment} gives
\begin{equation}
\widehat{\mathbf R}^{(1)}
\left(\frac{\widehat{\boldsymbol\Lambda}_R^{(1)}}{p_1p_2}\right)
=
\frac1{\mathcal T^2p_1p_2^2}
\sum_{\ell=1}^{L}\sum_{\tau,\sigma=1}^{\mathcal T}
z_\tau^{(\ell)}z_\sigma^{(\ell)}
\mathbf X_\tau
\widehat{\mathbf C}^{(0)}
\widehat{\mathbf C}^{(0)\prime}
\mathbf X_\sigma'
\widehat{\mathbf R}^{(1)}.
\label{eq:matrix_projected_expanded_eigenequation}
\end{equation}

Expanding $\mathbf X_\tau$ in
\eqref{eq:matrix_projected_expanded_eigenequation}
using \eqref{eq:matrix_C_factor_representation} gives
\begin{equation}
\widehat{\mathbf R}^{(1)}
\left(\frac{\widehat{\boldsymbol\Lambda}_R^{(1)}}{p_1p_2}\right)
=
\mathcal S_{R,FF}^{(1)}
+\mathcal E_{R,FG}^{(1)}
+\mathcal E_{R,F\Xi}^{(1)}
+\mathcal E_{R,GF}^{(1)}
+\mathcal E_{R,GG}^{(1)}
+\mathcal E_{R,G\Xi}^{(1)}
+\mathcal E_{R,\Xi F}^{(1)}
+\mathcal E_{R,\Xi G}^{(1)}
+\mathcal E_{R,\Xi\Xi}^{(1)}.
\label{eq:matrix_projected_product_decomposition}
\end{equation}

The relevant signal is
\begin{equation}
\mathcal S_{R,FF}^{(1)}
:=
\frac1{\mathcal T^2p_1p_2^2}
\sum_{\ell=1}^{L}\sum_{\tau,\sigma=1}^{\mathcal T}
z_\tau^{(\ell)}z_\sigma^{(\ell)}
\mathbf R_0\mathbf F_{0,\tau}
\mathbf C_0'\widehat{\mathbf C}^{(0)}
\widehat{\mathbf C}^{(0)\prime}\mathbf C_0
\mathbf F_{0,\sigma}'\mathbf R_0'
\widehat{\mathbf R}^{(1)}.
\label{eq:matrix_projected_FF_signal}
\end{equation}

The remaining eight products are defined as follows:
\begin{align*}
\mathcal E_{R,FG}^{(1)}
&:=
\frac1{\mathcal T^2p_1p_2^2}
\sum_{\ell=1}^{L}\sum_{\tau,\sigma=1}^{\mathcal T}
z_\tau^{(\ell)}z_\sigma^{(\ell)}
\mathbf R_0\mathbf F_{0,\tau}
\mathbf C_0'\widehat{\mathbf C}^{(0)}
\widehat{\mathbf C}^{(0)\prime}\mathbf C_0^{(g)}
\mathbf G_{0,\sigma}'\mathbf R_0^{(g)\prime}
\widehat{\mathbf R}^{(1)},\\
\mathcal E_{R,F\Xi}^{(1)}
&:=
\frac1{\mathcal T^2p_1p_2^2}
\sum_{\ell=1}^{L}\sum_{\tau,\sigma=1}^{\mathcal T}
z_\tau^{(\ell)}z_\sigma^{(\ell)}
\mathbf R_0\mathbf F_{0,\tau}
\mathbf C_0'\widehat{\mathbf C}^{(0)}
\widehat{\mathbf C}^{(0)\prime}
\boldsymbol\Xi_{0,\sigma}'
\widehat{\mathbf R}^{(1)},\\
\mathcal E_{R,GF}^{(1)}
&:=
\frac1{\mathcal T^2p_1p_2^2}
\sum_{\ell=1}^{L}\sum_{\tau,\sigma=1}^{\mathcal T}
z_\tau^{(\ell)}z_\sigma^{(\ell)}
\mathbf R_0^{(g)}\mathbf G_{0,\tau}
\mathbf C_0^{(g)\prime}\widehat{\mathbf C}^{(0)}
\widehat{\mathbf C}^{(0)\prime}\mathbf C_0
\mathbf F_{0,\sigma}'\mathbf R_0'
\widehat{\mathbf R}^{(1)},\\
\mathcal E_{R,GG}^{(1)}
&:=
\frac1{\mathcal T^2p_1p_2^2}
\sum_{\ell=1}^{L}\sum_{\tau,\sigma=1}^{\mathcal T}
z_\tau^{(\ell)}z_\sigma^{(\ell)}
\mathbf R_0^{(g)}\mathbf G_{0,\tau}
\mathbf C_0^{(g)\prime}\widehat{\mathbf C}^{(0)}
\widehat{\mathbf C}^{(0)\prime}\mathbf C_0^{(g)}
\mathbf G_{0,\sigma}'\mathbf R_0^{(g)\prime}
\widehat{\mathbf R}^{(1)},\\
\mathcal E_{R,G\Xi}^{(1)}
&:=
\frac1{\mathcal T^2p_1p_2^2}
\sum_{\ell=1}^{L}\sum_{\tau,\sigma=1}^{\mathcal T}
z_\tau^{(\ell)}z_\sigma^{(\ell)}
\mathbf R_0^{(g)}\mathbf G_{0,\tau}
\mathbf C_0^{(g)\prime}\widehat{\mathbf C}^{(0)}
\widehat{\mathbf C}^{(0)\prime}
\boldsymbol\Xi_{0,\sigma}'
\widehat{\mathbf R}^{(1)},\\
\mathcal E_{R,\Xi F}^{(1)}
&:=
\frac1{\mathcal T^2p_1p_2^2}
\sum_{\ell=1}^{L}\sum_{\tau,\sigma=1}^{\mathcal T}
z_\tau^{(\ell)}z_\sigma^{(\ell)}
\boldsymbol\Xi_{0,\tau}
\widehat{\mathbf C}^{(0)}
\widehat{\mathbf C}^{(0)\prime}\mathbf C_0
\mathbf F_{0,\sigma}'\mathbf R_0'
\widehat{\mathbf R}^{(1)},\\
\mathcal E_{R,\Xi G}^{(1)}
&:=
\frac1{\mathcal T^2p_1p_2^2}
\sum_{\ell=1}^{L}\sum_{\tau,\sigma=1}^{\mathcal T}
z_\tau^{(\ell)}z_\sigma^{(\ell)}
\boldsymbol\Xi_{0,\tau}
\widehat{\mathbf C}^{(0)}
\widehat{\mathbf C}^{(0)\prime}\mathbf C_0^{(g)}
\mathbf G_{0,\sigma}'\mathbf R_0^{(g)\prime}
\widehat{\mathbf R}^{(1)},\\
\mathcal E_{R,\Xi\Xi}^{(1)}
&:=
\frac1{\mathcal T^2p_1p_2^2}
\sum_{\ell=1}^{L}\sum_{\tau,\sigma=1}^{\mathcal T}
z_\tau^{(\ell)}z_\sigma^{(\ell)}
\boldsymbol\Xi_{0,\tau}
\widehat{\mathbf C}^{(0)}
\widehat{\mathbf C}^{(0)\prime}
\boldsymbol\Xi_{0,\sigma}'
\widehat{\mathbf R}^{(1)}.
\end{align*}

Unlike the initial estimator, the $FG$ and $GF$
products do not vanish identically, since
$\mathbf C_0'\mathbf C_0^{(g)}=\mathbf0$
does not imply
$\mathbf C_0'\widehat{\mathbf C}^{(0)}
\widehat{\mathbf C}^{(0)\prime}
\mathbf C_0^{(g)}=\mathbf0$.
Hence, all eight perturbations must be controlled.

Define
\begin{equation}
\widehat{\mathbf H}_R^{(1)}
:=
\left[
\frac1{\mathcal T^2}
\sum_{\ell=1}^{L}\sum_{\tau,\sigma=1}^{\mathcal T}
z_\tau^{(\ell)}z_\sigma^{(\ell)}
\mathbf F_{0,\tau}
\frac{
\mathbf C_0'\widehat{\mathbf C}^{(0)}
\widehat{\mathbf C}^{(0)\prime}\mathbf C_0
}{p_2^2}
\mathbf F_{0,\sigma}'
\right]
\frac{\mathbf R_0'\widehat{\mathbf R}^{(1)}}{p_1}
\left(
\frac{\widehat{\boldsymbol\Lambda}_R^{(1)}}{p_1p_2}
\right)^{-1}.
\label{eq:matrix_projected_rotation}
\end{equation}

By \namedref{Lemma}{lem:matrix_L5_projected_eigenvalues}, the diagonal entries of $\widehat{\boldsymbol\Lambda}_R^{(1)}/(p_1p_2)$ converge to distinct positive constants. Hence,

\begin{equation}
\left\|
\left(
\frac{\widehat{\boldsymbol\Lambda}_R^{(1)}}{p_1p_2}
\right)^{-1}
\right\|
=
O_p(1).
\label{eq:matrix_projected_inverse_eigenvalues}
\end{equation}

Moreover, \namedref{Lemma}{lem:matrix_L1_factor_moments}, \namedref{Lemma}{lem:matrix_pass1_initial_rates}, and \namedref{Assumption}{ass:matrix_B} imply that the matrix inside brackets in \eqref{eq:matrix_projected_rotation} has bounded norm in probability. Since $\|\mathbf R_0\|_F\asymp\|\widehat{\mathbf R}^{(1)}\|_F\asymp\sqrt{p_1}$, it follows that

\begin{equation}
\|\widehat{\mathbf H}_R^{(1)}\|=O_p(1).
\label{eq:matrix_projected_rotation_bounded}
\end{equation}

Substituting \eqref{eq:matrix_projected_rotation} into \eqref{eq:matrix_projected_product_decomposition} and rearranging gives the exact loading-error representation

\begin{equation}
\begin{aligned}
\widehat{\mathbf R}^{(1)}-\mathbf R_0\widehat{\mathbf H}_R^{(1)}
={}&
\left(
\mathcal E_{R,FG}^{(1)}
+\mathcal E_{R,F\Xi}^{(1)}
+\mathcal E_{R,GF}^{(1)}
+\mathcal E_{R,GG}^{(1)}
+\mathcal E_{R,G\Xi}^{(1)}
+\mathcal E_{R,\Xi F}^{(1)}
+\mathcal E_{R,\Xi G}^{(1)}
+\mathcal E_{R,\Xi\Xi}^{(1)}
\right)\\
&\qquad\qquad\qquad\qquad
\left(
\frac{\widehat{\boldsymbol\Lambda}_R^{(1)}}{p_1p_2}
\right)^{-1}.
\end{aligned}
\label{eq:matrix_projected_exact_loading_error}
\end{equation}

We now control the eight perturbations. By \namedref{Lemma}{lem:matrix_L6_projected_moments}, the initial column-loading error inside the projected idiosyncratic moments can be controlled at the refined rate. The detailed calculations in \namedref{Lemma}{lem:matrix_L7_projected_products} then yield

\begin{equation}
\begin{aligned}
\frac1{\sqrt{p_1}}
\bigl(
&\|\mathcal E_{R,FG}^{(1)}\|_F
+\|\mathcal E_{R,F\Xi}^{(1)}\|_F
+\|\mathcal E_{R,GF}^{(1)}\|_F
+\|\mathcal E_{R,GG}^{(1)}\|_F\\
&+\|\mathcal E_{R,G\Xi}^{(1)}\|_F
+\|\mathcal E_{R,\Xi F}^{(1)}\|_F
+\|\mathcal E_{R,\Xi G}^{(1)}\|_F
+\|\mathcal E_{R,\Xi\Xi}^{(1)}\|_F
\bigr)\\
&\le
O_p\left(
\frac1{\sqrt{\mathcal Tp_2}}
+\frac1{\mathcal Tp_1}
\right)
+
O_p\left(
\frac1{\sqrt{\mathcal Tp_2}}
+\frac1{\mathcal Tp_1}
\right)
\frac1{\sqrt{p_1}}
\left\|
\widehat{\mathbf R}^{(1)}-\mathbf R_0\widehat{\mathbf H}_R^{(1)}
\right\|_F.
\end{aligned}
\label{eq:matrix_projected_perturbation_bound}
\end{equation}

Combining \eqref{eq:matrix_projected_exact_loading_error}, \eqref{eq:matrix_projected_inverse_eigenvalues}, and \eqref{eq:matrix_projected_perturbation_bound} gives

\begin{equation}
\begin{aligned}
\frac1{\sqrt{p_1}}
\left\|
\widehat{\mathbf R}^{(1)}-\mathbf R_0\widehat{\mathbf H}_R^{(1)}
\right\|_F
&\le
O_p\left(
\frac1{\sqrt{\mathcal Tp_2}}
+\frac1{\mathcal Tp_1}
\right)\\
&\quad+
O_p\left(
\frac1{\sqrt{\mathcal Tp_2}}
+\frac1{\mathcal Tp_1}
\right)
\frac1{\sqrt{p_1}}
\left\|
\widehat{\mathbf R}^{(1)}-\mathbf R_0\widehat{\mathbf H}_R^{(1)}
\right\|_F.
\end{aligned}
\label{eq:matrix_projected_self_referential_bound}
\end{equation}

Since $\min\{\mathcal T,p_1,p_2\}\to\infty$, the coefficient of the last term converges to zero in probability. It can therefore be absorbed into the left-hand side, yielding

\begin{equation}
\frac1{\sqrt{p_1}}
\left\|
\widehat{\mathbf R}^{(1)}-\mathbf R_0\widehat{\mathbf H}_R^{(1)}
\right\|_F
=
O_p\left(
\frac1{\sqrt{\mathcal Tp_2}}
+\frac1{\mathcal Tp_1}
\right).
\label{eq:matrix_projected_row_rate_proved}
\end{equation}

The column-loading rate follows by interchanging rows and columns and applying the corresponding bounds in \namedref{Lemmas}{lem:matrix_L6_projected_moments} and~\ref{lem:matrix_L7_projected_products}.

It remains to establish the asymptotic orthogonality of the rotations. By Cauchy--Schwarz, \eqref{eq:matrix_projected_row_rate_proved}, and the loading normalisation,

\begin{equation}
\frac1{p_1}
\left\|
\mathbf R_0'
\left(
\widehat{\mathbf R}^{(1)}-\mathbf R_0\widehat{\mathbf H}_R^{(1)}
\right)
\right\|_F
=o_p(1),
\qquad
\frac1{p_1}
\left\|
\widehat{\mathbf R}^{(1)\prime}
\left(
\widehat{\mathbf R}^{(1)}-\mathbf R_0\widehat{\mathbf H}_R^{(1)}
\right)
\right\|_F
=o_p(1).
\label{eq:matrix_projected_rotation_preliminary}
\end{equation}

Since $\widehat{\mathbf R}^{(1)\prime}\widehat{\mathbf R}^{(1)}/p_1=\mathbf I_{r_1}$, substituting $\widehat{\mathbf R}^{(1)}=\mathbf R_0\widehat{\mathbf H}_R^{(1)}+(\widehat{\mathbf R}^{(1)}-\mathbf R_0\widehat{\mathbf H}_R^{(1)})$ gives

\begin{equation}
\mathbf I_{r_1}
=
\widehat{\mathbf H}_R^{(1)\prime}
\frac{\mathbf R_0'\mathbf R_0}{p_1}
\widehat{\mathbf H}_R^{(1)}
+o_p(1).
\label{eq:matrix_projected_rotation_normalization}
\end{equation}

By \namedref{Assumption}{ass:matrix_B}, $\mathbf R_0'\mathbf R_0/p_1\to\mathbf I_{r_1}$, and \eqref{eq:matrix_projected_rotation_bounded} ensures $\|\widehat{\mathbf H}_R^{(1)}\|=O_p(1)$. Consequently,

\begin{equation}
\widehat{\mathbf H}_R^{(1)\prime}\widehat{\mathbf H}_R^{(1)}
\xrightarrow{p}\mathbf I_{r_1}.
\label{eq:matrix_projected_row_rotation_orthogonality}
\end{equation}

The same argument gives

\begin{equation}
\widehat{\mathbf H}_C^{(1)\prime}\widehat{\mathbf H}_C^{(1)}
\xrightarrow{p}\mathbf I_{r_2}.
\label{eq:matrix_projected_column_rotation_orthogonality}
\end{equation}

This completes the proof.
\end{proof}

\begin{proof}[Proof of \namedref{Theorem}{thm:matrix_pass1_projected_an}]
We derive the first-order representation for each fixed loading
vector and apply the score Central Limit Theorems (CLTs) in \namedref{Assumption}{ass:matrix_D}.
By \namedref{Lemmas}{lem:matrix_L5_projected_eigenvalues} and
\ref{lem:matrix_L8_fixed_row},
$\widehat{\boldsymbol\Lambda}_R^{(1)}/(p_1p_2)
\xrightarrow{p}\boldsymbol\Lambda_R$ and
$\widehat{\boldsymbol\Lambda}_C^{(1)}/(p_1p_2)
\xrightarrow{p}\boldsymbol\Lambda_C$.
By \namedref{Lemma}{lem:matrix_pass1_rotation_identification} and
\namedref{Theorem}{thm:matrix_pass1_projected_rates},
\begin{equation}
\begin{gathered}
\widehat{\mathbf H}_R^{(1)}\xrightarrow{p}\boldsymbol\Gamma_R,\qquad
\widehat{\mathbf H}_C^{(1)}\xrightarrow{p}\boldsymbol\Gamma_C,\\[2pt]
\frac{\widehat{\mathbf R}^{(1)\prime}\mathbf R_0}{p_1}
\xrightarrow{p}\boldsymbol\Gamma_R',\qquad
\frac{\widehat{\mathbf C}^{(1)\prime}\mathbf C_0}{p_2}
\xrightarrow{p}\boldsymbol\Gamma_C'.
\end{gathered}
\label{eq:matrix_pass1_an_rotation_limits}
\end{equation}
Consequently, \eqref{eq:matrix_L8_linearization} and
\namedref{Assumption}{ass:matrix_D} give
\begin{equation}
\begin{aligned}
\sqrt{\mathcal Tp_2}
(\widehat{\mathbf R}^{(1)}_{i\cdot}-\mathbf R_{0,i\cdot}
\widehat{\mathbf H}_R^{(1)})'
&\xrightarrow{d}N(\mathbf0,\boldsymbol\Sigma_{R,i}),\\
\sqrt{\mathcal Tp_1}
(\widehat{\mathbf C}^{(1)}_{j\cdot}-\mathbf C_{0,j\cdot}
\widehat{\mathbf H}_C^{(1)})'
&\xrightarrow{d}N(\mathbf0,\boldsymbol\Sigma_{C,j}).
\end{aligned}
\label{eq:matrix_pass1_an_finish}
\end{equation}
\end{proof}

\subsubsection{Supplementary lemmas (Lemmas \ref{lem:matrix_L1_factor_moments}--\ref{lem:matrix_L8_fixed_row})}
\label{subsubsec:app_pass1_initial}
\begin{lemmaL}
\label{lem:matrix_L1_factor_moments}
Under \namedref{Assumption}{ass:matrix_A}, uniformly over $\ell=1,\ldots,L$,
\begin{equation}
\left\|\frac{1}{\mathcal T}\sum_{\tau=1}^{\mathcal T}
 z_\tau^{(\ell)}\mathbf F_{0,\tau}
-\mathbb E[z_\tau^{(\ell)}\mathbf F_{0,\tau}]\right\|_F
=O_p(\mathcal T^{-1/2}),\quad
\left\|\frac{1}{\mathcal T}\sum_{\tau=1}^{\mathcal T}
 z_\tau^{(\ell)}\mathbf G_{0,\tau}\right\|_F
=O_p(\mathcal T^{-1/2}).
\label{eq:matrix_L1_averages}
\end{equation}
\end{lemmaL}
\begin{proof}
For any fixed entry $a,b$ and either
$Z_\tau=z_\tau^{(\ell)}F_{0,\tau,ab}$ or
$Z_\tau=z_\tau^{(\ell)}G_{0,\tau,ab}$, the mixing covariance inequality and
\namedref{Assumption}{ass:matrix_A} give
\begin{equation}
|\operatorname{Cov}(Z_\tau,Z_{\tau-h})|
\le c\alpha(h)^{1-2/\gamma},\qquad
\mathbb E\left|\frac{1}{\mathcal T}\sum_{\tau=1}^{\mathcal T}
(Z_\tau-\mathbb EZ_\tau)\right|^2
\le\frac{c}{\mathcal T}\left(1+2\sum_{h=1}^{\infty}
\alpha(h)^{1-2/\gamma}\right).
\label{eq:matrix_L1_mixing_variance}
\end{equation}
Sum over the fixed factor coordinates and apply Markov's inequality.
The second conclusion also uses $\mathbb E[z_\tau^{(\ell)}\mathbf G_{0,\tau}]=0$.
\end{proof}
\begin{lemmaL}
\label{lem:matrix_L2_idiosyncratic_moments}
Under \namedref{Assumptions}{ass:matrix_B}--\ref{ass:matrix_C}, uniformly over
$\ell=1,\ldots,L$,
\begin{equation}
\left\|\frac{1}{\mathcal T}\sum_{\tau=1}^{\mathcal T}
 z_\tau^{(\ell)}\boldsymbol\Xi_{0,\tau}\right\|_F
=O_p\left(\sqrt{\frac{p_1p_2}{\mathcal T}}\right),\quad
\left\|\frac{1}{\mathcal T}\sum_{\tau=1}^{\mathcal T}
 z_\tau^{(\ell)}\boldsymbol\Xi_{0,\tau}\mathbf C_0\right\|_F
=O_p\left(\sqrt{\frac{p_1p_2}{\mathcal T}}\right).
\label{eq:matrix_L2_unprojected_single}
\end{equation}
The second result also holds with
$\boldsymbol\Xi_{0,\tau}\mathbf C_0$ replaced by
$\boldsymbol\Xi_{0,\tau}'\mathbf R_0$. Moreover,
\begin{equation}
\left\|\frac{1}{\mathcal Tp_1p_2}
\sum_{\tau=1}^{\mathcal T}z_\tau^{(\ell)}
\mathbf R_0'\boldsymbol\Xi_{0,\tau}\mathbf C_0\right\|_F
=O_p\left(\frac{1}{\sqrt{\mathcal Tp_1p_2}}\right).
\label{eq:matrix_L2_double_projection}
\end{equation}
The corresponding bounds hold for conformable irrelevant loading matrices.
\end{lemmaL}
\begin{proof}
By \namedref[(ii)]{Assumption}{ass:matrix_C},
\begin{equation}
\mathbb E\left\|\frac{1}{\mathcal T}\sum_{\tau=1}^{\mathcal T}
 z_\tau^{(\ell)}\boldsymbol\Xi_{0,\tau}\right\|_F^2
=\frac{1}{\mathcal T^2}\sum_{i=1}^{p_1}\sum_{j=1}^{p_2}
\sum_{\tau,\sigma=1}^{\mathcal T}
\mathbb E[z_\tau^{(\ell)}\xi_{0,\tau,ij}
 z_\sigma^{(\ell)}\xi_{0,\sigma,ij}]
\le\frac{cp_1p_2}{\mathcal T}.
\label{eq:matrix_L2_unprojected_variance}
\end{equation}
The bounded entries of the loading matrices and the same summability bound imply
\begin{equation}
\mathbb E\left\|\frac{1}{\mathcal T}\sum_{\tau=1}^{\mathcal T}
 z_\tau^{(\ell)}\boldsymbol\Xi_{0,\tau}\mathbf C_0\right\|_F^2
\le\frac{cp_1p_2}{\mathcal T},\qquad
\mathbb E\left\|\frac{1}{\mathcal Tp_1p_2}
\sum_{\tau=1}^{\mathcal T}z_\tau^{(\ell)}
\mathbf R_0'\boldsymbol\Xi_{0,\tau}\mathbf C_0\right\|_F^2
\le\frac{c}{\mathcal Tp_1p_2}.
\label{eq:matrix_L2_projected_variances}
\end{equation}
Markov's inequality completes the proof.
\end{proof}
\begin{lemmaL}
\label{lem:matrix_L3_initial_eigenvalues}
Suppose \namedref{Assumptions}{ass:matrix_A}--\ref{ass:matrix_C} hold.
For $j\le r_1$ and $k\le r_2$,
\begin{equation}
\lambda_j\left(\frac{\widehat{\mathbf S}_R^{(0)}}{p_1p_2}\right)
=\lambda_{R,j}+o_p(1),\qquad
\lambda_k\left(\frac{\widehat{\mathbf S}_C^{(0)}}{p_1p_2}\right)
=\lambda_{C,k}+o_p(1),
\label{eq:matrix_L3_initial_eigenvalues}
\end{equation}
where $\lambda_{R,j}$ and $\lambda_{C,k}$ are the diagonal entries
of $\boldsymbol\Lambda_R$ and $\boldsymbol\Lambda_C$.
\end{lemmaL}

\begin{proof}
By the quarterly factor representation,
\begin{equation}
\widehat{\mathbf M}_\ell
=\mathbf R_0\left(\frac{1}{\mathcal T}\sum_{\tau=1}^{\mathcal T}
 z_\tau^{(\ell)}\mathbf F_{0,\tau}\right)\mathbf C_0'
+\mathbf R_0^{(g)}\left(\frac{1}{\mathcal T}\sum_{\tau=1}^{\mathcal T}
 z_\tau^{(\ell)}\mathbf G_{0,\tau}\right)\mathbf C_0^{(g)\prime}+\frac{1}{\mathcal T}\sum_{\tau=1}^{\mathcal T}
 z_\tau^{(\ell)}\boldsymbol\Xi_{0,\tau}.
\label{eq:matrix_L3_moment_expansion}
\end{equation}
The relevant factor product in $\widehat{\mathbf S}_R^{(0)}/(p_1p_2)$ is
\begin{equation}
\begin{aligned}
&\frac{1}{p_1p_2}\sum_{\ell=1}^{L}
\mathbf R_0\left(\frac{1}{\mathcal T}\sum_{\tau=1}^{\mathcal T}
 z_\tau^{(\ell)}\mathbf F_{0,\tau}\right)
\mathbf C_0'\mathbf C_0
\left(\frac{1}{\mathcal T}\sum_{\tau=1}^{\mathcal T}
 z_\tau^{(\ell)}\mathbf F_{0,\tau}\right)'\mathbf R_0'\\
&\quad=\frac{\mathbf R_0}{\sqrt{p_1}}
\left[\sum_{\ell=1}^{L}
\left(\frac{1}{\mathcal T}\sum_{\tau=1}^{\mathcal T}z_\tau^{(\ell)}\mathbf F_{0,\tau}\right)
\frac{\mathbf C_0'\mathbf C_0}{p_2}
\left(\frac{1}{\mathcal T}\sum_{\tau=1}^{\mathcal T}z_\tau^{(\ell)}\mathbf F_{0,\tau}\right)'
\right]\frac{\mathbf R_0'}{\sqrt{p_1}}.
\end{aligned}
\label{eq:matrix_L3_signal}
\end{equation}
By \namedref{Lemmas}{lem:matrix_L1_factor_moments}--\ref{lem:matrix_L2_idiosyncratic_moments}
and \namedref[(iv)]{Assumptions}{ass:matrix_A}, \ref{ass:matrix_B}(ii)--(iii),
and~\ref{ass:matrix_C}(iii),
\begin{equation}
\left\|\frac{\widehat{\mathbf S}_R^{(0)}}{p_1p_2}-
\frac{\mathbf R_0}{\sqrt{p_1}}
\left(\sum_{\ell=1}^{L}
\mathbb E[z_\tau^{(\ell)}\mathbf F_{0,\tau}]
\mathbb E[z_\tau^{(\ell)}\mathbf F_{0,\tau}]'\right)
\frac{\mathbf R_0'}{\sqrt{p_1}}\right\|=o_p(1).
\label{eq:matrix_L3_perturbations}
\end{equation}
Weyl's inequality proves the row assertion; the column result follows by transposition.
\end{proof}
\begin{lemmaL}
\label{lem:matrix_L4_initial_products}
Suppose \namedref{Assumptions}{ass:matrix_A}--\ref{ass:matrix_C} hold.
For the terms $\mathcal E_{R,\cdot}^{(0)}$ in
\eqref{eq:matrix_initial_product_decomposition},
\begin{equation}
\begin{aligned}
\frac{1}{p_1}\|\mathcal E_{R,F\Xi}^{(0)}\|_F^2
&=O_p\left(\frac{1}{\mathcal Tp_1p_2}\right)
+O_p\left(\frac{1}{\mathcal Tp_2p_1}\right)
\|\widehat{\mathbf R}^{(0)}-\mathbf R_0\widehat{\mathbf H}_R^{(0)}\|_F^2,\\
\frac{1}{p_1}\|\mathcal E_{R,\Xi F}^{(0)}\|_F^2
&=O_p\left(\frac{1}{\mathcal Tp_2}\right),\qquad
\frac{1}{p_1}\|\mathcal E_{R,GG}^{(0)}\|_F^2
=O_p(\mathcal T^{-2})
\frac{\|\widehat{\mathbf R}^{(0)}-\mathbf R_0\widehat{\mathbf H}_R^{(0)}\|_F^2}{p_1}.
\end{aligned}
\label{eq:matrix_L4_initial_three}
\end{equation}
The analogous $G\Xi$, $\Xi G$ and $\Xi\Xi$ perturbations have the
bounds used in \eqref{eq:matrix_initial_combined_perturbation_bound}, with row--column
counterparts obtained by transposition.
\end{lemmaL}
\begin{proof}
Expand
$\widehat{\mathbf R}^{(0)}=\mathbf R_0\widehat{\mathbf H}_R^{(0)}+
(\widehat{\mathbf R}^{(0)}-\mathbf R_0\widehat{\mathbf H}_R^{(0)})$
in each perturbation. \namedref{Lemma}{lem:matrix_L2_idiosyncratic_moments}
controls products containing one idiosyncratic average.
For the quadratic product, subtract its expectation and apply
\namedref[(ii)]{Assumption}{ass:matrix_C}--(iv):
\begin{equation}
\begin{gathered}
\left\|\mathbb E\left[\frac{1}{\mathcal T^2p_1p_2}
\sum_{\tau,\sigma=1}^{\mathcal T}z_\tau^{(\ell)}z_\sigma^{(\ell)}
\boldsymbol\Xi_{0,\tau}\boldsymbol\Xi_{0,\sigma}'\right]\right\|
=O\left(\frac{1}{\mathcal Tp_1}\right),\\[2pt]
\mathbb E\left\|\frac{1}{\mathcal T^2p_1p_2}
\sum_{\tau,\sigma=1}^{\mathcal T}z_\tau^{(\ell)}z_\sigma^{(\ell)}
\boldsymbol\Xi_{0,\tau}\boldsymbol\Xi_{0,\sigma}'
-\mathbb E\left[\frac{1}{\mathcal T^2p_1p_2}
\sum_{\tau,\sigma=1}^{\mathcal T}z_\tau^{(\ell)}z_\sigma^{(\ell)}
\boldsymbol\Xi_{0,\tau}\boldsymbol\Xi_{0,\sigma}'\right]\right\|_F^2
\le\frac{c}{\mathcal T^2p_2}.
\end{gathered}
\label{eq:matrix_L4_XiXi_centering}
\end{equation}
Combining these bounds with the loading normalisations gives the stated orders.
\end{proof}
\begin{lemmaL}
\label{lem:matrix_L5_projected_eigenvalues}
Suppose \namedref{Assumptions}{ass:matrix_A}--\ref{ass:matrix_C} hold.
For $j\le r_1$ and $k\le r_2$,
\begin{equation}
\lambda_j\left(\frac{\widehat{\mathbf S}_R^{(1)}}{p_1p_2}\right)
=\lambda_{R,j}+o_p(1),\qquad
\lambda_k\left(\frac{\widehat{\mathbf S}_C^{(1)}}{p_1p_2}\right)
=\lambda_{C,k}+o_p(1).
\label{eq:matrix_L5_projected_eigenvalues}
\end{equation}
\end{lemmaL}
\begin{proof}
The row matrix satisfies
$\widehat{\mathbf S}_R^{(1)}
=p_2^{-1}\sum_{\ell=1}^L
\widehat{\mathbf M}_\ell\widehat{\mathbf C}^{(0)}
\widehat{\mathbf C}^{(0)\prime}\widehat{\mathbf M}_\ell'$.
By \namedref{Lemma}{lem:matrix_pass1_initial_rates} and
\namedref{Assumption}{ass:matrix_B},
\begin{equation}
\frac{\mathbf C_0'\widehat{\mathbf C}^{(0)}
\widehat{\mathbf C}^{(0)\prime}\mathbf C_0}{p_2^2}
\xrightarrow{p}\mathbf I_{r_2}.
\label{eq:matrix_L5_projection_overlap}
\end{equation}
Use \eqref{eq:matrix_L3_moment_expansion} and
\namedref{Lemma}{lem:matrix_L1_factor_moments} to identify the relevant factor product.
The remaining terms are $o_p(1)$ after normalisation by $p_1p_2$
using \namedref{Lemma}{lem:matrix_L2_idiosyncratic_moments} and
\namedref[(iii)]{Assumption}{ass:matrix_C}--(iv). Weyl's inequality concludes.
\end{proof}
\begin{lemmaL}
\label{lem:matrix_pass1_rotation_identification}
Under \namedref{Assumptions}{ass:matrix_A}--\ref{ass:matrix_C},
orient the columns of $\widehat{\mathbf R}^{(1)}$ and
$\widehat{\mathbf C}^{(1)}$ so that their inner products
with the corresponding columns of
$\mathbf R_0\boldsymbol\Gamma_R$ and
$\mathbf C_0\boldsymbol\Gamma_C$, respectively,
are non-negative. Then,
\begin{equation}
\widehat{\mathbf H}_R^{(1)}\xrightarrow{p}\boldsymbol\Gamma_R,
\qquad
\widehat{\mathbf H}_C^{(1)}\xrightarrow{p}\boldsymbol\Gamma_C.
\label{eq:matrix_pass1_rotation_identification}
\end{equation}
\end{lemmaL}

\begin{proof}
By \namedref{Lemmas}{lem:matrix_L1_factor_moments} and
\ref{lem:matrix_L5_projected_eigenvalues},
\begin{equation}
\frac{\widehat{\mathbf S}_R^{(1)}}{p_1p_2}
=\frac{\mathbf R_0}{\sqrt{p_1}}
\boldsymbol\Gamma_R\boldsymbol\Lambda_R\boldsymbol\Gamma_R'
\frac{\mathbf R_0'}{\sqrt{p_1}}+o_p(1),
\label{eq:matrix_pass1_rotation_spectral}
\end{equation}
in spectral norm, and similarly for the columns.

By \namedref[(ii)]{Assumption}{ass:matrix_B}, defining
$\mathbf U_{R,0}=\mathbf R_0
(\mathbf R_0'\mathbf R_0)^{-1/2}$, we have
$\|\mathbf R_0/\sqrt{p_1}-\mathbf U_{R,0}\|_F=o(1)$.
Hence, the leading term in
\eqref{eq:matrix_pass1_rotation_spectral} can be replaced by
$\mathbf U_{R,0}\boldsymbol\Gamma_R\boldsymbol\Lambda_R
\boldsymbol\Gamma_R'\mathbf U_{R,0}'$.

Since $\mathbf U_{R,0}'\mathbf U_{R,0}=\mathbf I_{r_1}$
and the eigenvalues are distinct under
\namedref[(iv)]{Assumption}{ass:matrix_A},
eigenvector perturbation bounds, together with the sign
convention specified in the lemma, yield
\[
\frac{1}{\sqrt{p_1}}
\left\|\widehat{\mathbf R}^{(1)}
-\mathbf R_0\boldsymbol\Gamma_R\right\|_F=o_p(1).
\]
Combining this result with
\namedref{Theorem}{thm:matrix_pass1_projected_rates} gives
\[
\frac{1}{\sqrt{p_1}}
\left\|\mathbf R_0
(\widehat{\mathbf H}_R^{(1)}-\boldsymbol\Gamma_R)
\right\|_F=o_p(1).
\]
By \namedref[(ii)]{Assumption}{ass:matrix_B},
$\mathbf R_0'\mathbf R_0/p_1\to\mathbf I_{r_1}$,
and therefore
$\widehat{\mathbf H}_R^{(1)}\xrightarrow{p}\boldsymbol\Gamma_R$.
The column result follows analogously.
\end{proof}

\begin{lemmaL}
\label{lem:matrix_pass1_initial_rates}
Suppose \namedref{Assumptions}{ass:matrix_A}--\ref{ass:matrix_C} hold.
There exist rotation matrices $\widehat{\mathbf H}_R^{(0)}$ and
$\widehat{\mathbf H}_C^{(0)}$ such that
\begin{equation}
\frac{\|\widehat{\mathbf R}^{(0)}-\mathbf R_0\widehat{\mathbf H}_R^{(0)}\|_F}{\sqrt{p_1}}
=O_p\left(\frac{1}{\sqrt{\mathcal Tp_2}}+\frac{1}{\sqrt{\mathcal Tp_1}}\right),\quad
\frac{\|\widehat{\mathbf C}^{(0)}-\mathbf C_0\widehat{\mathbf H}_C^{(0)}\|_F}{\sqrt{p_2}}
=O_p\left(\frac{1}{\sqrt{\mathcal Tp_1}}+\frac{1}{\sqrt{\mathcal Tp_2}}\right).
\label{eq:matrix_initial_rates_lemma}
\end{equation}
Moreover,
$\widehat{\mathbf H}_R^{(0)\prime}\widehat{\mathbf H}_R^{(0)}\xrightarrow{p}\mathbf I_{r_1}$ and
$\widehat{\mathbf H}_C^{(0)\prime}\widehat{\mathbf H}_C^{(0)}\xrightarrow{p}\mathbf I_{r_2}$.
\end{lemmaL}
\begin{proof}

We only prove the results for $\widehat{\mathbf R}^{(0)}$, since $\widehat{\mathbf C}^{(0)}$ is estimated by a parallel procedure.

Recall the quarterly matrix factor representation in \namedref{Assumption}{ass:matrix_B},
$\mathbf X_\tau=\mathbf R_0\mathbf F_{0,\tau}\mathbf C_0'
+\mathbf R_0^{(g)}\mathbf G_{0,\tau}\mathbf C_0^{(g)\prime}
+\boldsymbol\Xi_{0,\tau}$.
For each $\ell=1,\ldots,L$, define the proxy-weighted sample moment
\begin{equation}
\widehat{\mathbf M}_\ell
=
\frac1{\mathcal T}\sum_{\tau=1}^{\mathcal T}z_\tau^{(\ell)}\mathbf X_\tau.
\label{eq:matrix_pass1_initial_moment}
\end{equation}
The initial row-loading estimator $\widehat{\mathbf R}^{(0)}$ is obtained from the leading $r_1$ eigenvectors of
$\widehat{\mathbf S}_R^{(0)}=\sum_{\ell=1}^{L}\widehat{\mathbf M}_\ell\widehat{\mathbf M}_\ell'$,
normalised such that
$\widehat{\mathbf R}^{(0)\prime}\widehat{\mathbf R}^{(0)}=p_1\mathbf I_{r_1}$.
Define $\widehat{\boldsymbol\Lambda}_R^{(0)}$ as the $r_1\times r_1$ diagonal matrix of the corresponding leading eigenvalues. Then
\begin{equation}
\widehat{\mathbf R}^{(0)}
\left(\frac{\widehat{\boldsymbol\Lambda}_R^{(0)}}{p_1p_2}\right)
=
\frac{\widehat{\mathbf S}_R^{(0)}}{p_1p_2}\widehat{\mathbf R}^{(0)}.
\label{eq:matrix_initial_normalized_eigenequation}
\end{equation}

Expanding $\mathbf X_\tau$ in $\widehat{\mathbf M}_\ell$ gives
\begin{equation}
\widehat{\mathbf R}^{(0)}
\left(\frac{\widehat{\boldsymbol\Lambda}_R^{(0)}}{p_1p_2}\right)
=
\mathcal S_{R,FF}^{(0)}
+\mathcal E_{R,FG}^{(0)}
+\mathcal E_{R,F\Xi}^{(0)}
+\mathcal E_{R,GF}^{(0)}
+\mathcal E_{R,GG}^{(0)}
+\mathcal E_{R,G\Xi}^{(0)}
+\mathcal E_{R,\Xi F}^{(0)}
+\mathcal E_{R,\Xi G}^{(0)}
+\mathcal E_{R,\Xi\Xi}^{(0)}.
\label{eq:matrix_initial_product_decomposition}
\end{equation}

The relevant signal is
\begin{equation}
\mathcal S_{R,FF}^{(0)}
:=
\frac1{\mathcal T^2p_1p_2}
\sum_{\ell=1}^{L}\sum_{\tau,\sigma=1}^{\mathcal T}
z_\tau^{(\ell)}z_\sigma^{(\ell)}
\mathbf R_0\mathbf F_{0,\tau}\mathbf C_0'\mathbf C_0
\mathbf F_{0,\sigma}'\mathbf R_0'\widehat{\mathbf R}^{(0)}.
\label{eq:matrix_initial_FF_signal}
\end{equation}

The remaining eight products are defined as follows:
\begin{align*}
\mathcal E_{R,FG}^{(0)}
&:=
\frac1{\mathcal T^2p_1p_2}
\sum_{\ell=1}^{L}\sum_{\tau,\sigma=1}^{\mathcal T}
z_\tau^{(\ell)}z_\sigma^{(\ell)}
\mathbf R_0\mathbf F_{0,\tau}\mathbf C_0'\mathbf C_0^{(g)}
\mathbf G_{0,\sigma}'\mathbf R_0^{(g)\prime}\widehat{\mathbf R}^{(0)},\\
\mathcal E_{R,F\Xi}^{(0)}
&:=
\frac1{\mathcal T^2p_1p_2}
\sum_{\ell=1}^{L}\sum_{\tau,\sigma=1}^{\mathcal T}
z_\tau^{(\ell)}z_\sigma^{(\ell)}
\mathbf R_0\mathbf F_{0,\tau}\mathbf C_0'
\boldsymbol\Xi_{0,\sigma}'\widehat{\mathbf R}^{(0)},\\
\mathcal E_{R,GF}^{(0)}
&:=
\frac1{\mathcal T^2p_1p_2}
\sum_{\ell=1}^{L}\sum_{\tau,\sigma=1}^{\mathcal T}
z_\tau^{(\ell)}z_\sigma^{(\ell)}
\mathbf R_0^{(g)}\mathbf G_{0,\tau}\mathbf C_0^{(g)\prime}\mathbf C_0
\mathbf F_{0,\sigma}'\mathbf R_0'\widehat{\mathbf R}^{(0)},\\
\mathcal E_{R,GG}^{(0)}
&:=
\frac1{\mathcal T^2p_1p_2}
\sum_{\ell=1}^{L}\sum_{\tau,\sigma=1}^{\mathcal T}
z_\tau^{(\ell)}z_\sigma^{(\ell)}
\mathbf R_0^{(g)}\mathbf G_{0,\tau}\mathbf C_0^{(g)\prime}\mathbf C_0^{(g)}
\mathbf G_{0,\sigma}'\mathbf R_0^{(g)\prime}\widehat{\mathbf R}^{(0)},\\
\mathcal E_{R,G\Xi}^{(0)}
&:=
\frac1{\mathcal T^2p_1p_2}
\sum_{\ell=1}^{L}\sum_{\tau,\sigma=1}^{\mathcal T}
z_\tau^{(\ell)}z_\sigma^{(\ell)}
\mathbf R_0^{(g)}\mathbf G_{0,\tau}\mathbf C_0^{(g)\prime}
\boldsymbol\Xi_{0,\sigma}'\widehat{\mathbf R}^{(0)},\\
\mathcal E_{R,\Xi F}^{(0)}
&:=
\frac1{\mathcal T^2p_1p_2}
\sum_{\ell=1}^{L}\sum_{\tau,\sigma=1}^{\mathcal T}
z_\tau^{(\ell)}z_\sigma^{(\ell)}
\boldsymbol\Xi_{0,\tau}\mathbf C_0\mathbf F_{0,\sigma}'
\mathbf R_0'\widehat{\mathbf R}^{(0)},\\
\mathcal E_{R,\Xi G}^{(0)}
&:=
\frac1{\mathcal T^2p_1p_2}
\sum_{\ell=1}^{L}\sum_{\tau,\sigma=1}^{\mathcal T}
z_\tau^{(\ell)}z_\sigma^{(\ell)}
\boldsymbol\Xi_{0,\tau}\mathbf C_0^{(g)}\mathbf G_{0,\sigma}'
\mathbf R_0^{(g)\prime}\widehat{\mathbf R}^{(0)},\\
\mathcal E_{R,\Xi\Xi}^{(0)}
&:=
\frac1{\mathcal T^2p_1p_2}
\sum_{\ell=1}^{L}\sum_{\tau,\sigma=1}^{\mathcal T}
z_\tau^{(\ell)}z_\sigma^{(\ell)}
\boldsymbol\Xi_{0,\tau}\boldsymbol\Xi_{0,\sigma}'
\widehat{\mathbf R}^{(0)}.
\end{align*}

By the loading-space orthogonality in \namedref{Assumption}{ass:matrix_B}, $\mathcal E_{R,FG}^{(0)}=\mathcal E_{R,GF}^{(0)}=0$.

Define
\begin{equation}
\widehat{\mathbf H}_R^{(0)}
:=
\left[
\frac1{\mathcal T^2}
\sum_{\ell=1}^{L}\sum_{\tau,\sigma=1}^{\mathcal T}
z_\tau^{(\ell)}z_\sigma^{(\ell)}
\mathbf F_{0,\tau}\frac{\mathbf C_0'\mathbf C_0}{p_2}\mathbf F_{0,\sigma}'
\right]
\frac{\mathbf R_0'\widehat{\mathbf R}^{(0)}}{p_1}
\left(\frac{\widehat{\boldsymbol\Lambda}_R^{(0)}}{p_1p_2}\right)^{-1}.
\label{eq:matrix_initial_rotation}
\end{equation}

By \namedref{Lemma}{lem:matrix_L3_initial_eigenvalues},
the diagonal entries of
$\widehat{\boldsymbol\Lambda}_R^{(0)}/(p_1p_2)$
converge to positive constants. Hence,
\begin{equation}
\left\|
\left(\frac{\widehat{\boldsymbol\Lambda}_R^{(0)}}{p_1p_2}\right)^{-1}
\right\|
=O_p(1).
\label{eq:matrix_initial_inverse_eigenvalues}
\end{equation}
Moreover, by \namedref{Lemma}{lem:matrix_L1_factor_moments}
and \namedref{Assumption}{ass:matrix_B}, the matrix
inside brackets in
\eqref{eq:matrix_initial_rotation}
has bounded norm in probability. Since $\|\mathbf R_0\|_F\asymp\|\widehat{\mathbf R}^{(0)}\|_F\asymp\sqrt{p_1}$, it follows that
\begin{equation}
\|\widehat{\mathbf H}_R^{(0)}\|=O_p(1).
\label{eq:matrix_initial_rotation_bounded}
\end{equation}

Substituting \eqref{eq:matrix_initial_rotation} into \eqref{eq:matrix_initial_product_decomposition} and rearranging gives the exact loading-error representation
\begin{equation}
\widehat{\mathbf R}^{(0)}-\mathbf R_0\widehat{\mathbf H}_R^{(0)}
=
\left(
\mathcal E_{R,F\Xi}^{(0)}
+\mathcal E_{R,\Xi F}^{(0)}
+\mathcal E_{R,GG}^{(0)}
+\mathcal E_{R,G\Xi}^{(0)}
+\mathcal E_{R,\Xi G}^{(0)}
+\mathcal E_{R,\Xi\Xi}^{(0)}
\right)
\left(\frac{\widehat{\boldsymbol\Lambda}_R^{(0)}}{p_1p_2}\right)^{-1}.
\label{eq:matrix_initial_exact_loading_error}
\end{equation}

Next, the detailed calculations of the first five
perturbations in
\namedref{Lemma}{lem:matrix_L4_initial_products}
give
\begin{equation}
\begin{aligned}
\frac1{\sqrt{p_1}}\bigl(
&\|\mathcal E_{R,F\Xi}^{(0)}\|_F
+\|\mathcal E_{R,\Xi F}^{(0)}\|_F
+\|\mathcal E_{R,GG}^{(0)}\|_F
+\|\mathcal E_{R,G\Xi}^{(0)}\|_F
+\|\mathcal E_{R,\Xi G}^{(0)}\|_F
\bigr)\\
&=
O_p\left(\frac1{\sqrt{\mathcal T p_2}}+\frac1{\mathcal T\sqrt{p_1p_2}}\right)
+O_p\left(\frac1{\sqrt{\mathcal T p_2}}+\frac1{\mathcal T}\right)
\frac1{\sqrt{p_1}}
\left\|\widehat{\mathbf R}^{(0)}-\mathbf R_0\widehat{\mathbf H}_R^{(0)}\right\|_F.
\end{aligned}
\label{eq:matrix_initial_five_perturbation_bounds}
\end{equation}

For the remaining idiosyncratic product,
\namedref{Lemma}{lem:matrix_L4_initial_products}
establishes
\begin{equation}
\begin{aligned}
\frac1{\sqrt{p_1}}\|\mathcal E_{R,\Xi\Xi}^{(0)}\|_F
&=
O_p\left(\frac1{\mathcal T p_1}+\frac1{\mathcal T\sqrt{p_1p_2}}\right)\\
&\quad+
O_p\left[
\frac1{\mathcal T}\sqrt{\frac1{p_1}+\frac1{p_2}}
\right]
\frac1{\sqrt{p_1}}
\left\|\widehat{\mathbf R}^{(0)}-\mathbf R_0\widehat{\mathbf H}_R^{(0)}\right\|_F.
\end{aligned}
\label{eq:matrix_initial_quadratic_perturbation_bound}
\end{equation}

Combining these results, using $L$ fixed and $\mathcal T,p_1,p_2\to\infty$, gives
\begin{equation}
\begin{aligned}
\frac1{\sqrt{p_1}}\bigl(
&\|\mathcal E_{R,F\Xi}^{(0)}\|_F
+\|\mathcal E_{R,\Xi F}^{(0)}\|_F
+\|\mathcal E_{R,GG}^{(0)}\|_F
+\|\mathcal E_{R,G\Xi}^{(0)}\|_F
+\|\mathcal E_{R,\Xi G}^{(0)}\|_F
+\|\mathcal E_{R,\Xi\Xi}^{(0)}\|_F
\bigr)\\
&=
O_p\left(\frac1{\sqrt{\mathcal T p_2}}+\frac1{\mathcal T p_1}\right)
+o_p(1)\frac1{\sqrt{p_1}}
\left\|\widehat{\mathbf R}^{(0)}-\mathbf R_0\widehat{\mathbf H}_R^{(0)}\right\|_F.
\end{aligned}
\label{eq:matrix_initial_combined_perturbation_bound}
\end{equation}

By \eqref{eq:matrix_initial_exact_loading_error}, \eqref{eq:matrix_initial_inverse_eigenvalues}, and \eqref{eq:matrix_initial_combined_perturbation_bound},
\begin{equation}
\frac1{\sqrt{p_1}}
\left\|\widehat{\mathbf R}^{(0)}-\mathbf R_0\widehat{\mathbf H}_R^{(0)}\right\|_F
\le
O_p\left(\frac1{\sqrt{\mathcal T p_2}}+\frac1{\mathcal T p_1}\right)+
o_p(1)\frac1{\sqrt{p_1}}
\left\|\widehat{\mathbf R}^{(0)}-\mathbf R_0\widehat{\mathbf H}_R^{(0)}\right\|_F.
\label{eq:matrix_initial_self_referential_bound}
\end{equation}

The last coefficient converges to zero in probability and can be absorbed into the left-hand side. Hence,
\begin{equation}
\frac1{\sqrt{p_1}}
\left\|\widehat{\mathbf R}^{(0)}-\mathbf R_0\widehat{\mathbf H}_R^{(0)}\right\|_F
=
O_p\left(\frac1{\sqrt{\mathcal T p_2}}+\frac1{\mathcal T p_1}\right).
\label{eq:matrix_initial_row_rate_proved}
\end{equation}
The corresponding column-loading rate follows by the same argument, interchanging $p_1$ and $p_2$.

To complete the proof, it remains to show that $\widehat{\mathbf H}_R^{(0)\prime}\widehat{\mathbf H}_R^{(0)}\xrightarrow{p}\mathbf I_{r_1}$. By Cauchy--Schwarz,
\begin{equation}
\left\|
\frac1{p_1}\mathbf R_0'
\left(\widehat{\mathbf R}^{(0)}-\mathbf R_0\widehat{\mathbf H}_R^{(0)}\right)
\right\|_F
\le
\frac{\|\mathbf R_0\|_F}{\sqrt{p_1}}
\frac{\|\widehat{\mathbf R}^{(0)}-\mathbf R_0\widehat{\mathbf H}_R^{(0)}\|_F}{\sqrt{p_1}}
=o_p(1),
\label{eq:matrix_initial_rotation_cs_true}
\end{equation}
and, similarly,
\begin{equation}
\left\|
\frac1{p_1}\widehat{\mathbf R}^{(0)\prime}
\left(\widehat{\mathbf R}^{(0)}-\mathbf R_0\widehat{\mathbf H}_R^{(0)}\right)
\right\|_F
\le
\frac{\|\widehat{\mathbf R}^{(0)}\|_F}{\sqrt{p_1}}
\frac{\|\widehat{\mathbf R}^{(0)}-\mathbf R_0\widehat{\mathbf H}_R^{(0)}\|_F}{\sqrt{p_1}}
=o_p(1).
\label{eq:matrix_initial_rotation_cs_estimated}
\end{equation}

Since $p_1^{-1}\widehat{\mathbf R}^{(0)\prime}\widehat{\mathbf R}^{(0)}=\mathbf I_{r_1}$, it follows that
\begin{equation}
\mathbf I_{r_1}
=
\frac1{p_1}\widehat{\mathbf R}^{(0)\prime}\mathbf R_0\widehat{\mathbf H}_R^{(0)}
+o_p(1).
\label{eq:matrix_initial_rotation_identity}
\end{equation}
Moreover, by \eqref{eq:matrix_initial_rotation_cs_true} and $\|\widehat{\mathbf H}_R^{(0)}\|=O_p(1)$,
\begin{equation}
\frac1{p_1}\widehat{\mathbf R}^{(0)\prime}\mathbf R_0\widehat{\mathbf H}_R^{(0)}
=
\widehat{\mathbf H}_R^{(0)\prime}
\frac{\mathbf R_0'\mathbf R_0}{p_1}
\widehat{\mathbf H}_R^{(0)}
+o_p(1).
\label{eq:matrix_initial_rotation_expansion}
\end{equation}
By the loading pervasiveness in \namedref{Assumption}{ass:matrix_B},
$p_1^{-1}\mathbf R_0'\mathbf R_0\to\mathbf I_{r_1}$. Hence,
\begin{equation}
\mathbf I_{r_1}
=
\widehat{\mathbf H}_R^{(0)\prime}
\widehat{\mathbf H}_R^{(0)}
+o_p(1),
\label{eq:matrix_initial_rotation_orthogonality}
\end{equation}
which implies $\widehat{\mathbf H}_R^{(0)\prime}\widehat{\mathbf H}_R^{(0)}\xrightarrow{p}\mathbf I_{r_1}$. The column result follows identically. This concludes the proof.

\end{proof}
\begin{lemmaL}
\label{lem:matrix_L6_projected_moments}
Suppose \namedref{Assumptions}{ass:matrix_A}--\ref{ass:matrix_C}
hold. As $\min\{\mathcal T,p_1,p_2\}\to\infty$,
with fixed $r_1,r_2,v_1,v_2$ and $L$,
the following bounds hold uniformly over
$\ell=1,\ldots,L$.
\noindent\textit{(i) Refined idiosyncratic projection error.}
\begin{equation}
\frac1{\sqrt{p_1}p_2}
\left\|
\frac1{\mathcal T}
\sum_{\tau=1}^{\mathcal T}
z_\tau^{(\ell)}
\boldsymbol\Xi_{0,\tau}
\left(
\widehat{\mathbf C}^{(0)}
-\mathbf C_0\widehat{\mathbf H}_C^{(0)}
\right)
\right\|_F
=
O_p\left(
\frac1{\mathcal Tp_1}
+\frac1{\mathcal T\sqrt{p_1p_2}}
+\frac1{\mathcal T^{3/2}\sqrt{p_2}}
\right).
\label{eq:matrix_L6_refined_idio_error}
\end{equation}
Consequently,
\begin{equation}
\frac1{\sqrt{p_1}p_2}
\left\|
\frac1{\mathcal T}
\sum_{\tau=1}^{\mathcal T}
z_\tau^{(\ell)}
\boldsymbol\Xi_{0,\tau}
\widehat{\mathbf C}^{(0)}
\right\|_F
=
O_p\left(
\frac1{\sqrt{\mathcal Tp_2}}
+\frac1{\mathcal Tp_1}
\right).
\label{eq:matrix_L6_projected_idio}
\end{equation}
\noindent\textit{(ii) Irrelevant loading-space projection.}
\begin{equation}
\frac1{\sqrt{\mathcal T}p_2}
\left\|
\mathbf C_0^{(g)\prime}
\widehat{\mathbf C}^{(0)}
\right\|_F
=
O_p\left(
\frac1{\sqrt{\mathcal Tp_2}}
+\frac1{\mathcal Tp_1}
\right).
\label{eq:matrix_L6_G_projection}
\end{equation}
The corresponding column-loading results hold
with rows and columns interchanged.
\end{lemmaL}
\begin{proof}
We prove the results involving
$\widehat{\mathbf C}^{(0)}$,
since the corresponding row-loading results
follow by a parallel argument.
By \namedref{Lemma}{lem:matrix_pass1_initial_rates},
\begin{equation}
\frac1{\sqrt{p_2}}
\left\|
\widehat{\mathbf C}^{(0)}
-\mathbf C_0\widehat{\mathbf H}_C^{(0)}
\right\|_F
=
O_p\left(
\frac1{\sqrt{\mathcal Tp_1}}
+\frac1{\mathcal Tp_2}
\right).
\label{eq:matrix_L6_initial_column_error}
\end{equation}
Moreover, \namedref{Lemma}{lem:matrix_L3_initial_eigenvalues}
and the definition of
$\widehat{\mathbf H}_C^{(0)}$ imply
\begin{equation}
\left\|
\left(
\frac{\widehat{\boldsymbol\Lambda}_C^{(0)}}{p_1p_2}
\right)^{-1}
\right\|
=
O_p(1),
\qquad
\|\widehat{\mathbf H}_C^{(0)}\|=O_p(1).
\label{eq:matrix_L6_initial_rotation_bounds}
\end{equation}
We first establish the refined idiosyncratic
projection bound. Substituting
$\widehat{\mathbf C}^{(0)}
=\mathbf C_0\widehat{\mathbf H}_C^{(0)}
+(\widehat{\mathbf C}^{(0)}
-\mathbf C_0\widehat{\mathbf H}_C^{(0)})$
gives
\begin{equation}
\frac1{\mathcal T}
\sum_{\tau=1}^{\mathcal T}
z_\tau^{(\ell)}
\boldsymbol\Xi_{0,\tau}
\widehat{\mathbf C}^{(0)}
=
\frac1{\mathcal T}
\sum_{\tau=1}^{\mathcal T}
z_\tau^{(\ell)}
\boldsymbol\Xi_{0,\tau}
\mathbf C_0\widehat{\mathbf H}_C^{(0)}+
\frac1{\mathcal T}
\sum_{\tau=1}^{\mathcal T}
z_\tau^{(\ell)}
\boldsymbol\Xi_{0,\tau}
\left(
\widehat{\mathbf C}^{(0)}
-\mathbf C_0\widehat{\mathbf H}_C^{(0)}
\right).
\label{eq:matrix_L6_projection_decomposition}
\end{equation}
The single-projection bound in
\namedref{Lemma}{lem:matrix_L2_idiosyncratic_moments}
and \eqref{eq:matrix_L6_initial_rotation_bounds}
give
\begin{equation}
\frac1{\sqrt{p_1}p_2}
\left\|
\frac1{\mathcal T}
\sum_{\tau=1}^{\mathcal T}
z_\tau^{(\ell)}
\boldsymbol\Xi_{0,\tau}
\mathbf C_0\widehat{\mathbf H}_C^{(0)}
\right\|_F
=
O_p\left(
\frac1{\sqrt{\mathcal Tp_2}}
\right).
\label{eq:matrix_L6_true_column_projection}
\end{equation}
To control the second term in
\eqref{eq:matrix_L6_projection_decomposition},
we use the exact initial column-loading
error representation, obtained by
interchanging rows and columns in
\eqref{eq:matrix_initial_exact_loading_error}.
By the loading-space orthogonality in
\namedref{Assumption}{ass:matrix_C},
the $FG$ and $GF$ products vanish.
Therefore,
\begin{equation}
\begin{aligned}
&\frac1{\mathcal T}
\sum_{\tau=1}^{\mathcal T}
z_\tau^{(\ell)}
\boldsymbol\Xi_{0,\tau}
\left(
\widehat{\mathbf C}^{(0)}
-\mathbf C_0\widehat{\mathbf H}_C^{(0)}
\right)\\
&=
\frac1{\mathcal T^3p_1p_2}
\sum_{k=1}^{L}
\sum_{\tau,u,v=1}^{\mathcal T}
z_\tau^{(\ell)}z_u^{(k)}z_v^{(k)}
\boldsymbol\Xi_{0,\tau}
\Big[
\mathbf C_0\mathbf F_{0,u}'
\mathbf R_0'\boldsymbol\Xi_{0,v}
+
\boldsymbol\Xi_{0,u}'\mathbf R_0
\mathbf F_{0,v}\mathbf C_0'\\
&\qquad+
\mathbf C_0^{(g)}\mathbf G_{0,u}'
\mathbf R_0^{(g)\prime}\mathbf R_0^{(g)}
\mathbf G_{0,v}\mathbf C_0^{(g)\prime}
+
\mathbf C_0^{(g)}\mathbf G_{0,u}'
\mathbf R_0^{(g)\prime}\boldsymbol\Xi_{0,v}\\
&\qquad+
\boldsymbol\Xi_{0,u}'\mathbf R_0^{(g)}
\mathbf G_{0,v}\mathbf C_0^{(g)\prime}
+
\boldsymbol\Xi_{0,u}'\boldsymbol\Xi_{0,v}
\Big]
\widehat{\mathbf C}^{(0)}
\left(
\frac{\widehat{\boldsymbol\Lambda}_C^{(0)}}{p_1p_2}
\right)^{-1}.
\end{aligned}
\label{eq:matrix_L6_open_column_error}
\end{equation}
Following the decomposition strategy of
\cite{yu2022projected},
we control the six products separately.
The terms involving
$\boldsymbol\Xi_{0,\tau}\boldsymbol\Xi_{0,u}'$
require particular care because the proxy
indices $\ell$ and $k$ need not coincide.
For any $\ell,k=1,\ldots,L$,
\namedref{Assumption}{ass:matrix_C} implies
\begin{equation}
\left\|
\mathbb E\left[
\frac1{\mathcal T^2}
\sum_{\tau,u=1}^{\mathcal T}
z_\tau^{(\ell)}z_u^{(k)}
\boldsymbol\Xi_{0,\tau}
\boldsymbol\Xi_{0,u}'
\right]
\right\|
=
O\left(\frac{p_2}{\mathcal T}\right).
\label{eq:matrix_L6_cross_proxy_expectation}
\end{equation}
For $\ell=k$, this follows from the row-wise
second-order summability in \namedref{Assumption}{ass:matrix_C}.
For $\ell\ne k$, the same bound follows
from Cauchy--Schwarz applied to the
cross-covariance matrix and the corresponding
within-proxy covariance matrices.
Moreover, the fourth-order summability
condition in \namedref[(iii)]{Assumption}{ass:matrix_C} applies when $\ell=k$,
while \namedref{Assumption}{ass:matrix_C}
applies when $\ell\ne k$.
Expanding the squared Frobenius norm
and separating the covariance from the
product of expectations gives
\begin{equation}
\mathbb E\left[
\frac1{p_1}
\left\|
\frac1{\mathcal T^2p_1p_2}
\sum_{\tau,u=1}^{\mathcal T}
z_\tau^{(\ell)}z_u^{(k)}
\boldsymbol\Xi_{0,\tau}
\boldsymbol\Xi_{0,u}'\mathbf R_0
\right\|_F^2
\right]\le
\frac c{\mathcal T^2}
\left(
\frac1{p_1^2}
+\frac1{p_1p_2}
\right).
\label{eq:matrix_L6_cross_proxy_second_moment}
\end{equation}
Indeed, the centred contribution is bounded by
\begin{equation}
\frac{c}{\mathcal T^4p_1^3p_2^2}
\sum_{\tau,u,\sigma,v=1}^{\mathcal T}
\sum_{i,a,b=1}^{p_1}
\sum_{j,h=1}^{p_2}
\left|
\operatorname{Cov}\left(
z_\tau^{(\ell)}\xi_{0,\tau,ij}
z_u^{(k)}\xi_{0,u,aj},
z_\sigma^{(\ell)}\xi_{0,\sigma,ih}
z_v^{(k)}\xi_{0,v,bh}
\right)
\right|\le
\frac c{\mathcal T^2}
\left(
\frac1{p_1^2}
+\frac1{p_1p_2}
\right),
\label{eq:matrix_L6_cross_proxy_covariance}
\end{equation}
whereas
\eqref{eq:matrix_L6_cross_proxy_expectation}
gives an
$O(\mathcal T^{-2}p_1^{-2})$
contribution from the product of expectations.
The same argument applies with
$\mathbf R_0$ replaced by $\mathbf R_0^{(g)}$.
By Markov's inequality,
\begin{equation}
\frac1{\sqrt{p_1}}
\left\|
\frac1{\mathcal T^2p_1p_2}
\sum_{\tau,u=1}^{\mathcal T}
z_\tau^{(\ell)}z_u^{(k)}
\boldsymbol\Xi_{0,\tau}
\boldsymbol\Xi_{0,u}'\mathbf R_0
\right\|_F
=
O_p\left(
\frac1{\mathcal Tp_1}
+\frac1{\mathcal T\sqrt{p_1p_2}}
\right).
\label{eq:matrix_L6_cross_proxy_rate}
\end{equation}
Next, \namedref{Lemma}{lem:matrix_L2_idiosyncratic_moments},
\eqref{eq:matrix_L6_initial_column_error},
and the bounded loading norms imply
\begin{equation}
\begin{aligned}
\frac1{p_1p_2}
\left\|
\mathbf R_0'
\left(
\frac1{\mathcal T}
\sum_{\tau=1}^{\mathcal T}
z_\tau^{(\ell)}
\boldsymbol\Xi_{0,\tau}
\right)
\widehat{\mathbf C}^{(0)}
\right\|_F
=
O_p\left(
\frac1{\sqrt{\mathcal Tp_1p_2}}
+\frac1{\mathcal Tp_1}
+\frac1{\mathcal T^{3/2}p_2\sqrt{p_1}}
\right).
\end{aligned}
\label{eq:matrix_L6_initial_double_projection}
\end{equation}
The same bound holds with
$\mathbf R_0$ replaced by $\mathbf R_0^{(g)}$.
We now consider the first five products in
\eqref{eq:matrix_L6_open_column_error}.
Using the preceding bounds, the loading
normalisations, and \namedref{Lemma}{lem:matrix_L1_factor_moments},
their contributions after division by
$\sqrt{p_1}p_2$, in the order in which they
appear in \eqref{eq:matrix_L6_open_column_error},
are bounded by
\begin{align}
&
O_p\left(\frac1{\sqrt{\mathcal Tp_2}}\right)
O_p\left(
\frac1{\sqrt{\mathcal Tp_1p_2}}
+\frac1{\mathcal Tp_1}
+\frac1{\mathcal T^{3/2}p_2\sqrt{p_1}}
\right),
\label{eq:matrix_L6_first_product}\\
&
O_p\left(
\frac1{\mathcal Tp_1}
+\frac1{\mathcal T\sqrt{p_1p_2}}
\right),
\label{eq:matrix_L6_second_product}\\
&
O_p\left(
\frac1{\mathcal T^{3/2}\sqrt{p_2}}
\right),
\label{eq:matrix_L6_third_product}\\
&
O_p\left(\frac1{\mathcal T\sqrt{p_2}}\right)
O_p\left(
\frac1{\sqrt{\mathcal Tp_1p_2}}
+\frac1{\mathcal Tp_1}
+\frac1{\mathcal T^{3/2}p_2\sqrt{p_1}}
\right),
\label{eq:matrix_L6_fourth_product}\\
&
O_p\left(\frac1{\sqrt{\mathcal T}}\right)
O_p\left(
\frac1{\mathcal Tp_1}
+\frac1{\mathcal T\sqrt{p_1p_2}}
\right).
\label{eq:matrix_L6_fifth_product}
\end{align}
The first bound follows from the single
projection of
$\boldsymbol\Xi_{0,\tau}$ onto $\mathbf C_0$
and the double-projection bound in
\eqref{eq:matrix_L6_initial_double_projection}.
The second follows from the cross-proxy
quadratic bound
\eqref{eq:matrix_L6_cross_proxy_rate},
together with
$\|\mathbf C_0'\widehat{\mathbf C}^{(0)}/p_2\|=O_p(1)$.
The third follows from the single projection
onto $\mathbf C_0^{(g)}$, the two
$O_p(\mathcal T^{-1/2})$ irrelevant
factor moments, and the bounded loading
inner products.
The fourth combines one irrelevant
factor moment with the single- and
double-projection bounds.
Finally, the fifth follows from
\eqref{eq:matrix_L6_cross_proxy_rate},
the irrelevant factor moment bound,
and
$\|\mathbf C_0^{(g)\prime}
\widehat{\mathbf C}^{(0)}/p_2\|=O_p(1)$.
Combining these five bounds gives
\begin{equation}
O_p\left(
\frac1{\mathcal Tp_1}
+\frac1{\mathcal T\sqrt{p_1p_2}}
+\frac1{\mathcal T^{3/2}\sqrt{p_2}}
\right).
\label{eq:matrix_L6_first_five_products}
\end{equation}
For the last product, we again substitute
$\widehat{\mathbf C}^{(0)}
=\mathbf C_0\widehat{\mathbf H}_C^{(0)}
+(\widehat{\mathbf C}^{(0)}
-\mathbf C_0\widehat{\mathbf H}_C^{(0)})$.
By the unprojected bound in
\namedref{Lemma}{lem:matrix_L2_idiosyncratic_moments},
\begin{equation}
\left\|
\left(
\frac1{\mathcal T}
\sum_{\tau=1}^{\mathcal T}
z_\tau^{(\ell)}
\boldsymbol\Xi_{0,\tau}
\right)
\left(
\frac1{\mathcal T}
\sum_{u=1}^{\mathcal T}
z_u^{(k)}
\boldsymbol\Xi_{0,u}'
\right)
\right\|
=
O_p\left(
\frac{p_1p_2}{\mathcal T}
\right).
\label{eq:matrix_L6_unprojected_product}
\end{equation}
The component containing
$\mathbf C_0\widehat{\mathbf H}_C^{(0)}$
is therefore
$O_p((\mathcal T^{3/2}\sqrt{p_2})^{-1})$
after normalisation.
The component containing the initial
loading estimation error is bounded by
\begin{equation}
O_p(\mathcal T^{-1})
\max_{1\le k\le L}
\frac1{\sqrt{p_1}p_2}
\left\|
\frac1{\mathcal T}
\sum_{u=1}^{\mathcal T}
z_u^{(k)}
\boldsymbol\Xi_{0,u}
\left(
\widehat{\mathbf C}^{(0)}
-\mathbf C_0\widehat{\mathbf H}_C^{(0)}
\right)
\right\|_F.
\label{eq:matrix_L6_self_referential_remainder}
\end{equation}
Since $L$ is fixed and the inverse
eigenvalue matrix in
\eqref{eq:matrix_L6_initial_rotation_bounds}
has bounded norm in probability,
combining the six products yields
\begin{equation}
\begin{aligned}
&\max_{1\le\ell\le L}\frac{1}{\sqrt{p_1}p_2}
\left\|\frac{1}{\mathcal T}\sum_{\tau=1}^{\mathcal T}
 z_\tau^{(\ell)}\boldsymbol\Xi_{0,\tau}
(\widehat{\mathbf C}^{(0)}-\mathbf C_0\widehat{\mathbf H}_C^{(0)})\right\|_F\\
&\quad\le O_p\left(\frac{1}{\mathcal Tp_1}
+\frac{1}{\mathcal T\sqrt{p_1p_2}}+\frac{1}{\mathcal T^{3/2}\sqrt{p_2}}\right)\\
&\quad+O_p(\mathcal T^{-1})\max_{1\le k\le L}
\frac{1}{\sqrt{p_1}p_2}\left\|\frac{1}{\mathcal T}
\sum_{u=1}^{\mathcal T}z_u^{(k)}\boldsymbol\Xi_{0,u}
(\widehat{\mathbf C}^{(0)}-\mathbf C_0\widehat{\mathbf H}_C^{(0)})\right\|_F.
\end{aligned}
\label{eq:matrix_L6_self_referential_bound}
\end{equation}
The last coefficient converges to zero
in probability and can be absorbed into
the left-hand side.
This proves
\eqref{eq:matrix_L6_refined_idio_error}.
Together with
\eqref{eq:matrix_L6_projection_decomposition}
and
\eqref{eq:matrix_L6_true_column_projection},
it also proves
\eqref{eq:matrix_L6_projected_idio}.
Finally, we establish
\eqref{eq:matrix_L6_G_projection}.
Premultiplying the normalised initial
column eigenvalue equation by
$\mathbf C_0^{(g)\prime}$
eliminates the $FF$ and $F\Xi$ products,
because
$\mathbf C_0^{(g)\prime}\mathbf C_0=\mathbf0$.
The $FG$ and $GF$ products vanish
by the loading-space orthogonality
in \namedref{Assumption}{ass:matrix_C}.
The remaining products are
$\Xi F$, $GG$, $G\Xi$, $\Xi G$, and $\Xi\Xi$.
By \namedref{Lemmas}{lem:matrix_L1_factor_moments}
and~\ref{lem:matrix_L2_idiosyncratic_moments},
together with
\eqref{eq:matrix_L6_initial_double_projection}
and
\eqref{eq:matrix_L6_projected_idio},
their normalised contributions are bounded by
\begin{equation}
\begin{aligned}
\frac1{\sqrt{\mathcal T}p_2}
\left\|
\mathbf C_0^{(g)\prime}
\widehat{\mathbf C}^{(0)}
\right\|_F
\le{}&
O_p\left(
\frac1{\mathcal T\sqrt{p_1p_2}}
\right)
+
O_p\left(
\frac1{\mathcal T}
\right)
\left(
\frac1{\sqrt{\mathcal Tp_1p_2}}
+\frac1{\mathcal Tp_1}
+\frac1{\mathcal T^{3/2}p_2\sqrt{p_1}}
\right)\\
&+
O_p\left(
\frac1{\mathcal T\sqrt{p_2}}
\right)
\left(
\frac1{\sqrt{\mathcal Tp_2}}
+\frac1{\mathcal Tp_1}
\right)\\
&+
O_p\left(
\frac1{\mathcal T}
+\frac1{\mathcal T\sqrt{p_1p_2}}
\right)
\frac1{\sqrt{\mathcal T}p_2}
\left\|
\mathbf C_0^{(g)\prime}
\widehat{\mathbf C}^{(0)}
\right\|_F.
\end{aligned}
\label{eq:matrix_L6_G_projection_bound}
\end{equation}
The last coefficient converges to zero
in probability and can be absorbed
into the left-hand side.
The remaining terms are
$O_p((\mathcal Tp_2)^{-1/2}+(\mathcal Tp_1)^{-1})$,
which establishes
\eqref{eq:matrix_L6_G_projection}.
The column-loading results follow
by interchanging rows and columns
and using the column-wise condition
\namedref[(iv)]{Assumption}{ass:matrix_C}.
\end{proof}
\begin{lemmaL}
\label{lem:matrix_L7_projected_products}
Suppose \namedref{Assumptions}{ass:matrix_A}--\ref{ass:matrix_C}
hold. Let $\widehat{\mathbf H}_R^{(1)}$
be the rotation defined in
\eqref{eq:matrix_projected_rotation}.
As $\min\{\mathcal T,p_1,p_2\}\to\infty$,
with fixed $r_1,r_2,v_1,v_2$ and $L$,
the eight perturbations satisfy the following bounds.
\begin{align}
\frac1{\sqrt{p_1}}\|\mathcal E_{R,FG}^{(1)}\|_F
&=
O_p\left(
\frac1{\sqrt{\mathcal Tp_2}}
+\frac1{\mathcal Tp_1}
\right)
\frac{
\|\widehat{\mathbf R}^{(1)}
-\mathbf R_0\widehat{\mathbf H}_R^{(1)}\|_F
}{\sqrt{p_1}},
\label{eq:matrix_L7_FG}
\\[2pt]
\frac1{\sqrt{p_1}}\|\mathcal E_{R,F\Xi}^{(1)}\|_F
&=
O_p\left(
\frac1{\sqrt{\mathcal Tp_1p_2}}
+\frac1{\mathcal Tp_1}
+\frac1{\mathcal T^{3/2}p_2\sqrt{p_1}}
\right)
\notag\\
&\quad+
O_p\left(
\frac1{\sqrt{\mathcal Tp_2}}
+\frac1{\mathcal Tp_1}
\right)
\frac{
\|\widehat{\mathbf R}^{(1)}
-\mathbf R_0\widehat{\mathbf H}_R^{(1)}\|_F
}{\sqrt{p_1}},
\label{eq:matrix_L7_FXi}
\\[2pt]
\frac1{\sqrt{p_1}}\|\mathcal E_{R,GF}^{(1)}\|_F
&=
O_p\left(
\frac1{\sqrt{\mathcal Tp_2}}
+\frac1{\mathcal Tp_1}
\right),
\label{eq:matrix_L7_GF}
\\[2pt]
\frac1{\sqrt{p_1}}\|\mathcal E_{R,GG}^{(1)}\|_F
&=
O_p\left(
\frac1{\sqrt{\mathcal Tp_2}}
+\frac1{\mathcal Tp_1}
\right)^2
\frac{
\|\widehat{\mathbf R}^{(1)}
-\mathbf R_0\widehat{\mathbf H}_R^{(1)}\|_F
}{\sqrt{p_1}},
\label{eq:matrix_L7_GG}
\\[2pt]
\frac1{\sqrt{p_1}}\|\mathcal E_{R,G\Xi}^{(1)}\|_F
&=
O_p\left(
\frac1{\sqrt{\mathcal Tp_2}}
+\frac1{\mathcal Tp_1}
\right)^2
\left(
1+
\frac{
\|\widehat{\mathbf R}^{(1)}
-\mathbf R_0\widehat{\mathbf H}_R^{(1)}\|_F
}{\sqrt{p_1}}
\right),
\label{eq:matrix_L7_GXi}
\\[2pt]
\frac1{\sqrt{p_1}}\|\mathcal E_{R,\Xi F}^{(1)}\|_F
&=
O_p\left(
\frac1{\sqrt{\mathcal Tp_2}}
+\frac1{\mathcal Tp_1}
\right),
\label{eq:matrix_L7_XiF}
\\[2pt]
\frac1{\sqrt{p_1}}\|\mathcal E_{R,\Xi G}^{(1)}\|_F
&=
O_p\left(
\frac1{\sqrt{\mathcal Tp_2}}
+\frac1{\mathcal Tp_1}
\right)^2
\frac{
\|\widehat{\mathbf R}^{(1)}
-\mathbf R_0\widehat{\mathbf H}_R^{(1)}\|_F
}{\sqrt{p_1}},
\label{eq:matrix_L7_XiG}
\\[2pt]
\frac1{\sqrt{p_1}}\|\mathcal E_{R,\Xi\Xi}^{(1)}\|_F
&=
O_p\left(
\frac1{\sqrt{\mathcal Tp_2}}
+\frac1{\mathcal Tp_1}
\right)^2
\left(
1+
\frac{
\|\widehat{\mathbf R}^{(1)}
-\mathbf R_0\widehat{\mathbf H}_R^{(1)}\|_F
}{\sqrt{p_1}}
\right).
\label{eq:matrix_L7_XiXi}
\end{align}
The corresponding bounds for the projected
column-loading estimator hold with rows
and columns interchanged.
\end{lemmaL}
\begin{proof}
We prove the results for the row-loading estimator.
By \namedref{Lemma}{lem:matrix_L5_projected_eigenvalues},
the leading eigenvalues of the normalised
projected row operator converge to positive constants.
Hence, the inverse normalised eigenvalue matrix
has bounded norm in probability.
Moreover, \namedref{Lemma}{lem:matrix_L1_factor_moments},
\namedref{Lemma}{lem:matrix_pass1_initial_rates},
and \namedref{Assumption}{ass:matrix_C}
imply that the rotation
has bounded norm in probability.
By \namedref{Lemma}{lem:matrix_L1_factor_moments},
uniformly over $\ell=1,\ldots,L$,
\begin{equation}
\left\|
\frac1{\mathcal T}
\sum_{\tau=1}^{\mathcal T}
z_\tau^{(\ell)}\mathbf F_{0,\tau}
\right\|_F
=
O_p(1),
\qquad
\left\|
\frac1{\mathcal T}
\sum_{\tau=1}^{\mathcal T}
z_\tau^{(\ell)}\mathbf G_{0,\tau}
\right\|_F
=
O_p(\mathcal T^{-1/2}).
\label{eq:matrix_L7_factor_moments}
\end{equation}
The loading normalisation and
\namedref{Assumption}{ass:matrix_C}
also imply
\begin{equation}
\left\|
\frac{\mathbf R_0'\widehat{\mathbf R}^{(1)}}{p_1}
\right\|
=
O_p(1),
\qquad
\left\|
\frac{\mathbf C_0'\widehat{\mathbf C}^{(0)}}{p_2}
\right\|
=
O_p(1).
\label{eq:matrix_L7_loading_inner_products}
\end{equation}
By the loading-space orthogonality,
\begin{equation}
\mathbf R_0^{(g)\prime}
\widehat{\mathbf R}^{(1)}
=
\mathbf R_0^{(g)\prime}
\left(
\widehat{\mathbf R}^{(1)}
-\mathbf R_0\widehat{\mathbf H}_R^{(1)}
\right).
\label{eq:matrix_L7_G_orthogonality}
\end{equation}
Consequently,
\begin{equation}
\frac1{p_1}
\left\|
\mathbf R_0^{(g)\prime}
\widehat{\mathbf R}^{(1)}
\right\|_F
\le
c
\frac{
\|\widehat{\mathbf R}^{(1)}
-\mathbf R_0\widehat{\mathbf H}_R^{(1)}\|_F
}{\sqrt{p_1}}.
\label{eq:matrix_L7_G_loading_error}
\end{equation}
We now control the eight products.
First, consider the $FG$ product.
By its definition in the projected eigenvalue
decomposition, \namedref{Lemma}{lem:matrix_L1_factor_moments},
\eqref{eq:matrix_L7_G_loading_error},
and the irrelevant projection bound
\eqref{eq:matrix_L6_G_projection},
\begin{equation}
\begin{aligned}
\frac1{\sqrt{p_1}}
\|\mathcal E_{R,FG}^{(1)}\|_F
&\le
O_p(1)
\left\|
\frac1{\sqrt{\mathcal T}p_2}
\mathbf C_0^{(g)\prime}
\widehat{\mathbf C}^{(0)}
\right\|_F
\frac1{p_1}
\left\|
\mathbf R_0^{(g)\prime}
\widehat{\mathbf R}^{(1)}
\right\|_F\\
&=
O_p\left(
\frac1{\sqrt{\mathcal Tp_2}}
+\frac1{\mathcal Tp_1}
\right)
\frac{
\|\widehat{\mathbf R}^{(1)}
-\mathbf R_0\widehat{\mathbf H}_R^{(1)}\|_F
}{\sqrt{p_1}}.
\end{aligned}
\label{eq:matrix_L7_FG_proof}
\end{equation}
This establishes \eqref{eq:matrix_L7_FG}.
For the $F\Xi$ product, substitute
$\widehat{\mathbf R}^{(1)}
=\mathbf R_0\widehat{\mathbf H}_R^{(1)}
+(\widehat{\mathbf R}^{(1)}
-\mathbf R_0\widehat{\mathbf H}_R^{(1)})$.
By \eqref{eq:matrix_L7_factor_moments}
and \eqref{eq:matrix_L7_loading_inner_products},
\begin{equation}
\begin{aligned}
\frac1{\sqrt{p_1}}
\|\mathcal E_{R,F\Xi}^{(1)}\|_F
\le{}&
O_p(1)
\frac1{p_1p_2}
\left\|
\mathbf R_0'
\left(
\frac1{\mathcal T}
\sum_{\tau=1}^{\mathcal T}
z_\tau^{(\ell)}
\boldsymbol\Xi_{0,\tau}
\right)
\widehat{\mathbf C}^{(0)}
\right\|_F\\
&+
O_p(1)
\frac1{\sqrt{p_1}p_2}
\left\|
\frac1{\mathcal T}
\sum_{\tau=1}^{\mathcal T}
z_\tau^{(\ell)}
\boldsymbol\Xi_{0,\tau}
\widehat{\mathbf C}^{(0)}
\right\|_F
\frac{
\|\widehat{\mathbf R}^{(1)}
-\mathbf R_0\widehat{\mathbf H}_R^{(1)}\|_F
}{\sqrt{p_1}}.
\end{aligned}
\label{eq:matrix_L7_FXi_decomposition}
\end{equation}
The first term is controlled by
\eqref{eq:matrix_L6_initial_double_projection},
while the second is controlled by
\eqref{eq:matrix_L6_projected_idio}.
This proves \eqref{eq:matrix_L7_FXi}.
Next, the $GF$ product contains
$\mathbf C_0^{(g)\prime}
\widehat{\mathbf C}^{(0)}$.
By \eqref{eq:matrix_L7_factor_moments},
\eqref{eq:matrix_L7_loading_inner_products},
and \eqref{eq:matrix_L6_G_projection},
\begin{equation}
\frac1{\sqrt{p_1}}
\|\mathcal E_{R,GF}^{(1)}\|_F
\le
O_p(1)
\left\|
\frac1{\sqrt{\mathcal T}p_2}
\mathbf C_0^{(g)\prime}
\widehat{\mathbf C}^{(0)}
\right\|_F=
O_p\left(
\frac1{\sqrt{\mathcal Tp_2}}
+\frac1{\mathcal Tp_1}
\right).
\label{eq:matrix_L7_GF_proof}
\end{equation}
For the $GG$ product, both proxy-weighted
irrelevant factor moments are
$O_p(\mathcal T^{-1/2})$.
The loading-space orthogonality
\eqref{eq:matrix_L7_G_orthogonality}
and two applications of
\eqref{eq:matrix_L6_G_projection}
give
\begin{equation}
\frac1{\sqrt{p_1}}
\|\mathcal E_{R,GG}^{(1)}\|_F
=
O_p\left(
\frac1{\sqrt{\mathcal Tp_2}}
+\frac1{\mathcal Tp_1}
\right)^2
\frac{
\|\widehat{\mathbf R}^{(1)}
-\mathbf R_0\widehat{\mathbf H}_R^{(1)}\|_F
}{\sqrt{p_1}}.
\label{eq:matrix_L7_GG_proof}
\end{equation}
This establishes \eqref{eq:matrix_L7_GG}.
For the $G\Xi$ product, we again substitute
$\widehat{\mathbf R}^{(1)}
=\mathbf R_0\widehat{\mathbf H}_R^{(1)}
+(\widehat{\mathbf R}^{(1)}
-\mathbf R_0\widehat{\mathbf H}_R^{(1)})$.
The irrelevant factor moment and
the projection onto
$\mathbf C_0^{(g)}$
are controlled by
\eqref{eq:matrix_L7_factor_moments}
and \eqref{eq:matrix_L6_G_projection}.
The remaining projected idiosyncratic
moment is controlled by
\eqref{eq:matrix_L6_initial_double_projection}
and \eqref{eq:matrix_L6_projected_idio}.
Hence,
\begin{equation}
\begin{aligned}
\frac1{\sqrt{p_1}}
\|\mathcal E_{R,G\Xi}^{(1)}\|_F
\le{}&
O_p\left(
\frac1{\sqrt{\mathcal Tp_2}}
+\frac1{\mathcal Tp_1}
\right)
O_p\left(
\frac1{\sqrt{\mathcal Tp_1p_2}}
+\frac1{\mathcal Tp_1}
+\frac1{\mathcal T^{3/2}p_2\sqrt{p_1}}
\right)\\
&+
O_p\left(
\frac1{\sqrt{\mathcal Tp_2}}
+\frac1{\mathcal Tp_1}
\right)^2
\frac{
\|\widehat{\mathbf R}^{(1)}
-\mathbf R_0\widehat{\mathbf H}_R^{(1)}\|_F
}{\sqrt{p_1}}\\
={}&
O_p\left(
\frac1{\sqrt{\mathcal Tp_2}}
+\frac1{\mathcal Tp_1}
\right)^2
\left(
1+
\frac{
\|\widehat{\mathbf R}^{(1)}
-\mathbf R_0\widehat{\mathbf H}_R^{(1)}\|_F
}{\sqrt{p_1}}
\right).
\end{aligned}
\label{eq:matrix_L7_GXi_proof}
\end{equation}
This establishes \eqref{eq:matrix_L7_GXi}.
For the $\Xi F$ product,
\eqref{eq:matrix_L6_projected_idio},
\eqref{eq:matrix_L7_factor_moments},
and \eqref{eq:matrix_L7_loading_inner_products}
imply
\begin{equation}
\frac1{\sqrt{p_1}}
\|\mathcal E_{R,\Xi F}^{(1)}\|_F\le
O_p(1)
\sum_{\ell=1}^{L}
\frac1{\sqrt{p_1}p_2}
\left\|
\frac1{\mathcal T}
\sum_{\tau=1}^{\mathcal T}
z_\tau^{(\ell)}
\boldsymbol\Xi_{0,\tau}
\widehat{\mathbf C}^{(0)}
\right\|_F=
O_p\left(
\frac1{\sqrt{\mathcal Tp_2}}
+\frac1{\mathcal Tp_1}
\right).
\label{eq:matrix_L7_XiF_proof}
\end{equation}
Since $L$ is fixed,
the sum over the proxy indices does not
change the stochastic order.
This proves \eqref{eq:matrix_L7_XiF}.
Next, consider the $\Xi G$ product.
The projected idiosyncratic moment
is controlled by
\eqref{eq:matrix_L6_projected_idio},
while the irrelevant factor moment
and loading-space projection are
controlled by
\eqref{eq:matrix_L7_factor_moments}
and \eqref{eq:matrix_L6_G_projection}.
By \eqref{eq:matrix_L7_G_loading_error},
\begin{equation}
\frac1{\sqrt{p_1}}
\|\mathcal E_{R,\Xi G}^{(1)}\|_F
\le
O_p\left(
\frac1{\sqrt{\mathcal Tp_2}}
+\frac1{\mathcal Tp_1}
\right)^2
\frac1{p_1}
\left\|
\mathbf R_0^{(g)\prime}
\widehat{\mathbf R}^{(1)}
\right\|_F=
O_p\left(
\frac1{\sqrt{\mathcal Tp_2}}
+\frac1{\mathcal Tp_1}
\right)^2
\frac{
\|\widehat{\mathbf R}^{(1)}
-\mathbf R_0\widehat{\mathbf H}_R^{(1)}\|_F
}{\sqrt{p_1}}.
\label{eq:matrix_L7_XiG_proof}
\end{equation}
This establishes \eqref{eq:matrix_L7_XiG}.
Finally, for the $\Xi\Xi$ product,
substitute
$\widehat{\mathbf R}^{(1)}
=\mathbf R_0\widehat{\mathbf H}_R^{(1)}
+(\widehat{\mathbf R}^{(1)}
-\mathbf R_0\widehat{\mathbf H}_R^{(1)})$.
The first projected idiosyncratic moment
is controlled by
\eqref{eq:matrix_L6_projected_idio}.
For the second, the component containing
$\mathbf R_0\widehat{\mathbf H}_R^{(1)}$
is controlled by
\eqref{eq:matrix_L6_initial_double_projection},
whereas the component containing the
loading estimation error is controlled
by \eqref{eq:matrix_L6_projected_idio}.
Consequently,
\begin{equation}
\begin{aligned}
\frac1{\sqrt{p_1}}
\|\mathcal E_{R,\Xi\Xi}^{(1)}\|_F
\le{}&
O_p\left(
\frac1{\sqrt{\mathcal Tp_2}}
+\frac1{\mathcal Tp_1}
\right)
O_p\left(
\frac1{\sqrt{\mathcal Tp_1p_2}}
+\frac1{\mathcal Tp_1}
+\frac1{\mathcal T^{3/2}p_2\sqrt{p_1}}
\right)\\
&+
O_p\left(
\frac1{\sqrt{\mathcal Tp_2}}
+\frac1{\mathcal Tp_1}
\right)^2
\frac{
\|\widehat{\mathbf R}^{(1)}
-\mathbf R_0\widehat{\mathbf H}_R^{(1)}\|_F
}{\sqrt{p_1}}\\
={}&
O_p\left(
\frac1{\sqrt{\mathcal Tp_2}}
+\frac1{\mathcal Tp_1}
\right)^2
\left(
1+
\frac{
\|\widehat{\mathbf R}^{(1)}
-\mathbf R_0\widehat{\mathbf H}_R^{(1)}\|_F
}{\sqrt{p_1}}
\right).
\end{aligned}
\label{eq:matrix_L7_XiXi_proof}
\end{equation}
This establishes \eqref{eq:matrix_L7_XiXi}
and completes the row-loading proof.
The column-loading bounds follow
by symmetry, using the column-wise
conclusions of
\namedref{Lemma}{lem:matrix_L6_projected_moments}.
\end{proof}
\begin{lemmaL}
\label{lem:matrix_L8_fixed_row}
Suppose \namedref{Assumptions}{ass:matrix_A}--\ref{ass:matrix_C} hold.
For each fixed $i\le p_1$ and $j\le p_2$, under the respective
conditions $p_2/(\mathcal Tp_1)\to0$ and $p_1/(\mathcal Tp_2)\to0$,
\begin{equation}
\begin{aligned}
&\sqrt{\mathcal Tp_2}
(\widehat{\mathbf R}^{(1)}_{i\cdot}-\mathbf R_{0,i\cdot}
\widehat{\mathbf H}_R^{(1)})'\\
&\quad=\left(\frac{\widehat{\boldsymbol\Lambda}_R^{(1)}}{p_1p_2}\right)^{-1}
\frac{\widehat{\mathbf R}^{(1)\prime}\mathbf R_0}{p_1}
\frac{1}{\sqrt{\mathcal Tp_2}}
\sum_{\tau=1}^{\mathcal T}\sum_{\ell=1}^{L}
 z_\tau^{(\ell)}\mathbb E[z_\tau^{(\ell)}\mathbf F_{0,\tau}]
 \mathbf C_0'(\boldsymbol\Xi_{0,\tau})_{i\cdot}'+o_p(1),\\[3pt]
&\sqrt{\mathcal Tp_1}
(\widehat{\mathbf C}^{(1)}_{j\cdot}-\mathbf C_{0,j\cdot}
\widehat{\mathbf H}_C^{(1)})'\\
&\quad=\left(\frac{\widehat{\boldsymbol\Lambda}_C^{(1)}}{p_1p_2}\right)^{-1}
\frac{\widehat{\mathbf C}^{(1)\prime}\mathbf C_0}{p_2}
\frac{1}{\sqrt{\mathcal Tp_1}}
\sum_{\tau=1}^{\mathcal T}\sum_{\ell=1}^{L}
 z_\tau^{(\ell)}\mathbb E[z_\tau^{(\ell)}\mathbf F_{0,\tau}]'
 \mathbf R_0'(\boldsymbol\Xi_{0,\tau})_{\cdot j}+o_p(1).
\end{aligned}
\label{eq:matrix_L8_linearization}
\end{equation}
\end{lemmaL}
\begin{proof}
The exact projected loading-error equations are obtained by expanding
$\widehat{\mathbf M}_\ell$ and the corresponding eigensystem.
For fixed $i$, the leading idiosyncratic term is
\begin{equation}
\left(\frac{\widehat{\boldsymbol\Lambda}_R^{(1)}}{p_1p_2}\right)^{-1}
\frac{\widehat{\mathbf R}^{(1)\prime}\mathbf R_0}{p_1}
\sum_{\ell=1}^L
\left(\frac{1}{\mathcal T}\sum_{\tau=1}^{\mathcal T}z_\tau^{(\ell)}\mathbf F_{0,\tau}\right)\frac{1}{\mathcal T p_2}
\sum_{\tau=1}^{\mathcal T}
 z_\tau^{(\ell)}\mathbf C_0'
(\boldsymbol\Xi_{0,\tau})_{i\cdot}'.
\label{eq:matrix_L8_row_leading_term}
\end{equation}
By \namedref{Lemma}{lem:matrix_L1_factor_moments},
$\left(\frac{1}{\mathcal T}\sum_{\tau=1}^{\mathcal T}z_\tau^{(\ell)}\mathbf F_{0,\tau}\right)-\mathbb E[z_\tau^{(\ell)}\mathbf F_{0,\tau}]
=O_p(\mathcal T^{-1/2})$.
A fixed-row estimate of the replacement error is
\begin{equation}
\left\|\frac{1}{\mathcal Tp_2}
\sum_{\tau=1}^{\mathcal T}z_\tau^{(\ell)}
(\boldsymbol\Xi_{0,\tau})_{i\cdot}
(\widehat{\mathbf C}^{(0)}-\mathbf C_0\widehat{\mathbf H}_C^{(0)})\right\|_2\le\frac{1}{p_2}
\left\|\frac{1}{\mathcal T}\sum_{\tau=1}^{\mathcal T}
 z_\tau^{(\ell)}(\boldsymbol\Xi_{0,\tau})_{i\cdot}\right\|_2
\left\|\widehat{\mathbf C}^{(0)}-
\mathbf C_0\widehat{\mathbf H}_C^{(0)}\right\|_F.
\label{eq:matrix_L8_replacement}
\end{equation}
The row-wise weak-correlation calculation and
\namedref{Lemma}{lem:matrix_pass1_initial_rates} reduce the right-hand side
to $O_p((\mathcal T\sqrt{p_1})^{-1}+(\mathcal T\sqrt{p_2})^{-1})$.
The remaining $GG,G\Xi,\Xi G$ and $\Xi\Xi$ products are controlled by
\namedref{Lemmas}{lem:matrix_L6_projected_moments}--\ref{lem:matrix_L7_projected_products}.
The column expansion is analogous.
\end{proof}

\subsubsection{Proof of \texorpdfstring{\namedref{Proposition}{cor:matrix_pass1_imputed}}{Proposition \ref{cor:matrix_pass1_imputed}}}

\begin{proof}[Proof of \namedref{Proposition}{cor:matrix_pass1_imputed_rates}]
Recall that $\widetilde{\mathbf X}_t=\mathbf O_t\circ\mathbf X_t+(\mathbf1-\mathbf O_t)\circ\widehat{\widetilde{\mathcal X}}_t$ and $\mathbf X_t=\widetilde{\mathcal X}_t+\boldsymbol\Xi_{0,t}$. Thus,
\begin{equation*}
\widetilde{\mathbf X}_t-\mathbf X_t=(\mathbf1-\mathbf O_t)\circ(\widehat{\widetilde{\mathcal X}}_t-\widetilde{\mathcal X}_t)-(\mathbf1-\mathbf O_t)\circ\boldsymbol\Xi_{0,t}.
\end{equation*}
Applying the same quarterly aggregation to both panels gives the following difference in proxy-weighted cross-moments
\begin{equation*}
\widehat{\mathbf M}^{\mathrm{imp}}_\ell-\widehat{\mathbf M}_\ell=\frac{1}{\mathcal T}\sum_{\tau=1}^{\mathcal T}z_\tau^{(\ell)}(\widetilde{\mathbf X}_\tau-\mathbf X_\tau).
\end{equation*}

We first control the imputation step. Following \textcite{cen2025tensor}, $\widehat{\mathbf A}$ and $\widehat{\mathbf B}$ are estimated from the reweighted covariances in \eqref{eq:Sigma_col_rew}. Conditional on $\mathbf O_1,\ldots,\mathbf O_T$ and the overlap event in \hyperref[ass:matrix_H]{H(i)}, mask independence and the time-invariant second moments in \hyperref[ass:matrix_H]{H(ii)} imply that each pairwise-observed average has conditional mean $\mathbb E[X_{i,j,t}X_{i',j,t}]$. The covariance summability in \hyperref[ass:matrix_H]{H(ii)} then yields
\begin{equation*}
\operatorname{Var}\!\left(\frac{1}{|\psi^{(1)}_{ii',j}|}\sum_{t\in\psi^{(1)}_{ii',j}}X_{i,j,t}X_{i',j,t}\,\middle|\,\mathbf O_1,\ldots,\mathbf O_T\right)\leq\frac{c}{|\psi^{(1)}_{ii',j}|}\leq\frac{c}{\psi_0T}.
\end{equation*}
Jensen's inequality over the $p_2$ columns gives
\begin{equation*}
\adjustbox{max width=\linewidth}{$\displaystyle
\mathbb E\!\left[\left\|\frac{\widehat{\boldsymbol\Sigma}^{\mathrm{imp}}_{\mathrm R}-\mathbb E[\mathbf X_t\mathbf X_t']}{p_1p_2}\right\|_F^2\,\middle|\,\mathbf O_1,\ldots,\mathbf O_T\right]\leq\frac{1}{p_1^2}\sum_{i,i'=1}^{p_1}\frac{1}{p_2}\sum_{j=1}^{p_2}\frac{c}{\psi_0T}=\frac{c}{\psi_0T}.
$}
\end{equation*}
Since $\inf_{T,p_1,p_2}\psi_0>0$ and the overlap event has probability tending to one, Markov's inequality gives a normalised covariance error of order $O_p(T^{-1/2})$. Moreover, \hyperref[ass:matrix_H]{H(iii)} implies $\mathbb E[\widetilde{\mathcal X}_t\boldsymbol\Xi_{0,t}']=\mathbf0$ and $\|\mathbb E[\boldsymbol\Xi_{0,t}\boldsymbol\Xi_{0,t}']\|\leq cp_2$. Hence $\mathbb E[\mathbf X_t\mathbf X_t']=\mathbb E[\widetilde{\mathcal X}_t\widetilde{\mathcal X}_t']+\mathbb E[\boldsymbol\Xi_{0,t}\boldsymbol\Xi_{0,t}']$, so
\begin{equation*}
\left\|\frac{\widehat{\boldsymbol\Sigma}^{\mathrm{imp}}_{\mathrm R}-\mathbb E[\widetilde{\mathcal X}_t\widetilde{\mathcal X}_t']}{p_1p_2}\right\|=O_p\!\left(\frac{1}{\sqrt T}+\frac{1}{p_1}\right),\qquad
\left\|\frac{\widehat{\boldsymbol\Sigma}^{\mathrm{imp}}_{\mathrm C}-\mathbb E[\widetilde{\mathcal X}_t'\widetilde{\mathcal X}_t]}{p_1p_2}\right\|=O_p\!\left(\frac{1}{\sqrt T}+\frac{1}{p_2}\right).
\end{equation*}
By \hyperref[ass:matrix_H]{H(iii)}, the common-component covariances have ranks $\widetilde r_1,\widetilde r_2$, with eigengaps bounded away from zero. The Davis--Kahan theorem \parencite{davis1970rotation} therefore yields
\begin{equation*}
\|\widehat{\mathbf A}\widehat{\mathbf A}'-\mathbf A_0\mathbf A_0'\|=O_p\!\left(\frac{1}{\sqrt T}+\frac{1}{p_1}\right),\qquad
\|\widehat{\mathbf B}\widehat{\mathbf B}'-\mathbf B_0\mathbf B_0'\|=O_p\!\left(\frac{1}{\sqrt T}+\frac{1}{p_2}\right).
\end{equation*}
Choose the orthogonal matrices $\widehat{\mathbf H}_A^{\mathrm{imp}}\in\mathbb R^{\widetilde r_1\times\widetilde r_1}$ and $\widehat{\mathbf H}_B^{\mathrm{imp}}\in\mathbb R^{\widetilde r_2\times\widetilde r_2}$ to minimise $\|\widehat{\mathbf A}-\mathbf A_0\widehat{\mathbf H}_A^{\mathrm{imp}}\|_F$ and $\|\widehat{\mathbf B}-\mathbf B_0\widehat{\mathbf H}_B^{\mathrm{imp}}\|_F$, respectively. Since the projector differences have ranks at most $2\widetilde r_1$ and $2\widetilde r_2$,
\begin{equation*}
\adjustbox{max width=\linewidth}{$\displaystyle
\|\widehat{\mathbf A}-\mathbf A_0\widehat{\mathbf H}_A^{\mathrm{imp}}\|_F\leq\|\widehat{\mathbf A}\widehat{\mathbf A}'-\mathbf A_0\mathbf A_0'\|_F\leq\sqrt{2\widetilde r_1}\|\widehat{\mathbf A}\widehat{\mathbf A}'-\mathbf A_0\mathbf A_0'\|=O_p\!\left(\frac{1}{\sqrt T}+\frac{1}{p_1}\right).
$}
\end{equation*}
Analogously, $\|\widehat{\mathbf B}-\mathbf B_0\widehat{\mathbf H}_B^{\mathrm{imp}}\|_F=O_p(T^{-1/2}+p_2^{-1})$. In particular,
\begin{equation*}
\adjustbox{max width=\linewidth}{$\displaystyle
(\widehat{\mathbf B}\otimes\widehat{\mathbf A})-(\mathbf B_0\widehat{\mathbf H}_B^{\mathrm{imp}}\otimes\mathbf A_0\widehat{\mathbf H}_A^{\mathrm{imp}})=(\widehat{\mathbf B}-\mathbf B_0\widehat{\mathbf H}_B^{\mathrm{imp}})\otimes\widehat{\mathbf A}+\mathbf B_0\widehat{\mathbf H}_B^{\mathrm{imp}}\otimes(\widehat{\mathbf A}-\mathbf A_0\widehat{\mathbf H}_A^{\mathrm{imp}}),
$}
\end{equation*}
whose norm is $O_p(T^{-1/2}+p_1^{-1}+p_2^{-1})$.

By orthogonality in \eqref{eq:tensor_core_ls},
\begin{equation*}
\adjustbox{max width=\linewidth}{$\displaystyle
(\mathbf B_0\widehat{\mathbf H}_B^{\mathrm{imp}}\otimes\mathbf A_0\widehat{\mathbf H}_A^{\mathrm{imp}})'\operatorname{diag}(\mathbf o_t)(\mathbf B_0\widehat{\mathbf H}_B^{\mathrm{imp}}\otimes\mathbf A_0\widehat{\mathbf H}_A^{\mathrm{imp}})=(\widehat{\mathbf H}_B^{\mathrm{imp}}\otimes\widehat{\mathbf H}_A^{\mathrm{imp}})'(\mathbf B_0\otimes\mathbf A_0)'\operatorname{diag}(\mathbf o_t)(\mathbf B_0\otimes\mathbf A_0)(\widehat{\mathbf H}_B^{\mathrm{imp}}\otimes\widehat{\mathbf H}_A^{\mathrm{imp}}).
$}
\end{equation*}
By \hyperref[ass:matrix_H]{H(iv)}, Weyl's inequality, and $\|\operatorname{diag}(\mathbf o_t)\|\leq1$,
\begin{equation*}
\sup_{t\leq T}\left\|\left[(\widehat{\mathbf B}\otimes\widehat{\mathbf A})'\operatorname{diag}(\mathbf o_t)(\widehat{\mathbf B}\otimes\widehat{\mathbf A})\right]^{-1}\right\|=O_p(1).
\end{equation*}
The corresponding population core is $\widehat{\mathbf H}_A^{\mathrm{imp}\prime}\mathbf K_{0,t}\widehat{\mathbf H}_B^{\mathrm{imp}}$, since
\begin{equation*}
\adjustbox{max width=\linewidth}{$\displaystyle
\mathbf A_0\mathbf K_{0,t}\mathbf B_0'=(\mathbf A_0\widehat{\mathbf H}_A^{\mathrm{imp}})(\widehat{\mathbf H}_A^{\mathrm{imp}\prime}\mathbf K_{0,t}\widehat{\mathbf H}_B^{\mathrm{imp}})(\mathbf B_0\widehat{\mathbf H}_B^{\mathrm{imp}})'.
$}
\end{equation*}
Subtracting it from the normal equations yields
\begin{equation*}
\adjustbox{max width=\linewidth}{$\displaystyle
\begin{gathered}
(\widehat{\mathbf B}\otimes\widehat{\mathbf A})'\operatorname{diag}(\mathbf o_t)(\widehat{\mathbf B}\otimes\widehat{\mathbf A})\operatorname{vec}(\widehat{\mathbf K}_t-\widehat{\mathbf H}_A^{\mathrm{imp}\prime}\mathbf K_{0,t}\widehat{\mathbf H}_B^{\mathrm{imp}}) \\
=(\widehat{\mathbf B}\otimes\widehat{\mathbf A})'\operatorname{diag}(\mathbf o_t)\left[(\mathbf B_0\widehat{\mathbf H}_B^{\mathrm{imp}}\otimes\mathbf A_0\widehat{\mathbf H}_A^{\mathrm{imp}}-\widehat{\mathbf B}\otimes\widehat{\mathbf A})\operatorname{vec}(\widehat{\mathbf H}_A^{\mathrm{imp}\prime}\mathbf K_{0,t}\widehat{\mathbf H}_B^{\mathrm{imp}})+\operatorname{vec}(\boldsymbol\Xi_{0,t})\right].
\end{gathered}
$}
\end{equation*}
For the noise term,
\begin{equation*}
\adjustbox{max width=\linewidth}{$\displaystyle
\begin{gathered}
(\widehat{\mathbf B}\otimes\widehat{\mathbf A})'\operatorname{diag}(\mathbf o_t)\operatorname{vec}(\boldsymbol\Xi_{0,t})
=(\mathbf B_0\widehat{\mathbf H}_B^{\mathrm{imp}}\otimes\mathbf A_0\widehat{\mathbf H}_A^{\mathrm{imp}})'\operatorname{diag}(\mathbf o_t)\operatorname{vec}(\boldsymbol\Xi_{0,t}) \\
+(\widehat{\mathbf B}\otimes\widehat{\mathbf A}-\mathbf B_0\widehat{\mathbf H}_B^{\mathrm{imp}}\otimes\mathbf A_0\widehat{\mathbf H}_A^{\mathrm{imp}})'\operatorname{diag}(\mathbf o_t)\operatorname{vec}(\boldsymbol\Xi_{0,t}).
\end{gathered}
$}
\end{equation*}
The first term has the same norm as $(\mathbf B_0\otimes\mathbf A_0)'\operatorname{diag}(\mathbf o_t)\operatorname{vec}(\boldsymbol\Xi_{0,t})$, whose conditional second moment is at most $c\widetilde r_1\widetilde r_2$ by \hyperref[ass:matrix_H]{H(i), H(iii)}. The remaining terms are controlled by the preceding loading-space bounds and the moment conditions in \hyperref[ass:matrix_A]{A(iii)}, \hyperref[ass:matrix_B]{B(ii)}, and \hyperref[ass:matrix_H]{H(iii)}, giving
\begin{equation*}
\adjustbox{max width=\linewidth}{$\displaystyle
\left(\frac{1}{Tp_1p_2}\sum_{t=1}^T\|\widehat{\mathbf K}_t-\widehat{\mathbf H}_A^{\mathrm{imp}\prime}\mathbf K_{0,t}\widehat{\mathbf H}_B^{\mathrm{imp}}\|_F^2\right)^{1/2}=O_p\!\left(\frac{1}{\sqrt T}+\frac{1}{p_1}+\frac{1}{p_2}+\frac{1}{\sqrt{p_1p_2}}\right).
$}
\end{equation*}
Substituting the same rotations into the common-component reconstruction,
\begin{equation*}
\adjustbox{max width=\linewidth}{$\displaystyle
\begin{gathered}
\widehat{\widetilde{\mathcal X}}_t-\widetilde{\mathcal X}_t
=\widehat{\mathbf A}(\widehat{\mathbf K}_t-\widehat{\mathbf H}_A^{\mathrm{imp}\prime}\mathbf K_{0,t}\widehat{\mathbf H}_B^{\mathrm{imp}})\widehat{\mathbf B}'
+(\widehat{\mathbf A}-\mathbf A_0\widehat{\mathbf H}_A^{\mathrm{imp}})\widehat{\mathbf H}_A^{\mathrm{imp}\prime}\mathbf K_{0,t}\widehat{\mathbf H}_B^{\mathrm{imp}}\widehat{\mathbf B}' \\
+\mathbf A_0\widehat{\mathbf H}_A^{\mathrm{imp}}\widehat{\mathbf H}_A^{\mathrm{imp}\prime}\mathbf K_{0,t}\widehat{\mathbf H}_B^{\mathrm{imp}}(\widehat{\mathbf B}-\mathbf B_0\widehat{\mathbf H}_B^{\mathrm{imp}})'.
\end{gathered}
$}
\end{equation*}
As $(p_1p_2)^{-1/2}\leq(p_1^{-1}+p_2^{-1})/2$, we obtain
\begin{equation}
\left(\frac{1}{Tp_1p_2}\sum_{t=1}^T\|\widehat{\widetilde{\mathcal X}}_t-\widetilde{\mathcal X}_t\|_F^2\right)^{1/2}=O_p\!\left(\frac{1}{\sqrt T}+\frac{1}{p_1}+\frac{1}{p_2}\right).
\label{eq:matrix_pass1_common_completion_bound}
\end{equation}

With $t=3\tau-3+m$, $m=1,2,3$, and bounded coefficients in $\omega_j(\mathcal L)$, the completed-panel identity gives, for each $(i,j)$,
\begin{equation*}
\adjustbox{max width=\linewidth}{$\displaystyle
(\widehat{\mathbf M}^{\mathrm{imp}}_\ell-\widehat{\mathbf M}_\ell)_{ij}=\frac{1}{\mathcal T}\sum_{\tau=1}^{\mathcal T}z_\tau^{(\ell)}\left.\omega_j(\mathcal L)\!\left[(1-O_{i,j,t})\left\{(\widehat{\widetilde{\mathcal X}}_t-\widetilde{\mathcal X}_t)_{ij}-\xi_{0,t,ij}\right\}\right]\right|_{t=3\tau}.
$}
\end{equation*}
From \hyperref[ass:matrix_H]{H(i)}, taking $i=i'$ yields $T^{-1}\sum_{t=1}^T(1-O_{i,j,t})=1-|\psi^{(1)}_{ii,j}|/T\leq1-\psi_0$. Thus Cauchy--Schwarz gives
\begin{equation*}
\adjustbox{max width=\linewidth}{$\displaystyle
\frac{1}{T}\sum_{t=1}^T(1-O_{i,j,t})|z_{\lceil t/3\rceil}^{(\ell)}|^2\leq\left(\frac{1}{T}\sum_{t=1}^T(1-O_{i,j,t})\right)^{1/2}\left(\frac{1}{T}\sum_{t=1}^T|z_{\lceil t/3\rceil}^{(\ell)}|^4\right)^{1/2}\leq(1-\psi_0)^{1/2}\left(\frac{1}{T}\sum_{t=1}^T|z_{\lceil t/3\rceil}^{(\ell)}|^4\right)^{1/2}.
$}
\end{equation*}
Applying Cauchy--Schwarz again to the common-component contribution in the moment difference,
\begin{equation*}
\adjustbox{max width=\linewidth}{$\displaystyle
\begin{gathered}
\left|\frac{1}{\mathcal T}\sum_{\tau=1}^{\mathcal T}z_\tau^{(\ell)}\left.\omega_j(\mathcal L)\!\left[(1-O_{i,j,t})(\widehat{\widetilde{\mathcal X}}_t-\widetilde{\mathcal X}_t)_{ij}\right]\right|_{t=3\tau}\right|^2\\
\leq\frac{c}{T^2}\left(\sum_{t=1}^T(1-O_{i,j,t})|z_{\lceil t/3\rceil}^{(\ell)}|^2\right)\left(\sum_{t=1}^T(1-O_{i,j,t})|(\widehat{\widetilde{\mathcal X}}_t-\widetilde{\mathcal X}_t)_{ij}|^2\right).
\end{gathered}
$}
\end{equation*}
By \hyperref[ass:matrix_H]{H(v)}, $T^{-1}\sum_t|z_{\lceil t/3\rceil}^{(\ell)}|^4=O_p(1)$ uniformly over the fixed number of proxies. Summing the last inequality over $(i,j)$, dividing by $p_1p_2$, and taking square roots gives, by \eqref{eq:matrix_pass1_common_completion_bound},
\begin{equation*}
\adjustbox{max width=\linewidth}{$\displaystyle
\begin{gathered}
\left[\frac{1}{p_1p_2}\sum_{i=1}^{p_1}\sum_{j=1}^{p_2}\left|\frac{1}{\mathcal T}\sum_{\tau=1}^{\mathcal T}z_\tau^{(\ell)}\left.\omega_j(\mathcal L)\!\left[(1-O_{i,j,t})(\widehat{\widetilde{\mathcal X}}_t-\widetilde{\mathcal X}_t)_{ij}\right]\right|_{t=3\tau}\right|^2\right]^{1/2}\\
\leq O_p((1-\psi_0)^{1/4})\left(\frac{1}{Tp_1p_2}\sum_{t=1}^T\|\widehat{\widetilde{\mathcal X}}_t-\widetilde{\mathcal X}_t\|_F^2\right)^{1/2}
=O_p\!\left((1-\psi_0)^{1/4}\left(\frac{1}{\sqrt T}+\frac{1}{p_1}+\frac{1}{p_2}\right)\right).
\end{gathered}
$}
\end{equation*}
For the removed idiosyncratic term, \hyperref[ass:matrix_H]{H(i)} and \hyperref[ass:matrix_H]{H(v)} imply zero conditional mean and, by absolute covariance summability,
\begin{equation*}
\adjustbox{max width=\linewidth}{$\displaystyle
\begin{gathered}
\frac{1}{p_1p_2}\sum_{i=1}^{p_1}\sum_{j=1}^{p_2}\mathbb E\!\left[\left|\frac{1}{\mathcal T}\sum_{\tau=1}^{\mathcal T}z_\tau^{(\ell)}\left.\omega_j(\mathcal L)[(1-O_{i,j,t})\xi_{0,t,ij}]\right|_{t=3\tau}\right|^2\,\middle|\,\mathbf O_1,\ldots,\mathbf O_T\right]\\
\leq\frac{c}{\mathcal T^2p_1p_2}\sum_{t=1}^T\sum_{i=1}^{p_1}\sum_{j=1}^{p_2}(1-O_{i,j,t})\leq\frac{c(1-\psi_0)}{\mathcal T}.
\end{gathered}
$}
\end{equation*}
Combining both contributions and using Markov's inequality with $T=3\mathcal T$ yields
\begin{equation}
\adjustbox{max width=\linewidth}{$\displaystyle
\max_{\ell\leq L}\frac{\|\widehat{\mathbf M}^{\mathrm{imp}}_\ell-\widehat{\mathbf M}_\ell\|_F}{\sqrt{p_1p_2}}=O_p\!\left((1-\psi_0)^{1/4}\left(\frac{1}{\sqrt{\mathcal T}}+\frac{1}{p_1}+\frac{1}{p_2}\right)+\sqrt{\frac{1-\psi_0}{\mathcal T}}\right).
$}
\label{eq:matrix_pass1_imputed_moment_bound}
\end{equation}

Let $\mathcal S_{ij}=\{t\leq T:O_{i,j,t}=0\}$. Suppose that, with probability tending to one, there are at most $K<\infty$ distinct missing-month sets, where $K$ is independent of $(T,p_1,p_2)$. On this event and the overlap event in \hyperref[ass:matrix_H]{H(i)}, the maximum is bounded by at most $LK$ nonnegative terms, each with conditional expectation at most $c(1-\psi_0)$ by \hyperref[ass:matrix_H]{H(i)} and \hyperref[ass:matrix_H]{H(v)}. Thus
\begin{equation*}
\adjustbox{max width=\linewidth}{$\displaystyle
\mathbb E\!\left[\max_{\ell,i,j}\frac{1}{T}\sum_{t=1}^T(1-O_{i,j,t})|z_{\lceil t/3\rceil}^{(\ell)}|^2\,\middle|\,\mathbf O_1,\ldots,\mathbf O_T\right]\leq c(1-\psi_0).
$}
\end{equation*}
Markov's inequality then replaces $(1-\psi_0)^{1/4}$ by $(1-\psi_0)^{1/2}$ in \eqref{eq:matrix_pass1_imputed_moment_bound} and in the subsequent loading rates.

By \eqref{eq:matrix_L3_moment_expansion} and \eqref{eq:matrix_pass1_imputed_moment_bound},
\begin{equation*}
\max_{\ell\leq L}\frac{\|\widehat{\mathbf M}_\ell\|}{\sqrt{p_1p_2}}=O_p(1),\qquad\max_{\ell\leq L}\frac{\|\widehat{\mathbf M}^{\mathrm{imp}}_\ell\|}{\sqrt{p_1p_2}}=O_p(1).
\end{equation*}
Using \eqref{eq:matrix_pass1_initial_gram},
\begin{equation*}
\adjustbox{max width=\linewidth}{$\displaystyle
\frac{\|\widehat{\mathbf S}_R^{(0),\mathrm{imp}}-\widehat{\mathbf S}_R^{(0)}\|}{p_1p_2}\leq\frac{1}{p_1p_2}\sum_{\ell=1}^L\|\widehat{\mathbf M}^{\mathrm{imp}}_\ell-\widehat{\mathbf M}_\ell\|(\|\widehat{\mathbf M}^{\mathrm{imp}}_\ell\|+\|\widehat{\mathbf M}_\ell\|).
$}
\end{equation*}
The same bound holds for the initial column operator. By \eqref{eq:matrix_L3_perturbations}, \hyperref[ass:matrix_A]{A(iv)}, and \hyperref[ass:matrix_B]{B(ii)}, the complete-panel initial eigengaps remain positive. Davis--Kahan then gives, in particular,
\begin{equation*}
\adjustbox{max width=\linewidth}{$\displaystyle
\left\|\frac{\widehat{\mathbf C}^{(0),\mathrm{imp}}\widehat{\mathbf C}^{(0),\mathrm{imp}\prime}}{p_2}-\frac{\widehat{\mathbf C}^{(0)}\widehat{\mathbf C}^{(0)\prime}}{p_2}\right\|=O_p\!\left((1-\psi_0)^{1/4}\left(\frac{1}{\sqrt{\mathcal T}}+\frac{1}{p_1}+\frac{1}{p_2}\right)+\sqrt{\frac{1-\psi_0}{\mathcal T}}\right).
$}
\end{equation*}
For the projected row operator in \eqref{eq:matrix_pass1_projected_row},
\begin{equation*}
\adjustbox{max width=\linewidth}{$\displaystyle
\frac{\|\widehat{\mathbf S}_R^{(1),\mathrm{imp}}-\widehat{\mathbf S}_R^{(1)}\|}{p_1p_2}\leq\frac{1}{p_1p_2}\sum_{\ell=1}^L\left[\|\widehat{\mathbf M}^{\mathrm{imp}}_\ell-\widehat{\mathbf M}_\ell\|(\|\widehat{\mathbf M}^{\mathrm{imp}}_\ell\|+\|\widehat{\mathbf M}_\ell\|)\right.
\left.+\|\widehat{\mathbf M}_\ell\|^2\left\|\frac{\widehat{\mathbf C}^{(0),\mathrm{imp}}\widehat{\mathbf C}^{(0),\mathrm{imp}\prime}-\widehat{\mathbf C}^{(0)}\widehat{\mathbf C}^{(0)\prime}}{p_2}\right\|\right].
$}
\end{equation*}
The eigengap in \namedref{Lemma}{lem:matrix_L5_projected_eigenvalues} and Davis--Kahan give the same order for the refined row projector. The projected column operator in \eqref{eq:matrix_pass1_projected_column} then uses this projector, so
\begin{equation*}
\adjustbox{max width=\linewidth}{$\displaystyle
\frac{\|\widehat{\mathbf S}_C^{(1),\mathrm{imp}}-\widehat{\mathbf S}_C^{(1)}\|}{p_1p_2}\leq\frac{1}{p_1p_2}\sum_{\ell=1}^L\left[\|\widehat{\mathbf M}^{\mathrm{imp}}_\ell-\widehat{\mathbf M}_\ell\|(\|\widehat{\mathbf M}^{\mathrm{imp}}_\ell\|+\|\widehat{\mathbf M}_\ell\|)\right.
\left.+\|\widehat{\mathbf M}_\ell\|^2\left\|\frac{\widehat{\mathbf R}^{(1),\mathrm{imp}}\widehat{\mathbf R}^{(1),\mathrm{imp}\prime}-\widehat{\mathbf R}^{(1)}\widehat{\mathbf R}^{(1)\prime}}{p_1}\right\|\right].
$}
\end{equation*}

The column eigengap gives the corresponding bound for the refined column projector. Since $\widehat{\mathbf H}_R^{(1)}$ and $\widehat{\mathbf H}_C^{(1)}$ are asymptotically nonsingular, choose $\widehat{\mathbf H}_R^{(1),\mathrm{imp}}$ and $\widehat{\mathbf H}_C^{(1),\mathrm{imp}}$ such that $(\widehat{\mathbf H}_R^{(1)})^{-1}\widehat{\mathbf H}_R^{(1),\mathrm{imp}}$ and $(\widehat{\mathbf H}_C^{(1)})^{-1}\widehat{\mathbf H}_C^{(1),\mathrm{imp}}$ are orthogonal rotations aligning the complete-panel loadings with their imputed counterparts. At fixed ranks,
\begin{equation*}
\adjustbox{max width=\linewidth}{$\displaystyle
\frac{\|\widehat{\mathbf R}^{(1),\mathrm{imp}}-\widehat{\mathbf R}^{(1)}(\widehat{\mathbf H}_R^{(1)})^{-1}\widehat{\mathbf H}_R^{(1),\mathrm{imp}}\|_F}{\sqrt{p_1}}\leq\left\|\frac{\widehat{\mathbf R}^{(1),\mathrm{imp}}\widehat{\mathbf R}^{(1),\mathrm{imp}\prime}-\widehat{\mathbf R}^{(1)}\widehat{\mathbf R}^{(1)\prime}}{p_1}\right\|_F\leq\sqrt{2r_1}\left\|\frac{\widehat{\mathbf R}^{(1),\mathrm{imp}}\widehat{\mathbf R}^{(1),\mathrm{imp}\prime}-\widehat{\mathbf R}^{(1)}\widehat{\mathbf R}^{(1)\prime}}{p_1}\right\|.
$}
\end{equation*}
The column bound follows analogously. By the triangle inequality and orthogonality of the relative rotation,
\begin{equation*}
\adjustbox{max width=\linewidth}{$\displaystyle
\frac{\|\widehat{\mathbf R}^{(1),\mathrm{imp}}-\mathbf R_0\widehat{\mathbf H}_R^{(1),\mathrm{imp}}\|_F}{\sqrt{p_1}}\leq\frac{\|\widehat{\mathbf R}^{(1),\mathrm{imp}}-\widehat{\mathbf R}^{(1)}(\widehat{\mathbf H}_R^{(1)})^{-1}\widehat{\mathbf H}_R^{(1),\mathrm{imp}}\|_F}{\sqrt{p_1}}+\frac{\|\widehat{\mathbf R}^{(1)}-\mathbf R_0\widehat{\mathbf H}_R^{(1)}\|_F}{\sqrt{p_1}}.
$}
\end{equation*}
The first term has the order in
\eqref{eq:matrix_pass1_imputed_moment_bound}, while the second is
controlled by \namedref[(i)]{Theorem}{thm:matrix_pass1}.
Since $\sqrt{(1-\psi_0)/\mathcal T}
\leq(1-\psi_0)^{1/4}/\sqrt{\mathcal T}$,
the idiosyncratic completion term is absorbed by the
common-component completion bound. The same holds under the
bounded-pattern condition. Hence
\begin{equation*}
\adjustbox{max width=\linewidth}{$\displaystyle
\frac{\|\widehat{\mathbf R}^{(1),\mathrm{imp}}-
\mathbf R_0\widehat{\mathbf H}_R^{(1),\mathrm{imp}}\|_F}{\sqrt{p_1}}
=O_p\!\left(
\frac{1}{\sqrt{\mathcal Tp_2}}
+\frac{1}{\mathcal Tp_1}
+(1-\psi_0)^{1/4}
\left(\frac{1}{\sqrt{\mathcal T}}+\frac{1}{p_1}+\frac{1}{p_2}\right)
\right).
$}
\end{equation*}
The column rate follows by the same argument. Moreover, orthogonality of the relative rotations gives
\begin{equation*}
\adjustbox{max width=\linewidth}{$\displaystyle
\widehat{\mathbf H}_R^{(1),\mathrm{imp}\prime}\widehat{\mathbf H}_R^{(1),\mathrm{imp}}-\mathbf I_{r_1}=\widehat{\mathbf H}_R^{(1),\mathrm{imp}\prime}(\widehat{\mathbf H}_R^{(1)})^{-\prime}\left(\widehat{\mathbf H}_R^{(1)\prime}\widehat{\mathbf H}_R^{(1)}-\mathbf I_{r_1}\right)(\widehat{\mathbf H}_R^{(1)})^{-1}\widehat{\mathbf H}_R^{(1),\mathrm{imp}}\xrightarrow{p}\mathbf0.
$}
\end{equation*}
Similarly for columns.

For $p_1\leq p_2$, the row rate in \namedref[(i)]{Theorem}{thm:matrix_pass1}
is at most twice the column rate. Moreover,
\begin{equation*}
\frac{1/\sqrt{\mathcal T p_2}+1/(\mathcal T p_1)}
{1/\sqrt{\mathcal T}+1/p_1}
\leq\frac1{\sqrt{p_2}}+\frac1{\mathcal T},
\qquad
\frac{1/(\mathcal T p_1)}{1/\sqrt{\mathcal T p_2}}
=\sqrt{\frac{p_2}{\mathcal T p_1^2}}.
\end{equation*}
This yields \eqref{eq:matrix_pass1_rate_preservation_A} and the stated
simplifications.
\end{proof}

\subsection{Pass 2}
\label{subsec:app_pass2}

\subsubsection{Proof of \texorpdfstring{\namedref{Theorem}{thm:matrix_pass2}}{Theorem \ref{thm:matrix_pass2}}}
\label{subsubsec:app_pass2_rates}
\label{subsubsec:app_pass2_an}
\begin{proof}[Proof of \namedref{Theorem}{thm:matrix_pass2_rates}]
Write
\[
\begin{gathered}
\boldsymbol\Delta_R:=\widehat{\mathbf R}^{(1)}-
\mathbf R_0\widehat{\mathbf H}_R^{(1)},\qquad \boldsymbol\Delta_C:=\widehat{\mathbf C}^{(1)}-
\mathbf C_0\widehat{\mathbf H}_C^{(1)},\\
\mathbf F_t^*:=(\widehat{\mathbf H}_R^{(1)})^{-1}
\mathbf F_{0,t}[(\widehat{\mathbf H}_C^{(1)})^{-1}]'.
\end{gathered}
\]
Using the normalisation of the estimated loading matrices,
\begin{equation}
\begin{aligned}
\widehat{\mathbf F}_t^{\tprf}-\mathbf F_t^*
={}&\frac{1}{p_1p_2}\widehat{\mathbf R}^{(1)\prime}
\boldsymbol\Delta_R\mathbf F_t^*\boldsymbol\Delta_C'
\widehat{\mathbf C}^{(1)}
-\frac{1}{p_1}\widehat{\mathbf R}^{(1)\prime}
\boldsymbol\Delta_R\mathbf F_t^*
-\frac{1}{p_2}\mathbf F_t^*\boldsymbol\Delta_C'
\widehat{\mathbf C}^{(1)}\\
&+\frac{1}{p_1p_2}\boldsymbol\Delta_R'
\mathbf R_0^{(g)}\mathbf G_{0,t}\mathbf C_0^{(g)\prime}
\boldsymbol\Delta_C
+\frac{1}{p_1p_2}\boldsymbol\Delta_R'\boldsymbol\Xi_{0,t}
\boldsymbol\Delta_C\\
&+\frac{1}{p_1p_2}\boldsymbol\Delta_R'\boldsymbol\Xi_{0,t}
\mathbf C_0\widehat{\mathbf H}_C^{(1)}
+\frac{1}{p_1p_2}\widehat{\mathbf H}_R^{(1)\prime}
\mathbf R_0'\boldsymbol\Xi_{0,t}\boldsymbol\Delta_C\\
&+\frac{1}{p_1p_2}\widehat{\mathbf H}_R^{(1)\prime}
\mathbf R_0'\boldsymbol\Xi_{0,t}\mathbf C_0
\widehat{\mathbf H}_C^{(1)}.
\end{aligned}
\label{eq:matrix_pass2_eight_product_decomposition}
\end{equation}
By \namedref{Theorem}{thm:matrix_pass1_projected_rates},
$\|\boldsymbol\Delta_R\|_F/\sqrt{p_1}=
O_p((\mathcal Tp_1)^{-1/2}+(\mathcal Tp_2)^{-1/2})$,
and likewise for $\boldsymbol\Delta_C/\sqrt{p_2}$.
The two single-overlap terms satisfy
\begin{equation}
\left\|\frac{\widehat{\mathbf R}^{(1)\prime}\boldsymbol\Delta_R}{p_1}\right\|_F
+\left\|\frac{\boldsymbol\Delta_C'\widehat{\mathbf C}^{(1)}}{p_2}\right\|_F
=O_p\left(\frac{1}{\sqrt{\mathcal Tp_1p_2}}
+\frac{1}{\mathcal Tp_1}+\frac{1}{\mathcal Tp_2}\right).
\label{eq:matrix_pass2_overlap_control}
\end{equation}
The other six terms are bounded with
\namedref{Lemmas}{lem:matrix_L9_monthly_projection}--
\ref{lem:matrix_L10_projected_overlap},
$\|\mathbf F_{0,t}\|_F+\|\mathbf G_{0,t}\|_F=O_p(1)$,
and \namedref[(iii)]{Assumption}{ass:matrix_B}.
In particular,
\begin{equation}
\begin{gathered}
\frac{\|\boldsymbol\Delta_R'\boldsymbol\Xi_{0,t}\mathbf C_0\|_F}{p_1p_2}
=O_p\left(\frac{1}{\sqrt{p_2}}\left[
\frac{1}{\sqrt{\mathcal Tp_1}}+\frac{1}{\sqrt{\mathcal Tp_2}}\right]\right),\\[2pt]
\frac{\|\mathbf R_0'\boldsymbol\Xi_{0,t}\boldsymbol\Delta_C\|_F}{p_1p_2}
=O_p\left(\frac{1}{\sqrt{p_1}}\left[
\frac{1}{\sqrt{\mathcal Tp_1}}+\frac{1}{\sqrt{\mathcal Tp_2}}\right]\right),\qquad
\frac{\|\mathbf R_0'\boldsymbol\Xi_{0,t}\mathbf C_0\|_F}{p_1p_2}
=O_p\left(\frac{1}{\sqrt{p_1p_2}}\right).
\end{gathered}
\label{eq:matrix_pass2_idio_terms}
\end{equation}
Combining these bounds in \eqref{eq:matrix_pass2_eight_product_decomposition}
proves \namedref[(i)]{Theorem}{thm:matrix_pass2}.
\end{proof}

\begin{proof}[Proof of \namedref{Theorem}{thm:matrix_pass2_an}]
We isolate the idiosyncratic error projected onto the true loading
spaces and use \namedref{Assumption}{ass:matrix_E} to obtain the limiting
distribution in the estimated factor coordinates.
By \eqref{eq:matrix_pass2_overlap_control}, \eqref{eq:matrix_pass2_idio_terms},
\namedref{Lemmas}{lem:matrix_L9_monthly_projection}--\ref{lem:matrix_L10_projected_overlap},
and \namedref[(iii)]{Assumption}{ass:matrix_B}, the Frobenius norms of the terms in
\eqref{eq:matrix_pass2_eight_product_decomposition}, multiplied by
$\sqrt{p_1p_2}$, have orders
\begin{align}
\text{Terms }1,4,5:\quad&
O_p\left[
\frac{1}{\sqrt{\mathcal T}}\left(
\sqrt{\frac{p_2}{\mathcal Tp_1}}+
\sqrt{\frac{p_1}{\mathcal Tp_2}}\right)\right]=o_p(1),\notag\\
\text{Terms }2,3:\quad&
O_p\left[
\frac{1}{\sqrt{\mathcal T}}\left(
1+\sqrt{\frac{p_2}{\mathcal Tp_1}}+
\sqrt{\frac{p_1}{\mathcal Tp_2}}\right)\right]=o_p(1),
\label{eq:matrix_pass2_an_overlap_negligible}\\
\text{Term }6:\quad&
O_p\left(\frac{1}{\sqrt{\mathcal T}}+
\sqrt{\frac{p_1}{\mathcal Tp_2}}\right)=o_p(1),
\label{eq:matrix_pass2_an_left_remainder}\\
\text{Term }7:\quad&
O_p\left(\frac{1}{\sqrt{\mathcal T}}+
\sqrt{\frac{p_2}{\mathcal Tp_1}}\right)=o_p(1),\notag\\
\text{Term }8:\quad& O_p(1).\notag
\end{align}
Hence
\begin{equation}
\sqrt{p_1p_2}\operatorname{vec}
\left(\widehat{\mathbf F}^{\tprf}_t-\mathbf F_t^*\right)
=\left(\widehat{\mathbf H}_C^{(1)\prime}
\otimes\widehat{\mathbf H}_R^{(1)\prime}\right)
\frac{\operatorname{vec}(\mathbf R_0'\boldsymbol\Xi_{0,t}\mathbf C_0)}
{\sqrt{p_1p_2}}+o_p(1).
\label{eq:matrix_pass2_an_linearization}
\end{equation}
The rotation limits in \namedref{Lemma}{lem:matrix_pass1_rotation_identification} and
\namedref{Assumption}{ass:matrix_E}, together with Slutsky's theorem,
yield \namedref[(ii)]{Theorem}{thm:matrix_pass2}.
\end{proof}

\subsubsection{Supplementary lemmas (Lemmas \ref{lem:matrix_L9_monthly_projection}--\ref{lem:matrix_L10_projected_overlap})}
\begin{lemmaL}
\label{lem:matrix_L9_monthly_projection}
Suppose \namedref[(ii)]{Assumptions}{ass:matrix_B} and
\ref{ass:matrix_C}(ii) hold. For every fixed monthly date $t$,
\begin{equation}
\|\boldsymbol\Xi_{0,t}\|_F
+\|\boldsymbol\Xi_{0,t}\mathbf C_0\|_F
+\|\mathbf R_0'\boldsymbol\Xi_{0,t}\|_F
+\|\mathbf R_0'\boldsymbol\Xi_{0,t}\mathbf C_0\|_F
=O_p(\sqrt{p_1p_2}).
\label{eq:matrix_L9_monthly_bounds}
\end{equation}
\end{lemmaL}
\begin{proof}
\namedref[(ii)]{Assumption}{ass:matrix_C} implies
\begin{equation}
\mathbb E\|\boldsymbol\Xi_{0,t}\|_F^2
=\sum_{i=1}^{p_1}\sum_{j=1}^{p_2}
\mathbb E[\xi_{0,t,ij}^2]
\le\sum_{i,a=1}^{p_1}\sum_{j,b=1}^{p_2}
|\mathbb E[\xi_{0,t,ij}\xi_{0,t,ab}]|\le cp_1p_2.
\label{eq:matrix_L9_unprojected}
\end{equation}
The loading boundedness in \namedref[(ii)]{Assumption}{ass:matrix_B} gives
\begin{equation}
\mathbb E\|\mathbf R_0'\boldsymbol\Xi_{0,t}\mathbf C_0\|_F^2
\le c\sum_{i,a=1}^{p_1}\sum_{j,b=1}^{p_2}
|\mathbb E[\xi_{0,t,ij}\xi_{0,t,ab}]|
\le cp_1p_2.
\label{eq:matrix_L9_double}
\end{equation}
The single-projection inequalities follow in the same manner.
\end{proof}
\begin{lemmaL}
\label{lem:matrix_L10_projected_overlap}
Under \namedref{Assumptions}{ass:matrix_A}--\ref{ass:matrix_C},
\begin{equation}
\begin{gathered}
\frac{1}{p_1}\left\|\widehat{\mathbf R}^{(1)\prime}
(\widehat{\mathbf R}^{(1)}-\mathbf R_0\widehat{\mathbf H}_R^{(1)})\right\|_F
=O_p\left(\frac{1}{\sqrt{\mathcal Tp_1p_2}}
+\frac{1}{\mathcal Tp_1}+\frac{1}{\mathcal Tp_2}\right),\\[2pt]
\frac{1}{p_2}\left\|\widehat{\mathbf C}^{(1)\prime}
(\widehat{\mathbf C}^{(1)}-\mathbf C_0\widehat{\mathbf H}_C^{(1)})\right\|_F
=O_p\left(\frac{1}{\sqrt{\mathcal Tp_1p_2}}
+\frac{1}{\mathcal Tp_1}+\frac{1}{\mathcal Tp_2}\right).
\end{gathered}
\label{eq:matrix_L10_overlap}
\end{equation}
\end{lemmaL}
\begin{proof}
Premultiply the projected row loading-error equation by
$\widehat{\mathbf R}^{(1)\prime}/p_1$.
With $\boldsymbol\Delta_R=\widehat{\mathbf R}^{(1)}-
\mathbf R_0\widehat{\mathbf H}_R^{(1)}$, this gives
\begin{equation}
\frac{\widehat{\mathbf R}^{(1)\prime}\boldsymbol\Delta_R}{p_1}
=\frac{\widehat{\mathbf R}^{(1)\prime}}{p_1}
(\mathcal E_{R,FG}^{(1)}+\mathcal E_{R,GF}^{(1)}+
\mathcal E_{R,F\Xi}^{(1)}+\mathcal E_{R,\Xi F}^{(1)}+
\mathcal E_{R,GG}^{(1)}+\mathcal E_{R,G\Xi}^{(1)}+
\mathcal E_{R,\Xi G}^{(1)}+\mathcal E_{R,\Xi\Xi}^{(1)})
\left(\frac{\widehat{\boldsymbol\Lambda}_R^{(1)}}{p_1p_2}\right)^{-1}.
\label{eq:matrix_L10_overlap_identity}
\end{equation}
The eigenvalue inverse is $O_p(1)$ by
\namedref{Lemma}{lem:matrix_L5_projected_eigenvalues}.
By \namedref[(iii)]{Assumption}{ass:matrix_B}, the $FG$ and $GF$ products contain
both $\mathbf C_0^{(g)\prime}\widehat{\mathbf C}^{(0)}/p_2$ and
$\mathbf R_0^{(g)\prime}\widehat{\mathbf R}^{(1)}/p_1$ after projection.
Using the loading rates and \eqref{eq:matrix_L7_factor_moments},
\begin{equation*}
\frac{1}{p_1}\left(
\|\widehat{\mathbf R}^{(1)\prime}\mathcal E_{R,FG}^{(1)}\|_F+
\|\widehat{\mathbf R}^{(1)\prime}\mathcal E_{R,GF}^{(1)}\|_F
\right)
=O_p\left[
\frac{1}{\sqrt{\mathcal T}}
\left(\frac{1}{\sqrt{\mathcal Tp_1}}+
\frac{1}{\sqrt{\mathcal Tp_2}}\right)^2
\right].
\end{equation*}
Applying \namedref{Lemmas}{lem:matrix_L6_projected_moments}--
\ref{lem:matrix_L7_projected_products} to the remaining
six terms gives \eqref{eq:matrix_L10_overlap}. The column argument is symmetric.
\end{proof}

\begingroup

\subsubsection{Proof of \texorpdfstring{\namedref{Proposition}{cor:matrix_pass2_imputed}}{Proposition \ref{cor:matrix_pass2_imputed}}}
\label{subsubsec:app_pass2_imputed}
\begin{proof}[Proof of \namedref{Proposition}{cor:matrix_pass2_imputed_rates}]
By the orthogonality of $(\widehat{\mathbf H}_R^{(1)})^{-1}\widehat{\mathbf H}_R^{(1),\mathrm{imp}}$ and $(\widehat{\mathbf H}_C^{(1)})^{-1}\widehat{\mathbf H}_C^{(1),\mathrm{imp}}$, the triangle inequality and \namedref[(i)]{Theorem}{thm:matrix_pass2} give
\begin{equation*}
\begin{multlined}
\|\widehat{\mathbf F}^{\tprf,\mathrm{imp}}_t-(\widehat{\mathbf H}_R^{(1),\mathrm{imp}})^{-1}\mathbf F_{0,t}[(\widehat{\mathbf H}_C^{(1),\mathrm{imp}})^{-1}]'\|_F\leq\\
\|\widehat{\mathbf F}^{\tprf,\mathrm{imp}}_t-(\widehat{\mathbf H}_R^{(1),\mathrm{imp}})^{-1}\widehat{\mathbf H}_R^{(1)}\widehat{\mathbf F}^{\tprf}_t\widehat{\mathbf H}_C^{(1)\prime}[(\widehat{\mathbf H}_C^{(1),\mathrm{imp}})^{-1}]'\|_F
+O_p\!\left(\frac{1}{\sqrt{\mathcal T}\min\{p_1,p_2\}}+\frac{1}{\sqrt{p_1p_2}}\right).
\end{multlined}
\end{equation*}
After adding and subtracting the projection of $\mathbf X_t$ through the imputed loadings, the relative loading bounds in the proof of \namedref{Proposition}{cor:matrix_pass1_imputed}, the loading normalisations and $\|\mathbf X_t\|/\sqrt{p_1p_2}=O_p(1)$ bound the first term by
\begin{equation*}
\frac{\|(\widehat{\mathbf R}^{(1),\mathrm{imp}})'(\widetilde{\mathbf X}_t-\mathbf X_t)\widehat{\mathbf C}^{(1),\mathrm{imp}}\|_F}{p_1p_2}
+O_p\!\left((1-\psi_0)^{1/4}\left[\frac{1}{\sqrt T}+\frac{1}{p_1}+\frac{1}{p_2}\right]\right),
\end{equation*}
where we used \eqref{eq:matrix_pass1_imputed_moment_bound} and $(1-\psi_0)^{1/2}\leq(1-\psi_0)^{1/4}$. It remains to bound the projected completion error. Recall that
\begin{equation*}
\widetilde{\mathbf X}_t-\mathbf X_t=(\mathbf1-\mathbf O_t)\circ(\widehat{\widetilde{\mathcal X}}_t-\widetilde{\mathcal X}_t)-(\mathbf1-\mathbf O_t)\circ\boldsymbol\Xi_{0,t}.
\end{equation*}
Throughout, condition on $\mathbf O_1,\ldots,\mathbf O_T$ and work on the overlap event in \hyperref[ass:matrix_H]{H(i)}. Expectations below are conditional on the masks. By \hyperref[ass:matrix_H]{H(i), (iii)} and \hyperref[ass:matrix_B]{B(ii)},
\begin{equation*}
\begin{aligned}
\mathbb E\| (\mathbf1-\mathbf O_t)\circ\boldsymbol\Xi_{0,t}\|_F^2
&=\sum_{i,j}(1-O_{i,j,t})\mathbb E[\xi_{0,t,ij}^2]\leq cp_1p_2\rho_t,\\
\mathbb E\|\mathbf R_0'[(\mathbf1-\mathbf O_t)\circ\boldsymbol\Xi_{0,t}]\mathbf C_0\|_F^2
&\leq c\sum_{a=1}^{r_1}\sum_{b=1}^{r_2}\sum_{i,j}R_{0,ia}^2C_{0,jb}^2(1-O_{i,j,t})\leq cp_1p_2\rho_t.
\end{aligned}
\end{equation*}
Hence, by Markov's inequality,
\begin{equation*}
\frac{\|(\mathbf1-\mathbf O_t)\circ\boldsymbol\Xi_{0,t}\|_F}{\sqrt{p_1p_2}}=O_p(\sqrt{\rho_t}),\qquad
\frac{\|\mathbf R_0'[(\mathbf1-\mathbf O_t)\circ\boldsymbol\Xi_{0,t}]\mathbf C_0\|_F}{p_1p_2}=O_p\!\left(\sqrt{\frac{\rho_t}{p_1p_2}}\right).
\end{equation*}

By the proof of \namedref{Proposition}{cor:matrix_pass1_imputed} that
\begin{equation*}
\|\widehat{\mathbf A}(\widehat{\mathbf H}_A^{\mathrm{imp}})'-\mathbf A_0\|_F=O_p\!\left(\frac{1}{\sqrt T}+\frac{1}{p_1}\right),\quad
\|\widehat{\mathbf B}(\widehat{\mathbf H}_B^{\mathrm{imp}})'-\mathbf B_0\|_F=O_p\!\left(\frac{1}{\sqrt T}+\frac{1}{p_2}\right),
\end{equation*}
$\|\mathbf K_{0,t}\|_F/\sqrt{p_1p_2}=O_p(1)$, and
\begin{equation*}
\sup_{t\leq T}\left\|[(\widehat{\mathbf B}\otimes\widehat{\mathbf A})'\operatorname{diag}(\mathbf o_t)(\widehat{\mathbf B}\otimes\widehat{\mathbf A})]^{-1}\right\|=O_p(1).
\end{equation*}
By \eqref{eq:Sigma_col_rew},
\begin{equation*}
\left(\widehat{\boldsymbol\Sigma}^{\mathrm{imp}}_{\mathrm R}-\frac{1}{T}\sum_{s=1}^T\mathbf X_s\mathbf X_s'\right)_{ii'}=\sum_{j=1}^{p_2}\sum_{s=1}^T\left(\frac{\mathbf1\{s\in\psi^{(1)}_{ii',j}\}}{|\psi^{(1)}_{ii',j}|}-\frac{1}{T}\right)X_{i,j,s}X_{i',j,s}.
\end{equation*}
By \hyperref[ass:matrix_H]{H(i)}, the weights satisfy
\begin{equation*}
\sum_{s=1}^T\left(\frac{\mathbf1\{s\in\psi^{(1)}_{ii',j}\}}{|\psi^{(1)}_{ii',j}|}-\frac{1}{T}\right)=0,\qquad
\sum_{s=1}^T\left(\frac{\mathbf1\{s\in\psi^{(1)}_{ii',j}\}}{|\psi^{(1)}_{ii',j}|}-\frac{1}{T}\right)^2\leq\frac{1-\psi_0}{\psi_0T}.
\end{equation*}
By \hyperref[ass:matrix_H]{H(i)--(ii)}, the weighted sums have zero conditional mean. Absolute covariance summability gives
\begin{equation*}
\mathbb E\left|\sum_{s=1}^T\left(\frac{\mathbf1\{s\in\psi^{(1)}_{ii',j}\}}{|\psi^{(1)}_{ii',j}|}-\frac{1}{T}\right)X_{i,j,s}X_{i',j,s}\right|^2\leq c\frac{1-\psi_0}{T}.
\end{equation*}
Summing over $(i,i',j)$ by Jensen's inequality as in the proof of \namedref{Proposition}{cor:matrix_pass1_imputed} and applying Markov's inequality yields
\begin{equation*}
\left\|\frac{\widehat{\boldsymbol\Sigma}^{\mathrm{imp}}_{\mathrm R}-T^{-1}\sum_{s=1}^T\mathbf X_s\mathbf X_s'}{p_1p_2}\right\|_F=O_p\!\left(\sqrt{\frac{1-\psi_0}{T}}\right),
\end{equation*}
and analogously for the column covariance.

For $\mathbf u$ fixed given the observation pattern, write
\begin{equation*}
\mathbf u'(\widehat{\mathbf A}(\widehat{\mathbf H}_A^{\mathrm{imp}})'-\mathbf A_0)
=\underbrace{\mathbf u'(\mathbf I_{p_1}-\mathbf A_0\mathbf A_0')\widehat{\mathbf A}(\widehat{\mathbf H}_A^{\mathrm{imp}})'}_{\mathrm I}
+\underbrace{\mathbf u'\mathbf A_0(\mathbf A_0'\widehat{\mathbf A}(\widehat{\mathbf H}_A^{\mathrm{imp}})'-\mathbf I_{\widetilde r_1})}_{\mathrm{II}}.
\end{equation*}
For I, the eigenvector equation yields
\begin{equation*}
\mathbf u'(\mathbf I_{p_1}-\mathbf A_0\mathbf A_0')\widehat{\mathbf A}
=\frac{\mathbf u'(\mathbf I_{p_1}-\mathbf A_0\mathbf A_0')\widehat{\boldsymbol\Sigma}^{\mathrm{imp}}_{\mathrm R}\widehat{\mathbf A}}{p_1p_2}
\left(\frac{\widehat{\mathbf A}'\widehat{\boldsymbol\Sigma}^{\mathrm{imp}}_{\mathrm R}\widehat{\mathbf A}}{p_1p_2}\right)^{-1}.
\end{equation*}
Since $(\mathbf I_{p_1}-\mathbf A_0\mathbf A_0')\mathbf A_0=\mathbf0$, the covariance bound in the proof of \namedref{Proposition}{cor:matrix_pass1_imputed} and \hyperref[ass:matrix_H]{H(iii)} give
\begin{equation*}
\left\|\frac{(\mathbf I_{p_1}-\mathbf A_0\mathbf A_0')\widehat{\boldsymbol\Sigma}^{\mathrm{imp}}_{\mathrm R}}{p_1p_2}\right\|=O_p\!\left(\frac{1}{\sqrt T}+\frac{1}{p_1}\right),\quad
\left\|\left(\frac{\widehat{\mathbf A}'\widehat{\boldsymbol\Sigma}^{\mathrm{imp}}_{\mathrm R}\widehat{\mathbf A}}{p_1p_2}\right)^{-1}\right\|=O_p(1).
\end{equation*}
Replacing $\widehat{\mathbf A}$ in the numerator by $\mathbf A_0\widehat{\mathbf H}_A^{\mathrm{imp}}$ thus costs $O_p(\|\mathbf u\|(T^{-1}+p_1^{-2}))$. By orthogonality and the preceding reweighted covariance bound,
\begin{equation*}
\begin{multlined}
\|\mathrm I\|\leq O_p(1)\left\|\frac{1}{Tp_1p_2}\sum_{s=1}^T\mathbf u'(\mathbf I_{p_1}-\mathbf A_0\mathbf A_0')\mathbf X_s\mathbf X_s'\mathbf A_0\right\|
\\+O_p\!\left(\|\mathbf u\|\left[\frac{1}{T}+\frac{1}{p_1^2}+\sqrt{\frac{1-\psi_0}{T}}\right]\right).
\end{multlined}
\end{equation*}
Substituting $\mathbf X_s=\mathbf A_0\mathbf K_{0,s}\mathbf B_0'+\boldsymbol\Xi_{0,s}$ gives
\begin{equation*}
\mathbf u'(\mathbf I_{p_1}-\mathbf A_0\mathbf A_0')\mathbf X_s\mathbf X_s'\mathbf A_0
=\mathbf u'(\mathbf I_{p_1}-\mathbf A_0\mathbf A_0')\boldsymbol\Xi_{0,s}\mathbf B_0\mathbf K_{0,s}'
+\mathbf u'(\mathbf I_{p_1}-\mathbf A_0\mathbf A_0')\boldsymbol\Xi_{0,s}\boldsymbol\Xi_{0,s}'\mathbf A_0.
\end{equation*}
By \hyperref[ass:matrix_H]{H(i), (iii)}, orthonormality and fixed ranks,
\begin{equation*}
\begin{gathered}
\mathbb E\|\mathbf u'(\mathbf I_{p_1}-\mathbf A_0\mathbf A_0')\boldsymbol\Xi_{0,s}\mathbf B_0\|^2\leq c\|\mathbf u\|^2,\qquad
\mathbb E\|\mathbf K_{0,s}\|_F^2\leq cp_1p_2,\\
\mathbb E\|\mathbf u'(\mathbf I_{p_1}-\mathbf A_0\mathbf A_0')\boldsymbol\Xi_{0,s}\|^2\leq cp_2\|\mathbf u\|^2,\qquad
\mathbb E\|\boldsymbol\Xi_{0,s}'\mathbf A_0\|_F^2\leq cp_2,
\end{gathered}
\end{equation*}
where the core bound follows from \hyperref[ass:matrix_A]{A(iii)} and \hyperref[ass:matrix_B]{B(ii)}. By Cauchy--Schwarz, the expected norms of the two terms are bounded by $c\|\mathbf u\|\sqrt{p_1p_2}$ and $c\|\mathbf u\|p_2$, respectively. Thus, by the triangle and Markov inequalities,
\begin{equation*}
\left\|\frac{1}{Tp_1p_2}\sum_{s=1}^T\mathbf u'(\mathbf I_{p_1}-\mathbf A_0\mathbf A_0')\mathbf X_s\mathbf X_s'\mathbf A_0\right\|=O_p\!\left(\|\mathbf u\|\left[\frac{1}{\sqrt{p_1p_2}}+\frac{1}{p_1}\right]\right).
\end{equation*}
For II, $\mathbf A_0'\widehat{\mathbf A}(\widehat{\mathbf H}_A^{\mathrm{imp}})'$ is symmetric by the choice of rotation in the proof of \namedref{Proposition}{cor:matrix_pass1_imputed}. By orthonormality,
\begin{equation*}
(\widehat{\mathbf A}(\widehat{\mathbf H}_A^{\mathrm{imp}})'-\mathbf A_0)'(\widehat{\mathbf A}(\widehat{\mathbf H}_A^{\mathrm{imp}})'-\mathbf A_0)
=2(\mathbf I_{\widetilde r_1}-\mathbf A_0'\widehat{\mathbf A}(\widehat{\mathbf H}_A^{\mathrm{imp}})'),
\end{equation*}
so $\|\mathrm{II}\|\leq\frac12\|\mathbf u\|\|\widehat{\mathbf A}(\widehat{\mathbf H}_A^{\mathrm{imp}})'-\mathbf A_0\|_F^2=O_p(\|\mathbf u\|(T^{-1}+p_1^{-2}))$. Combining I and II and proceeding analogously for $\mathbf v$ fixed given the masks,
\begin{equation*}
\begin{aligned}
\|\mathbf u'(\widehat{\mathbf A}(\widehat{\mathbf H}_A^{\mathrm{imp}})'-\mathbf A_0)\|&=O_p\!\left(\|\mathbf u\|\left[\frac{1}{\sqrt{p_1p_2}}+\frac{1}{p_1}+\frac{1}{T}+\sqrt{\frac{1-\psi_0}{T}}\right]\right),\\
\|\mathbf v'(\widehat{\mathbf B}(\widehat{\mathbf H}_B^{\mathrm{imp}})'-\mathbf B_0)\|&=O_p\!\left(\|\mathbf v\|\left[\frac{1}{\sqrt{p_1p_2}}+\frac{1}{p_2}+\frac{1}{T}+\sqrt{\frac{1-\psi_0}{T}}\right]\right).
\end{aligned}
\end{equation*}

Holding the core fixed at its rotated population counterpart, write
\begin{equation*}
\begin{multlined}
\widehat{\mathbf A}(\widehat{\mathbf H}_A^{\mathrm{imp}})'\mathbf K_{0,t}\widehat{\mathbf H}_B^{\mathrm{imp}}\widehat{\mathbf B}'-\mathbf A_0\mathbf K_{0,t}\mathbf B_0'
=\underbrace{(\widehat{\mathbf A}(\widehat{\mathbf H}_A^{\mathrm{imp}})'-\mathbf A_0)\mathbf K_{0,t}\mathbf B_0'}_{\mathrm{III}}\\
+\underbrace{\mathbf A_0\mathbf K_{0,t}(\widehat{\mathbf B}(\widehat{\mathbf H}_B^{\mathrm{imp}})'-\mathbf B_0)'}_{\mathrm{IV}}
+\underbrace{(\widehat{\mathbf A}(\widehat{\mathbf H}_A^{\mathrm{imp}})'-\mathbf A_0)\mathbf K_{0,t}(\widehat{\mathbf B}(\widehat{\mathbf H}_B^{\mathrm{imp}})'-\mathbf B_0)'}_{\mathrm V}.
\end{multlined}
\end{equation*}
By the loading bounds, $\|\mathbf K_{0,t}\|_F/\sqrt{p_1p_2}=O_p(1)$ and $2xy\leq x^2+y^2$,
\begin{equation*}
\begin{gathered}
\frac{\|\mathrm{III}\|_F}{\sqrt{p_1p_2}}=O_p\!\left(\frac{1}{\sqrt T}+\frac{1}{p_1}\right),\qquad
\frac{\|\mathrm{IV}\|_F}{\sqrt{p_1p_2}}=O_p\!\left(\frac{1}{\sqrt T}+\frac{1}{p_2}\right),\\
\frac{\|\mathrm V\|_F}{\sqrt{p_1p_2}}=O_p\!\left(\left[\frac{1}{\sqrt T}+\frac{1}{p_1}\right]\left[\frac{1}{\sqrt T}+\frac{1}{p_2}\right]\right)=O_p\!\left(\frac{1}{T}+\frac{1}{p_1^2}+\frac{1}{p_2^2}\right).
\end{gathered}
\end{equation*}
Consequently, $\|\mathrm{III}+\mathrm{IV}+\mathrm V\|_F/\sqrt{p_1p_2}=O_p(T^{-1/2}+p_1^{-1}+p_2^{-1})$. Let $\mathbf u,\mathbf v$ be columns of $\mathbf A_0,\mathbf B_0$ or of $\mathbf R_0/\sqrt{p_1},\mathbf C_0/\sqrt{p_2}$, respectively. By \hyperref[ass:matrix_B]{B(ii)--(iii)}, $\max\{|u_i|,|A_{0,ia}|\}\leq c/\sqrt{p_1}$ and $\max\{|v_j|,|B_{0,jb}|\}\leq c/\sqrt{p_2}$. For III,
\begin{equation*}
\mathbf u'[(\mathbf1-\mathbf O_t)\circ\mathrm{III}]\mathbf v
=\sum_{k=1}^{\widetilde r_1}\sum_{h=1}^{\widetilde r_2}K_{0,t,kh}\sum_{i=1}^{p_1}\left[u_i\sum_{j=1}^{p_2}(1-O_{i,j,t})v_jB_{0,jh}\right](\widehat{\mathbf A}(\widehat{\mathbf H}_A^{\mathrm{imp}})'-\mathbf A_0)_{ik}.
\end{equation*}
The direction in square brackets is fixed given the masks and satisfies
\begin{equation*}
\sum_{i=1}^{p_1}\left[u_i\sum_{j=1}^{p_2}(1-O_{i,j,t})v_jB_{0,jh}\right]^2
\leq\frac{c}{p_1}\sum_{i=1}^{p_1}\left(\frac{1}{p_2}\sum_{j=1}^{p_2}(1-O_{i,j,t})\right)^2\leq c\rho_t.
\end{equation*}
Since $\sum_{k,h}|K_{0,t,kh}|/\sqrt{p_1p_2}\leq\sqrt{\widetilde r_1\widetilde r_2}\|\mathbf K_{0,t}\|_F/\sqrt{p_1p_2}=O_p(1)$, the directional bounds give
\begin{equation*}
\begin{aligned}
\frac{|\mathbf u'[(\mathbf1-\mathbf O_t)\circ\mathrm{III}]\mathbf v|}{\sqrt{p_1p_2}}&=O_p\!\left(\sqrt{\rho_t}\left[\frac{1}{\sqrt{p_1p_2}}+\frac{1}{p_1}+\frac{1}{T}+\sqrt{\frac{1-\psi_0}{T}}\right]\right),\\
\frac{|\mathbf u'[(\mathbf1-\mathbf O_t)\circ\mathrm{IV}]\mathbf v|}{\sqrt{p_1p_2}}&=O_p\!\left(\sqrt{\rho_t}\left[\frac{1}{\sqrt{p_1p_2}}+\frac{1}{p_2}+\frac{1}{T}+\sqrt{\frac{1-\psi_0}{T}}\right]\right),
\end{aligned}
\end{equation*}
where the second bound follows symmetrically. For V,
\begin{equation*}
\|\operatorname{diag}(\mathbf1-\mathbf o_t)(\mathbf v\otimes\mathbf u)\|^2=\sum_{i,j}(1-O_{i,j,t})u_i^2v_j^2\leq c\rho_t.
\end{equation*}
Thus, by vectorisation and Cauchy--Schwarz,
\begin{equation*}
\frac{|\mathbf u'[(\mathbf1-\mathbf O_t)\circ\mathrm V]\mathbf v|}{\sqrt{p_1p_2}}
\leq\frac{c\sqrt{\rho_t}\|\mathrm V\|_F}{\sqrt{p_1p_2}}=O_p\!\left(\sqrt{\rho_t}\left[\frac{1}{T}+\frac{1}{p_1^2}+\frac{1}{p_2^2}\right]\right).
\end{equation*}
Combining III--V, using $(p_1p_2)^{-1/2}\leq(p_1^{-1}+p_2^{-1})/2$, and replacing the missing mask by the observed mask for the second bound,
\begin{equation*}
\begin{aligned}
\frac{|\mathbf u'[(\mathbf1-\mathbf O_t)\circ(\mathrm{III}+\mathrm{IV}+\mathrm V)]\mathbf v|}{\sqrt{p_1p_2}}&=O_p\!\left(\sqrt{\rho_t}\left[\frac{1}{T}+\frac{1}{p_1}+\frac{1}{p_2}+\sqrt{\frac{1-\psi_0}{T}}\right]\right),\\
\frac{|\mathbf u'[\mathbf O_t\circ(\mathrm{III}+\mathrm{IV}+\mathrm V)]\mathbf v|}{\sqrt{p_1p_2}}&=O_p\!\left(\sqrt{1-\rho_t}\left[\frac{1}{T}+\frac{1}{p_1}+\frac{1}{p_2}+\sqrt{\frac{1-\psi_0}{T}}\right]\right).
\end{aligned}
\end{equation*}

Subtracting the rotated core in \eqref{eq:tensor_core_ls} yields
\begin{equation*}
\begin{multlined}
[(\widehat{\mathbf B}\otimes\widehat{\mathbf A})'\operatorname{diag}(\mathbf o_t)(\widehat{\mathbf B}\otimes\widehat{\mathbf A})]\operatorname{vec}(\widehat{\mathbf K}_t-(\widehat{\mathbf H}_A^{\mathrm{imp}})'\mathbf K_{0,t}\widehat{\mathbf H}_B^{\mathrm{imp}})\\
=\operatorname{vec}\bigl(\widehat{\mathbf A}'[\mathbf O_t\circ(\boldsymbol\Xi_{0,t}-\mathrm{III}-\mathrm{IV}-\mathrm V)]\widehat{\mathbf B}\bigr).
\end{multlined}
\end{equation*}
For the signal term, replacing the outer loadings by their rotated population counterparts and using the unprojected and observed-cell bounds for III--V gives
\begin{equation*}
\begin{multlined}
\frac{\|\widehat{\mathbf A}'[\mathbf O_t\circ(\mathrm{III}+\mathrm{IV}+\mathrm V)]\widehat{\mathbf B}\|_F}{\sqrt{p_1p_2}}
\leq\frac{\|\mathbf A_0'[\mathbf O_t\circ(\mathrm{III}+\mathrm{IV}+\mathrm V)]\mathbf B_0\|_F}{\sqrt{p_1p_2}}+O_p\!\left(\frac{1}{T}+\frac{1}{p_1^2}+\frac{1}{p_2^2}\right)\\
=O_p\!\left(\frac{1}{T}+\frac{1}{p_1}+\frac{1}{p_2}+\sqrt{\frac{1-\psi_0}{T}}\right).
\end{multlined}
\end{equation*}
For the noise term, \hyperref[ass:matrix_H]{H(i), (iii)} give
\begin{equation*}
\begin{gathered}
\|\mathbf A_0'(\mathbf O_t\circ\boldsymbol\Xi_{0,t})\mathbf B_0\|_F=O_p(1),\qquad
\|(\mathbf O_t\circ\boldsymbol\Xi_{0,t})\mathbf B_0\|_F=O_p(\sqrt{p_1}),\\
\|\mathbf A_0'(\mathbf O_t\circ\boldsymbol\Xi_{0,t})\|_F=O_p(\sqrt{p_2}),\qquad
\|\mathbf O_t\circ\boldsymbol\Xi_{0,t}\|_F=O_p(\sqrt{p_1p_2}).
\end{gathered}
\end{equation*}
Expanding the outer loadings around the rotated population loadings and using $2xy\leq x^2+y^2$,
\begin{equation*}
\begin{multlined}
\frac{\|\widehat{\mathbf A}'(\mathbf O_t\circ\boldsymbol\Xi_{0,t})\widehat{\mathbf B}\|_F}{\sqrt{p_1p_2}}=O_p\!\left(\frac{1}{\sqrt{p_1p_2}}+\frac{T^{-1/2}+p_1^{-1}}{\sqrt{p_2}}+\frac{T^{-1/2}+p_2^{-1}}{\sqrt{p_1}}\right.\\
\left.\vphantom{\frac{1}{\sqrt{p_1p_2}}}+(T^{-1/2}+p_1^{-1})(T^{-1/2}+p_2^{-1})\right)=O_p\!\left(\frac{1}{T}+\frac{1}{p_1}+\frac{1}{p_2}\right).
\end{multlined}
\end{equation*}
By \hyperref[ass:matrix_H]{H(iv)},
\begin{equation*}
\frac{\|\widehat{\mathbf K}_t-(\widehat{\mathbf H}_A^{\mathrm{imp}})'\mathbf K_{0,t}\widehat{\mathbf H}_B^{\mathrm{imp}}\|_F}{\sqrt{p_1p_2}}=O_p\!\left(\frac{1}{T}+\frac{1}{p_1}+\frac{1}{p_2}+\sqrt{\frac{1-\psi_0}{T}}\right).
\end{equation*}
Since
\begin{equation*}
\widehat{\widetilde{\mathcal X}}_t-\widetilde{\mathcal X}_t=\widehat{\mathbf A}(\widehat{\mathbf K}_t-(\widehat{\mathbf H}_A^{\mathrm{imp}})'\mathbf K_{0,t}\widehat{\mathbf H}_B^{\mathrm{imp}})\widehat{\mathbf B}'+\mathrm{III}+\mathrm{IV}+\mathrm V,
\end{equation*}
the core and unprojected loading bounds yield $\|\widehat{\widetilde{\mathcal X}}_t-\widetilde{\mathcal X}_t\|_F/\sqrt{p_1p_2}=O_p(T^{-1/2}+p_1^{-1}+p_2^{-1})$. For $\mathbf u,\mathbf v$ columns of $\mathbf R_0/\sqrt{p_1},\mathbf C_0/\sqrt{p_2}$, Cauchy--Schwarz and orthonormality imply
\begin{equation*}
\begin{multlined}
|\mathbf u'[(\mathbf1-\mathbf O_t)\circ(\widehat{\mathbf A}(\widehat{\mathbf K}_t-(\widehat{\mathbf H}_A^{\mathrm{imp}})'\mathbf K_{0,t}\widehat{\mathbf H}_B^{\mathrm{imp}})\widehat{\mathbf B}')]\mathbf v|\\
\leq\|\operatorname{diag}(\mathbf1-\mathbf o_t)(\mathbf v\otimes\mathbf u)\|\,\|\widehat{\mathbf K}_t-(\widehat{\mathbf H}_A^{\mathrm{imp}})'\mathbf K_{0,t}\widehat{\mathbf H}_B^{\mathrm{imp}}\|_F.
\end{multlined}
\end{equation*}
Combining the masked Kronecker bound, the core bound and the missing-cell bounds for III--V, with fixed $r_1,r_2$, gives
\begin{equation*}
\frac{\|\mathbf R_0'[(\mathbf1-\mathbf O_t)\circ(\widehat{\widetilde{\mathcal X}}_t-\widetilde{\mathcal X}_t)]\mathbf C_0\|_F}{p_1p_2}=O_p\!\left(\sqrt{\rho_t}\left[\frac{1}{T}+\frac{1}{p_1}+\frac{1}{p_2}+\sqrt{\frac{1-\psi_0}{T}}\right]\right).
\end{equation*}
Adding the idiosyncratic bounds and using $(p_1p_2)^{-1/2}\leq(p_1^{-1}+p_2^{-1})/2$,
\begin{equation*}
\begin{aligned}
\frac{\|\mathbf R_0'(\widetilde{\mathbf X}_t-\mathbf X_t)\mathbf C_0\|_F}{p_1p_2}&=O_p\!\left(\sqrt{\rho_t}\left[\frac{1}{T}+\frac{1}{p_1}+\frac{1}{p_2}+\sqrt{\frac{1-\psi_0}{T}}\right]\right),\\
\frac{\|\widetilde{\mathbf X}_t-\mathbf X_t\|_F}{\sqrt{p_1p_2}}&=O_p\!\left(\frac{1}{\sqrt T}+\frac{1}{p_1}+\frac{1}{p_2}+\sqrt{\rho_t}\right).
\end{aligned}
\end{equation*}
Both errors are zero if $\rho_t=0$. After successively replacing the estimated loadings by their rotated population counterparts, the loading normalisations and bounded rotations yield
\begin{equation*}
\begin{multlined}
\frac{\|(\widehat{\mathbf R}^{(1),\mathrm{imp}})'(\widetilde{\mathbf X}_t-\mathbf X_t)\widehat{\mathbf C}^{(1),\mathrm{imp}}\|_F}{p_1p_2}
\leq O_p(1)\frac{\|\mathbf R_0'(\widetilde{\mathbf X}_t-\mathbf X_t)\mathbf C_0\|_F}{p_1p_2}\\
+O_p(1)\left(\frac{\|\widehat{\mathbf R}^{(1),\mathrm{imp}}-\mathbf R_0\widehat{\mathbf H}_R^{(1),\mathrm{imp}}\|_F}{\sqrt{p_1}}+\frac{\|\widehat{\mathbf C}^{(1),\mathrm{imp}}-\mathbf C_0\widehat{\mathbf H}_C^{(1),\mathrm{imp}}\|_F}{\sqrt{p_2}}\right)\frac{\|\widetilde{\mathbf X}_t-\mathbf X_t\|_F}{\sqrt{p_1p_2}}.
\end{multlined}
\end{equation*}
By \namedref{Proposition}{cor:matrix_pass1_imputed}, the sum of the normalised loading errors is of order
\begin{equation*}
O_p\!\left(\frac{1}{\sqrt{\mathcal T\min\{p_1,p_2\}}}+(1-\psi_0)^{1/4}\left[\frac{1}{\sqrt T}+\frac{1}{p_1}+\frac{1}{p_2}\right]\right).
\end{equation*}
The additional loading completion term is multiplied by $O_p(1)$. For the complete-panel loading terms, retain the sharper completion bound. Since $T=3\mathcal T$ and $2xy\leq x^2+y^2$,
\begin{equation*}
\begin{multlined}
\frac{\mathbf1\{\rho_t>0\}}{\sqrt{\mathcal T\min\{p_1,p_2\}}}\left(\frac{1}{\sqrt T}+\frac{1}{p_1}+\frac{1}{p_2}+\sqrt{\rho_t}\right)\\
\leq c\left(\frac{1}{\sqrt{\mathcal T}\min\{p_1,p_2\}}+\frac{\mathbf1\{\rho_t>0\}}{T}+\frac{\sqrt{\rho_t}}{\min\{p_1,p_2\}}\right).
\end{multlined}
\end{equation*}
On the overlap event, $\rho_t>0$ implies $\psi_0T\leq|\psi^{(1)}_{ii,j}|\leq T-1$ for some $(i,j)$, hence $1-\psi_0\geq T^{-1}$. Thus
\begin{equation*}
\frac{\sqrt{\rho_t}}{T}\leq\frac{\mathbf1\{\rho_t>0\}}{T}\leq\sqrt{\frac{1-\psi_0}{T}},\qquad
\sqrt{\frac{\rho_t(1-\psi_0)}{T}}\leq\sqrt{\frac{1-\psi_0}{T}}\leq\frac{(1-\psi_0)^{1/4}}{\sqrt T}.
\end{equation*}
Combining the population projection and loading replacement bounds yields
\begin{equation*}
\begin{multlined}
\frac{\|(\widehat{\mathbf R}^{(1),\mathrm{imp}})'(\widetilde{\mathbf X}_t-\mathbf X_t)\widehat{\mathbf C}^{(1),\mathrm{imp}}\|_F}{p_1p_2}\\
=O_p\!\left(\frac{1}{\sqrt{\mathcal T}\min\{p_1,p_2\}}+(1-\psi_0)^{1/4}\left[\frac{1}{\sqrt{\mathcal T}}+\frac{1}{\min\{p_1,p_2\}}\right]+\frac{\sqrt{\rho_t}}{\min\{p_1,p_2\}}\right),
\end{multlined}
\end{equation*}
which, together with the initial factor-error decomposition, \eqref{eq:matrix_pass1_imputed_moment_bound} and \namedref[(i)]{Theorem}{thm:matrix_pass2}, proves \namedref{Proposition}{cor:matrix_pass2_imputed}. Under the bounded-pattern condition, $(1-\psi_0)^{1/4}$ is replaced by $(1-\psi_0)^{1/2}$ by \namedref{Proposition}{cor:matrix_pass1_imputed}; the preceding arguments are unchanged.

Comparing with \namedref[(i)]{Theorem}{thm:matrix_pass2},
\begin{equation*}
\begin{aligned}
(1-\psi_0)^{1/4}\left(1+\frac{\min\{p_1,p_2\}}{\sqrt{\mathcal T}}\right)&=O\!\left(\frac{1}{\sqrt{\mathcal T}}+\sqrt{\frac{\min\{p_1,p_2\}}{\max\{p_1,p_2\}}}\right),\\
\sqrt{\rho_t}&=O_p\!\left(\frac{1}{\sqrt{\mathcal T}}+\sqrt{\frac{\min\{p_1,p_2\}}{\max\{p_1,p_2\}}}\right).
\end{aligned}
\end{equation*}
Squaring gives
\begin{equation*}
1-\psi_0=O\!\left(\left[\min\left\{1,\frac{\mathcal T}{\min\{p_1,p_2\}^2}\right\}\left(\frac{1}{\mathcal T}+\frac{\min\{p_1,p_2\}}{\max\{p_1,p_2\}}\right)\right]^2\right),
\end{equation*}
with the square omitted under the bounded-pattern condition, while the second is equivalent to $\rho_t=O_p(\mathcal T^{-1}+\min\{p_1,p_2\}/\max\{p_1,p_2\})$. For $p_1\asymp p_2\asymp p$, these sufficient conditions reduce to $1-\psi_0=O(\mathcal T^2/p^4)$ and $1-\psi_0=O(\mathcal T/p^2)$, respectively, and the condition on $\rho_t$ is automatic. Since $1-\psi_0\leq1$, $p=O(\sqrt{\mathcal T})$ suffices even under non-vanishing missingness.

\end{proof}
\endgroup

\subsection{Pass 3}
\label{subsec:app_pass3}
For each fixed unit $i$, recall the population projection in
\eqref{eq:matrix_pass3_population_regression}, which satisfies
\begin{equation}
\mathbb E[\mathbf w_{0,\tau}u_{0,i,\tau}]=\mathbf0.
\label{eq:matrix_pass3_population_orthogonality}
\end{equation}
Define the feasible quarterly regressor as
\begin{equation}
\widehat{\mathbf w}_\tau=(1,
\operatorname{vec}(\widehat{\mathbf F}_{3\tau-2}^{\tprf})',
\operatorname{vec}(\widehat{\mathbf F}_{3\tau-1}^{\tprf})',
\operatorname{vec}(\widehat{\mathbf F}_{3\tau}^{\tprf})')'.
\label{eq:matrix_pass3_feasible_x}
\end{equation}
Let $\widetilde{\mathbf w}_\tau$ have intercept one and monthly factor
blocks
\begin{equation}
\operatorname{vec}\left(
(\widehat{\mathbf H}_R^{(1)})^{-1}\mathbf F_{0,3\tau-3+m}
[(\widehat{\mathbf H}_C^{(1)})^{-1}]'\right)
=\left((\widehat{\mathbf H}_C^{(1)})^{-1}\otimes
(\widehat{\mathbf H}_R^{(1)})^{-1}\right)
\operatorname{vec}(\mathbf F_{0,3\tau-3+m}),\qquad m=1,2,3.
\label{eq:matrix_pass3_rotated_factor_block}
\end{equation}
Set
\begin{equation}
\boldsymbol\theta_{i,0}^{\dagger}
=\operatorname{diag}\left(1,
\widehat{\mathbf H}_C^{(1)\prime}\otimes\widehat{\mathbf H}_R^{(1)\prime},
\widehat{\mathbf H}_C^{(1)\prime}\otimes\widehat{\mathbf H}_R^{(1)\prime},
\widehat{\mathbf H}_C^{(1)\prime}\otimes\widehat{\mathbf H}_R^{(1)\prime}\right)
\boldsymbol\theta_{i,0}.
\label{eq:matrix_pass3_rotated_coefficient_appendix}
\end{equation}
The exact infeasible regression identity and the two least-squares
estimators are
\begin{equation}
\widetilde{\mathbf w}_\tau'\boldsymbol\theta_{i,0}^{\dagger}
=\mathbf w_{0,\tau}'\boldsymbol\theta_{i,0},\qquad
 y_{i,\tau}=\widetilde{\mathbf w}_\tau'\boldsymbol\theta_{i,0}^{\dagger}+u_{0,i,\tau},
\label{eq:matrix_pass3_exact_infeasible_regression}
\end{equation}
\begin{equation}
\widehat{\boldsymbol\theta}_i
=\left(\frac{1}{\mathcal T}\sum_{\tau=1}^{\mathcal T}
\widehat{\mathbf w}_\tau\widehat{\mathbf w}_\tau'\right)^{-1}
\left(\frac{1}{\mathcal T}\sum_{\tau=1}^{\mathcal T}\widehat{\mathbf w}_\tau y_{i,\tau}\right).
\label{eq:matrix_pass3_feasible_ols}
\end{equation}
\begin{equation}
\widetilde{\boldsymbol\theta}_i
=\left(\frac{1}{\mathcal T}\sum_{\tau=1}^{\mathcal T}
\widetilde{\mathbf w}_\tau\widetilde{\mathbf w}_\tau'\right)^{-1}
\left(\frac{1}{\mathcal T}\sum_{\tau=1}^{\mathcal T}\widetilde{\mathbf w}_\tau y_{i,\tau}\right).
\label{eq:matrix_pass3_infeasible_ols}
\end{equation}
By \namedref{Theorem}{thm:matrix_pass1_projected_rates},
$\|\widehat{\mathbf H}_R^{(1)}\|+
\|(\widehat{\mathbf H}_R^{(1)})^{-1}\|+
\|\widehat{\mathbf H}_C^{(1)}\|+
\|(\widehat{\mathbf H}_C^{(1)})^{-1}\|=O_p(1)$.
\namedref{Assumption}{ass:matrix_F} and Cauchy--Schwarz give
$\|\boldsymbol\theta_{i,0}\|_2=O(1)$ and
$\|\boldsymbol\theta_{i,0}^{\dagger}\|_2=O_p(1)$.

\subsubsection{Proof of \texorpdfstring{\namedref{Theorem}{thm:matrix_pass3}}{Theorem \ref{thm:matrix_pass3}}}
\label{subsubsec:app_pass3_rates}
\label{subsubsec:app_pass3_an}
\begin{proof}[Proof of \namedref{Theorem}{thm:matrix_pass3_rates}]
Write $\boldsymbol\delta_\tau:=\widehat{\mathbf w}_\tau-\widetilde{\mathbf w}_\tau$ and
\begin{equation}
\widehat{\mathbf Q}:=\frac{1}{\mathcal T}\sum_{\tau=1}^{\mathcal T}
\widehat{\mathbf w}_\tau\widehat{\mathbf w}_\tau',\qquad
\widetilde{\mathbf Q}:=\frac{1}{\mathcal T}\sum_{\tau=1}^{\mathcal T}
\widetilde{\mathbf w}_\tau\widetilde{\mathbf w}_\tau'.
\label{eq:matrix_pass3_gram_defs}
\end{equation}

By direct expansion,
\begin{equation}
\widehat{\mathbf Q}-\widetilde{\mathbf Q}
=\frac{1}{\mathcal T}\sum_{\tau=1}^{\mathcal T}
\left(\widetilde{\mathbf w}_\tau\boldsymbol\delta_\tau'
+\boldsymbol\delta_\tau\widetilde{\mathbf w}_\tau'
+\boldsymbol\delta_\tau\boldsymbol\delta_\tau'\right).
\label{eq:matrix_pass3_gram_exact}
\end{equation}
\namedref{Lemma}{lem:matrix_pass3_generated_regressors} implies
\begin{equation}
\|\widehat{\mathbf Q}-\widetilde{\mathbf Q}\|
=O_p\left(\frac{1}{p_1p_2}
+\frac{1}{\sqrt{\mathcal Tp_1p_2}}
+\frac{1}{\mathcal Tp_1}+\frac{1}{\mathcal Tp_2}\right)=o_p(1).
\label{eq:matrix_pass3_gram_equivalence}
\end{equation}
By \namedref{Lemma}{lem:matrix_pass3_infeasible_ols} and Weyl's inequality,
$\|\widehat{\mathbf Q}^{-1}\|+
\|\widetilde{\mathbf Q}^{-1}\|=O_p(1)$.
Moreover,
\begin{equation}
\widehat{\mathbf Q}^{-1}-\widetilde{\mathbf Q}^{-1}
=\widehat{\mathbf Q}^{-1}
(\widetilde{\mathbf Q}-\widehat{\mathbf Q})\widetilde{\mathbf Q}^{-1},\qquad
\|\widehat{\mathbf Q}^{-1}-\widetilde{\mathbf Q}^{-1}\|
=O_p\left(\frac{1}{p_1p_2}
+\frac{1}{\sqrt{\mathcal Tp_1p_2}}
+\frac{1}{\mathcal Tp_1}+\frac{1}{\mathcal Tp_2}\right).
\label{eq:matrix_pass3_inverse_equivalence}
\end{equation}

By the exact regression identity
\eqref{eq:matrix_pass3_exact_infeasible_regression},
\begin{equation}
\widehat{\boldsymbol\theta}_i-\boldsymbol\theta_{i,0}^{\dagger}
=\widehat{\mathbf Q}^{-1}\left[
\frac{1}{\mathcal T}\sum_{\tau=1}^{\mathcal T}
\widehat{\mathbf w}_\tau u_{0,i,\tau}
-\frac{1}{\mathcal T}\sum_{\tau=1}^{\mathcal T}
\widehat{\mathbf w}_\tau\boldsymbol\delta_\tau'
\boldsymbol\theta_{i,0}^{\dagger}\right].
\label{eq:matrix_pass3_feasible_exact_score}
\end{equation}
The three bounds in \namedref{Lemma}{lem:matrix_pass3_generated_regressors} give
\begin{equation}
\begin{gathered}
\left\|\frac{1}{\mathcal T}\sum_{\tau=1}^{\mathcal T}
\boldsymbol\delta_\tau u_{0,i,\tau}\right\|_2
=O_p\left(\frac{1}{\sqrt{\mathcal Tp_1p_2}}
+\frac{1}{\mathcal Tp_1}+\frac{1}{\mathcal Tp_2}\right),\\[2pt]
\left\|\frac{1}{\mathcal T}\sum_{\tau=1}^{\mathcal T}
\widehat{\mathbf w}_\tau\boldsymbol\delta_\tau'\right\|
=O_p\left(\frac{1}{p_1p_2}
+\frac{1}{\sqrt{\mathcal Tp_1p_2}}
+\frac{1}{\mathcal Tp_1}+\frac{1}{\mathcal Tp_2}\right).
\end{gathered}
\label{eq:matrix_pass3_score_cross_bounds}
\end{equation}
\namedref{Lemma}{lem:matrix_pass3_infeasible_ols} yields
$\|\mathcal T^{-1}\sum_{\tau=1}^{\mathcal T}
\widetilde{\mathbf w}_\tau u_{0,i,\tau}\|_2
=O_p(\mathcal T^{-1/2})$.
Since $\|\boldsymbol\theta_{i,0}^{\dagger}\|_2=O_p(1)$,
substitution into \eqref{eq:matrix_pass3_feasible_exact_score} gives
\begin{equation*}
\left\|\widehat{\boldsymbol\theta}_i-
\boldsymbol\theta_{i,0}^{\dagger}\right\|_2
=O_p\left(
\frac{1}{\sqrt{\mathcal T}}+\frac{1}{p_1p_2}
+\frac{1}{\sqrt{\mathcal Tp_1p_2}}
+\frac{1}{\mathcal Tp_1}+\frac{1}{\mathcal Tp_2}\right)
=O_p\left(\frac{1}{\sqrt{\mathcal T}}+\frac{1}{p_1p_2}\right).
\end{equation*}

Subtracting the infeasible OLS identity gives
\begin{equation}
\widehat{\boldsymbol\theta}_i-\widetilde{\boldsymbol\theta}_i
=(\widehat{\mathbf Q}^{-1}-\widetilde{\mathbf Q}^{-1})
\frac{1}{\mathcal T}\sum_{\tau=1}^{\mathcal T}
\widetilde{\mathbf w}_\tau u_{0,i,\tau}
+\widehat{\mathbf Q}^{-1}\frac{1}{\mathcal T}
\sum_{\tau=1}^{\mathcal T}\boldsymbol\delta_\tau u_{0,i,\tau}
-\widehat{\mathbf Q}^{-1}\frac{1}{\mathcal T}
\sum_{\tau=1}^{\mathcal T}
\widehat{\mathbf w}_\tau\boldsymbol\delta_\tau'\boldsymbol\theta_{i,0}^{\dagger}.
\label{eq:matrix_pass3_exact_feasible_infeasible}
\end{equation}
Under $\sqrt{\mathcal T}/(p_1p_2)\to0$,
\eqref{eq:matrix_pass3_inverse_equivalence} and
\eqref{eq:matrix_pass3_score_cross_bounds} yield
\begin{equation}
\sqrt{\mathcal T}\|\widehat{\boldsymbol\theta}_i-
\widetilde{\boldsymbol\theta}_i\|_2=o_p(1).
\label{eq:matrix_pass3_first_order_equivalence}
\end{equation}
Finally, by \namedref{Lemma}{lem:matrix_pass3_infeasible_ols},
\begin{equation}
\sqrt{\mathcal T}(\widetilde{\boldsymbol\theta}_i-
\boldsymbol\theta_{i,0}^{\dagger})
=\widetilde{\mathbf Q}^{-1}\frac{1}{\sqrt{\mathcal T}}
\sum_{\tau=1}^{\mathcal T}\widetilde{\mathbf w}_\tau u_{0,i,\tau}.
\label{eq:matrix_pass3_infeasible_first_order}
\end{equation}
Combining \eqref{eq:matrix_pass3_first_order_equivalence} and
\eqref{eq:matrix_pass3_infeasible_first_order} gives the first-order
representation of the feasible estimator.
\end{proof}

\begin{proof}[Proof of \namedref{Theorem}{thm:matrix_pass3_an}]
We use first-order equivalence with infeasible least squares to
transfer the score CLT in \namedref{Assumption}{ass:matrix_G} to the
coefficient estimator in the estimated factor coordinates.
By \namedref{Theorem}{thm:matrix_pass3_rates},
\begin{equation}
\sqrt{\mathcal T}(\widehat{\boldsymbol\theta}_i-\boldsymbol\theta_{i,0}^{\dagger})
=\sqrt{\mathcal T}(\widetilde{\boldsymbol\theta}_i-\boldsymbol\theta_{i,0}^{\dagger})+o_p(1).
\label{eq:matrix_pass3_an_first_order_reduction}
\end{equation}
Define $\mathbf D_{\mathcal T}:=\operatorname{diag}(1,
(\widehat{\mathbf H}_C^{(1)})^{-1}\otimes(\widehat{\mathbf H}_R^{(1)})^{-1},
(\widehat{\mathbf H}_C^{(1)})^{-1}\otimes(\widehat{\mathbf H}_R^{(1)})^{-1},
(\widehat{\mathbf H}_C^{(1)})^{-1}\otimes(\widehat{\mathbf H}_R^{(1)})^{-1})$.
Then $\widetilde{\mathbf w}_\tau=\mathbf D_{\mathcal T}\mathbf w_{0,\tau}$ and
\begin{equation}
\begin{aligned}
\sqrt{\mathcal T}(\widetilde{\boldsymbol\theta}_i-\boldsymbol\theta_{i,0}^{\dagger})
&=\left(\frac{1}{\mathcal T}\sum_{\tau=1}^{\mathcal T}
\widetilde{\mathbf w}_\tau\widetilde{\mathbf w}_\tau'\right)^{-1}
\frac{1}{\sqrt{\mathcal T}}\sum_{\tau=1}^{\mathcal T}\widetilde{\mathbf w}_\tau u_{0,i,\tau}\\
&=\mathbf D_{\mathcal T}^{-\prime}
\left(\frac{1}{\mathcal T}\sum_{\tau=1}^{\mathcal T}
\mathbf w_{0,\tau}\mathbf w_{0,\tau}'\right)^{-1}
\frac{1}{\sqrt{\mathcal T}}\sum_{\tau=1}^{\mathcal T}\mathbf w_{0,\tau}u_{0,i,\tau}.
\end{aligned}
\label{eq:matrix_pass3_an_rotated_score}
\end{equation}
\namedref[(iii)]{Assumption}{ass:matrix_F} and the fixed regressor dimension yield
$\mathcal T^{-1}\sum_{\tau}\mathbf w_{0,\tau}\mathbf w_{0,\tau}'
-\mathbb E[\mathbf w_{0,\tau}\mathbf w_{0,\tau}']=O_p(\mathcal T^{-1/2})$.
Thus, by \namedref[(i)]{Assumption}{ass:matrix_F},
\begin{equation}
\left(\frac{1}{\mathcal T}\sum_{\tau=1}^{\mathcal T}
\mathbf w_{0,\tau}\mathbf w_{0,\tau}'\right)^{-1}
\xrightarrow{p}\mathbf Q_0^{-1},\qquad
\frac{1}{\sqrt{\mathcal T}}\sum_{\tau=1}^{\mathcal T}
\mathbf w_{0,\tau}u_{0,i,\tau}
\xrightarrow{d}N(\mathbf0,\boldsymbol\Omega_i).
\label{eq:matrix_pass3_an_gram_score}
\end{equation}
The second convergence follows from \namedref{Assumption}{ass:matrix_G}.
\namedref{Lemma}{lem:matrix_pass1_rotation_identification} yields
$\widehat{\mathbf H}_R^{(1)}\xrightarrow{p}\boldsymbol\Gamma_R$ and
$\widehat{\mathbf H}_C^{(1)}\xrightarrow{p}\boldsymbol\Gamma_C$.
Consequently, $\mathbf D_{\mathcal T}^{-\prime}\xrightarrow{p}\mathbf H_0$.
Slutsky's theorem applied to \eqref{eq:matrix_pass3_an_first_order_reduction}
and \eqref{eq:matrix_pass3_an_rotated_score} establishes
\namedref[(ii)]{Theorem}{thm:matrix_pass3}.
\end{proof}

\subsubsection{Supplementary lemmas (Lemmas \ref{lem:matrix_pass3_generated_regressors}--\ref{lem:matrix_pass3_infeasible_ols})}
\begin{lemmaL}
\label{lem:matrix_pass3_generated_regressors}
Suppose \namedref{Assumptions}{ass:matrix_A}--\ref{ass:matrix_C} and~\ref{ass:matrix_F} hold, and let $\widehat{\mathbf w}_\tau$ and $\widetilde{\mathbf w}_\tau$ be defined above. With fixed factor dimensions and $\mathcal T,p_1,p_2\to\infty$,
\begin{equation}
\frac1{\mathcal T}\sum_{\tau=1}^{\mathcal T}\|\widehat{\mathbf w}_\tau-\widetilde{\mathbf w}_\tau\|_2^2=O_p\left(\frac1{p_1p_2}+\frac1{\mathcal T p_1^2}+\frac1{\mathcal T p_2^2}\right).
\label{eq:matrix_pass3_L11_mse}
\end{equation}
Moreover, for every fixed unit $i$,
\begin{equation}
\left\|\frac1{\sqrt{\mathcal T}}\sum_{\tau=1}^{\mathcal T}(\widehat{\mathbf w}_\tau-\widetilde{\mathbf w}_\tau)u_{0,i,\tau}\right\|_2=O_p\left(\frac1{\sqrt{p_1p_2}}+\frac1{\sqrt{\mathcal T}p_1}+\frac1{\sqrt{\mathcal T}p_2}\right),
\label{eq:matrix_pass3_L11_weighted_score}
\end{equation}
and
\begin{equation}
\left\|\frac1{\sqrt{\mathcal T}}\sum_{\tau=1}^{\mathcal T}\widetilde{\mathbf w}_\tau(\widehat{\mathbf w}_\tau-\widetilde{\mathbf w}_\tau)'\right\|=O_p\left(\frac1{\sqrt{p_1p_2}}+\frac1{\sqrt{\mathcal T}p_1}+\frac1{\sqrt{\mathcal T}p_2}\right).
\label{eq:matrix_pass3_L11_weighted_cross}
\end{equation}
\end{lemmaL}
\begin{proof}
Since the intercept is unchanged and $T=3\mathcal T$, the three monthly factor blocks imply the exact identity
\begin{equation}
\frac1{\mathcal T}\sum_{\tau=1}^{\mathcal T}\|\widehat{\mathbf w}_\tau-\widetilde{\mathbf w}_\tau\|_2^2=\frac3T\sum_{t=1}^T\left\|\widehat{\mathbf F}_t^{\mathrm{TPRF}}-(\widehat{\mathbf H}_R^{(1)})^{-1}\mathbf F_{0,t}[(\widehat{\mathbf H}_C^{(1)})^{-1}]'\right\|_F^2.
\label{eq:matrix_pass3_L11_factor_mse_identity}
\end{equation}
Recall the exact eight-product decomposition established in Pass 2:
\begin{equation}
\widehat{\mathbf F}_t^{\mathrm{TPRF}}-(\widehat{\mathbf H}_R^{(1)})^{-1}\mathbf F_{0,t}[(\widehat{\mathbf H}_C^{(1)})^{-1}]'=I_{F,t}+II_{F,t}+III_{F,t}+IV_{F,t}+V_{F,t}+VI_{F,t}+VII_{F,t}+VIII_{F,t}.
\label{eq:matrix_pass3_L11_eight_terms}
\end{equation}
All the matrices $\widehat{\mathbf H}_R^{(1)}$, $\widehat{\mathbf H}_C^{(1)}$ and their inverses have $O_p(1)$ operator norms. \namedref{Theorem}{thm:matrix_pass1_projected_rates} gives the projected loading rates
\begin{equation}
\frac{\|\widehat{\mathbf R}^{(1)}-\mathbf R_0\widehat{\mathbf H}_R^{(1)}\|_F}{\sqrt{p_1}}=O_p\left(\frac1{\sqrt{\mathcal T p_2}}+\frac1{\sqrt{\mathcal T p_1}}\right),
\label{eq:matrix_pass3_L11_row_rate}
\end{equation}
\begin{equation}
\frac{\|\widehat{\mathbf C}^{(1)}-\mathbf C_0\widehat{\mathbf H}_C^{(1)}\|_F}{\sqrt{p_2}}=O_p\left(\frac1{\sqrt{\mathcal T p_1}}+\frac1{\sqrt{\mathcal T p_2}}\right).
\label{eq:matrix_pass3_L11_column_rate}
\end{equation}
Furthermore, the refined overlap bounds of \namedref{Lemma}{lem:matrix_L10_projected_overlap} give
\begin{equation}
\left\|\frac{\widehat{\mathbf R}^{(1)\prime}(\widehat{\mathbf R}^{(1)}-\mathbf R_0\widehat{\mathbf H}_R^{(1)})}{p_1}\right\|_F=O_p\left(\frac1{\sqrt{\mathcal T p_1p_2}}+\frac1{\mathcal T p_1}+\frac1{\mathcal T p_2}\right),
\label{eq:matrix_pass3_L11_row_overlap}
\end{equation}
and the same order holds for $\widehat{\mathbf C}^{(1)\prime}(\widehat{\mathbf C}^{(1)}-\mathbf C_0\widehat{\mathbf H}_C^{(1)})/p_2$.

\namedref[(iii)]{Assumption}{ass:matrix_A} and the monthly moment bounds of \namedref{Lemma}{lem:matrix_L9_monthly_projection} imply
\begin{equation}
\frac1T\sum_{t=1}^T\|\mathbf F_{0,t}\|_F^2=O_p(1),\qquad \frac1T\sum_{t=1}^T\|\mathbf G_{0,t}\|_F^2=O_p(1),
\label{eq:matrix_pass3_L11_common_moments}
\end{equation}
\begin{equation}
\frac1T\sum_{t=1}^T\big(\|\boldsymbol\Xi_{0,t}\|_F^2+\|\boldsymbol\Xi_{0,t}\mathbf C_0\|_F^2+\|\mathbf R_0'\boldsymbol\Xi_{0,t}\|_F^2+\|\mathbf R_0'\boldsymbol\Xi_{0,t}\mathbf C_0\|_F^2\big)=O_p(p_1p_2).
\label{eq:matrix_pass3_L11_idio_moments}
\end{equation}
For $I_{F,t}$, the two estimated loading errors occur on opposite sides of $\mathbf F_{0,t}$. By submultiplicativity, \eqref{eq:matrix_pass3_L11_row_rate}--\eqref{eq:matrix_pass3_L11_common_moments} yield
\begin{equation}
\frac1T\sum_{t=1}^T\|I_{F,t}\|_F^2=O_p\left[\left(\frac1{\sqrt{\mathcal T p_1}}+\frac1{\sqrt{\mathcal T p_2}}\right)^4\right].
\label{eq:matrix_pass3_L11_product_I}
\end{equation}
For $II_{F,t}$ and $III_{F,t}$, the estimated loading matrices premultiply the loading errors. Hence we use the refined overlaps \eqref{eq:matrix_pass3_L11_row_overlap}, rather than the unprojected Frobenius errors:
\begin{equation}
\frac1T\sum_{t=1}^T\big(\|II_{F,t}\|_F^2+\|III_{F,t}\|_F^2\big)=O_p\left[\left(\frac1{\sqrt{\mathcal T p_1p_2}}+\frac1{\mathcal T p_1}+\frac1{\mathcal T p_2}\right)^2\right].
\label{eq:matrix_pass3_L11_products_II_III}
\end{equation}
For $IV_{F,t}$, the orthogonality $\mathbf R_0'\mathbf R_0^{(g)}=0$ and $\mathbf C_0'\mathbf C_0^{(g)}=0$ allows us to replace both relevant--irrelevant overlaps by the corresponding loading errors. As a result,
\begin{equation}
\frac1T\sum_{t=1}^T\|IV_{F,t}\|_F^2=O_p\left[\left(\frac1{\sqrt{\mathcal T p_1}}+\frac1{\sqrt{\mathcal T p_2}}\right)^4\right].
\label{eq:matrix_pass3_L11_product_IV}
\end{equation}
The fifth product involves the idiosyncratic matrix between two loading errors. Using \eqref{eq:matrix_pass3_L11_idio_moments},
\begin{equation}
\frac1T\sum_{t=1}^T\|V_{F,t}\|_F^2=O_p\left[\left(\frac1{\sqrt{\mathcal T p_1}}+\frac1{\sqrt{\mathcal T p_2}}\right)^4\right].
\label{eq:matrix_pass3_L11_product_V}
\end{equation}
For the sixth product, the population column loading remains inside the idiosyncratic projection, while only the row loading is estimated with error:
\begin{equation}
\frac1T\sum_{t=1}^T\|VI_{F,t}\|_F^2=O_p\left[\frac1{p_2}\left(\frac1{\sqrt{\mathcal T p_1}}+\frac1{\sqrt{\mathcal T p_2}}\right)^2\right].
\label{eq:matrix_pass3_L11_product_VI}
\end{equation}
Likewise,
\begin{equation}
\frac1T\sum_{t=1}^T\|VII_{F,t}\|_F^2=O_p\left[\frac1{p_1}\left(\frac1{\sqrt{\mathcal T p_1}}+\frac1{\sqrt{\mathcal T p_2}}\right)^2\right].
\label{eq:matrix_pass3_L11_product_VII}
\end{equation}
Finally, the fully projected idiosyncratic term satisfies
\begin{equation}
\frac1T\sum_{t=1}^T\|VIII_{F,t}\|_F^2=O_p\left(\frac1{p_1p_2}\right).
\label{eq:matrix_pass3_L11_product_VIII}
\end{equation}
The squared triangle inequality, \eqref{eq:matrix_pass3_L11_factor_mse_identity}, and the eight bounds \eqref{eq:matrix_pass3_L11_product_I}--\eqref{eq:matrix_pass3_L11_product_VIII} establish \eqref{eq:matrix_pass3_L11_mse}.

\medskip
Fix $m\in\{1,2,3\}$. By the finite second moments of $u_{0,i,\tau}$ and the common factors and by Cauchy--Schwarz,
\begin{equation}
\left\|\frac1{\sqrt{\mathcal T}}\sum_{\tau=1}^{\mathcal T}u_{0,i,\tau}\mathbf F_{0,3\tau-3+m}\right\|_F=O_p(\sqrt{\mathcal T}),\qquad \left\|\frac1{\sqrt{\mathcal T}}\sum_{\tau=1}^{\mathcal T}u_{0,i,\tau}\mathbf G_{0,3\tau-3+m}\right\|_F=O_p(\sqrt{\mathcal T}).
\label{eq:matrix_pass3_L11_factor_weighted_moments}
\end{equation}
The same upper bounds hold when $u_{0,i,\tau}$ is replaced by $1$ or by any fixed coordinate of the quarterly blocks of true factors. The score orthogonality \eqref{eq:matrix_pass3_population_orthogonality} and the covariance bound in \namedref[(iii)]{Assumption}{ass:matrix_F} give the sharper, but not necessary, estimate
\begin{equation}
\left\|\frac1{\sqrt{\mathcal T}}\sum_{\tau=1}^{\mathcal T}u_{0,i,\tau}\mathbf F_{0,3\tau-3+m}\right\|_F=O_p(1).
\label{eq:matrix_pass3_L11_centered_predictive_score}
\end{equation}
No corresponding centring is imposed on $u_{0,i,\tau}\mathbf G_{0,3\tau-3+m}$ or on products of two relevant factors.

For the idiosyncratic component, apply \namedref{Assumption}{ass:matrix_F} to deterministic canonical directions and then to the normalised columns of $\mathbf R_0$ and $\mathbf C_0$. Since the factor dimensions are fixed, Markov's inequality gives
\begin{equation}
\left\|\frac1{\sqrt{\mathcal T}}\sum_{\tau=1}^{\mathcal T}u_{0,i,\tau}\boldsymbol\Xi_{0,3\tau-3+m}\right\|_F=O_p(\sqrt{p_1p_2}),
\label{eq:matrix_pass3_L11_weighted_Xi}
\end{equation}
\begin{equation}
\left\|\frac1{\sqrt{\mathcal T}}\sum_{\tau=1}^{\mathcal T}u_{0,i,\tau}\boldsymbol\Xi_{0,3\tau-3+m}\mathbf C_0\right\|_F=O_p(\sqrt{p_1p_2}),
\label{eq:matrix_pass3_L11_weighted_XiC}
\end{equation}
\begin{equation}
\left\|\frac1{\sqrt{\mathcal T}}\sum_{\tau=1}^{\mathcal T}u_{0,i,\tau}\mathbf R_0'\boldsymbol\Xi_{0,3\tau-3+m}\right\|_F=O_p(\sqrt{p_1p_2}),
\label{eq:matrix_pass3_L11_weighted_RXi}
\end{equation}
\begin{equation}
\left\|\frac1{\sqrt{\mathcal T}}\sum_{\tau=1}^{\mathcal T}u_{0,i,\tau}\mathbf R_0'\boldsymbol\Xi_{0,3\tau-3+m}\mathbf C_0\right\|_F=O_p(\sqrt{p_1p_2}).
\label{eq:matrix_pass3_L11_weighted_RXiC}
\end{equation}
These four estimates also hold with $u_{0,i,\tau}$ replaced by $1$ or a fixed true-factor coordinate, as stipulated in \namedref{Assumption}{ass:matrix_F}.

All loading errors and rotations in the eight-term factor decomposition are common to the dates $\tau$ and can be taken outside the temporal sums. In particular,
\begin{align}
&\frac1{\sqrt{\mathcal T}}\sum_{\tau=1}^{\mathcal T}u_{0,i,\tau}II_{F,3\tau-3+m}\nonumber\\
&\quad=\frac{\widehat{\mathbf R}^{(1)\prime}}{p_1}\left[\mathbf R_0-\widehat{\mathbf R}^{(1)}(\widehat{\mathbf H}_R^{(1)})^{-1}\right]\left(\frac1{\sqrt{\mathcal T}}\sum_{\tau=1}^{\mathcal T}u_{0,i,\tau}\mathbf F_{0,3\tau-3+m}\right)[(\widehat{\mathbf H}_C^{(1)})^{-1}]'.
\label{eq:matrix_pass3_L11_exact_II_sum}
\end{align}
Applying \eqref{eq:matrix_pass3_L11_factor_weighted_moments} and \eqref{eq:matrix_pass3_L11_row_overlap}, we obtain
\begin{equation}
\left\|\frac1{\sqrt{\mathcal T}}\sum_{\tau=1}^{\mathcal T}u_{0,i,\tau}II_{F,3\tau-3+m}\right\|_F=O_p\left(\frac1{\sqrt{p_1p_2}}+\frac1{\sqrt{\mathcal T}p_1}+\frac1{\sqrt{\mathcal T}p_2}\right).
\label{eq:matrix_pass3_L11_weighted_II_III}
\end{equation}
The same bound holds with $II_{F,3\tau-3+m}$ replaced by $III_{F,3\tau-3+m}$.
For the first and fourth products, the two loading-error factors and \eqref{eq:matrix_pass3_L11_factor_weighted_moments} give
\begin{equation}
\left\|\frac1{\sqrt{\mathcal T}}\sum_{\tau=1}^{\mathcal T}u_{0,i,\tau}IV_{F,3\tau-3+m}\right\|_F=O_p\left(\frac1{\sqrt{\mathcal T}p_1}+\frac1{\sqrt{\mathcal T}p_2}\right).
\label{eq:matrix_pass3_L11_weighted_I_IV}
\end{equation}
The same bound holds for $I_{F,3\tau-3+m}$.
For the double-loading-error idiosyncratic term, \eqref{eq:matrix_pass3_L11_weighted_Xi} yields
\begin{equation}
\left\|\frac1{\sqrt{\mathcal T}}\sum_{\tau=1}^{\mathcal T}u_{0,i,\tau}V_{F,3\tau-3+m}\right\|_F=O_p\left[\left(\frac1{\sqrt{\mathcal T p_1}}+\frac1{\sqrt{\mathcal T p_2}}\right)^2\right].
\label{eq:matrix_pass3_L11_weighted_V}
\end{equation}
For the sixth product, extracting the row-loading error gives the exact identity
\begin{equation}
\frac1{\sqrt{\mathcal T}}\sum_{\tau=1}^{\mathcal T}u_{0,i,\tau}VI_{F,3\tau-3+m}=\frac{[\widehat{\mathbf R}^{(1)}-\mathbf R_0\widehat{\mathbf H}_R^{(1)}]'}{p_1p_2}\left(\frac1{\sqrt{\mathcal T}}\sum_{\tau=1}^{\mathcal T}u_{0,i,\tau}\boldsymbol\Xi_{0,3\tau-3+m}\mathbf C_0\right)\widehat{\mathbf H}_C^{(1)}.
\label{eq:matrix_pass3_L11_exact_VI_sum}
\end{equation}
Together with \eqref{eq:matrix_pass3_L11_weighted_XiC}, this implies
\begin{equation}
\left\|\frac1{\sqrt{\mathcal T}}\sum_{\tau=1}^{\mathcal T}u_{0,i,\tau}VI_{F,3\tau-3+m}\right\|_F=O_p\left[\frac1{\sqrt{p_2}}\left(\frac1{\sqrt{\mathcal T p_1}}+\frac1{\sqrt{\mathcal T p_2}}\right)\right].
\label{eq:matrix_pass3_L11_weighted_VI}
\end{equation}
Similarly,
\begin{equation}
\left\|\frac1{\sqrt{\mathcal T}}\sum_{\tau=1}^{\mathcal T}u_{0,i,\tau}VII_{F,3\tau-3+m}\right\|_F=O_p\left[\frac1{\sqrt{p_1}}\left(\frac1{\sqrt{\mathcal T p_1}}+\frac1{\sqrt{\mathcal T p_2}}\right)\right].
\label{eq:matrix_pass3_L11_weighted_VII}
\end{equation}
Finally, by \eqref{eq:matrix_pass3_L11_weighted_RXiC},
\begin{equation}
\left\|\frac1{\sqrt{\mathcal T}}\sum_{\tau=1}^{\mathcal T}u_{0,i,\tau}VIII_{F,3\tau-3+m}\right\|_F=O_p\left(\frac1{\sqrt{p_1p_2}}\right).
\label{eq:matrix_pass3_L11_weighted_VIII}
\end{equation}
The quarterly regressor contains three factor blocks of fixed dimension, so adding the eight bounds for $m=1,2,3$ proves \eqref{eq:matrix_pass3_L11_weighted_score}.

\medskip
The three factor blocks of $\widetilde{\mathbf w}_\tau$ are obtained from the blocks of true factors by the same rotations in \eqref{eq:matrix_pass3_rotated_factor_block}. These rotations have $O_p(1)$ norms and do not depend on $\tau$. Thus the bounds for the regression-weighted temporal averages remain valid after replacing $u_{0,i,\tau}$ by $1$ or a fixed coordinate of the quarterly blocks of true factors. In particular, we retain the $O_p(\sqrt{\mathcal T})$ bound for sums of two common-factor terms, which need not be centred. The idiosyncratic bounds continue to follow from \namedref{Assumption}{ass:matrix_F}. Applying the triangle inequality to the three quarterly blocks gives \eqref{eq:matrix_pass3_L11_weighted_cross}.
\end{proof}
\begin{lemmaL}
\label{lem:matrix_pass3_infeasible_ols}
Suppose \namedref{Assumptions}{ass:matrix_A}--\ref{ass:matrix_C} and~\ref{ass:matrix_F} hold. For every fixed unit $i$, the sample second-moment matrix and the infeasible quarterly regression score satisfy
\begin{equation}
\left\|\left(\frac1{\mathcal T}\sum_{\tau=1}^{\mathcal T}\widetilde{\mathbf w}_\tau\widetilde{\mathbf w}_\tau'\right)^{-1}\right\|=O_p(1),\qquad \left\|\frac1{\sqrt{\mathcal T}}\sum_{\tau=1}^{\mathcal T}\widetilde{\mathbf w}_\tau u_{0,i,\tau}\right\|_2=O_p(1).
\label{eq:matrix_pass3_L12_moment_and_score}
\end{equation}
Consequently,
\begin{equation}
\|\widetilde{\boldsymbol\theta}_i-\boldsymbol\theta_{i,0}^{\dagger}\|_2=O_p(\mathcal T^{-1/2}).
\label{eq:matrix_pass3_L12_oracle_rate}
\end{equation}
\end{lemmaL}
\begin{proof}
For fixed coordinates $a,b$ of $\mathbf w_{0,\tau}$, stationarity and the covariance summability in \namedref{Assumption}{ass:matrix_F} imply
\begin{align}
&E\left|\frac1{\mathcal T}\sum_{\tau=1}^{\mathcal T}\big(w_{0,\tau,a}w_{0,\tau,b}-E[w_{0,\tau,a}w_{0,\tau,b}]\big)\right|^2\nonumber\\
&\quad\le\frac1{\mathcal T}\sum_{h=-\infty}^{\infty}\big|\operatorname{Cov}(w_{0,\tau,a}w_{0,\tau,b},w_{0,\tau-h,a}w_{0,\tau-h,b})\big|\le\frac c{\mathcal T}.
\label{eq:matrix_pass3_L12_element_second_moment}
\end{align}
The dimension of $\mathbf w_{0,\tau}$ is fixed. Summing over its entries and applying Markov's inequality therefore gives
\begin{equation}
\left\|\frac1{\mathcal T}\sum_{\tau=1}^{\mathcal T}\mathbf w_{0,\tau}\mathbf w_{0,\tau}'-E[\mathbf w_{0,\tau}\mathbf w_{0,\tau}']\right\|_F=O_p(\mathcal T^{-1/2}).
\label{eq:matrix_pass3_L12_primitive_gram}
\end{equation}
By \namedref{Assumption}{ass:matrix_F}, the minimum eigenvalue of the population second-moment matrix is bounded away from zero. Hence Weyl's inequality and \eqref{eq:matrix_pass3_L12_primitive_gram} yield
\begin{equation}
\left\|\left(\frac1{\mathcal T}\sum_{\tau=1}^{\mathcal T}\mathbf w_{0,\tau}\mathbf w_{0,\tau}'\right)^{-1}\right\|=O_p(1).
\label{eq:matrix_pass3_L12_primitive_inverse}
\end{equation}

\medskip
The population normal equations \eqref{eq:matrix_pass3_population_orthogonality} give $E[\mathbf w_{0,\tau}u_{0,i,\tau}]=0$. Expanding the second moment and applying \namedref{Assumption}{ass:matrix_F},
\begin{equation}
E\left\|\frac1{\sqrt{\mathcal T}}\sum_{\tau=1}^{\mathcal T}\mathbf w_{0,\tau}u_{0,i,\tau}\right\|_2^2=O(1).
\label{eq:matrix_pass3_L12_score_variance}
\end{equation}
Indeed, after expanding the squared norm, the covariance sum is bounded by a fixed-dimensional constant multiplied by the absolutely summable matrix covariance norms in \namedref[(iii)]{Assumption}{ass:matrix_F}.
Since the score dimension is fixed, Markov's inequality implies
\begin{equation}
\left\|\frac1{\sqrt{\mathcal T}}\sum_{\tau=1}^{\mathcal T}\mathbf w_{0,\tau}u_{0,i,\tau}\right\|_2=O_p(1).
\label{eq:matrix_pass3_L12_primitive_score}
\end{equation}

\medskip
By \eqref{eq:matrix_pass3_rotated_factor_block}, $\widetilde{\mathbf w}_\tau$ differs from $\mathbf w_{0,\tau}$ only by the same nonsingular blockwise rotation, while the intercept is unchanged. \namedref{Theorem}{thm:matrix_pass1_projected_rates} implies that this rotation and its inverse have $O_p(1)$ operator norms. Consequently, the sample second-moment inverse bound \eqref{eq:matrix_pass3_L12_primitive_inverse} and score bound \eqref{eq:matrix_pass3_L12_primitive_score} transfer to $\widetilde{\mathbf w}_\tau$, proving \eqref{eq:matrix_pass3_L12_moment_and_score}.

\medskip
By \eqref{eq:matrix_pass3_exact_infeasible_regression}, the normal equations for the infeasible regression give the exact identity
\begin{equation}
\widetilde{\boldsymbol\theta}_i-\boldsymbol\theta_{i,0}^{\dagger}
=\left(\frac{1}{\mathcal T}\sum_{\tau=1}^{\mathcal T}
\widetilde{\mathbf w}_\tau\widetilde{\mathbf w}_\tau'\right)^{-1}\left(\frac{1}{\mathcal T}\sum_{\tau=1}^{\mathcal T}
\widetilde{\mathbf w}_\tau u_{0,i,\tau}\right).
\label{eq:matrix_pass3_L12_ols_identity}
\end{equation}
The first bound in \eqref{eq:matrix_pass3_L12_moment_and_score} and the $O_p(\mathcal T^{-1/2})$ unnormalised score implied by its second bound establish \eqref{eq:matrix_pass3_L12_oracle_rate}.
\end{proof}

\subsubsection{Proof of \texorpdfstring{\namedref{Proposition}{cor:matrix_pass3_imputed}}{Proposition \ref{cor:matrix_pass3_imputed}}}
\begin{proof}
Work in the imputed coordinates, with complete-panel factor blocks
\[
\bigl[(\widehat{\mathbf H}_C^{(1),\mathrm{imp}})^{-1}
\widehat{\mathbf H}_C^{(1)}\bigr]\otimes
\bigl[(\widehat{\mathbf H}_R^{(1),\mathrm{imp}})^{-1}
\widehat{\mathbf H}_R^{(1)}\bigr].
\]
Write $\widehat{\mathbf R}^{(1)},\widehat{\mathbf C}^{(1)},
\widehat{\mathbf F}^{\tprf}_t,\widehat{\mathbf w}_\tau$ and
$\widehat{\boldsymbol\theta}_i$ in these coordinates. Then
\begin{equation*}
\begin{aligned}
p_1p_2(\widehat{\mathbf F}^{\tprf,\mathrm{imp}}_t-\widehat{\mathbf F}^{\tprf}_t)
={}&(\widehat{\mathbf R}^{(1),\mathrm{imp}}-\widehat{\mathbf R}^{(1)})'
\mathbf X_t\widehat{\mathbf C}^{(1),\mathrm{imp}}\\
&+(\widehat{\mathbf R}^{(1)})'\mathbf X_t
(\widehat{\mathbf C}^{(1),\mathrm{imp}}-\widehat{\mathbf C}^{(1)})\\
&+(\widehat{\mathbf R}^{(1),\mathrm{imp}})'[(\mathbf1-\mathbf O_t)\circ
(\widehat{\widetilde{\mathcal X}}_t-\widetilde{\mathcal X}_t-\boldsymbol\Xi_{0,t})]
\widehat{\mathbf C}^{(1),\mathrm{imp}}.
\end{aligned}
\end{equation*}
By \eqref{eq:matrix_pass1_imputed_moment_bound} and
\hyperref[ass:matrix_H]{H(i), (iii)--(iv)},
\begin{equation*}
\frac{1}{Tp_1p_2}\sum_t(\|\mathbf X_t\|_F^2+\|\boldsymbol\Xi_{0,t}\|_F^2)=O_p(1),
\qquad \frac1T\sum_t\rho_t\leq1-\psi_0 .
\end{equation*}
The core normal equations give
\begin{equation*}
\begin{multlined}
\frac{\|\widehat{\widetilde{\mathcal X}}_t-\widetilde{\mathcal X}_t\|_F}{\sqrt{p_1p_2}}
\leq O_p\!\left(\frac1{\sqrt T}+\frac1{p_1}+\frac1{p_2}\right)
\frac{\|\mathbf K_{0,t}\|_F+\|\boldsymbol\Xi_{0,t}\|_F}{\sqrt{p_1p_2}}\\
{}+O_p(1)\frac{\|\mathbf A_0'(\mathbf O_t\circ\boldsymbol\Xi_{0,t})\mathbf B_0\|_F}{\sqrt{p_1p_2}},
\end{multlined}
\end{equation*}
with the same stochastic constants for all $t$. By \hyperref[ass:matrix_H]{H(i), (iii)},
\begin{equation*}
\begin{aligned}
\frac1T\sum_t\rho_t
\mathbb E\!\left[\frac{\|\mathbf K_{0,t}\|_F^2+\|\boldsymbol\Xi_{0,t}\|_F^2}{p_1p_2}
\ \middle|\ \mathbf O_1,\ldots,\mathbf O_T\right]&\leq c(1-\psi_0),\\
\frac1T\sum_t\rho_t\,
\mathbb E\!\left[\|\mathbf A_0'(\mathbf O_t\circ\boldsymbol\Xi_{0,t})\mathbf B_0\|_F^2
\ \middle|\ \mathbf O_1,\ldots,\mathbf O_T\right]&\leq c(1-\psi_0).
\end{aligned}
\end{equation*}
For the projected common error, \hyperref[ass:matrix_B]{B(ii)} gives
\begin{equation*}
\begin{multlined}
\frac1T\sum_t\left\|\frac{\mathbf R_0'[(\mathbf1-\mathbf O_t)\circ
(\widehat{\widetilde{\mathcal X}}_t-\widetilde{\mathcal X}_t)]\mathbf C_0}{p_1p_2}\right\|_F^2\\
\leq\frac{c}{T}\sum_t\rho_t
\frac{\|\widehat{\widetilde{\mathcal X}}_t-\widetilde{\mathcal X}_t\|_F^2}{p_1p_2}
=O_p\!\left((1-\psi_0)\left(\frac1{\sqrt T}+\frac1{p_1}+\frac1{p_2}\right)^2\right).
\end{multlined}
\end{equation*}
By the conditional covariance bound in \hyperref[ass:matrix_H]{H(iii)},
\begin{equation*}
\begin{aligned}
\frac1T\sum_t\left\|\frac{\mathbf R_0'[(\mathbf1-\mathbf O_t)\circ\boldsymbol\Xi_{0,t}]
\mathbf C_0}{p_1p_2}\right\|_F^2&=O_p\!\left(\frac{1-\psi_0}{p_1p_2}\right),\\
\frac1{Tp_1p_2}\sum_t\|(\mathbf1-\mathbf O_t)\circ\boldsymbol\Xi_{0,t}\|_F^2
&=O_p(1-\psi_0).
\end{aligned}
\end{equation*}
The loading replacements cost at most the normalised loading errors
in \namedref{Proposition}{cor:matrix_pass1_imputed} times the unprojected
root mean square completion error, which is $O_p(1)$.
Thus
\begin{equation}
\left(\frac1{\mathcal T}\sum_\tau
\|\widehat{\mathbf w}_\tau^{\mathrm{imp}}-\widehat{\mathbf w}_\tau\|_2^2\right)^{1/2}
=O_p\!\left(\frac1{\sqrt{\mathcal T}}
+(1-\psi_0)^{1/4}\left(\frac1{p_1}+\frac1{p_2}\right)\right).
\label{eq:matrix_pass3_imputed_rms}
\end{equation}
Under bounded patterns, use $(1-\psi_0)^{1/2}$ by
\namedref{Proposition}{cor:matrix_pass1_imputed}.
Set $\widehat{\mathbf Q}=\mathcal T^{-1}\sum_\tau\widehat{\mathbf w}_\tau
\widehat{\mathbf w}_\tau'$ and define $\widehat{\mathbf Q}^{\mathrm{imp}}$
using $\widehat{\mathbf w}_\tau^{\mathrm{imp}}$.
By \namedref{Assumption}{ass:matrix_F} and \eqref{eq:matrix_pass3_imputed_rms},
\[
\|\widehat{\mathbf Q}^{-1}\|=O_p(1),\qquad
\|\widehat{\mathbf Q}^{\mathrm{imp}}-\widehat{\mathbf Q}\|=o_p(1),
\qquad\|(\widehat{\mathbf Q}^{\mathrm{imp}})^{-1}\|=O_p(1).
\]
The two normal equations give
\begin{equation}
\begin{aligned}
\widehat{\mathbf Q}^{\mathrm{imp}}(\widehat{\boldsymbol\theta}_i^{\mathrm{imp}}
-\widehat{\boldsymbol\theta}_i)
={}&\frac1{\mathcal T}\sum_\tau
(\widehat{\mathbf w}_\tau^{\mathrm{imp}}-\widehat{\mathbf w}_\tau)
(y_{i,\tau}-\widehat{\mathbf w}_\tau'\widehat{\boldsymbol\theta}_i)\\
&-\frac1{\mathcal T}\sum_\tau
\widehat{\mathbf w}_\tau(\widehat{\mathbf w}_\tau^{\mathrm{imp}}-\widehat{\mathbf w}_\tau)'
\widehat{\boldsymbol\theta}_i\\
&-\frac1{\mathcal T}\sum_\tau
(\widehat{\mathbf w}_\tau^{\mathrm{imp}}-\widehat{\mathbf w}_\tau)
(\widehat{\mathbf w}_\tau^{\mathrm{imp}}-\widehat{\mathbf w}_\tau)'
\widehat{\boldsymbol\theta}_i .
\end{aligned}
\label{eq:matrix_pass3_imputed_scores}
\end{equation}
Cauchy--Schwarz and \eqref{eq:matrix_pass3_imputed_rms} bound the
right-hand side by the order in \eqref{eq:matrix_pass3_imputed_rms}.
With \namedref[(i)]{Theorem}{thm:matrix_pass3}, this gives
\eqref{eq:matrix_pass3_imputed_coarse_rate} and
\eqref{eq:matrix_pass3_imputed_rate_growth}.

\end{proof}

\clearpage
\FloatBarrier

\begingroup
\setstretch{1}
\section{Additional Monte Carlo evidence}
\label{sec:app_B}
\captionsetup{skip=3pt}
\captionsetup[subfigure]{skip=2pt}

\subsection{Nowcast performance by month of the quarter}
\label{subsec:mc_vintage}

\namedref{Figure}{fig:mc_vintage_2x2} complements \namedref{Table}{tab:mc_all} with month-specific RMSFEs for four persistence configurations. 

\begin{figure}[H] 
    \centering

    \mclegend

    \vspace{0.2em}

    \begin{subfigure}{0.48\linewidth}
        \centering
        \includegraphics[
            width=\linewidth,height=4.5cm,keepaspectratio,
            trim={0.1cm 0.15cm 3.2cm 0.65cm},
            clip
        ]{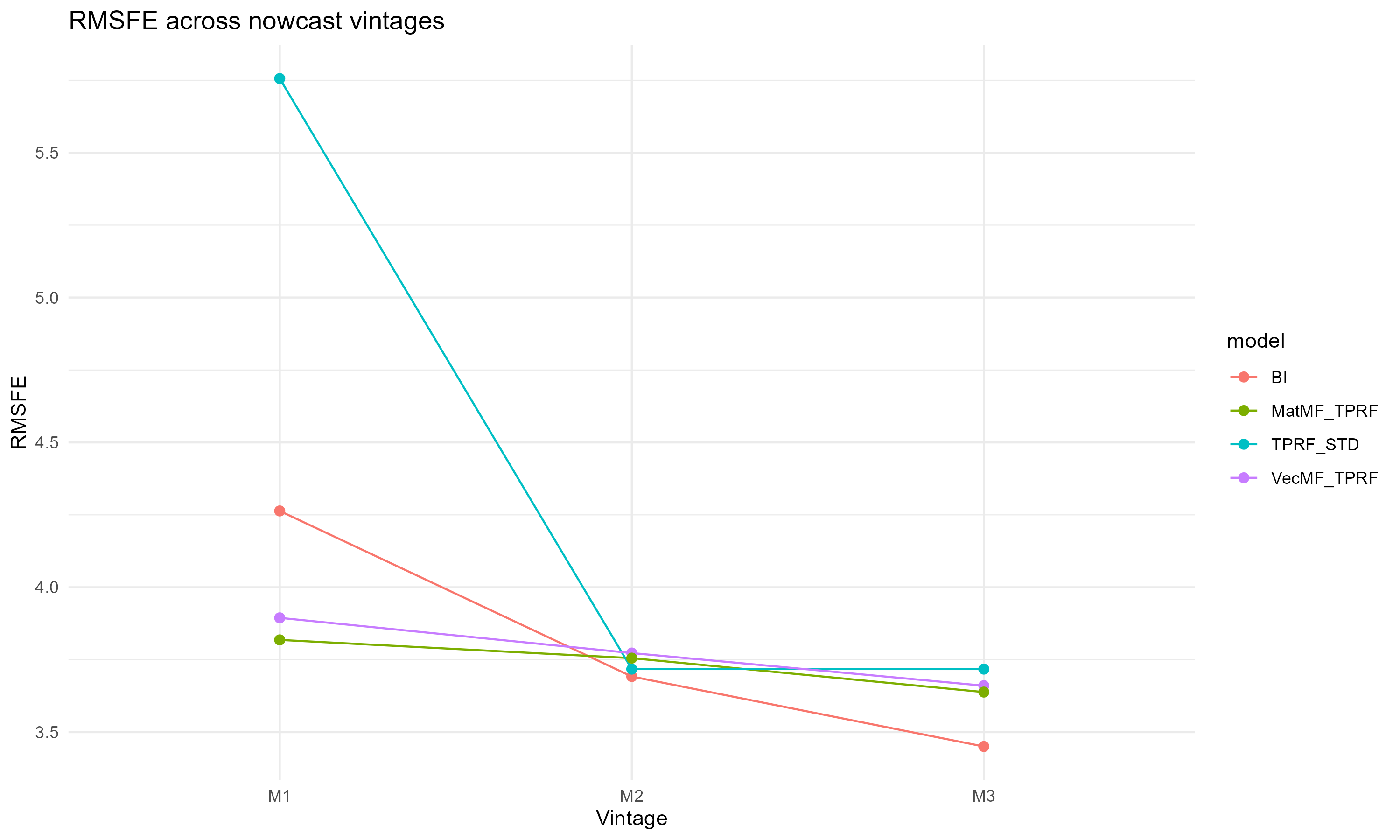}
        \caption*{\footnotesize \(B_g \otimes A_g = 0.3I,\; B_e \otimes A_e = 0I\)}
    \end{subfigure}
    \hfill
    \begin{subfigure}{0.48\linewidth}
        \centering
        \includegraphics[
            width=\linewidth,height=4.5cm,keepaspectratio,
            trim={0.1cm 0.15cm 3.2cm 0.65cm},
            clip
        ]{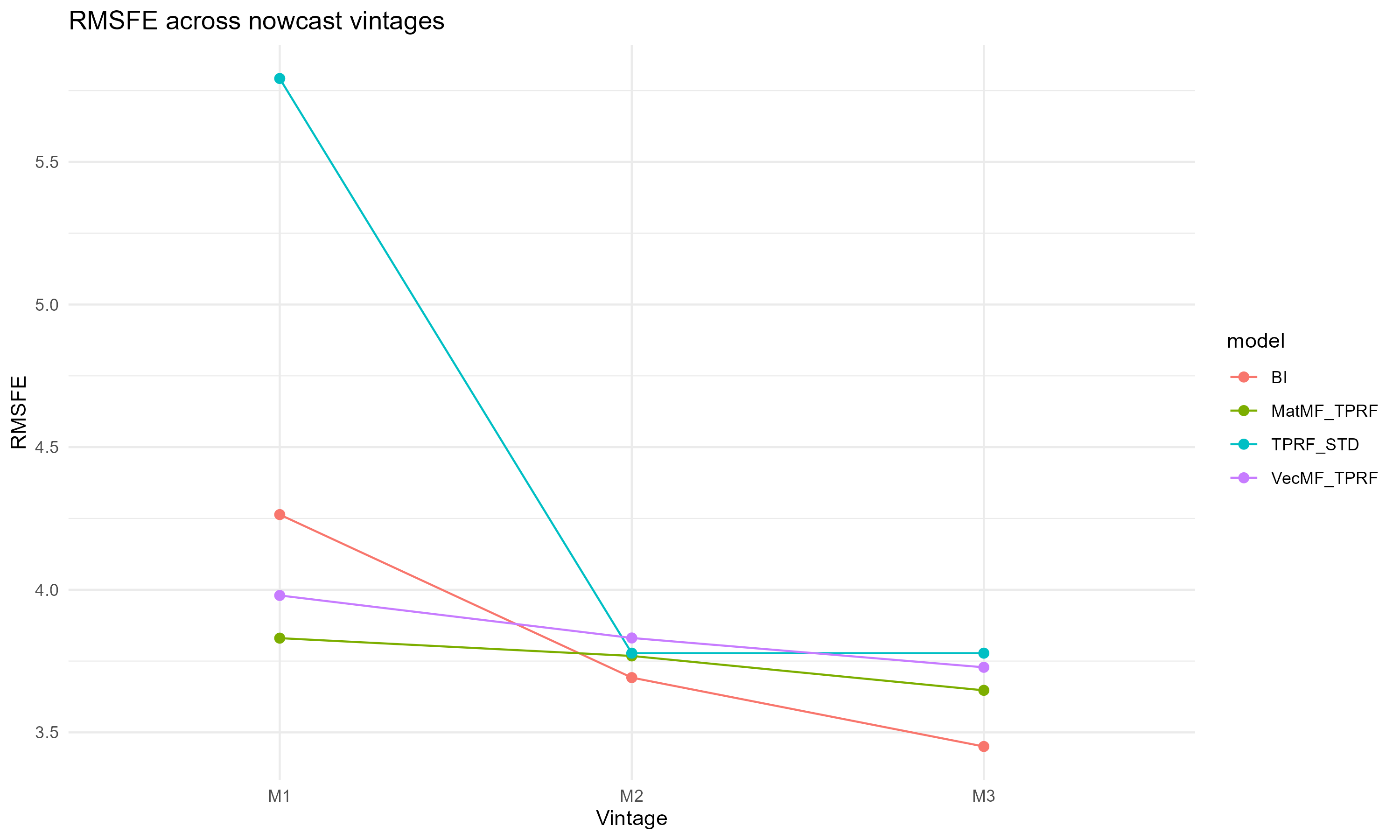}
        \caption*{\footnotesize \(B_g \otimes A_g = 0.3I,\; B_e \otimes A_e = 0.9I\)}
    \end{subfigure}

    \vspace{0.2em}

    \begin{subfigure}{0.48\linewidth}
        \centering
        \includegraphics[
            width=\linewidth,height=4.5cm,keepaspectratio,
            trim={0.1cm 0.15cm 3.2cm 0.65cm},
            clip
        ]{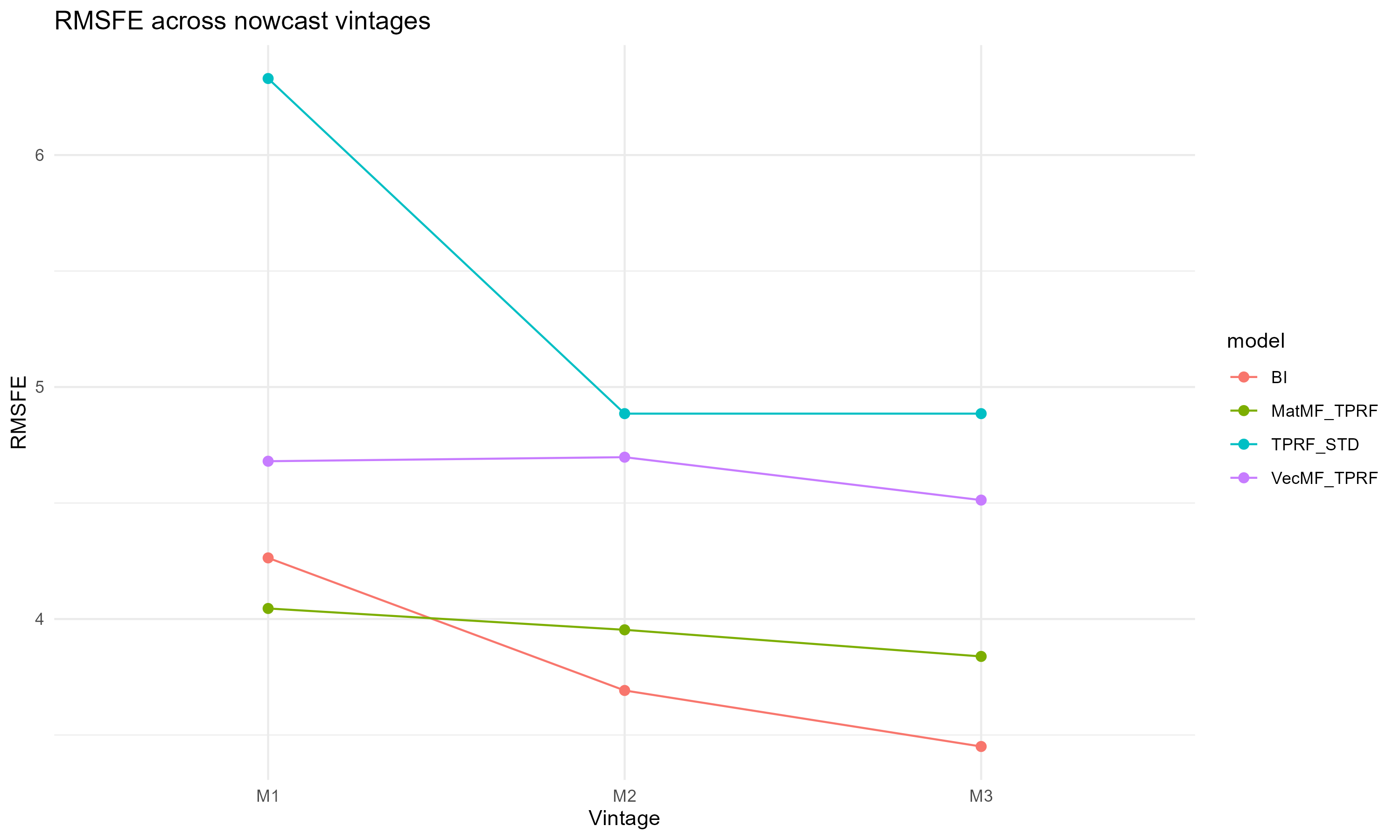}
        \caption*{\footnotesize \(B_g \otimes A_g = 0.95I,\; B_e \otimes A_e = 0I\)}
    \end{subfigure}
    \hfill
    \begin{subfigure}{0.48\linewidth}
        \centering
        \includegraphics[
            width=\linewidth,height=4.5cm,keepaspectratio,
            trim={0.1cm 0.15cm 3.2cm 0.65cm},
            clip
        ]{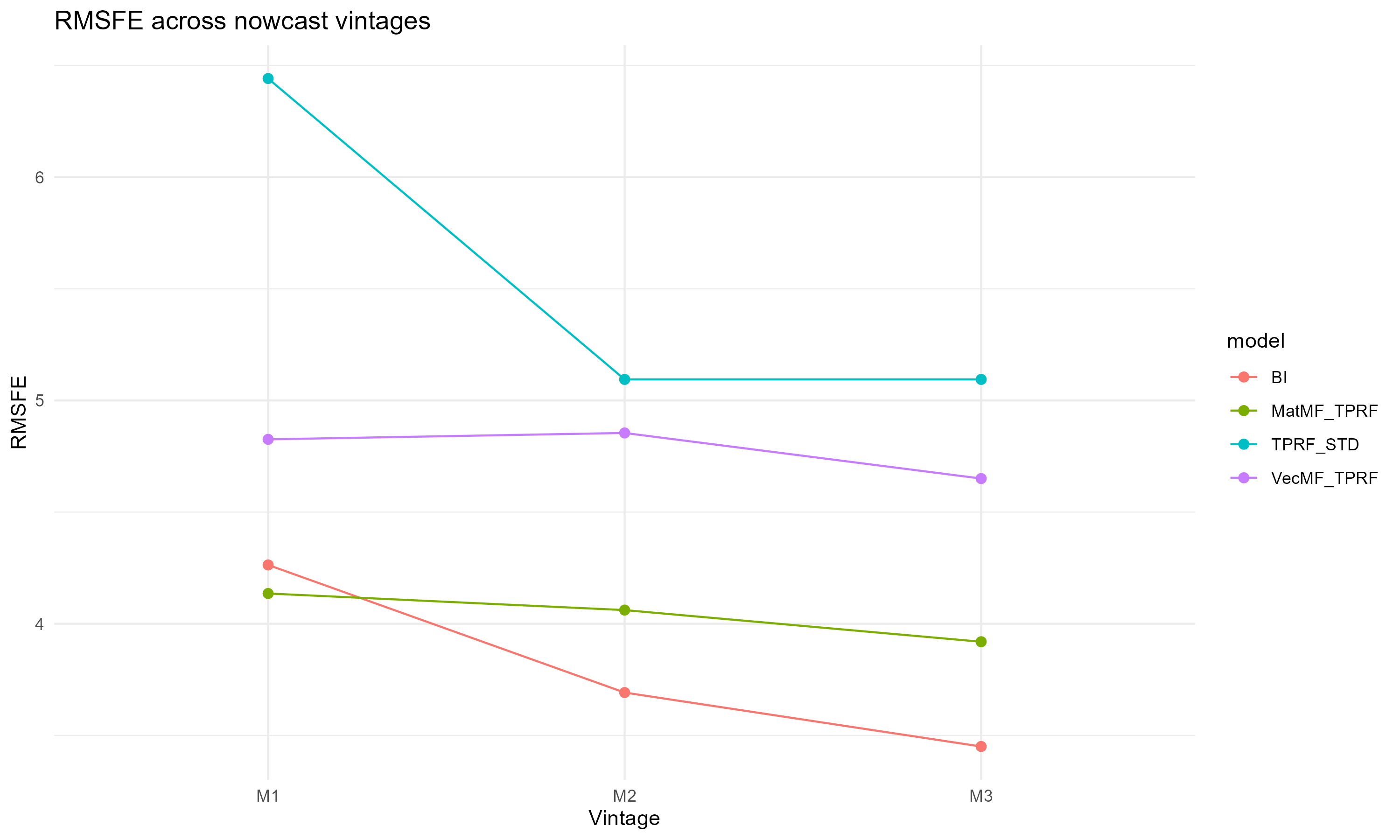}
        \caption*{\footnotesize \(B_g \otimes A_g = 0.95I,\; B_e \otimes A_e = 0.9I\)}
    \end{subfigure}

    \caption{Monte Carlo nowcast performance by month of the quarter for \(T=201\), \(p_1=20\), and \(p_2=50\), under alternative persistence values for the irrelevant common and idiosyncratic components.}
    \label{fig:mc_vintage_2x2}
\end{figure}
\subsection{Verifying the asymptotic normality}
\label{subsubsec:mc_loading_an_diagnostics}

\namedref{Figure}{fig:an_hist_all_passes} reports the histograms
corresponding to the Q--Q plots in
\namedref{Figure}{fig:an_qq_all_passes}.

\begin{figure}[H]
    \centering
    \includegraphics[width=\textwidth]{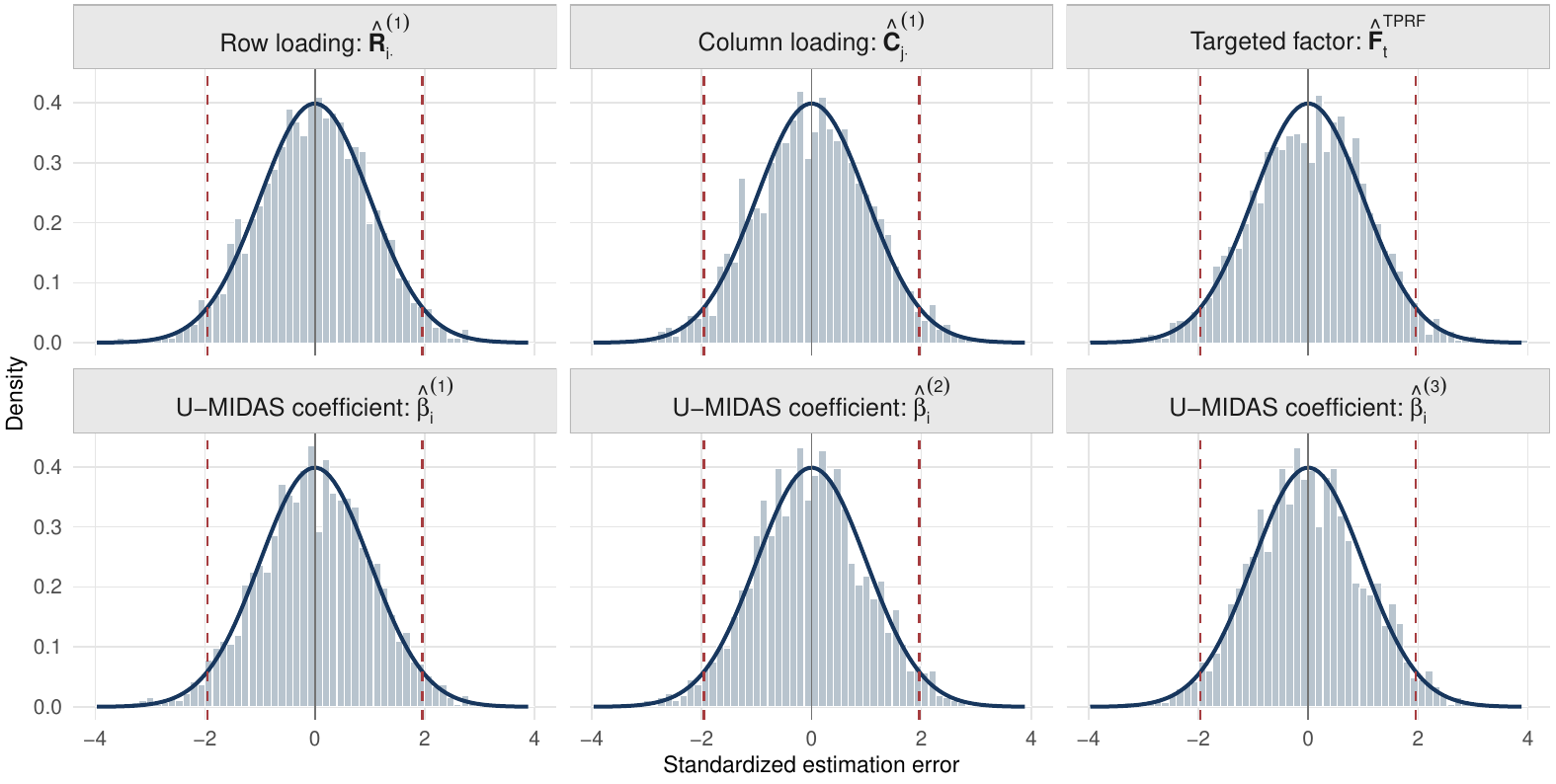}
    \caption{Histograms of the standardised estimation errors
    of the projected loadings, targeted factor and U--MIDAS
    coefficients over 2,000 replications. The solid blue curves
    represent the standard normal density, and the dashed red
    lines its 2.5th and 97.5th percentiles.}
    \label{fig:an_hist_all_passes}
\end{figure}
\endgroup
\clearpage

\section{Additional empirical results}
\label{sec:app_C}

\subsection{Predictor panel}
\label{subsec:PredictorSelected}

\vspace{0.05cm}
\renewcommand{\arraystretch}{0.82}
\setlength{\tabcolsep}{1.6pt}
\newcommand{\setcell}[1]{{\fontsize{4.1}{4.4}\selectfont #1}}
\begingroup
\centering
\fontsize{7.7}{8.1}\selectfont
\providecommand{\setcell}[1]{#1}
\renewcommand{\setcell}[1]{{\fontsize{4.8}{6.1}\selectfont #1}}
\renewcommand{\arraystretch}{0.55}
\setlength{\extrarowheight}{0pt}
\setlength{\tabcolsep}{1.6pt}
\setlength{\LTleft}{0pt plus 1fill}
\setlength{\LTright}{0pt plus 1fill}
\setlength{\LTpre}{0pt}
\setlength{\LTpost}{0pt}
\begin{longtable}{@{}c p{1.55cm} p{7.90cm} *{13}{c}@{}}
\caption{Composition and country coverage of the information set} 
\vspace{-0.2cm}
\label{tab:fixed_information_set} \\
\toprule
\textbf{N} & \textbf{ID} & \textbf{Series} & \textbf{Cl.} & \textbf{Cat.} & \textbf{Tr.} & \textbf{Fr.} & \textbf{Del.} & \textbf{DE} & \textbf{FR} & \textbf{IT} & \textbf{ES} & \textbf{NL} & \textbf{BE} & \textbf{AT} & \textbf{PT} \\
\midrule \midrule \endfirsthead
\multicolumn{16}{c}{\scriptsize\textit{Table \thetable\ continued}} \\
\toprule
\textbf{N} & \textbf{ID} & \textbf{Series} & \textbf{Cl.} & \textbf{Cat.} & \textbf{Tr.} & \textbf{Fr.} & \textbf{Del.} & \textbf{DE} & \textbf{FR} & \textbf{IT} & \textbf{ES} & \textbf{NL} & \textbf{BE} & \textbf{AT} & \textbf{PT} \\
\midrule \midrule \endhead
\midrule \multicolumn{16}{r}{\scriptsize\textit{Continued on next page}} \\
\endfoot
\bottomrule \endlastfoot
\multicolumn{16}{c}{\textbf{National Accounts / Real Economy}} \\
\midrule
1 & EXPGS & Real Export Goods and services & R & H & 1 & Q & 45 & \setcell{$\checkmark$} & \setcell{$\checkmark$} & \setcell{$\checkmark$} & \setcell{$\checkmark$} & \setcell{$\checkmark$} & \setcell{$\checkmark$} & \setcell{$\checkmark$} & \setcell{$\checkmark$} \\
2 & GCF & Real Gross capital formation & R & H & 1 & Q & 45 & \setcell{$\checkmark$} & \setcell{$\checkmark$} & \setcell{$\checkmark$} & \setcell{$\checkmark$} & \setcell{$\checkmark$} & \setcell{$\checkmark$} & \setcell{$\checkmark$} & \setcell{$\checkmark$} \\
3 & GFACON & Real Gross Fixed Capital Formation: Construction & R & H & 1 & Q & 45 & \setcell{$\checkmark$} & \setcell{$\checkmark$} & \setcell{$\checkmark$} & \setcell{$\checkmark$} & \setcell{$\checkmark$} & - & \setcell{$\checkmark$} & \setcell{$\checkmark$} \\
4 & GFAMG & Real Gross Fixed Capital Formation: Machinery and Equipment & R & H & 1 & Q & 45 & \setcell{$\checkmark$} & \setcell{$\checkmark$} & \setcell{$\checkmark$} & \setcell{$\checkmark$} & \setcell{$\checkmark$} & - & \setcell{$\checkmark$} & \setcell{$\checkmark$} \\
5 & GFCF & Real Gross fixed capital formation & R & H & 1 & Q & 45 & \setcell{$\checkmark$} & \setcell{$\checkmark$} & \setcell{$\checkmark$} & \setcell{$\checkmark$} & \setcell{$\checkmark$} & \setcell{$\checkmark$} & \setcell{$\checkmark$} & \setcell{$\checkmark$} \\
6 & GNFCPS & Gross Profit Share of Non-Financial Corporations & R & H & 1 & Q & 45 & \setcell{$\checkmark$} & \setcell{$\checkmark$} & \setcell{$\checkmark$} & \setcell{$\checkmark$} & \setcell{$\checkmark$} & \setcell{$\checkmark$} & \setcell{$\checkmark$} & \setcell{$\checkmark$} \\
7 & HFCE & Real Households consumption expenditure & R & H & 1 & Q & 45 & \setcell{$\checkmark$} & \setcell{$\checkmark$} & \setcell{$\checkmark$} & \setcell{$\checkmark$} & \setcell{$\checkmark$} & \setcell{$\checkmark$} & \setcell{$\checkmark$} & \setcell{$\checkmark$} \\
8 & IMPGS & Real Import Goods and services & R & H & 1 & Q & 45 & \setcell{$\checkmark$} & \setcell{$\checkmark$} & \setcell{$\checkmark$} & \setcell{$\checkmark$} & \setcell{$\checkmark$} & \setcell{$\checkmark$} & \setcell{$\checkmark$} & \setcell{$\checkmark$} \\
\midrule
\multicolumn{16}{c}{\textbf{Labor Market}} \\
\midrule
9 & UNEO25 & Unemployment: Over 25 years & R & H & 0 & M & 45 & \setcell{$\checkmark$} & \setcell{$\checkmark$} & \setcell{$\checkmark$} & \setcell{$\checkmark$} & \setcell{$\checkmark$} & \setcell{$\checkmark$} & \setcell{$\checkmark$} & \setcell{$\checkmark$} \\
10 & EMP & Employees (domestic concept) & R & H & 1 & Q & 45 & \setcell{$\checkmark$} & \setcell{$\checkmark$} & \setcell{$\checkmark$} & \setcell{$\checkmark$} & \setcell{$\checkmark$} & \setcell{$\checkmark$} & \setcell{$\checkmark$} & \setcell{$\checkmark$} \\
11 & EMPCON & Quarterly Employment: Construction & R & H & 1 & Q & 45 & \setcell{$\checkmark$} & \setcell{$\checkmark$} & \setcell{$\checkmark$} & \setcell{$\checkmark$} & \setcell{$\checkmark$} & \setcell{$\checkmark$} & \setcell{$\checkmark$} & \setcell{$\checkmark$} \\
12 & EMPPR & Quarterly Employment: Professional, Scientific, Technical activities & R & H & 1 & Q & 45 & \setcell{$\checkmark$} & \setcell{$\checkmark$} & \setcell{$\checkmark$} & \setcell{$\checkmark$} & \setcell{$\checkmark$} & \setcell{$\checkmark$} & \setcell{$\checkmark$} & \setcell{$\checkmark$} \\
13 & EMPRT & Quarterly Employment: Wholesale/Retail trade, transport, food & R & H & 1 & Q & 45 & \setcell{$\checkmark$} & \setcell{$\checkmark$} & \setcell{$\checkmark$} & \setcell{$\checkmark$} & \setcell{$\checkmark$} & \setcell{$\checkmark$} & \setcell{$\checkmark$} & \setcell{$\checkmark$} \\
14 & RPRP & Real Labour Productivity (person) & R & H & 1 & Q & 45 & \setcell{$\checkmark$} & \setcell{$\checkmark$} & \setcell{$\checkmark$} & \setcell{$\checkmark$} & \setcell{$\checkmark$} & \setcell{$\checkmark$} & \setcell{$\checkmark$} & \setcell{$\checkmark$} \\
15 & TEMP & Total Employment (domestic concept) & R & H & 1 & Q & 45 & \setcell{$\checkmark$} & \setcell{$\checkmark$} & \setcell{$\checkmark$} & \setcell{$\checkmark$} & \setcell{$\checkmark$} & \setcell{$\checkmark$} & \setcell{$\checkmark$} & \setcell{$\checkmark$} \\
16 & THOURS & Hours Worked: Total & R & H & 1 & Q & 45 & \setcell{$\checkmark$} & \setcell{$\checkmark$} & \setcell{$\checkmark$} & \setcell{$\checkmark$} & \setcell{$\checkmark$} & - & \setcell{$\checkmark$} & \setcell{$\checkmark$} \\
\midrule
\multicolumn{16}{c}{\textbf{Financial Markets}} \\
\midrule
17 & SHIX & Stock Price Index & F & S & 1 & M & 1 & \setcell{$\checkmark$} & \setcell{$\checkmark$} & \setcell{$\checkmark$} & \setcell{$\checkmark$} & \setcell{$\checkmark$} & \setcell{$\checkmark$} & \setcell{$\checkmark$} & \setcell{$\checkmark$} \\
\midrule
\multicolumn{16}{c}{\textbf{Interest Rates}} \\
\midrule
18 & LTIRT & Long-Term Interest Rates (EMU Criterion) & F & H & 2 & M & 35 & \setcell{$\checkmark$} & \setcell{$\checkmark$} & \setcell{$\checkmark$} & \setcell{$\checkmark$} & \setcell{$\checkmark$} & \setcell{$\checkmark$} & \setcell{$\checkmark$} & \setcell{$\checkmark$} \\
\midrule
\multicolumn{16}{c}{\textbf{Industrial Production and Turnover}} \\
\midrule
19 & IPCAG & Industrial Production Index: Capital Goods & R & H & 1 & M & 45 & \setcell{$\checkmark$} & \setcell{$\checkmark$} & \setcell{$\checkmark$} & \setcell{$\checkmark$} & \setcell{$\checkmark$} & \setcell{$\checkmark$} & \setcell{$\checkmark$} & \setcell{$\checkmark$} \\
20 & IPCOG & Industrial Production Index: Consumer Goods & R & H & 1 & M & 45 & \setcell{$\checkmark$} & \setcell{$\checkmark$} & \setcell{$\checkmark$} & \setcell{$\checkmark$} & - & \setcell{$\checkmark$} & \setcell{$\checkmark$} & \setcell{$\checkmark$} \\
21 & IPDCOG & Industrial Production Index: Durable Consumer Goods & R & H & 1 & M & 45 & \setcell{$\checkmark$} & \setcell{$\checkmark$} & \setcell{$\checkmark$} & \setcell{$\checkmark$} & \setcell{$\checkmark$} & \setcell{$\checkmark$} & \setcell{$\checkmark$} & \setcell{$\checkmark$} \\
22 & IPING & Industrial Production Index: Intermediate Goods & R & H & 1 & M & 45 & \setcell{$\checkmark$} & \setcell{$\checkmark$} & \setcell{$\checkmark$} & \setcell{$\checkmark$} & \setcell{$\checkmark$} & \setcell{$\checkmark$} & \setcell{$\checkmark$} & \setcell{$\checkmark$} \\
23 & IPMN & Industrial Production Index: Manufacturing & R & H & 1 & M & 45 & \setcell{$\checkmark$} & \setcell{$\checkmark$} & \setcell{$\checkmark$} & \setcell{$\checkmark$} & \setcell{$\checkmark$} & \setcell{$\checkmark$} & \setcell{$\checkmark$} & \setcell{$\checkmark$} \\
24 & IPNDCOG & Industrial Production Index: Non Durable Consumer Goods & R & H & 1 & M & 45 & \setcell{$\checkmark$} & \setcell{$\checkmark$} & \setcell{$\checkmark$} & \setcell{$\checkmark$} & \setcell{$\checkmark$} & \setcell{$\checkmark$} & \setcell{$\checkmark$} & \setcell{$\checkmark$} \\
25 & TRNCAG & Turnover Index: Capital Goods & R & H & 1 & M & 45 & \setcell{$\checkmark$} & \setcell{$\checkmark$} & \setcell{$\checkmark$} & \setcell{$\checkmark$} & \setcell{$\checkmark$} & \setcell{$\checkmark$} & \setcell{$\checkmark$} & \setcell{$\checkmark$} \\
26 & TRNCOG & Turnover Index: Consumer Goods & R & H & 1 & M & 45 & \setcell{$\checkmark$} & \setcell{$\checkmark$} & \setcell{$\checkmark$} & \setcell{$\checkmark$} & \setcell{$\checkmark$} & \setcell{$\checkmark$} & \setcell{$\checkmark$} & \setcell{$\checkmark$} \\
27 & TRNDCOG & Turnover Index: Durable Consumer Goods & R & H & 1 & M & 45 & \setcell{$\checkmark$} & \setcell{$\checkmark$} & \setcell{$\checkmark$} & \setcell{$\checkmark$} & \setcell{$\checkmark$} & \setcell{$\checkmark$} & \setcell{$\checkmark$} & \setcell{$\checkmark$} \\
28 & TRNING & Turnover Index: Intermediate Goods & R & H & 1 & M & 45 & \setcell{$\checkmark$} & \setcell{$\checkmark$} & \setcell{$\checkmark$} & \setcell{$\checkmark$} & \setcell{$\checkmark$} & \setcell{$\checkmark$} & \setcell{$\checkmark$} & \setcell{$\checkmark$} \\
29 & TRNMN & Turnover Index: Manufacturing & R & H & 1 & M & 45 & \setcell{$\checkmark$} & \setcell{$\checkmark$} & - & \setcell{$\checkmark$} & \setcell{$\checkmark$} & \setcell{$\checkmark$} & \setcell{$\checkmark$} & \setcell{$\checkmark$} \\
30 & TRNNDCOG & Turnover Index: Non Durable Consumer Goods & R & H & 1 & M & 45 & \setcell{$\checkmark$} & \setcell{$\checkmark$} & \setcell{$\checkmark$} & \setcell{$\checkmark$} & \setcell{$\checkmark$} & \setcell{$\checkmark$} & \setcell{$\checkmark$} & \setcell{$\checkmark$} \\
31 & TRNNRG & Turnover Index: Energy & R & H & 1 & M & 45 & \setcell{$\checkmark$} & \setcell{$\checkmark$} & \setcell{$\checkmark$} & \setcell{$\checkmark$} & - & \setcell{$\checkmark$} & \setcell{$\checkmark$} & \setcell{$\checkmark$} \\
\midrule
\multicolumn{16}{c}{\textbf{Prices}} \\
\midrule
32 & HICPG & Harmonized Index of Consumer Prices: Goods & N & H & 1 & M & 40 & \setcell{$\checkmark$} & \setcell{$\checkmark$} & \setcell{$\checkmark$} & \setcell{$\checkmark$} & \setcell{$\checkmark$} & \setcell{$\checkmark$} & \setcell{$\checkmark$} & \setcell{$\checkmark$} \\
33 & HICPIN & Harmonized Index of Consumer Prices: Industrial Goods & N & H & 1 & M & 40 & \setcell{$\checkmark$} & \setcell{$\checkmark$} & \setcell{$\checkmark$} & \setcell{$\checkmark$} & \setcell{$\checkmark$} & \setcell{$\checkmark$} & \setcell{$\checkmark$} & \setcell{$\checkmark$} \\
34 & HICPNEF & Harmonized Index of Consumer Prices: All Items, no Energy/Food & N & H & 1 & M & 40 & \setcell{$\checkmark$} & \setcell{$\checkmark$} & \setcell{$\checkmark$} & \setcell{$\checkmark$} & \setcell{$\checkmark$} & \setcell{$\checkmark$} & \setcell{$\checkmark$} & \setcell{$\checkmark$} \\
35 & HICPNG & Harmonized Index of Consumer Prices: Energy & N & H & 1 & M & 40 & \setcell{$\checkmark$} & \setcell{$\checkmark$} & \setcell{$\checkmark$} & \setcell{$\checkmark$} & \setcell{$\checkmark$} & \setcell{$\checkmark$} & \setcell{$\checkmark$} & \setcell{$\checkmark$} \\
36 & HICPOV & Harmonized Index of Consumer Prices: Overall Index & N & H & 1 & M & 40 & \setcell{$\checkmark$} & \setcell{$\checkmark$} & \setcell{$\checkmark$} & \setcell{$\checkmark$} & \setcell{$\checkmark$} & \setcell{$\checkmark$} & \setcell{$\checkmark$} & \setcell{$\checkmark$} \\
37 & HICPSV & Harmonized Index of Consumer Prices: Services & N & H & 1 & M & 40 & \setcell{$\checkmark$} & \setcell{$\checkmark$} & \setcell{$\checkmark$} & \setcell{$\checkmark$} & \setcell{$\checkmark$} & \setcell{$\checkmark$} & \setcell{$\checkmark$} & \setcell{$\checkmark$} \\
38 & PPICAG & Producer Price Index: Capital Goods & N & H & 1 & M & 40 & \setcell{$\checkmark$} & \setcell{$\checkmark$} & \setcell{$\checkmark$} & \setcell{$\checkmark$} & \setcell{$\checkmark$} & \setcell{$\checkmark$} & \setcell{$\checkmark$} & - \\
39 & PPICOG & Producer Price Index: Consumer Goods & N & H & 1 & M & 40 & \setcell{$\checkmark$} & \setcell{$\checkmark$} & \setcell{$\checkmark$} & \setcell{$\checkmark$} & \setcell{$\checkmark$} & \setcell{$\checkmark$} & \setcell{$\checkmark$} & - \\
40 & PPIING & Producer Price Index: Intermediate Goods & N & H & 1 & M & 40 & \setcell{$\checkmark$} & \setcell{$\checkmark$} & \setcell{$\checkmark$} & \setcell{$\checkmark$} & \setcell{$\checkmark$} & \setcell{$\checkmark$} & \setcell{$\checkmark$} & - \\
41 & PPINDCOG & Producer Price Index: Non Durable Consumer Goods & N & H & 1 & M & 40 & \setcell{$\checkmark$} & \setcell{$\checkmark$} & \setcell{$\checkmark$} & \setcell{$\checkmark$} & \setcell{$\checkmark$} & \setcell{$\checkmark$} & \setcell{$\checkmark$} & - \\
42 & PPINRG & Producer Price Index: Energy & N & H & 1 & M & 40 & \setcell{$\checkmark$} & \setcell{$\checkmark$} & \setcell{$\checkmark$} & \setcell{$\checkmark$} & \setcell{$\checkmark$} & \setcell{$\checkmark$} & \setcell{$\checkmark$} & - \\
\midrule
\multicolumn{16}{c}{\textbf{Confidence Indicators}} \\
\midrule
43 & BCI & Business Confidence Index & C & S & 1 & M & 5 & \setcell{$\checkmark$} & \setcell{$\checkmark$} & \setcell{$\checkmark$} & \setcell{$\checkmark$} & \setcell{$\checkmark$} & \setcell{$\checkmark$} & \setcell{$\checkmark$} & \setcell{$\checkmark$} \\
44 & CCI & Consumer Confidence Index & C & S & 1 & M & 5 & \setcell{$\checkmark$} & \setcell{$\checkmark$} & \setcell{$\checkmark$} & \setcell{$\checkmark$} & \setcell{$\checkmark$} & \setcell{$\checkmark$} & \setcell{$\checkmark$} & \setcell{$\checkmark$} \\
45 & CCONFIX & Consumer Confidence Indicator & C & S & 0 & M & 5 & \setcell{$\checkmark$} & \setcell{$\checkmark$} & \setcell{$\checkmark$} & \setcell{$\checkmark$} & \setcell{$\checkmark$} & \setcell{$\checkmark$} & \setcell{$\checkmark$} & \setcell{$\checkmark$} \\
46 & ESENTIX & Economic Sentiment Indicator & C & S & 0 & M & 5 & \setcell{$\checkmark$} & \setcell{$\checkmark$} & \setcell{$\checkmark$} & \setcell{$\checkmark$} & \setcell{$\checkmark$} & \setcell{$\checkmark$} & \setcell{$\checkmark$} & \setcell{$\checkmark$} \\
47 & ICONFIX & Industrial Confidence Indicator & C & S & 0 & M & 5 & \setcell{$\checkmark$} & \setcell{$\checkmark$} & \setcell{$\checkmark$} & \setcell{$\checkmark$} & \setcell{$\checkmark$} & \setcell{$\checkmark$} & \setcell{$\checkmark$} & \setcell{$\checkmark$} \\
48 & KCONFIX & Construction Confidence Indicator & C & S & 0 & M & 5 & \setcell{$\checkmark$} & \setcell{$\checkmark$} & \setcell{$\checkmark$} & \setcell{$\checkmark$} & \setcell{$\checkmark$} & \setcell{$\checkmark$} & \setcell{$\checkmark$} & \setcell{$\checkmark$} \\
49 & RTCONFIX & Retail Confidence Indicator & C & S & 0 & M & 5 & \setcell{$\checkmark$} & \setcell{$\checkmark$} & \setcell{$\checkmark$} & \setcell{$\checkmark$} & \setcell{$\checkmark$} & \setcell{$\checkmark$} & \setcell{$\checkmark$} & \setcell{$\checkmark$} \\
50 & SCONFIX & Services Confidence Indicator & C & S & 0 & M & 5 & \setcell{$\checkmark$} & \setcell{$\checkmark$} & \setcell{$\checkmark$} & \setcell{$\checkmark$} & \setcell{$\checkmark$} & \setcell{$\checkmark$} & \setcell{$\checkmark$} & \setcell{$\checkmark$} \\
\midrule
\multicolumn{8}{r}{\textbf{Unavailable series}} & \textbf{0} & \textbf{0} & \textbf{1} & \textbf{0} & \textbf{2} & \textbf{3} & \textbf{0} & \textbf{5} \\
\end{longtable}
\vspace{-0.27cm}
\begin{center}
\parbox{0.98\textwidth}{%
\fontsize{7}{5}\selectfont
\textit{Notes:} The table reports the 50 monthly and quarterly indicators in the information set. A checkmark denotes an available country--indicator series, while a dash denotes an unavailable series. The final row counts unavailable series by country. Matrix MF--TPRF retains the full \(8\times50\) panel, and VEC-P pools the 389 available series. VEC-C and the DFM use domestic predictors, with the DFM also including the GDP target. \textbf{Cl.}: $R$ = real activity, $N$ = nominal, $C$ = confidence, $F$ = financial. \textbf{Cat.}: $H$ = hard, $S$ = soft. \textbf{Tr.}, \textbf{Fr.}, and \textbf{Del.} denote transformation, frequency, and approximate publication delay.
}
\end{center}
\endgroup

\begingroup
\setlength{\intextsep}{4pt}
\begin{table}[H]
\centering
\small
\renewcommand{\arraystretch}{0.88}
\setlength{\tabcolsep}{12pt}
\definecolor{topgray}{gray}{0.92}
\caption{Predictor unavailability by period and frequency}
\label{tab:realtime_missingness}
\vspace{-0.1cm}
\begin{tabular}{lccc}
\toprule
\rowcolor{topgray}
\textbf{Period} & \textbf{Monthly} & \textbf{Quarterly} & \textbf{Overall} \\
\midrule
Pre-COVID & 3.7 & 67.8 & 23.0 \\
COVID & 4.8 & 68.9 & 24.0 \\
Post-COVID & 5.9 & 69.8 & 25.1 \\
\bottomrule
\end{tabular}
\vspace{0.41cm}
\begin{minipage}{0.85\textwidth}
\fontsize{7}{5}\selectfont
\centering
\textit{Notes:} At each monthly nowcast date, missing shares (\%) are computed
after applying publication delays and before imputation, over all
months covered by the corresponding information set. Monthly and Quarterly refer to
predictor frequency, and Overall pools both groups. Shares are
averaged across monthly nowcast dates within each period.
\end{minipage}
\end{table}
\endgroup
\FloatBarrier
\clearpage

\subsection{Estimated factors}

\subsubsection{Matrix factor and loadings}
\label{subsec:factor_interpretation}

This appendix collects evidence on the static matrix factor
extracted through the Matrix MF--TPRF procedure. The economic
interpretation of the estimated factor is discussed in
\namedref{Section}{subsec:in_sample}.

\begin{figure}[H]
    \centering
    \includegraphics[
        width=0.95\linewidth,
        height=0.22\textheight,
        keepaspectratio,
        trim={0cm 0.65cm 0.8cm 1.75cm},
        clip
    ]{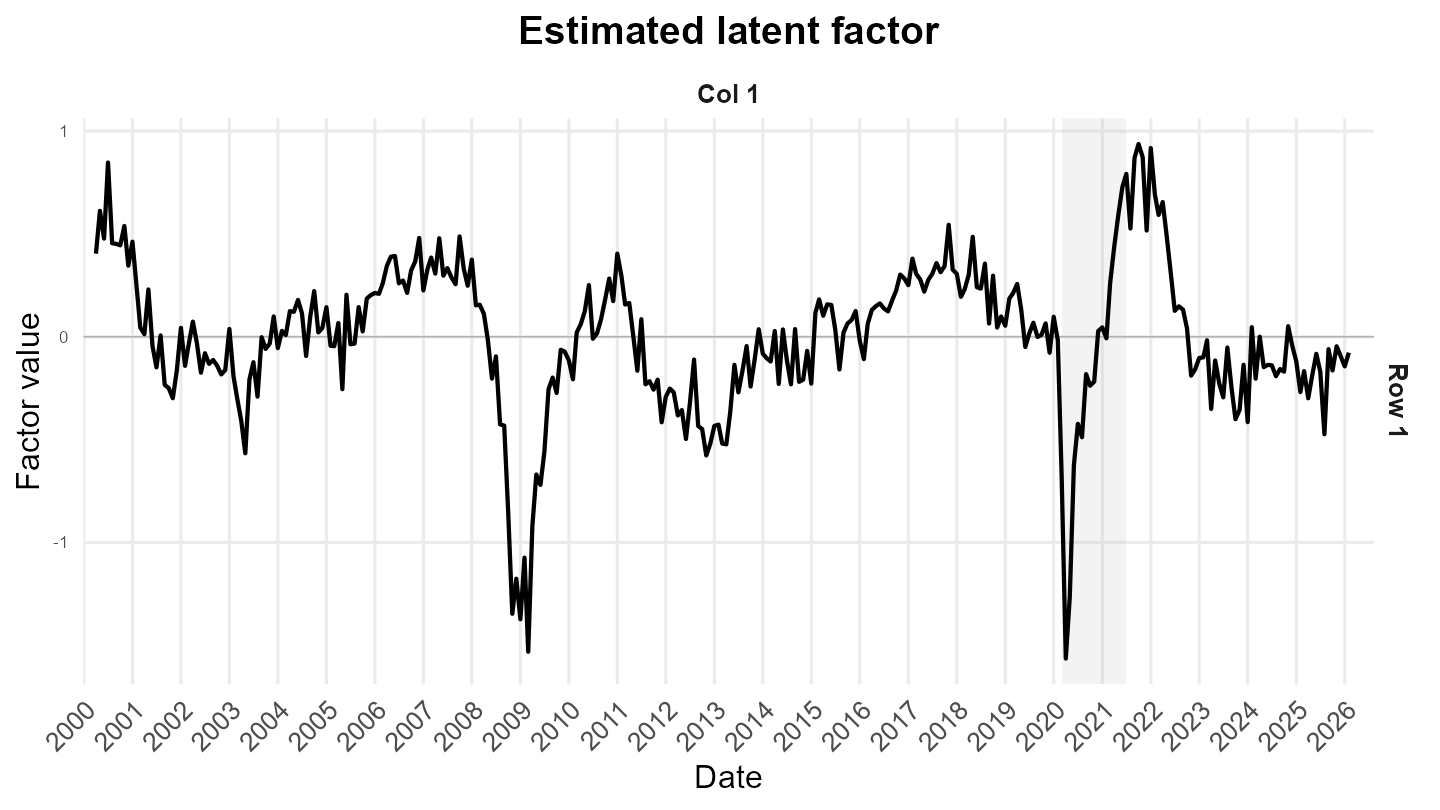}
    \caption{Estimated baseline matrix factor.}
    \label{fig:factor_estimated}
\end{figure}

\vspace{0.4cm}

\noindent
\begin{minipage}[c]{0.24\textwidth}
    \centering
    \small
    \renewcommand{\arraystretch}{1.15}

    \begin{tabular}{lr}
        \toprule
        Country & Loading \\
        \midrule
        DE & 0.979 \\
        FR & 1.136 \\
        IT & 1.052 \\
        ES & 0.983 \\
        NL & 0.981 \\
        BE & 1.007 \\
        AT & 0.983 \\
        PT & 0.858 \\
        \bottomrule
    \end{tabular}

    \captionof{table}{Estimated
    row loadings \textbf{R}.}
    \label{tab:rowloadings_factor1}
    \label{tab:baseline_row_loadings}
\end{minipage}
\hfill
\begin{minipage}[c]{0.72\textwidth}
    \centering
    \includegraphics[
        width=\linewidth,
        height=0.25\textheight,
        keepaspectratio,
        trim={0cm 0.42cm 0cm 0cm},
        clip
    ]{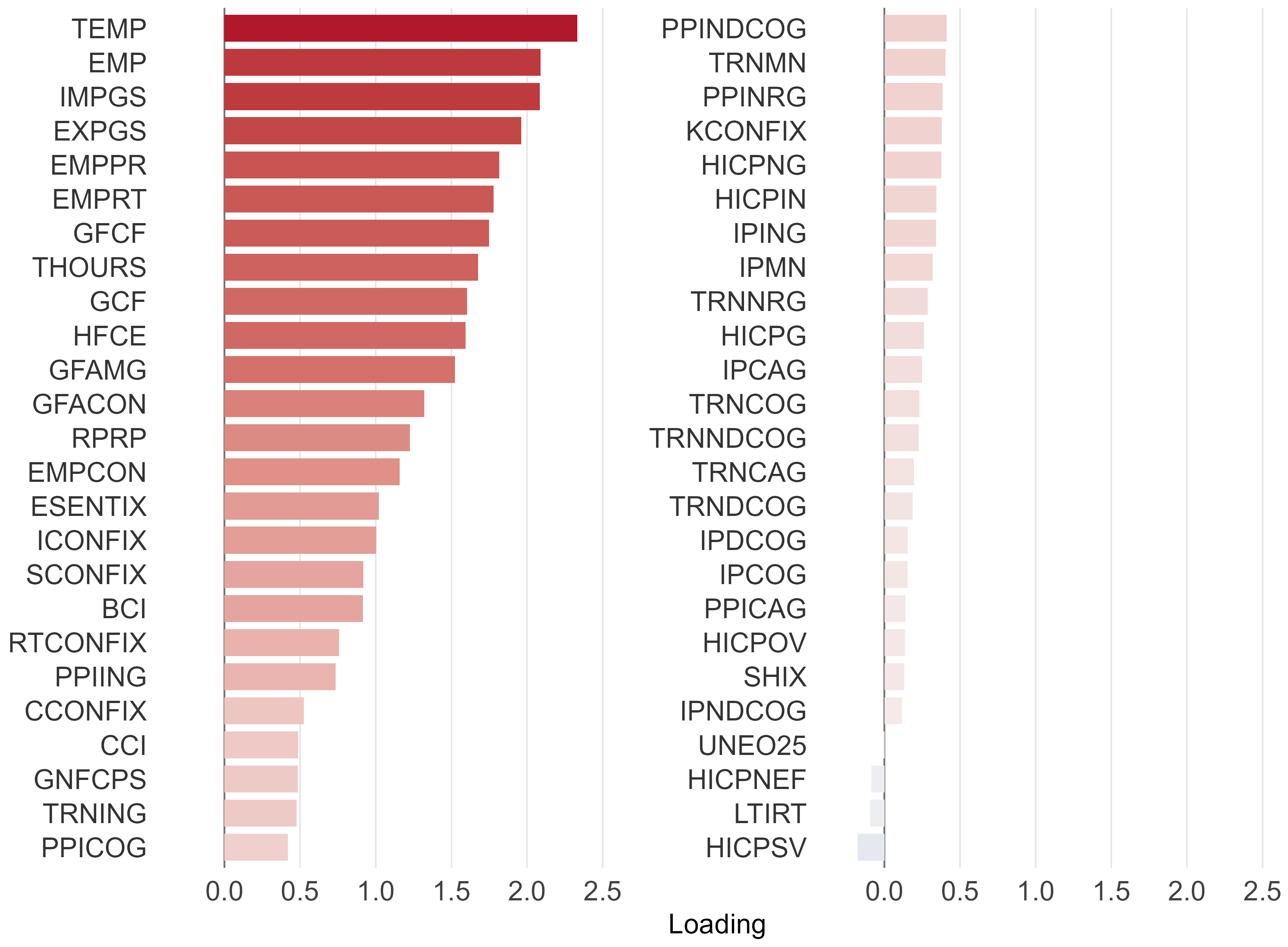}

    \captionof{figure}{Estimated column loadings \textbf{C}.}
    \label{fig:col_int}
\end{minipage}

\vspace{0.4cm}

\begin{figure}[H]
    \centering
    \includegraphics[
        width=\linewidth,
        height=0.25\textheight,
        keepaspectratio
    ]{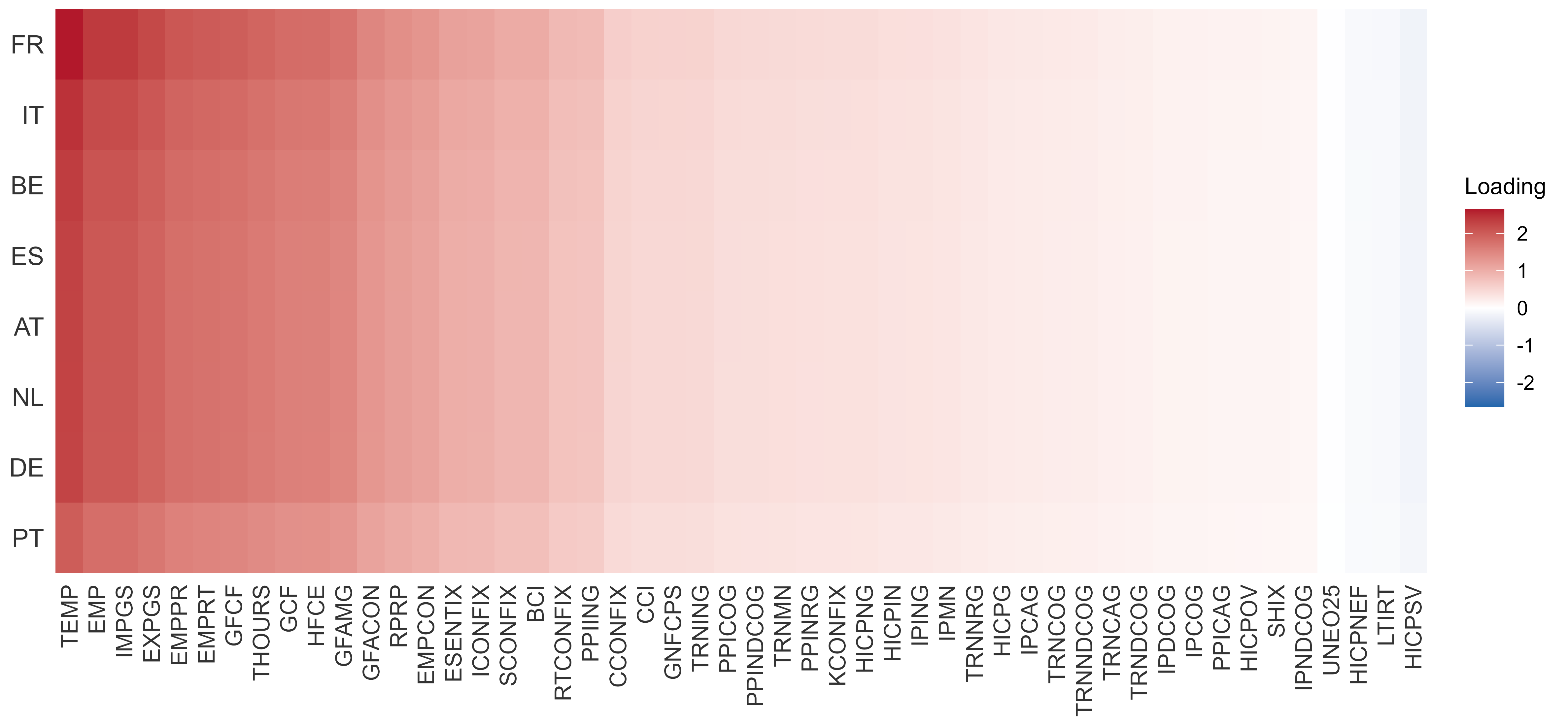}
    \caption{The country-by-indicator loading structure $C \kron R $.}
    \label{fig:matrix_loading_map}
\end{figure}

\clearpage

\subsubsection{Matrix and vector factors}
\label{subsec:factor_comparison}

We compare the estimated matrix and vector factors, using the Matrix MF--TPRF and the vector MF--TPRF respectively, in terms of
their correlation with euro-area GDP growth year-on-year.

\begin{figure}[H]
    \centering
    \includegraphics[
        width=\linewidth,
        height=0.40\textheight,
        keepaspectratio,
        trim={0cm 0cm 0cm 1.2cm},
        clip
    ]{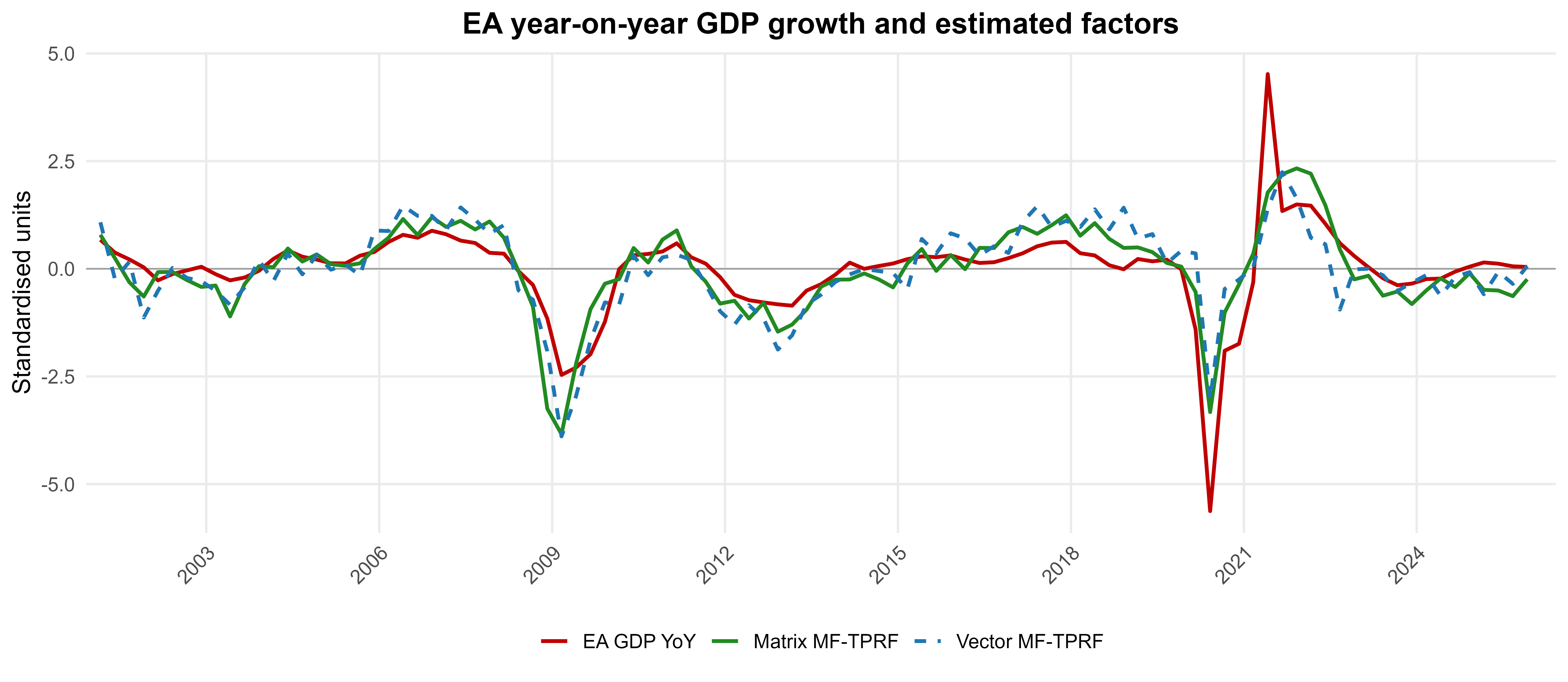}
    \caption{Matrix and vector factors versus euro-area GDP growth (YoY).}
    \label{fig:comparizon_fit}
\end{figure}

\vspace{0.3cm}

\begin{table}[H]
    \centering
    \small
    \renewcommand{\arraystretch}{1.15}
    \begin{tabular}{lcccc}
        \toprule
        & \multicolumn{2}{c}{Quarterly average}
        & \multicolumn{2}{c}{$M1$-$M2$-$M3$} \\
        \cmidrule(lr){2-3}
        \cmidrule(lr){4-5}
        Model
        & $R^2$ & Adj. $R^2$
        & $R^2$ & Adj. $R^2$ \\
        \midrule
        Matrix MF--TPRF & 64.8 & 64.4 & 66.3 & 65.3 \\
        Vector MF--TPRF & 54.8 & 54.3 & 57.0 & 55.7 \\
        \bottomrule
    \end{tabular}

    \caption{In-sample explanatory power for euro-area GDP growth (YoY).}
    \label{tab:ea_factor_fit}

    \vspace{0.1cm}
    \begin{minipage}{0.85\textwidth}
        \footnotesize
        \textit{Notes:} The table reports $R^2$ and adjusted
        $R^2$ in percentages. The quarterly-average specification
        uses the mean of the three monthly factors, while the
        alternative includes $M1$, $M2$, and $M3$ separately.
    \end{minipage}
\end{table}

\clearpage
\FloatBarrier
\clearpage

\subsection{Country-level nowcasts}
\label{subsec:corr_other_parametrization}

\subsubsection{DFM benchmark}
\label{subsec:benchmark_comparison}
\begin{table}[!ht]
\centering
\begingroup
\scriptsize
\renewcommand{\arraystretch}{1.06}
\setlength{\tabcolsep}{1.25pt}
\newcommand{\dfmhp}{\fontsize{4.2}{4.8}\selectfont}
\newcommand{\dfmhdr}{\fontsize{4.3}{5.0}\selectfont}
\newcommand{\dfmcell}[1]{\cellcolor{matrixgray}#1}
\newcommand{\dfmsym}[1]{\textsuperscript{\fontsize{3.8}{3.8}\selectfont#1}}
\definecolor{topgray}{gray}{0.86}
\definecolor{hypergray}{gray}{0.91}
\definecolor{matrixgray}{gray}{0.965}
\caption{DFM RMSFE and relative RMSFE by country}
\label{tab:dfm_relative_rmsfe}
\resizebox{\textwidth}{!}{%
\begin{tabular}{>{\centering\arraybackslash}p{1.05cm}@{\hspace{0.16cm}}*{3}{>{\columncolor{matrixgray}\centering\arraybackslash}p{0.82cm}}*{2}{>{\columncolor{matrixgray}\centering\arraybackslash}p{0.13cm}}@{\hspace{0.16cm}}*{3}{>{\centering\arraybackslash}p{0.72cm}}*{4}{>{\centering\arraybackslash}p{0.13cm}}@{\hspace{0.16cm}}*{3}{>{\centering\arraybackslash}p{0.72cm}}*{4}{>{\centering\arraybackslash}p{0.13cm}}}
\toprule
\multicolumn{1}{>{\cellcolor{white}}c@{\hspace{0.16cm}}}{} & \multicolumn{5}{@{}>{\columncolor{matrixgray}}c@{\hspace{0.16cm}}}{\textbf{DFM}} & \multicolumn{7}{c}{\textbf{$\dfrac{\text{DFM}}{\text{VEC-P MF--TPRF}}$}} & \multicolumn{7}{c}{\textbf{$\dfrac{\text{DFM}}{\text{VEC-C MF--TPRF}}$}} \\
\cmidrule(lr){2-6}\cmidrule(lr){7-13}\cmidrule(lr){14-20}
\textbf{Country} & \cellcolor{matrixgray}M1 & \cellcolor{matrixgray}M2 & \cellcolor{matrixgray}M3 & \multicolumn{2}{>{\columncolor{matrixgray}}c}{HP} & M1 & M2 & M3 & \multicolumn{4}{c}{HP} & M1 & M2 & M3 & \multicolumn{4}{c}{HP} \\
\specialrule{0.08em}{0.15em}{0.08em}
\multicolumn{20}{l}{{\fontsize{5.8}{6.3}\selectfont\textbf{Pre-COVID}}}\\[-0.60em]
\multicolumn{20}{l}{{\fontsize{4.5}{4.8}\selectfont Jan 2017 -- Feb 2020}}\\[-0.32em]
\cmidrule{1-20}
\rowcolor{hypergray}
\textit{\fontsize{5.0}{5.8}\selectfont Hyper-params} & \multicolumn{3}{c}{} & \cellcolor{hypergray}\dfmhdr $P_f$ & \cellcolor{hypergray}\dfmhdr $r$ & \multicolumn{3}{c}{} & \cellcolor{hypergray}\dfmhdr $L$ & \cellcolor{hypergray}\dfmhdr $P_f$ & \cellcolor{hypergray}\dfmhdr $P_\rho$ & \cellcolor{hypergray}\dfmhdr $r$ & \multicolumn{3}{c}{} & \cellcolor{hypergray}\dfmhdr $L$ & \cellcolor{hypergray}\dfmhdr $P_f$ & \cellcolor{hypergray}\dfmhdr $P_\rho$ & \cellcolor{hypergray}\dfmhdr $r$\\[0.25em]
DE & \dfmcell{0.015} & \dfmcell{0.018} & \dfmcell{0.019} & \dfmhp 2 & \dfmhp 1 & 2.472 & 2.762 & 2.248 & \dfmhp 2 & \dfmhp 0 & \dfmhp 0 & \dfmhp 1 & 1.567 & 2.727 & 3.084 & \dfmhp 1 & \dfmhp 3 & \dfmhp 0 & \dfmhp 1 \\
FR & \dfmcell{0.006} & \dfmcell{0.007} & \dfmcell{0.007} & \dfmhp 2 & \dfmhp 1 & 1.218 & 1.523 & 1.500 & \dfmhp 1 & \dfmhp 0 & \dfmhp 1 & \dfmhp 1 & 1.179 & 1.533 & 1.518 & \dfmhp 1 & \dfmhp 1 & \dfmhp 0 & \dfmhp 1 \\
IT & \dfmcell{0.007} & \dfmcell{0.009} & \dfmcell{0.009} & \dfmhp 2 & \dfmhp 1 & 2.001 & 2.850 & 1.611 & \dfmhp 2 & \dfmhp 0 & \dfmhp 0 & \dfmhp 1 & 1.760 & 2.490 & 2.482 & \dfmhp 1 & \dfmhp 0 & \dfmhp 1 & \dfmhp 1 \\
ES & \dfmcell{0.006} & \dfmcell{0.009} & \dfmcell{0.010} & \dfmhp 3 & \dfmhp 1 & 1.573 & 4.640 & 2.384 & \dfmhp 2 & \dfmhp 0 & \dfmhp 0 & \dfmhp 1 & 2.777 & 2.211 & 2.306 & \dfmhp 1 & \dfmhp 0 & \dfmhp 0 & \dfmhp 1 \\
NL & \dfmcell{0.010} & \dfmcell{0.011} & \dfmcell{0.011} & \dfmhp 2 & \dfmhp 1 & 3.610 & 3.452 & 2.316 & \dfmhp 2 & \dfmhp 0 & \dfmhp 0 & \dfmhp 1 & 3.581 & 3.246 & 2.602 & \dfmhp 2 & \dfmhp 0 & \dfmhp 0 & \dfmhp 1 \\
BE & \dfmcell{0.005} & \dfmcell{0.007} & \dfmcell{0.007} & \dfmhp 2 & \dfmhp 1 & 1.808 & 1.919 & 1.820 & \dfmhp 2 & \dfmhp 0 & \dfmhp 0 & \dfmhp 1 & 1.678 & 2.112 & 2.003 & \dfmhp 2 & \dfmhp 0 & \dfmhp 0 & \dfmhp 1 \\
AT & \dfmcell{0.015} & \dfmcell{0.014} & \dfmcell{0.014} & \dfmhp 2 & \dfmhp 2 & 2.143 & 2.487 & 2.168 & \dfmhp 1 & \dfmhp 0 & \dfmhp 0 & \dfmhp 1 & 2.504 & 1.868 & 1.295 & \dfmhp 1 & \dfmhp 0 & \dfmhp 3 & \dfmhp 2 \\
PT & \dfmcell{0.012} & \dfmcell{0.015} & \dfmcell{0.016} & \dfmhp 3 & \dfmhp 1 & 1.150 & 2.121 & 4.091 & \dfmhp 1 & \dfmhp 0 & \dfmhp 0 & \dfmhp 1 & 1.761 & 1.131 & 1.044 & \dfmhp 1 & \dfmhp 0 & \dfmhp 0 & \dfmhp 2 \\
\specialrule{0.08em}{0.15em}{0.08em}
\multicolumn{20}{l}{{\fontsize{5.8}{6.3}\selectfont\textbf{COVID}}}\\[-0.60em]
\multicolumn{20}{l}{{\fontsize{4.5}{4.8}\selectfont Mar 2020 -- Jul 2021}}\\[-0.32em]
\cmidrule{1-20}
\rowcolor{hypergray}
\textit{\fontsize{5.0}{5.8}\selectfont Hyper-params} & \multicolumn{3}{c}{} & \cellcolor{hypergray}\dfmhdr $P_f$ & \cellcolor{hypergray}\dfmhdr $r$ & \multicolumn{3}{c}{} & \cellcolor{hypergray}\dfmhdr $L$ & \cellcolor{hypergray}\dfmhdr $P_f$ & \cellcolor{hypergray}\dfmhdr $P_\rho$ & \cellcolor{hypergray}\dfmhdr $r$ & \multicolumn{3}{c}{} & \cellcolor{hypergray}\dfmhdr $L$ & \cellcolor{hypergray}\dfmhdr $P_f$ & \cellcolor{hypergray}\dfmhdr $P_\rho$ & \cellcolor{hypergray}\dfmhdr $r$\\[0.25em]
DE & \dfmcell{0.052} & \dfmcell{0.048} & \dfmcell{0.046} & \dfmhp 2 & \dfmhp 1 & 0.988 & 0.899 & 0.935 & \dfmhp 2 & \dfmhp 0 & \dfmhp 0 & \dfmhp 1 & 1.057 & 1.024 & 1.041 & \dfmhp 1 & \dfmhp 3 & \dfmhp 0 & \dfmhp 1 \\
FR & \dfmcell{0.085} & \dfmcell{0.076} & \dfmcell{0.078} & \dfmhp 2 & \dfmhp 1 & 0.520\dfmsym{*} & 0.464\dfmsym{*} & 0.479\dfmsym{*} & \dfmhp 1 & \dfmhp 0 & \dfmhp 1 & \dfmhp 1 & 1.163 & 1.074 & 1.112 & \dfmhp 1 & \dfmhp 1 & \dfmhp 0 & \dfmhp 1 \\
IT & \dfmcell{0.098} & \dfmcell{0.088} & \dfmcell{0.084} & \dfmhp 2 & \dfmhp 1 & 1.181 & 1.042 & 1.052 & \dfmhp 2 & \dfmhp 0 & \dfmhp 0 & \dfmhp 1 & 0.658 & 0.594\dfmsym{*} & 0.573 & \dfmhp 1 & \dfmhp 0 & \dfmhp 1 & \dfmhp 1 \\
ES & \dfmcell{0.105} & \dfmcell{0.099} & \dfmcell{0.099} & \dfmhp 3 & \dfmhp 1 & 0.978 & 0.897 & 0.934 & \dfmhp 2 & \dfmhp 0 & \dfmhp 0 & \dfmhp 1 & 0.995 & 0.937 & 0.956 & \dfmhp 1 & \dfmhp 0 & \dfmhp 0 & \dfmhp 1 \\
NL & \dfmcell{0.048} & \dfmcell{0.042} & \dfmcell{0.041} & \dfmhp 2 & \dfmhp 1 & 0.998 & 0.908 & 0.977 & \dfmhp 2 & \dfmhp 0 & \dfmhp 0 & \dfmhp 1 & 1.040 & 0.939 & 0.934 & \dfmhp 2 & \dfmhp 0 & \dfmhp 0 & \dfmhp 1 \\
BE & \dfmcell{0.069} & \dfmcell{0.063} & \dfmcell{0.066} & \dfmhp 2 & \dfmhp 1 & 1.001 & 0.904 & 1.008 & \dfmhp 2 & \dfmhp 0 & \dfmhp 0 & \dfmhp 1 & 1.017 & 0.848 & 1.003 & \dfmhp 2 & \dfmhp 0 & \dfmhp 0 & \dfmhp 1 \\
AT & \dfmcell{0.075} & \dfmcell{0.070} & \dfmcell{0.067} & \dfmhp 2 & \dfmhp 2 & 0.949 & 0.907 & 0.931 & \dfmhp 1 & \dfmhp 0 & \dfmhp 0 & \dfmhp 1 & 0.912 & 0.806\dfmsym{***} & 0.887 & \dfmhp 1 & \dfmhp 0 & \dfmhp 3 & \dfmhp 2 \\
PT & \dfmcell{0.097} & \dfmcell{0.089} & \dfmcell{0.088} & \dfmhp 3 & \dfmhp 1 & 0.982 & 0.936 & 0.984 & \dfmhp 1 & \dfmhp 0 & \dfmhp 0 & \dfmhp 1 & 0.955 & 0.566 & 0.815 & \dfmhp 1 & \dfmhp 0 & \dfmhp 0 & \dfmhp 2 \\
\specialrule{0.08em}{0.15em}{0.08em}
\multicolumn{20}{l}{{\fontsize{5.8}{6.3}\selectfont\textbf{Post-COVID}}}\\[-0.60em]
\multicolumn{20}{l}{{\fontsize{4.5}{4.8}\selectfont Aug 2021 -- Feb 2026}}\\[-0.32em]
\cmidrule{1-20}
\rowcolor{hypergray}
\textit{\fontsize{5.0}{5.8}\selectfont Hyper-params} & \multicolumn{3}{c}{} & \cellcolor{hypergray}\dfmhdr $P_f$ & \cellcolor{hypergray}\dfmhdr $r$ & \multicolumn{3}{c}{} & \cellcolor{hypergray}\dfmhdr $L$ & \cellcolor{hypergray}\dfmhdr $P_f$ & \cellcolor{hypergray}\dfmhdr $P_\rho$ & \cellcolor{hypergray}\dfmhdr $r$ & \multicolumn{3}{c}{} & \cellcolor{hypergray}\dfmhdr $L$ & \cellcolor{hypergray}\dfmhdr $P_f$ & \cellcolor{hypergray}\dfmhdr $P_\rho$ & \cellcolor{hypergray}\dfmhdr $r$\\[0.25em]
DE & \dfmcell{0.016} & \dfmcell{0.023} & \dfmcell{0.025} & \dfmhp 2 & \dfmhp 1 & 1.436 & 2.761 & 2.930 & \dfmhp 1 & \dfmhp 1 & \dfmhp 2 & \dfmhp 1 & 1.721 & 3.140 & 2.799 & \dfmhp 1 & \dfmhp 1 & \dfmhp 0 & \dfmhp 1 \\
FR & \dfmcell{0.009} & \dfmcell{0.013} & \dfmcell{0.016} & \dfmhp 2 & \dfmhp 1 & 0.494\dfmsym{**} & 0.842 & 1.141 & \dfmhp 1 & \dfmhp 2 & \dfmhp 2 & \dfmhp 1 & 0.417\dfmsym{**} & 0.938 & 1.221 & \dfmhp 1 & \dfmhp 2 & \dfmhp 0 & \dfmhp 1 \\
IT & \dfmcell{0.012} & \dfmcell{0.021} & \dfmcell{0.022} & \dfmhp 2 & \dfmhp 1 & 0.496\dfmsym{**} & 1.233 & 1.527 & \dfmhp 1 & \dfmhp 2 & \dfmhp 0 & \dfmhp 1 & 0.495\dfmsym{*} & 1.329 & 1.264 & \dfmhp 1 & \dfmhp 2 & \dfmhp 0 & \dfmhp 1 \\
ES & \dfmcell{0.004} & \dfmcell{0.007} & \dfmcell{0.010} & \dfmhp 3 & \dfmhp 1 & 0.176\dfmsym{**} & 0.373\dfmsym{***} & 0.530\dfmsym{***} & \dfmhp 1 & \dfmhp 2 & \dfmhp 2 & \dfmhp 1 & 0.196\dfmsym{*} & 0.378\dfmsym{*} & 0.657 & \dfmhp 1 & \dfmhp 1 & \dfmhp 1 & \dfmhp 1 \\
NL & \dfmcell{0.009} & \dfmcell{0.010} & \dfmcell{0.010} & \dfmhp 2 & \dfmhp 1 & 0.636 & 1.023 & 1.135 & \dfmhp 1 & \dfmhp 1 & \dfmhp 1 & \dfmhp 1 & 0.805 & 1.019 & 0.844 & \dfmhp 1 & \dfmhp 1 & \dfmhp 0 & \dfmhp 1 \\
BE & \dfmcell{0.015} & \dfmcell{0.020} & \dfmcell{0.021} & \dfmhp 2 & \dfmhp 1 & 0.840 & 1.792 & 2.171 & \dfmhp 1 & \dfmhp 1 & \dfmhp 1 & \dfmhp 1 & 0.978 & 1.679 & 1.725 & \dfmhp 1 & \dfmhp 1 & \dfmhp 2 & \dfmhp 1 \\
AT & \dfmcell{0.019} & \dfmcell{0.023} & \dfmcell{0.024} & \dfmhp 1 & \dfmhp 1 & 1.059 & 1.804 & 2.062 & \dfmhp 1 & \dfmhp 2 & \dfmhp 0 & \dfmhp 1 & 0.884 & 1.605 & 1.629 & \dfmhp 1 & \dfmhp 1 & \dfmhp 2 & \dfmhp 1 \\
PT & \dfmcell{0.009} & \dfmcell{0.009} & \dfmcell{0.009} & \dfmhp 1 & \dfmhp 2 & 0.329\dfmsym{*} & 0.454\dfmsym{***} & 0.534\dfmsym{**} & \dfmhp 1 & \dfmhp 1 & \dfmhp 2 & \dfmhp 1 & 0.239\dfmsym{**} & 0.213\dfmsym{***} & 0.205\dfmsym{**} & \dfmhp 1 & \dfmhp 1 & \dfmhp 2 & \dfmhp 2 \\
\bottomrule
\end{tabular}%
}
\vspace{0.15cm}
\parbox{0.96\textwidth}{\footnotesize The shaded block reports DFM RMSFEs and selected hyperparameters. The other blocks report RMSFE ratios relative to VEC-P and VEC-C; values below one favour DFM. Asterisks indicate one-sided Diebold--Mariano significance in favour of DFM using squared errors and a Newey--West HAC variance estimator ($^{*}\,p\!<\!0.10$, $^{**}\,p\!<\!0.05$, $^{***}\,p\!<\!0.01$).}
\endgroup
\end{table}

\FloatBarrier
\clearpage
\clearpage

\subsubsection{GDP growth nowcasts for euro area member countries}
\label{subsec:EA_Member_country_Nowcasts}

\begin{figure}[!ht]
    \centering
    \captionsetup{font=footnotesize}

    \begin{minipage}{\linewidth}
        \centering
        \textbf{Germany}\par\vspace{0.35em}
        \includegraphics[
            width=\linewidth,
            height=0.19\textheight,
            keepaspectratio,
            trim={0cm 1.35cm 0cm 0.8cm},
            clip
        ]{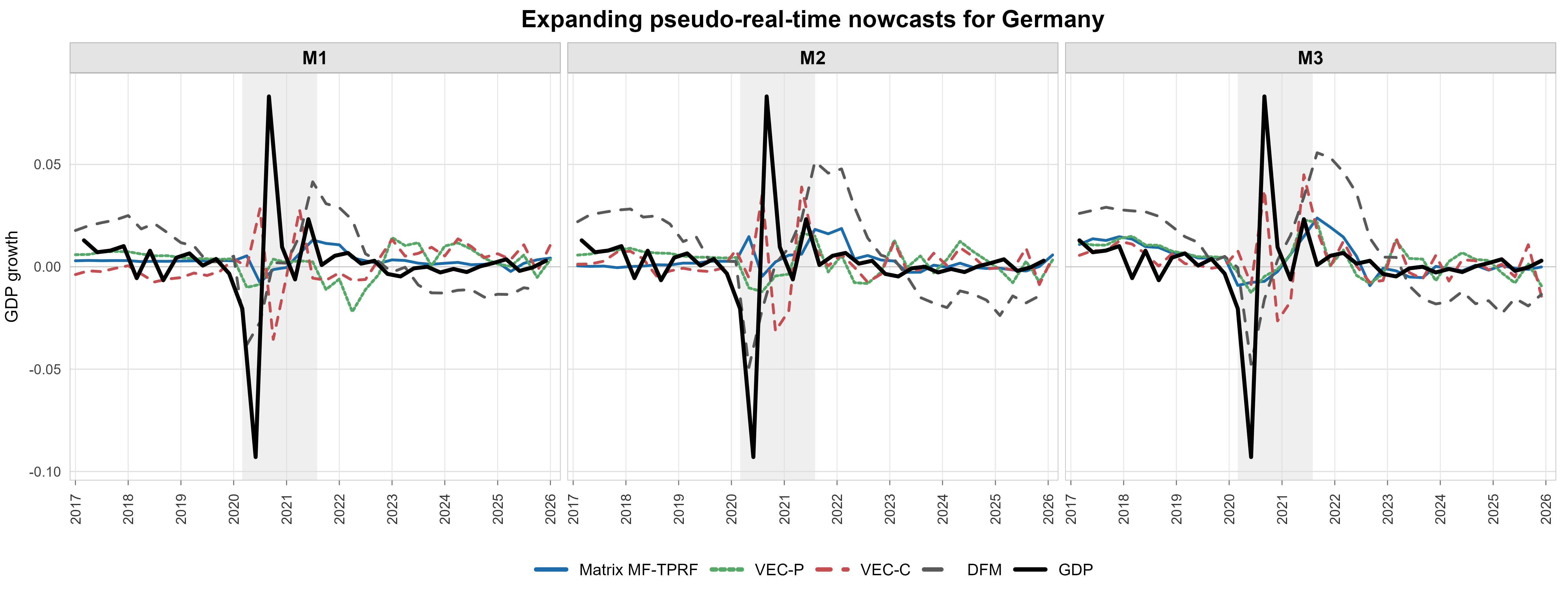}
    \end{minipage}

    \vspace{0.7em}

    \begin{minipage}{\linewidth}
        \centering
        \textbf{France}\par\vspace{0.35em}
        \includegraphics[
            width=\linewidth,
            height=0.19\textheight,
            keepaspectratio,
            trim={0cm 1.35cm 0cm 1.8cm},
            clip
        ]{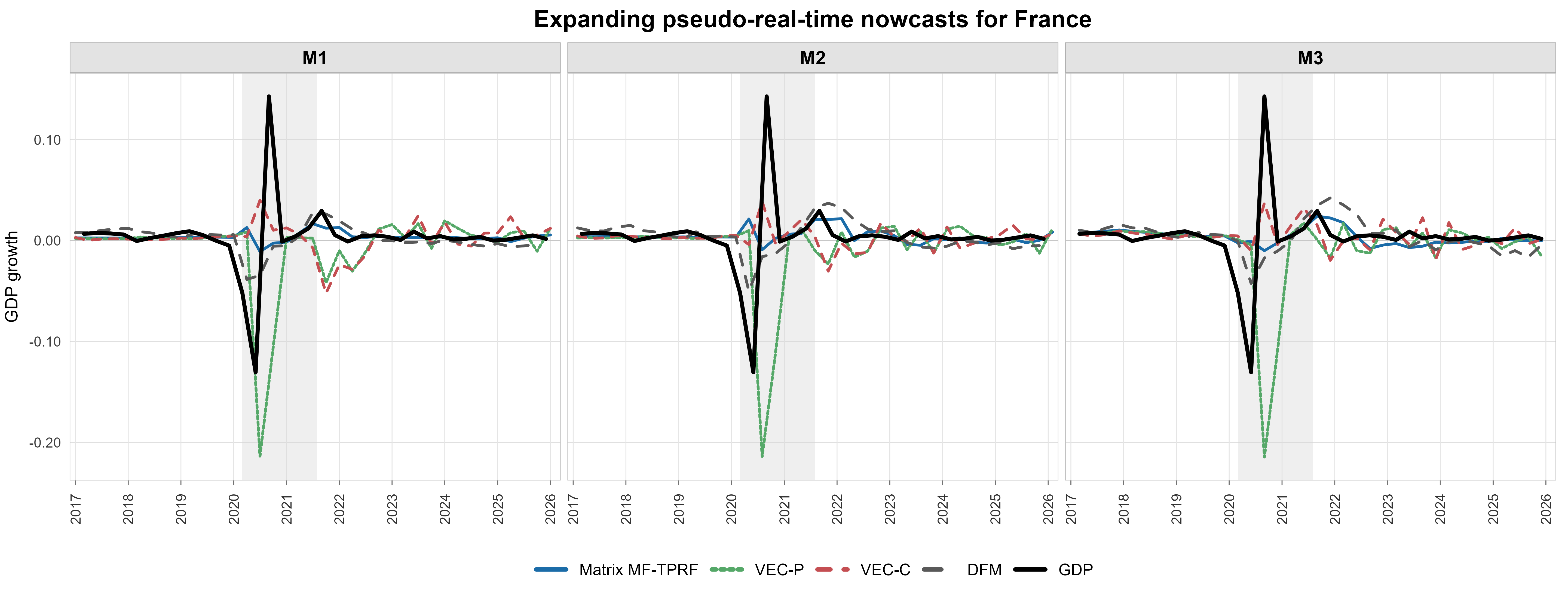}
    \end{minipage}

    \vspace{0.7em}

    \begin{minipage}{\linewidth}
        \centering
        \textbf{Italy}\par\vspace{0.35em}
        \includegraphics[
            width=\linewidth,
            height=0.19\textheight,
            keepaspectratio,
            trim={0cm 1.35cm 0cm 1.8cm},
            clip
        ]{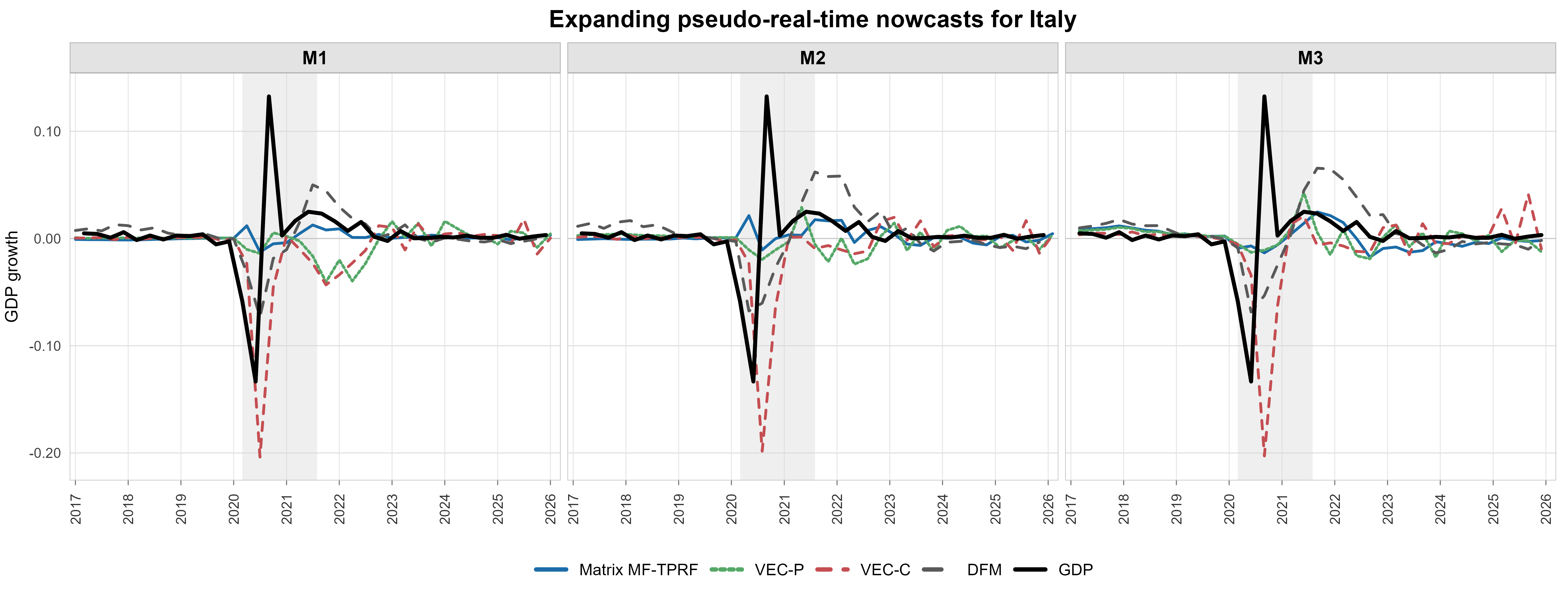}
    \end{minipage}

    \vspace{0.7em}

    \begin{minipage}{\linewidth}
        \centering
        \textbf{Spain}\par\vspace{0.35em}
        \includegraphics[
            width=\linewidth,
            height=0.19\textheight,
            keepaspectratio,
            trim={0cm 0.2cm 0cm 1.8cm},
            clip
        ]{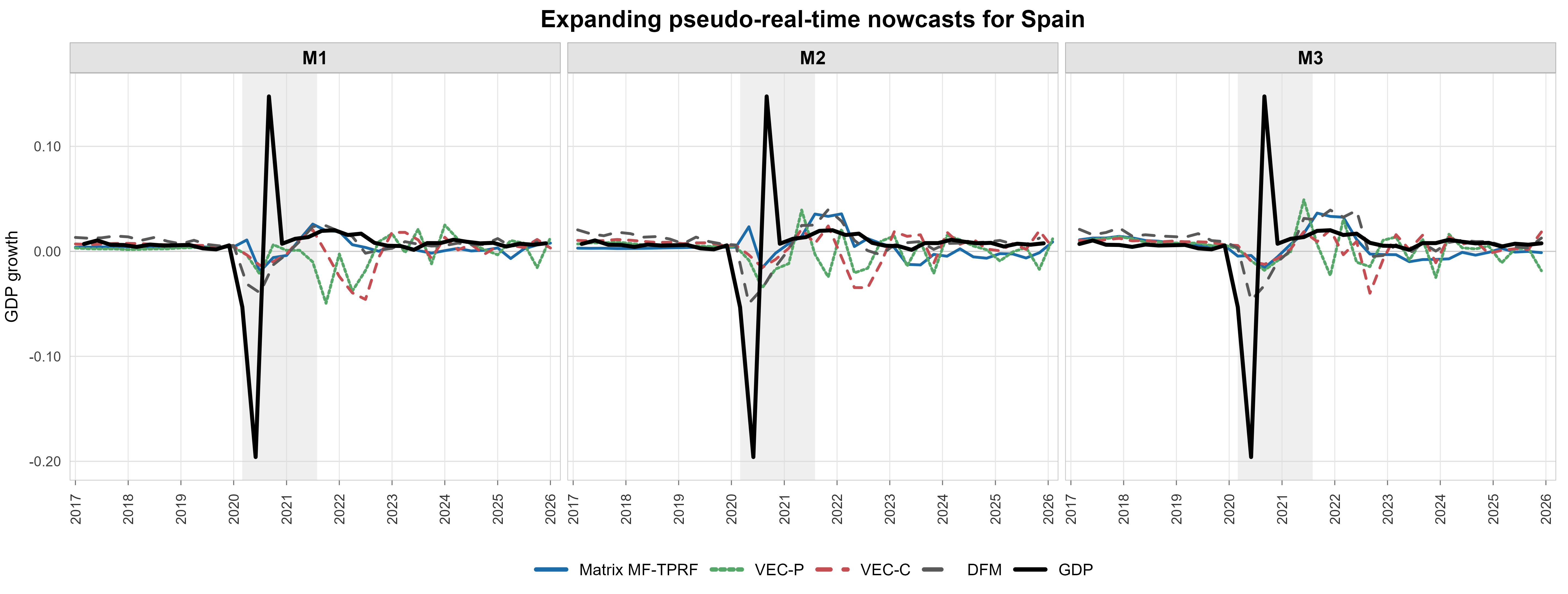}
    \end{minipage}

    \caption{Expanding pseudo-real-time nowcasts for euro-area
    member countries. Each panel compares Matrix MF--TPRF,
    VEC-P, VEC-C, and DFM across the three within-quarter
    nowcast updates (M1, M2, and M3).}

    \label{fig:EA_member_country_nowcasts}
\end{figure}

\begin{figure}[p]
    \ContinuedFloat
    \centering
    \captionsetup{font=footnotesize}

    \begin{minipage}{\linewidth}
        \centering
        \textbf{Netherlands}\par\vspace{0.35em}
        \includegraphics[
            width=\linewidth,
            height=0.19\textheight,
            keepaspectratio,
            trim={0cm 1.35cm 0cm 0.8cm},
            clip
        ]{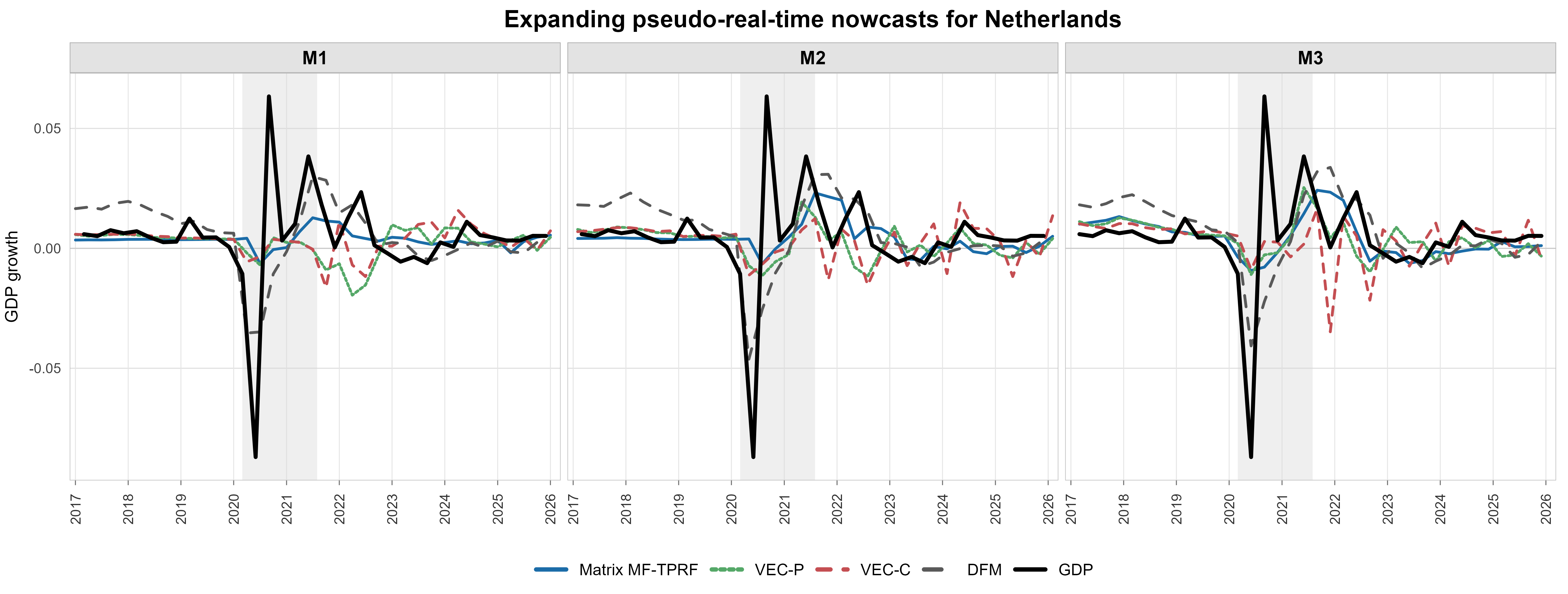}
    \end{minipage}

    \vspace{0.7em}

    \begin{minipage}{\linewidth}
        \centering
        \textbf{Belgium}\par\vspace{0.35em}
        \includegraphics[
            width=\linewidth,
            height=0.19\textheight,
            keepaspectratio,
            trim={0cm 1.35cm 0cm 1.8cm},
            clip
        ]{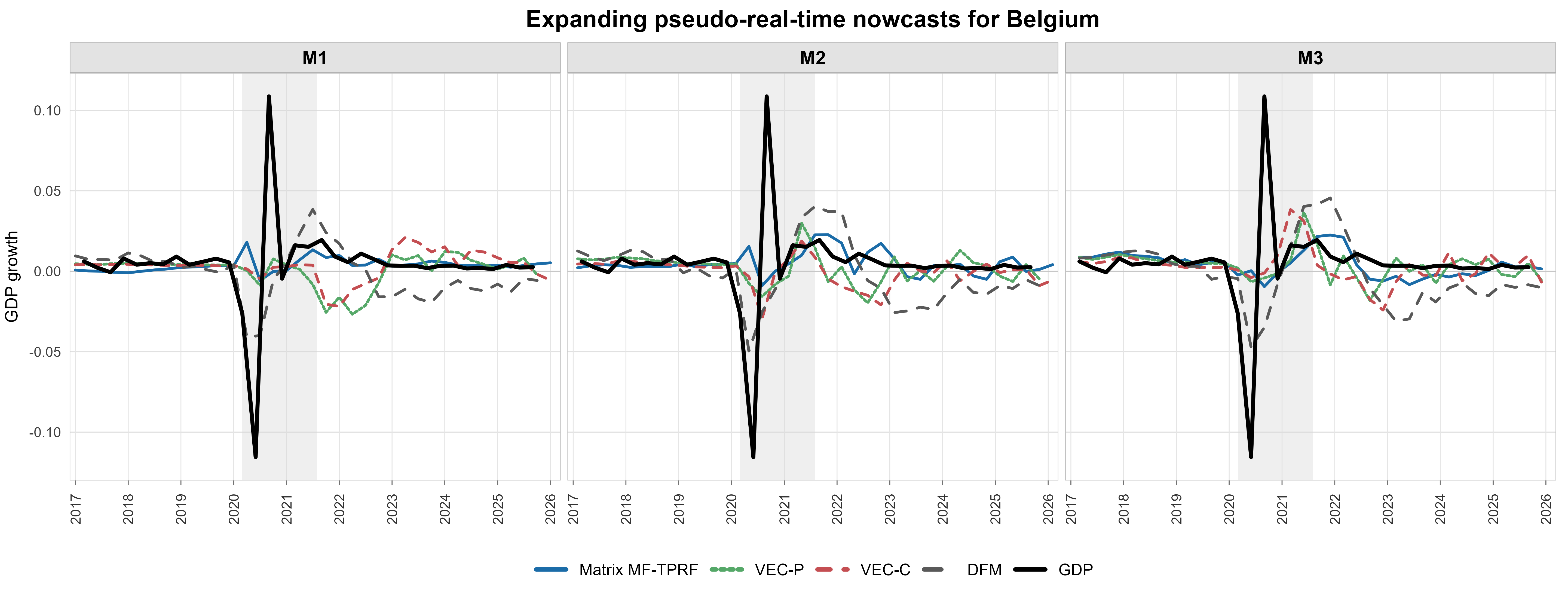}
    \end{minipage}

    \vspace{0.7em}

    \begin{minipage}{\linewidth}
        \centering
        \textbf{Austria}\par\vspace{0.35em}
        \includegraphics[
            width=\linewidth,
            height=0.19\textheight,
            keepaspectratio,
            trim={0cm 1.35cm 0cm 1.8cm},
            clip
        ]{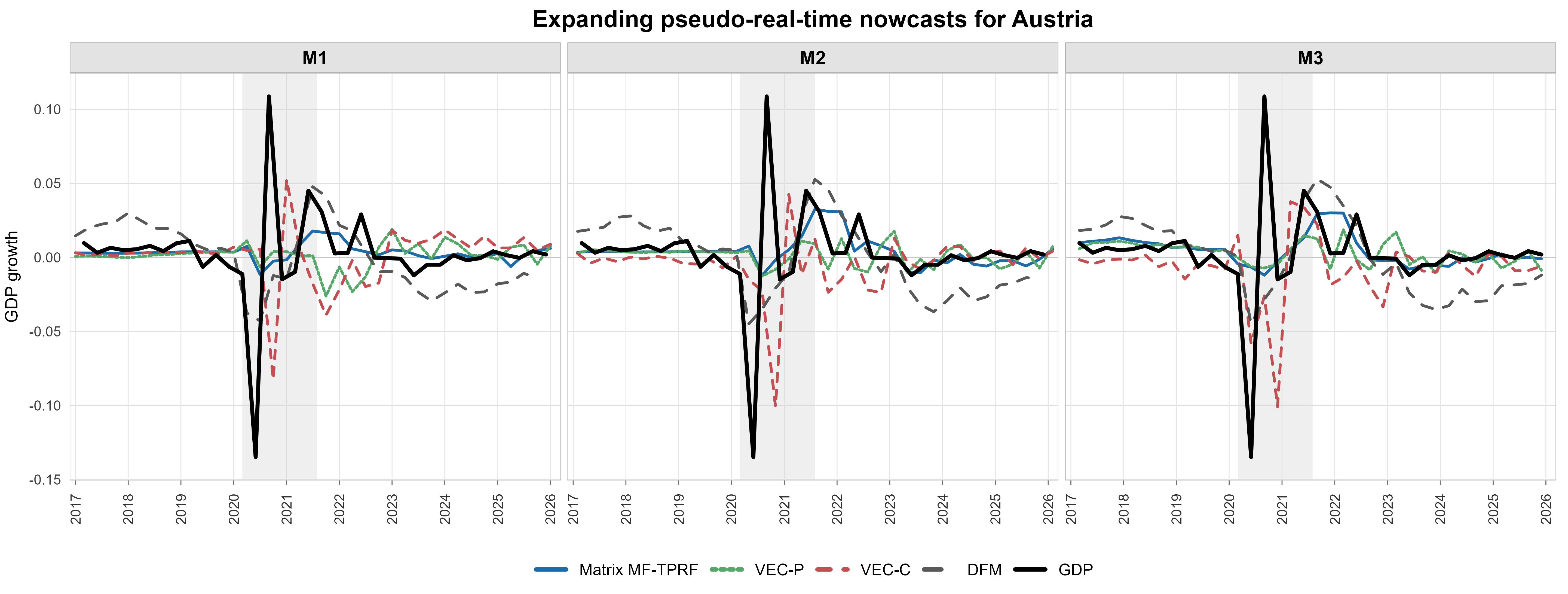}
    \end{minipage}

    \vspace{0.7em}

    \begin{minipage}{\linewidth}
        \centering
        \textbf{Portugal}\par\vspace{0.35em}
        \includegraphics[
            width=\linewidth,
            height=0.19\textheight,
            keepaspectratio,
            trim={0cm 0.2cm 0cm 1.8cm},
            clip
        ]{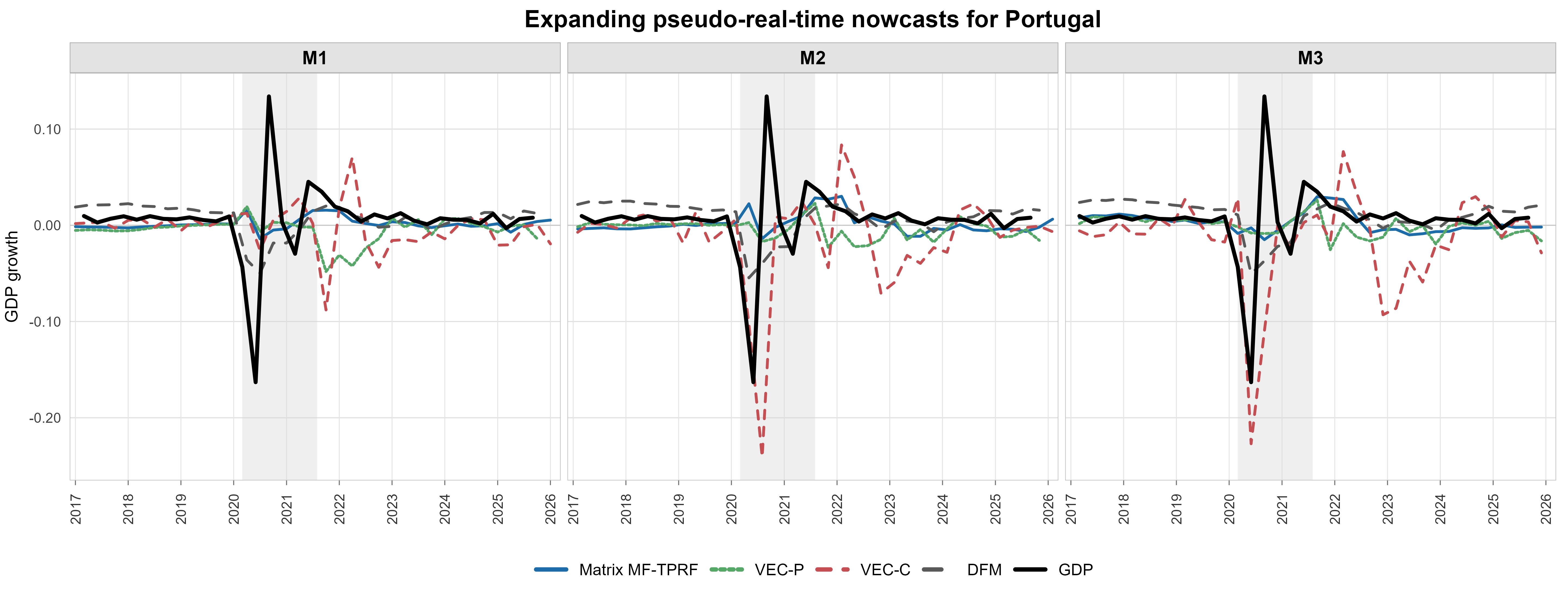}
    \end{minipage}

    \caption[]{Expanding pseudo-real-time nowcasts for
    euro-area member countries (continued).}

\end{figure}

\FloatBarrier
\clearpage

\subsubsection{Post-COVID nowcasts}
\label{subsec:Post-COVID_Nowcasts}

For each country and model, \namedref{Figure}{fig:postcovid_country_nowcasts}
connects the M1, M2, and M3 nowcasts in sequential order, building
a single series with one nowcast per month within each quarter.

\begin{figure}[H]
    \centering
    \includegraphics[
        width=\linewidth,
        height=0.83\textheight,
        keepaspectratio
    ]{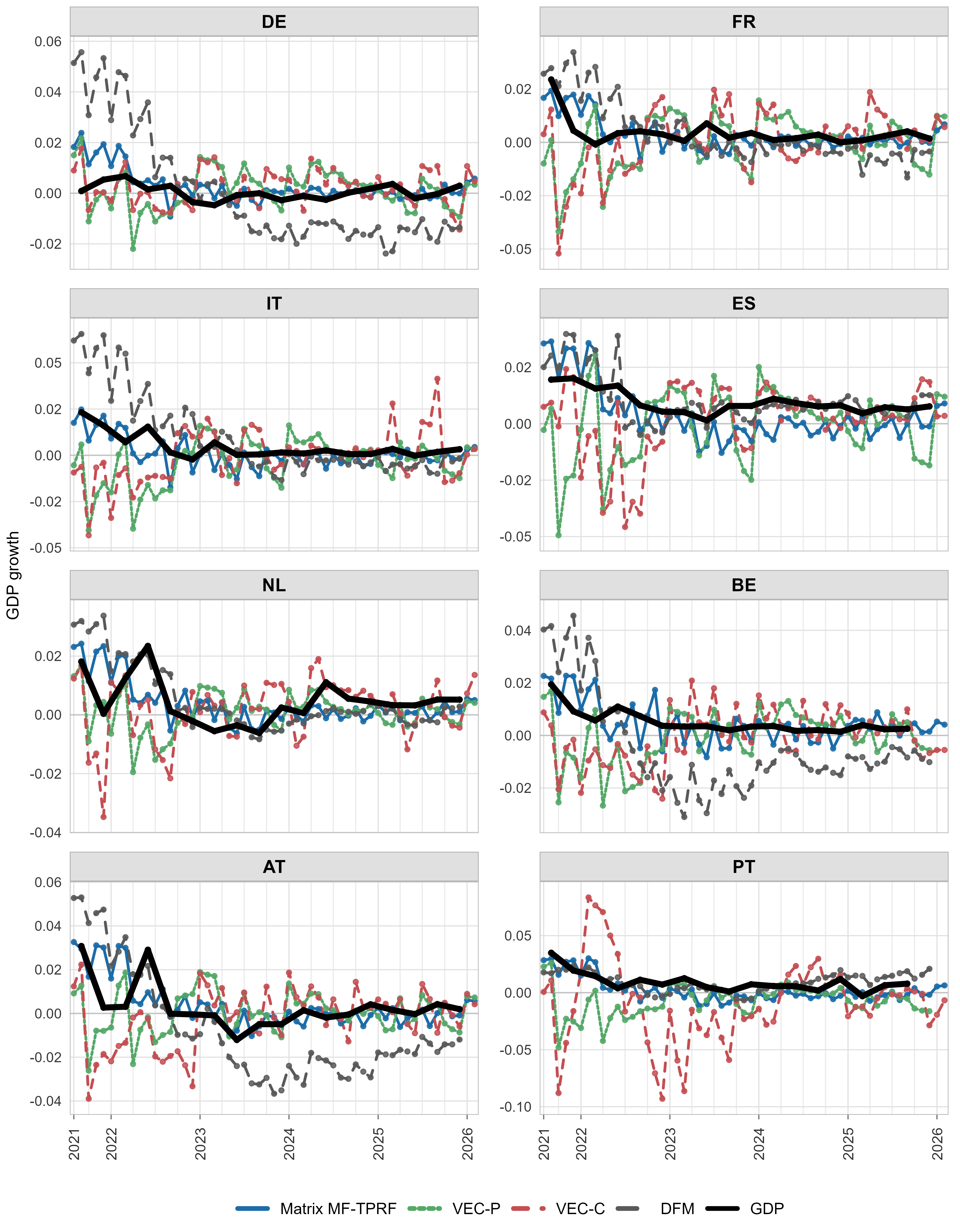}
    \caption{Post-COVID country-level pseudo-real-time nowcasts
    for Matrix MF--TPRF and its benchmarks.}
    \label{fig:postcovid_country_nowcasts}
\end{figure}

\clearpage

\FloatBarrier
\clearpage
\subsubsection{Unit-target proxies}
\label{subsec:multivariate_proxy_robustness_corr}
\begin{table}[!htbp]
\centering
\begingroup
\fontsize{8.4}{9.1}\selectfont
\renewcommand{\arraystretch}{1.02}
\setlength{\tabcolsep}{0pt}
\newcommand{\unitstars}[1]{\rlap{\textsuperscript{\fontsize{4.2}{4.6}\selectfont #1}}}
\definecolor{matrixgray}{gray}{0.965}
\definecolor{regimegray}{gray}{0.94}
\caption{Unit-target proxy design: RMSFE and relative performance}
\label{tab:unit_target_comparison}
\resizebox{0.98\textwidth}{!}{%
\begin{tabular}{@{}>{\centering\arraybackslash}p{1.35cm}@{\hspace{0.18cm}}
*{3}{>{\columncolor{matrixgray}\centering\arraybackslash}p{1.40cm}}@{\hspace{0.18cm}}
*{3}{>{\centering\arraybackslash}p{1.40cm}}@{\hspace{0.18cm}}
*{3}{>{\centering\arraybackslash}p{1.40cm}}@{}}
\toprule
& \multicolumn{3}{c}{\textbf{Unit-target proxy design}} & \multicolumn{3}{c}{\textbf{$\dfrac{\text{Unit-target}}{\text{Aggregate-target}}$}} & \multicolumn{3}{c}{\textbf{$\dfrac{\text{Unit-target}}{\text{DFM}}$}} \\
\cmidrule(lr){2-4}\cmidrule(lr){5-7}\cmidrule(lr){8-10}
\textbf{Country} & M1 & M2 & M3 & M1 & M2 & M3 & M1 & M2 & M3 \\
\midrule
\rowcolor{regimegray}
\multicolumn{10}{@{}l}{\textbf{Pre-COVID}} \\
\cmidrule{1-10}
DE & 0.006 & 0.007 & 0.008 & 0.997 & 0.997\unitstars{*} & 1.001 & 0.407\unitstars{**} & 0.382\unitstars{***} & 0.432\unitstars{***} \\
FR & 0.004 & 0.004 & 0.005 & 0.996\unitstars{**} & 1.002 & 1.002 & 0.725 & 0.584\unitstars{*} & 0.679\unitstars{***} \\
IT & 0.004 & 0.004 & 0.006 & 0.984\unitstars{***} & 0.991\unitstars{***} & 0.999\unitstars{*} & 0.605\unitstars{**} & 0.443\unitstars{**} & 0.693\unitstars{**} \\
ES & 0.003 & 0.003 & 0.005 & 0.985\unitstars{**} & 0.987\unitstars{***} & 0.995\unitstars{**} & 0.432\unitstars{***} & 0.380\unitstars{***} & 0.445\unitstars{***} \\
NL & 0.003 & 0.003 & 0.005 & 0.990\unitstars{***} & 0.993\unitstars{**} & 0.994\unitstars{**} & 0.332\unitstars{***} & 0.278\unitstars{***} & 0.431\unitstars{***} \\
BE & 0.005 & 0.003 & 0.005 & 0.982\unitstars{***} & 0.999 & 1.006 & 0.951 & 0.490\unitstars{***} & 0.701\unitstars{*} \\
AT & 0.006 & 0.006 & 0.007 & 0.995\unitstars{**} & 0.998 & 1.001 & 0.392\unitstars{***} & 0.395\unitstars{***} & 0.486\unitstars{**} \\
PT & 0.008 & 0.009 & 0.004 & 0.989\unitstars{***} & 0.989\unitstars{***} & 0.999 & 0.677\unitstars{***} & 0.614\unitstars{***} & 0.220\unitstars{***} \\
\addlinespace[0.20em]
\rowcolor{regimegray}
\multicolumn{10}{@{}l}{\textbf{COVID}} \\
\cmidrule{1-10}
DE & 0.056 & 0.058 & 0.052 & 0.996 & 0.998 & 1.000 & 1.083 & 1.221 & 1.111 \\
FR & 0.088 & 0.090 & 0.084 & 0.997 & 0.998 & 0.999 & 1.040 & 1.186 & 1.085 \\
IT & 0.088 & 0.090 & 0.082 & 0.997 & 0.997 & 0.999 & 0.898 & 1.026 & 0.970 \\
ES & 0.111 & 0.114 & 0.105 & 0.999 & 0.998 & 1.000 & 1.058 & 1.146 & 1.062 \\
NL & 0.049 & 0.049 & 0.044 & 1.001 & 0.998 & 1.000 & 1.030 & 1.158 & 1.082 \\
BE & 0.073 & 0.073 & 0.068 & 0.998 & 0.996\unitstars{*} & 0.998 & 1.056 & 1.166 & 1.030 \\
AT & 0.078 & 0.078 & 0.074 & 1.000 & 0.999 & 1.000 & 1.041 & 1.115 & 1.093 \\
PT & 0.098 & 0.100 & 0.092 & 0.998 & 0.996\unitstars{*} & 0.999\unitstars{*} & 1.017 & 1.126 & 1.046 \\
\addlinespace[0.20em]
\rowcolor{regimegray}
\multicolumn{10}{@{}l}{\textbf{Post-COVID}} \\
\cmidrule{1-10}
DE & 0.005 & 0.014 & 0.013 & 1.150 & 2.196 & 1.650 & 0.319\unitstars{**} & 0.609\unitstars{**} & 0.500\unitstars{**} \\
FR & 0.006 & 0.019 & 0.017 & 1.089 & 2.287 & 2.014 & 0.638\unitstars{**} & 1.393 & 1.076 \\
IT & 0.006 & 0.019 & 0.020 & 1.156 & 2.700 & 2.199 & 0.516\unitstars{*} & 0.930 & 0.919 \\
ES & 0.008 & 0.021 & 0.022 & 1.214 & 1.713 & 1.837 & 1.871 & 2.992 & 2.253 \\
NL & 0.008 & 0.014 & 0.012 & 1.115 & 1.611 & 1.470 & 0.864 & 1.435 & 1.183 \\
BE & 0.003 & 0.017 & 0.016 & 1.085 & 2.286 & 2.037 & 0.233\unitstars{***} & 0.853 & 0.766\unitstars{*} \\
AT & 0.011 & 0.019 & 0.015 & 1.201 & 1.565 & 1.433 & 0.575\unitstars{***} & 0.848 & 0.626\unitstars{**} \\
PT & 0.010 & 0.017 & 0.019 & 1.209 & 1.610 & 1.632 & 1.138 & 1.882 & 2.002 \\
\bottomrule
\end{tabular}%
}
\par\vspace{0.10cm}
\parbox{0.96\textwidth}{\footnotesize \textit{Notes:} The shaded block reports RMSFEs for the unit-target proxy design. The remaining blocks report RMSFE ratios relative to the aggregate-target proxy design and DFM. All statistics use common evaluable forecasts; ratios below one favour unit-target. Asterisks indicate one-sided Diebold--Mariano significance using a Newey--West HAC variance estimator ($^{*}p<0.10$, $^{**}p<0.05$, $^{***}p<0.01$).}
\endgroup
\end{table}

\subsubsection{Computational costs}
\label{subsubsec:computational_cost}

\namedref{Table}{tab:computational_cost} compares the elapsed time
for one run of each empirical workflow, covering full-sample estimation,
hyperparameter calibration, rolling nowcasts, and saving results.
Matrix MF--TPRF also produces an aggregate euro-area nowcast, while
VEC-P and DFM produce national nowcasts. Recall that the DFM uses country-specific
predictor panels.

\begin{table}[H]
\centering
\caption{Computational costs of the nowcasting methods}
\label{tab:computational_cost}
\begin{tabular}{lrrr}
\toprule
Model & R workers & Time (min.) & Relative time \\
\midrule
Matrix MF--TPRF & 1 & 3.99 & 1.00 \\
VEC-P & 8 & 5.46 & 1.37 \\
DFM & 8 & 130.49 & 32.74 \\
\bottomrule
\end{tabular}
\par\medskip
\begin{minipage}{0.95\linewidth}\footnotesize
    \centering
\textit{Notes:} Relative times use Matrix MF--TPRF as the benchmark. Times are wall-clock minutes for one run per method in R 4.5.2 on Windows 10 x64 with 10 physical cores. Matrix MF--TPRF uses one R process, while VEC-P and the DFM each use eight workers. Initial common panel construction and the production of tables and figures are excluded.
\end{minipage}
\end{table}

\clearpage
\subsubsection{Nowcast win shares}
\label{app:summary_results}
\begingroup
\definecolor{topgray}{gray}{0.92}
\definecolor{regimegray}{gray}{0.965}
\captionsetup{font=footnotesize,skip=3pt}

\noindent\begin{minipage}{\linewidth}
\centering
\captionof{table}{Country-level RMSFE win shares of Matrix MF--TPRF}
\label{tab:country_rmsfe_win_shares}
{\fontsize{9.0}{10.0}\selectfont\renewcommand{\arraystretch}{1.0}
\setlength{\tabcolsep}{4pt}
\begin{tabular}{l@{\hspace{0.28cm}}ccc@{\hspace{0.20cm}}ccc@{\hspace{0.20cm}}ccc}
\toprule
& \multicolumn{3}{c}{\textbf{VEC-P}} & \multicolumn{3}{c}{\textbf{VEC-C}} & \multicolumn{3}{c}{\textbf{DFM}} \\
\cmidrule(lr){2-4}\cmidrule(lr){5-7}\cmidrule(lr){8-10}
\rowcolor{topgray}
\textbf{Period} & \textbf{M1} & \textbf{M2} & \textbf{M3} & \textbf{M1} & \textbf{M2} & \textbf{M3} & \textbf{M1} & \textbf{M2} & \textbf{M3} \\
\midrule
Pre-COVID & 50.0 & 50.0 & 25.0 & 37.5 & \textbf{62.5} & 25.0 & \textbf{100.0} & \textbf{100.0} & \textbf{100.0} \\
COVID & 25.0 & 12.5 & 25.0 & 37.5 & 50.0 & 37.5 & 12.5 & 0.0 & 12.5 \\
Post-COVID & \textbf{100.0} & \textbf{100.0} & \textbf{100.0} & \textbf{100.0} & \textbf{100.0} & \textbf{100.0} & \textbf{87.5} & \textbf{75.0} & \textbf{75.0} \\
\bottomrule
\end{tabular}}
\par\vspace{2pt}
{\centering\fontsize{7.7}{8.6}\selectfont\parbox{0.96\linewidth}{\centering\textit{Notes:} Percentage of countries with lower Matrix MF--TPRF RMSFE than the benchmark, by period and month of the quarter. Bold indicates shares above 50\%.}\par}
\end{minipage}
\par\vspace{7pt}

\noindent\begin{minipage}{\linewidth}
\centering
\captionof{table}{Forecast-level wins of Matrix MF--TPRF against the benchmarks}
\label{tab:forecast_wins_summary}
{\fontsize{8.8}{9.7}\selectfont\renewcommand{\arraystretch}{0.98}
\setlength{\tabcolsep}{4pt}
\begin{tabular}{l c@{\hspace{0.25cm}}cc@{\hspace{0.20cm}}cc@{\hspace{0.20cm}}cc}
\toprule
 & & \multicolumn{2}{c}{\textbf{VEC-P}} & \multicolumn{2}{c}{\textbf{VEC-C}} & \multicolumn{2}{c}{\textbf{DFM}} \\
\cmidrule(lr){3-4}\cmidrule(lr){5-6}\cmidrule(lr){7-8}
\rowcolor{topgray}
\textbf{Group} & \textbf{Total} & \textbf{Wins} & \textbf{Share} & \textbf{Wins} & \textbf{Share} & \textbf{Wins} & \textbf{Share} \\
\midrule
Overall & 858 & 488 & \textbf{56.9} & 521 & \textbf{60.7} & 604 & \textbf{70.4} \\
\rowcolor{regimegray}\multicolumn{8}{@{}l}{\textbf{By evaluation period}} \\
Pre-COVID & 288 & 131 & 45.5 & 137 & 47.6 & 227 & \textbf{78.8} \\
COVID & 144 & 78 & \textbf{54.2} & 80 & \textbf{55.6} & 84 & \textbf{58.3} \\
Post-COVID & 426 & 279 & \textbf{65.5} & 304 & \textbf{71.4} & 293 & \textbf{68.8} \\
\rowcolor{regimegray}\multicolumn{8}{@{}l}{\textbf{By month of the quarter}} \\
M1 & 286 & 193 & \textbf{67.5} & 184 & \textbf{64.3} & 194 & \textbf{67.8} \\
M2 & 286 & 155 & \textbf{54.2} & 168 & \textbf{58.7} & 202 & \textbf{70.6} \\
M3 & 286 & 140 & 49.0 & 169 & \textbf{59.1} & 208 & \textbf{72.7} \\
\bottomrule
\end{tabular}}
\par\vspace{2pt}
{\centering\fontsize{7.7}{8.6}\selectfont\parbox{0.96\linewidth}{\centering\textit{Notes:} Wins count matched forecasts with strictly lower Matrix MF--TPRF squared error. Shares are percentages; bold indicates shares above 50\%.}\par}
\end{minipage}
\par\vspace{7pt}

\noindent\begin{minipage}{\linewidth}
\centering
\captionof{table}{Forecast-level win shares of Matrix MF--TPRF by country, period and month of the quarter}
\label{tab:forecast_wins_country_period_month}
{\fontsize{8.45}{9.2}\selectfont\renewcommand{\arraystretch}{0.97}
\setlength{\tabcolsep}{3.4pt}
\begin{tabular}{l@{\hspace{0.28cm}}ccc@{\hspace{0.21cm}}ccc@{\hspace{0.21cm}}ccc}
\toprule
 & \multicolumn{3}{c}{\textbf{VEC-P}} & \multicolumn{3}{c}{\textbf{VEC-C}} & \multicolumn{3}{c}{\textbf{DFM}} \\
\cmidrule(lr){2-4}\cmidrule(lr){5-7}\cmidrule(lr){8-10}
\rowcolor{topgray}
\textbf{Country} & \textbf{M1} & \textbf{M2} & \textbf{M3} & \textbf{M1} & \textbf{M2} & \textbf{M3} & \textbf{M1} & \textbf{M2} & \textbf{M3} \\
\midrule
\rowcolor{regimegray}\multicolumn{10}{@{}l}{\textbf{Pre-COVID}} \\
DE & 33.3 & 33.3 & 50.0 & \textbf{75.0} & 41.7 & 25.0 & \textbf{83.3} & \textbf{83.3} & \textbf{100.0} \\
FR & \textbf{83.3} & \textbf{75.0} & 41.7 & \textbf{75.0} & \textbf{66.7} & 33.3 & \textbf{58.3} & \textbf{75.0} & \textbf{91.7} \\
IT & 33.3 & 41.7 & 16.7 & 25.0 & 33.3 & 8.3 & 41.7 & \textbf{75.0} & \textbf{66.7} \\
ES & \textbf{83.3} & 25.0 & 33.3 & 25.0 & \textbf{58.3} & 50.0 & \textbf{75.0} & \textbf{75.0} & \textbf{100.0} \\
NL & 33.3 & \textbf{58.3} & \textbf{66.7} & 33.3 & \textbf{66.7} & 50.0 & \textbf{91.7} & \textbf{91.7} & \textbf{91.7} \\
BE & 16.7 & \textbf{58.3} & 16.7 & 16.7 & \textbf{58.3} & 33.3 & 50.0 & \textbf{83.3} & \textbf{58.3} \\
AT & \textbf{75.0} & 41.7 & 16.7 & 50.0 & \textbf{83.3} & \textbf{66.7} & \textbf{83.3} & \textbf{83.3} & \textbf{75.0} \\
PT & \textbf{100.0} & 16.7 & 41.7 & 33.3 & 41.7 & \textbf{91.7} & \textbf{75.0} & \textbf{83.3} & \textbf{100.0} \\
\rowcolor{regimegray}\multicolumn{10}{@{}l}{\textbf{COVID}} \\
DE & \textbf{66.7} & 50.0 & 16.7 & 33.3 & 50.0 & 50.0 & 50.0 & 50.0 & \textbf{66.7} \\
FR & \textbf{66.7} & \textbf{66.7} & \textbf{83.3} & \textbf{66.7} & 50.0 & \textbf{66.7} & \textbf{83.3} & 50.0 & \textbf{83.3} \\
IT & 50.0 & \textbf{66.7} & 33.3 & 50.0 & \textbf{66.7} & 50.0 & 50.0 & 50.0 & \textbf{83.3} \\
ES & 33.3 & \textbf{83.3} & \textbf{83.3} & 50.0 & \textbf{66.7} & \textbf{66.7} & \textbf{66.7} & \textbf{83.3} & \textbf{83.3} \\
NL & 50.0 & \textbf{66.7} & 50.0 & 33.3 & \textbf{83.3} & \textbf{66.7} & \textbf{66.7} & \textbf{66.7} & \textbf{66.7} \\
BE & \textbf{66.7} & 50.0 & 33.3 & 50.0 & 16.7 & \textbf{66.7} & 33.3 & 50.0 & 33.3 \\
AT & \textbf{66.7} & 33.3 & 50.0 & \textbf{66.7} & \textbf{66.7} & \textbf{66.7} & 16.7 & 33.3 & 33.3 \\
PT & 50.0 & 33.3 & 50.0 & 50.0 & 50.0 & 50.0 & \textbf{66.7} & \textbf{66.7} & \textbf{66.7} \\
\rowcolor{regimegray}\multicolumn{10}{@{}l}{\textbf{Post-COVID}} \\
DE & \textbf{83.3} & \textbf{61.1} & \textbf{61.1} & \textbf{94.4} & \textbf{55.6} & \textbf{55.6} & \textbf{88.9} & \textbf{100.0} & \textbf{94.4} \\
FR & \textbf{88.9} & \textbf{77.8} & \textbf{66.7} & \textbf{83.3} & \textbf{66.7} & \textbf{83.3} & \textbf{77.8} & \textbf{77.8} & \textbf{66.7} \\
IT & \textbf{88.9} & \textbf{61.1} & 50.0 & \textbf{88.9} & \textbf{72.2} & \textbf{66.7} & \textbf{72.2} & \textbf{77.8} & \textbf{66.7} \\
ES & \textbf{61.1} & \textbf{55.6} & 38.9 & \textbf{61.1} & 38.9 & 50.0 & 33.3 & 16.7 & 27.8 \\
NL & \textbf{61.1} & \textbf{55.6} & \textbf{55.6} & \textbf{61.1} & \textbf{55.6} & \textbf{72.2} & \textbf{61.1} & \textbf{61.1} & \textbf{66.7} \\
BE & \textbf{100.0} & \textbf{64.7} & \textbf{58.8} & \textbf{94.1} & \textbf{64.7} & \textbf{64.7} & \textbf{94.1} & \textbf{94.1} & \textbf{94.1} \\
AT & \textbf{77.8} & 50.0 & \textbf{72.2} & \textbf{100.0} & 50.0 & \textbf{77.8} & \textbf{83.3} & \textbf{77.8} & \textbf{88.9} \\
PT & \textbf{64.7} & \textbf{58.8} & \textbf{58.8} & \textbf{94.1} & \textbf{88.2} & \textbf{76.5} & \textbf{58.8} & 41.2 & 29.4 \\
\bottomrule
\end{tabular}}
\par\vspace{2pt}
{\centering\fontsize{7.7}{8.6}\selectfont\parbox{0.96\linewidth}{\centering\textit{Notes:} Percentage of matched forecasts with lower Matrix MF--TPRF squared error. Bold indicates shares above 50\%.}\par}
\end{minipage}
\endgroup
\clearpage
\FloatBarrier
\clearpage

\subsection{Nowcasts under common matrix imputation}
\label{app:common_imputation}

To assess whether the gains from Matrix MF--TPRF extend beyond
imputation, we re-estimate the three benchmarks using the same
matrix-completed $8\times50$ predictor panel at each monthly nowcast date.
VEC-P uses all 400 series, whereas VEC-C and DFM use the 50
domestic predictors. The imputation ranks are
$(\widetilde r_1,\widetilde r_2)=(1,1)$ before and during COVID
and $(1,2)$ thereafter. Hyperparameters are reselected using
the baseline criteria and calibration windows, while forecasting
specifications and Matrix MF--TPRF nowcasts remain unchanged.

\namedref{Table}{tab:robustness_shared50} shows heterogeneous performance
before and during COVID. In the post-COVID period, however,
Matrix MF--TPRF outperforms all three benchmarks across all
countries and months of the quarter, indicating that its gains are not solely
attributable to imputation.

\begin{table}[!ht]
\centering
\scriptsize
\renewcommand{\arraystretch}{1.06}
\setlength{\tabcolsep}{1.25pt}

\newcommand{\hpstyle}{\fontsize{4.2}{4.8}\selectfont}
\newcommand{\hphdr}{\fontsize{4.3}{5.0}\selectfont}
\newcommand{\matcell}[1]{\cellcolor{matrixgray}#1}
\newcommand{\sym}[1]{\textsuperscript{\fontsize{3.8}{3.8}\selectfont#1}}

\definecolor{topgray}{gray}{0.86}
\definecolor{hypergray}{gray}{0.91}
\definecolor{matrixgray}{gray}{0.965}

\caption{Country-level nowcast performance under common matrix imputation}
\label{tab:robustness_shared50}

\resizebox{\textwidth}{!}{%
\begin{tabular}{
>{\centering\arraybackslash}p{1.05cm}@{\hspace{0.16cm}}>{\columncolor{matrixgray}\centering\arraybackslash}p{0.82cm}>{\columncolor{matrixgray}\centering\arraybackslash}p{0.82cm}>{\columncolor{matrixgray}\centering\arraybackslash}p{0.82cm}@{\hspace{0.16cm}}*{3}{>{\centering\arraybackslash}p{0.72cm}}*{4}{>{\centering\arraybackslash}p{0.13cm}}@{\hspace{0.16cm}}*{3}{>{\centering\arraybackslash}p{0.72cm}}*{4}{>{\centering\arraybackslash}p{0.13cm}}@{\hspace{0.16cm}}*{3}{>{\centering\arraybackslash}p{0.72cm}}*{2}{>{\centering\arraybackslash}p{0.13cm}}
}
\toprule
\multicolumn{1}{>{\cellcolor{white}}c@{\hspace{0.16cm}}}{\textbf{}} & \multicolumn{3}{@{}>{\columncolor{matrixgray}}c@{\hspace{0.16cm}}}{\textbf{Matrix MF--TPRF}} & \multicolumn{7}{c}{\textbf{$\dfrac{\text{Matrix MF--TPRF}}{\text{VEC-P MF--TPRF}}$}} & \multicolumn{7}{c}{\textbf{$\dfrac{\text{Matrix MF--TPRF}}{\text{VEC-C MF--TPRF}}$}} & \multicolumn{5}{c}{\textbf{$\dfrac{\text{Matrix MF--TPRF}}{\text{DFM}}$}}
\\
\cmidrule(lr){2-4}\cmidrule(lr){5-11}\cmidrule(lr){12-18}\cmidrule(lr){19-23}
\textbf{Country}& \cellcolor{matrixgray}M1 & \cellcolor{matrixgray}M2 & \cellcolor{matrixgray}M3& M1 & M2 & M3 & \multicolumn{4}{c}{HP}& M1 & M2 & M3 & \multicolumn{4}{c}{HP}& M1 & M2 & M3 & \multicolumn{2}{c}{HP}
\\
\specialrule{0.08em}{0.15em}{0.08em}
\multicolumn{23}{l}{{\fontsize{5.8}{6.3}\selectfont\textbf{Pre-COVID}}}\\[-0.60em]
\multicolumn{23}{l}{{\fontsize{4.5}{4.8}\selectfont Jan 2017 -- Feb 2020}}\\[-0.32em]
\cmidrule{1-23}
\rowcolor{hypergray}
\textit{\fontsize{5.0}{5.8}\selectfont Hyper-params} & \multicolumn{3}{@{}>{\columncolor{hypergray}}c@{\hspace{0.18cm}}}{\fontsize{4.8}{5.5}\selectfont $L=2,\; P_f=0,\; P_\rho=0,\; (\hat r_1,\hat r_2)=(1,1)$} & \multicolumn{3}{c}{} & \cellcolor{hypergray}\hphdr $L$ & \cellcolor{hypergray}\hphdr $P_f$ & \cellcolor{hypergray}\hphdr $P_\rho$ & \cellcolor{hypergray}\hphdr $r$ & \multicolumn{3}{c}{} & \cellcolor{hypergray}\hphdr $L$ & \cellcolor{hypergray}\hphdr $P_f$ & \cellcolor{hypergray}\hphdr $P_\rho$ & \cellcolor{hypergray}\hphdr $r$ & \multicolumn{3}{c}{} & \cellcolor{hypergray}\hphdr $P_f$ & \cellcolor{hypergray}\hphdr $r$\\[0.25em]
DE & \matcell{0.006} & \matcell{0.007} & \matcell{0.008} & 1.024 & 1.032 & 1.005 & \hpstyle 2 & \hpstyle 0 & \hpstyle 0 & \hpstyle 1 & 1.022 & 1.213 & 1.202 & \hpstyle 1 & \hpstyle 0 & \hpstyle 0 & \hpstyle 1 & 0.434\sym{**} & 0.418\sym{***} & 0.754\sym{***} & \hpstyle 2 & \hpstyle 1 \\
FR & \matcell{0.004} & \matcell{0.004} & \matcell{0.005} & 0.715\sym{**} & 0.889 & 1.143 & \hpstyle 1 & \hpstyle 1 & \hpstyle 0 & \hpstyle 1 & 0.962\sym{***} & 0.922 & 1.198 & \hpstyle 1 & \hpstyle 0 & \hpstyle 0 & \hpstyle 1 & 0.696 & 0.561\sym{*} & 0.970\sym{**} & \hpstyle 2 & \hpstyle 1 \\
IT & \matcell{0.004} & \matcell{0.004} & \matcell{0.006} & 1.237 & 1.239 & 1.301 & \hpstyle 2 & \hpstyle 0 & \hpstyle 0 & \hpstyle 1 & 1.159 & 1.160 & 1.733 & \hpstyle 1 & \hpstyle 0 & \hpstyle 1 & \hpstyle 1 & 0.452\sym{**} & 0.358\sym{**} & 0.862\sym{**} & \hpstyle 2 & \hpstyle 1 \\
ES & \matcell{0.003} & \matcell{0.003} & \matcell{0.005} & 0.695\sym{***} & 1.718 & 1.295 & \hpstyle 2 & \hpstyle 0 & \hpstyle 0 & \hpstyle 1 & 0.700\sym{**} & 1.137 & 1.432 & \hpstyle 1 & \hpstyle 2 & \hpstyle 0 & \hpstyle 1 & 0.460\sym{***} & 0.431\sym{***} & 1.163 & \hpstyle 3 & \hpstyle 1 \\
NL & \matcell{0.003} & \matcell{0.003} & \matcell{0.005} & 1.214 & 0.961 & 1.066 & \hpstyle 2 & \hpstyle 0 & \hpstyle 0 & \hpstyle 1 & 1.202 & 0.799\sym{**} & 0.882 & \hpstyle 2 & \hpstyle 0 & \hpstyle 0 & \hpstyle 1 & 0.270\sym{***} & 0.240\sym{***} & 0.459\sym{***} & \hpstyle 2 & \hpstyle 1 \\
BE & \matcell{0.005} & \matcell{0.003} & \matcell{0.005} & 1.730 & 0.933 & 1.403 & \hpstyle 2 & \hpstyle 0 & \hpstyle 0 & \hpstyle 1 & 1.711 & 1.083 & 1.486 & \hpstyle 2 & \hpstyle 0 & \hpstyle 0 & \hpstyle 1 & 1.047 & 0.558\sym{***} & 1.013 & \hpstyle 2 & \hpstyle 1 \\
AT & \matcell{0.006} & \matcell{0.006} & \matcell{0.007} & 0.808\sym{***} & 0.937\sym{**} & 1.071 & \hpstyle 1 & \hpstyle 0 & \hpstyle 0 & \hpstyle 1 & 1.121 & 1.083 & 1.080 & \hpstyle 1 & \hpstyle 0 & \hpstyle 3 & \hpstyle 1 & 0.455\sym{***} & 0.371\sym{***} & 0.672\sym{**} & \hpstyle 2 & \hpstyle 1 \\
PT & \matcell{0.008} & \matcell{0.009} & \matcell{0.004} & 1.010 & 1.454 & 0.997 & \hpstyle 1 & \hpstyle 0 & \hpstyle 0 & \hpstyle 1 & 1.313 & 1.888 & 1.354 & \hpstyle 1 & \hpstyle 0 & \hpstyle 0 & \hpstyle 1 & 0.582\sym{***} & 0.589\sym{***} & 0.322\sym{***} & \hpstyle 3 & \hpstyle 1 \\
\specialrule{0.08em}{0.15em}{0.08em}
\multicolumn{23}{l}{{\fontsize{5.8}{6.3}\selectfont\textbf{COVID}}}\\[-0.60em]
\multicolumn{23}{l}{{\fontsize{4.5}{4.8}\selectfont Mar 2020 -- Jul 2021}}\\[-0.32em]
\cmidrule{1-23}
DE & \matcell{0.056} & \matcell{0.058} & \matcell{0.052} & 1.070 & 1.104 & 1.023 & \hpstyle 2 & \hpstyle 0 & \hpstyle 0 & \hpstyle 1 & 1.038 & 1.112 & 1.017 & \hpstyle 1 & \hpstyle 0 & \hpstyle 0 & \hpstyle 1 & 1.162 & 1.251 & 1.080 & \hpstyle 2 & \hpstyle 1 \\
FR & \matcell{0.089} & \matcell{0.091} & \matcell{0.084} & 1.252 & 1.266 & 1.257 & \hpstyle 1 & \hpstyle 1 & \hpstyle 0 & \hpstyle 1 & 1.051 & 1.069 & 1.016 & \hpstyle 1 & \hpstyle 0 & \hpstyle 0 & \hpstyle 1 & 1.107 & 1.211 & 1.061 & \hpstyle 2 & \hpstyle 1 \\
IT & \matcell{0.088} & \matcell{0.090} & \matcell{0.082} & 1.060 & 1.058 & 1.013 & \hpstyle 2 & \hpstyle 0 & \hpstyle 0 & \hpstyle 1 & 0.554 & 0.571 & 0.512 & \hpstyle 1 & \hpstyle 0 & \hpstyle 1 & \hpstyle 1 & 1.042 & 1.119 & 1.048 & \hpstyle 2 & \hpstyle 1 \\
ES & \matcell{0.111} & \matcell{0.114} & \matcell{0.105} & 1.036 & 1.019 & 0.989 & \hpstyle 2 & \hpstyle 0 & \hpstyle 0 & \hpstyle 1 & 1.175 & 1.238 & 1.133 & \hpstyle 1 & \hpstyle 2 & \hpstyle 0 & \hpstyle 1 & 1.116 & 1.188 & 1.049 & \hpstyle 3 & \hpstyle 1 \\
NL & \matcell{0.049} & \matcell{0.049} & \matcell{0.044} & 1.031 & 1.040 & 1.042 & \hpstyle 2 & \hpstyle 0 & \hpstyle 0 & \hpstyle 1 & 1.081 & 1.118 & 1.087 & \hpstyle 2 & \hpstyle 0 & \hpstyle 0 & \hpstyle 1 & 1.121 & 1.225 & 1.116 & \hpstyle 2 & \hpstyle 1 \\
BE & \matcell{0.073} & \matcell{0.073} & \matcell{0.068} & 1.061 & 1.044 & 1.031 & \hpstyle 2 & \hpstyle 0 & \hpstyle 0 & \hpstyle 1 & 1.072 & 0.995 & 1.058 & \hpstyle 2 & \hpstyle 0 & \hpstyle 0 & \hpstyle 1 & 1.151 & 1.223 & 1.068 & \hpstyle 2 & \hpstyle 1 \\
AT & \matcell{0.078} & \matcell{0.078} & \matcell{0.074} & 0.985 & 1.015 & 1.011 & \hpstyle 1 & \hpstyle 0 & \hpstyle 0 & \hpstyle 1 & 0.962 & 0.959 & 0.905\sym{**} & \hpstyle 1 & \hpstyle 0 & \hpstyle 3 & \hpstyle 1 & 1.111 & 1.173 & 1.075 & \hpstyle 2 & \hpstyle 1 \\
PT & \matcell{0.099} & \matcell{0.101} & \matcell{0.093} & 1.002 & 1.064 & 1.021 & \hpstyle 1 & \hpstyle 0 & \hpstyle 0 & \hpstyle 1 & 1.065 & 1.101 & 1.036 & \hpstyle 1 & \hpstyle 0 & \hpstyle 0 & \hpstyle 1 & 1.108 & 1.215 & 1.101 & \hpstyle 3 & \hpstyle 1 \\
\specialrule{0.08em}{0.15em}{0.08em}
\multicolumn{23}{l}{{\fontsize{5.8}{6.3}\selectfont\textbf{Post-COVID}}}\\[-0.60em]
\multicolumn{23}{l}{{\fontsize{4.5}{4.8}\selectfont Aug 2021 -- Feb 2026}}\\[-0.32em]
\cmidrule{1-23}
\rowcolor{hypergray}
\textit{\fontsize{5.0}{5.8}\selectfont Hyper-params} & \multicolumn{3}{@{}>{\columncolor{hypergray}}c@{\hspace{0.18cm}}}{\fontsize{4.8}{5.5}\selectfont $L=2,\; P_f=0,\; P_\rho=0,\; (\hat r_1,\hat r_2)=(1,1)$} & \multicolumn{3}{c}{} & \cellcolor{hypergray}\hphdr $L$ & \cellcolor{hypergray}\hphdr $P_f$ & \cellcolor{hypergray}\hphdr $P_\rho$ & \cellcolor{hypergray}\hphdr $r$ & \multicolumn{3}{c}{} & \cellcolor{hypergray}\hphdr $L$ & \cellcolor{hypergray}\hphdr $P_f$ & \cellcolor{hypergray}\hphdr $P_\rho$ & \cellcolor{hypergray}\hphdr $r$ & \multicolumn{3}{c}{} & \cellcolor{hypergray}\hphdr $P_f$ & \cellcolor{hypergray}\hphdr $r$\\[0.25em]
DE & \matcell{0.005} & \matcell{0.006} & \matcell{0.008} & 0.208\sym{**} & 0.355\sym{***} & 0.425\sym{***} & \hpstyle 2 & \hpstyle 2 & \hpstyle 1 & \hpstyle 1 & 0.370\sym{**} & 0.691 & 0.713 & \hpstyle 1 & \hpstyle 1 & \hpstyle 0 & \hpstyle 1 & 0.223\sym{***} & 0.261\sym{***} & 0.378\sym{**} & \hpstyle 2 & \hpstyle 2 \\
FR & \matcell{0.005} & \matcell{0.008} & \matcell{0.009} & 0.252\sym{***} & 0.332\sym{***} & 0.264\sym{***} & \hpstyle 1 & \hpstyle 1 & \hpstyle 4 & \hpstyle 1 & 0.168\sym{**} & 0.253\sym{*} & 0.224\sym{**} & \hpstyle 2 & \hpstyle 2 & \hpstyle 1 & \hpstyle 1 & 0.260\sym{***} & 0.331\sym{***} & 0.368\sym{**} & \hpstyle 3 & \hpstyle 2 \\
IT & \matcell{0.005} & \matcell{0.007} & \matcell{0.009} & 0.167\sym{***} & 0.177\sym{***} & 0.161\sym{***} & \hpstyle 2 & \hpstyle 1 & \hpstyle 4 & \hpstyle 1 & 0.160\sym{***} & 0.202\sym{**} & 0.223\sym{**} & \hpstyle 2 & \hpstyle 2 & \hpstyle 1 & \hpstyle 1 & 0.227\sym{***} & 0.263\sym{***} & 0.330\sym{**} & \hpstyle 1 & \hpstyle 4 \\
ES & \matcell{0.007} & \matcell{0.012} & \matcell{0.012} & 0.307\sym{**} & 0.661\sym{**} & 0.453\sym{**} & \hpstyle 1 & \hpstyle 1 & \hpstyle 0 & \hpstyle 1 & 0.366\sym{**} & 0.614\sym{***} & 0.553\sym{***} & \hpstyle 1 & \hpstyle 1 & \hpstyle 2 & \hpstyle 1 & 0.409\sym{***} & 0.674\sym{*} & 0.482 & \hpstyle 2 & \hpstyle 2 \\
NL & \matcell{0.007} & \matcell{0.009} & \matcell{0.008} & 0.329\sym{**} & 0.624\sym{**} & 0.423\sym{*} & \hpstyle 2 & \hpstyle 2 & \hpstyle 1 & \hpstyle 1 & 0.580\sym{**} & 0.570\sym{***} & 0.288\sym{*} & \hpstyle 3 & \hpstyle 0 & \hpstyle 1 & \hpstyle 1 & 0.345\sym{***} & 0.429\sym{***} & 0.425\sym{**} & \hpstyle 2 & \hpstyle 2 \\
BE & \matcell{0.003} & \matcell{0.007} & \matcell{0.008} & 0.197\sym{***} & 0.476\sym{**} & 0.322\sym{***} & \hpstyle 1 & \hpstyle 1 & \hpstyle 3 & \hpstyle 1 & 0.190\sym{***} & 0.417\sym{***} & 0.362\sym{***} & \hpstyle 2 & \hpstyle 2 & \hpstyle 0 & \hpstyle 1 & 0.183\sym{***} & 0.341\sym{**} & 0.384\sym{*} & \hpstyle 3 & \hpstyle 2 \\
AT & \matcell{0.009} & \matcell{0.012} & \matcell{0.011} & 0.510\sym{***} & 0.890 & 0.576\sym{*} & \hpstyle 1 & \hpstyle 1 & \hpstyle 1 & \hpstyle 1 & 0.374\sym{**} & 0.455\sym{**} & 0.375\sym{***} & \hpstyle 2 & \hpstyle 1 & \hpstyle 4 & \hpstyle 1 & 0.413\sym{***} & 0.500\sym{***} & 0.416\sym{**} & \hpstyle 1 & \hpstyle 2 \\
PT & \matcell{0.008} & \matcell{0.010} & \matcell{0.011} & 0.419\sym{*} & 0.536\sym{***} & 0.443\sym{**} & \hpstyle 1 & \hpstyle 1 & \hpstyle 2 & \hpstyle 1 & 0.350\sym{*} & 0.495\sym{**} & 0.554\sym{**} & \hpstyle 1 & \hpstyle 1 & \hpstyle 2 & \hpstyle 1 & 0.433\sym{***} & 0.453\sym{**} & 0.433\sym{**} & \hpstyle 3 & \hpstyle 2 \\
\bottomrule
\end{tabular}%
}
\vspace{0.15cm}
\parbox{0.96\textwidth}{\footnotesize All models use the same matrix-completed predictor panel, retaining their original model-specific predictor scope and forecasting specifications. RMSFEs are evaluated over the common available forecast dates of all four models within each country, period and month of the quarter; the evaluation window and periods are assigned by the GDP reference-quarter date, as in the main table. The shaded block reports the Matrix MF--TPRF RMSFE for M1, M2, and M3 nowcasts. The remaining blocks report relative RMSFE with respect to VEC-P, VEC-C, and DFM; values below one favour Matrix MF--TPRF. Asterisks denote one-sided Diebold--Mariano significance in favour of Matrix MF--TPRF based on squared forecast errors and a Newey--West HAC variance estimator ($^{*}\, p\!<\!0.10$, $^{**}\, p\!<\!0.05$, $^{***}\, p\!<\!0.01$).}
\end{table}
\FloatBarrier

\subsection{Euro area GDP growth nowcasts}
\label{app:nowcast_EA}

\begin{table}[H]
    \centering
    \begingroup
    \small
    \renewcommand{\arraystretch}{1.12}
    \setlength{\tabcolsep}{5pt}
    \definecolor{topgray}{gray}{0.92}
    \captionsetup{font=footnotesize}

    \caption{Euro Area GDP growth nowcasting: RMSFE comparison}
    \label{tab:ea_rmsfe_matrix_vector}

    \resizebox{0.95\linewidth}{!}{%
        \begin{tabular}{@{}lccc@{\hspace{0.40cm}}ccc@{\hspace{0.40cm}}ccc@{}}
            \toprule
            & \multicolumn{3}{c}{\textbf{Matrix MF--TPRF}}
            & \multicolumn{3}{c}{\textbf{VEC-C}}
            & \multicolumn{3}{c}{\textbf{$\dfrac{\text{Matrix MF--TPRF}}{\text{VEC-C}}$}} \\
            \cmidrule(lr){2-4}
            \cmidrule(lr){5-7}
            \cmidrule(lr){8-10}
            \rowcolor{topgray}
            \textbf{Period}
            & \textbf{M1} & \textbf{M2} & \textbf{M3}
            & \textbf{M1} & \textbf{M2} & \textbf{M3}
            & \textbf{M1} & \textbf{M2} & \textbf{M3} \\
            \midrule
            Pre-COVID  & 0.004 & 0.004 & 0.005 & 0.003 & 0.005 & 0.006 & 1.258 & 0.953 & 0.902 \\
            COVID      & 0.073 & 0.074 & 0.068 & 0.069 & 0.068 & 0.065 & 1.060 & 1.101 & 1.043 \\
            Post-COVID & 0.003 & 0.006 & 0.007 & 0.014 & 0.008 & 0.009 & 0.193 & 0.807 & 0.821 \\
            \bottomrule
        \end{tabular}%
    }

    \vspace{0.12cm}
    \begin{minipage}{0.92\linewidth}
        \centering\footnotesize
        \textit{Notes:} RMSFEs are computed over common evaluable forecasts.
        Ratios below one favour Matrix MF--TPRF.
    \end{minipage}
    \endgroup
\end{table}

\vspace{0.15cm}

\begin{figure}[H]
    \centering
    \captionsetup{font=footnotesize}
    \includegraphics[
        width=\linewidth,
        height=0.45\textheight,
        keepaspectratio,
        trim={0cm 0.35cm 0cm 0.35cm},
        clip
    ]{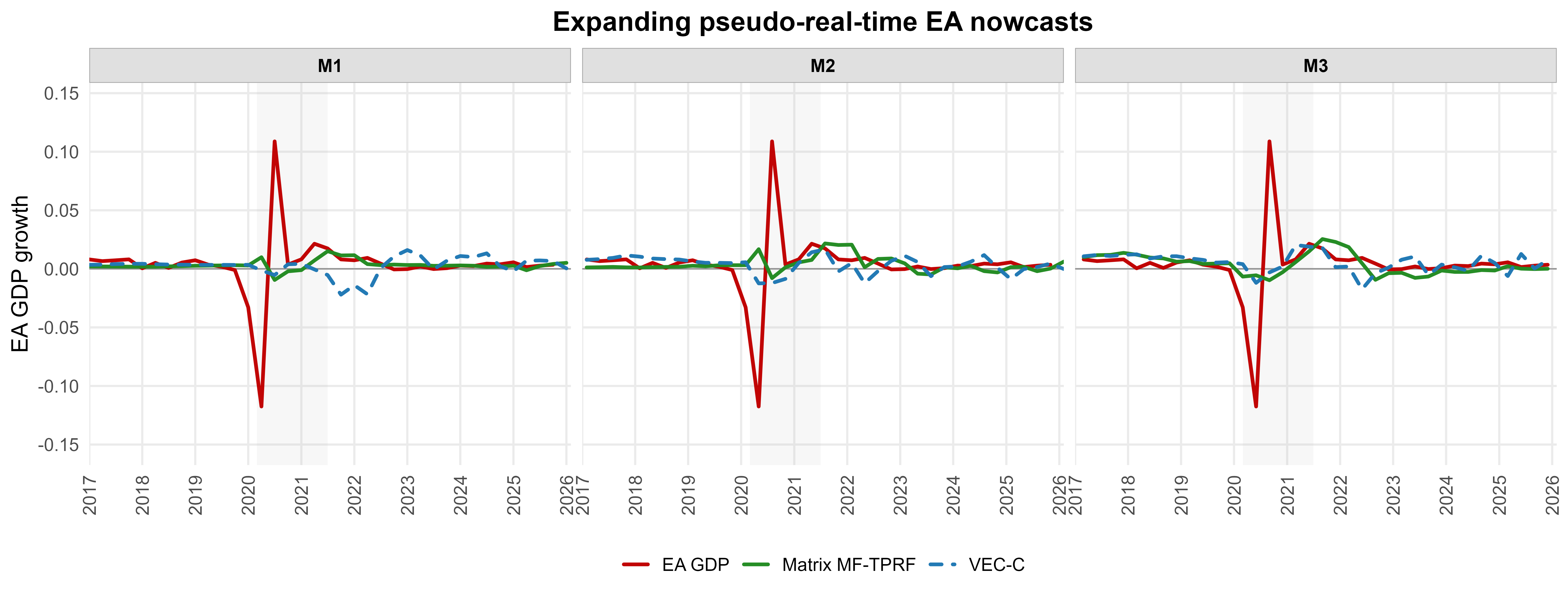}
    \caption{Pseudo-real-time nowcasts of euro-area GDP growth. Performance comparison between the
    Matrix MF--TPRF and VEC-C across the three months of the quarter, $M1$, $M2$, and $M3$.}
    \label{fig:ea_nowcasts_matrix_vecc}
\end{figure}
\FloatBarrier

\end{document}